%% file: main.tex
\documentclass[lettersize,journal]{IEEEtran}
\usepackage{amsmath,amssymb,amsfonts}
\usepackage{amsthm}
\usepackage{graphicx}
\usepackage{booktabs}
\usepackage{xcolor}
\usepackage{url}
\usepackage{cite}
\usepackage{tikz}
\usetikzlibrary{positioning,fit,backgrounds,arrows.meta}
\newtheorem{remark}{Remark}
\input{numbers}

\newif\ifshowchanges \showchangesfalse
\newcommand{\new}[1]{\ifshowchanges{\color{blue}#1}\else#1\fi}

\begin{document}

\title{Interaction-Aware Parking Spot Assignment for Automated Vehicle Fleets via Direct Policy Search}

\author{\new{Haewoo Lee, Seungtaek Kim, Chaeho Lim, and Seibum Ben Choi,~\IEEEmembership{Member,~IEEE}}%
\thanks{This work has been submitted to the IEEE for possible publication. Copyright may be transferred without notice, after which this version may no longer be accessible.}%
\thanks{\new{This work was supported by the National Research Foundation of Korea (NRF) grant funded by the Korea government (MSIT) (No.~RS-2024-00346702), and by the Ministry of Trade, Industry \& Energy (MOTIE, Korea) and the Korea Evaluation Institute of Industrial Technology (KEIT) (No.~20023815 and No.~20018181).}}%
\thanks{\new{Haewoo Lee, Seungtaek Kim, Chaeho Lim, and Seibum Ben Choi are with the Department of Mechanical Engineering, Korea Advanced Institute of Science and Technology (KAIST), Daejeon 34141, Republic of Korea (e-mail: zkdlgodn@kaist.ac.kr; kimst9o9@kaist.ac.kr; cheho0928@kaist.ac.kr; sbchoi@kaist.ac.kr).}}%
\thanks{\new{Corresponding author: Seibum Ben Choi.}}}

\maketitle

\begin{abstract}
\new{This paper studies parking spot assignment for fleets of automated vehicles that enter a shared lot. The spot given to each vehicle sets its own travel distance, but also how often its maneuver blocks, or is blocked by, those of other vehicles. Existing strategies either use hand-designed spacing rules, which are hard to generalize, or predict each vehicle's own parking time, which ignores the delay a decision causes for other vehicles. We propose an interpretable state-feedback policy that gives each vehicle the free spot with the lowest cost. The cost combines state features, such as interference with the targets of active vehicles at the spot and along the route to it, and the deviation from a target route length that adapts to remaining demand. Its 13 parameters are optimized directly on the episode-level fleet objective by direct policy search with the cross-entropy method. We compare the policy with random, closest-spot, data-driven, and customized spacing strategies from prior work in a closed-loop multi-vehicle simulator on a real lot layout. With 30 to 340 vehicles in empty and partially occupied lots, it is significantly faster than the best baseline in \nSigConds{} of \nTestConds{} scenarios, mainly because vehicles wait less at the entrance under high demand. One parameter vector works from light to saturated demand without retuning. When the arrival time of the next vehicle is known, an extension with one more parameter is significantly faster than the best baseline in \ext{v6Sig} of \ext{v6Tot} scenarios.}
\end{abstract}


\section{Introduction}
\label{sec:introduction}
 
\IEEEPARstart{A}{utomated} vehicles can park themselves, but a parking lot is a shared and tightly constrained space. \new{When many automated vehicles arrive within a short period, a vehicle performing a multi-point parking maneuver blocks the aisle for the vehicles behind it. This happens, for example, during a morning peak at an office, at an event venue, at the drop-off zone of an automated valet parking (AVP) facility, or at a port terminal where many imported and exported vehicles are moved~\cite{banzhaf2017future,wang2023pse,rolfs2024terminal}. If each vehicle simply takes the free spot closest to the entrance, the maneuvers concentrate in a few aisles and the following vehicles queue behind them. A choice that is good for one vehicle can thus be poor for the fleet. Fleet efficiency therefore depends strongly on which spot each arriving vehicle is sent to, not only on how well each vehicle drives.}

\new{Several strategies have been proposed for assigning spots inside a lot. Shen~et~al.~\cite{shen2020fleet} showed on a small two-block lot that keeping consecutive vehicles a minimum number of spots apart reduces the mean parking time. A grid search over this single parameter gave an optimal spacing of about four spots. They later presented a multi-vehicle parking simulator of the Dragon Lake Parking (DLP) lot~\cite{dlp,shen2022parkpredict} with hierarchical path planning and collision avoidance, and compared random, closest-spot, data-driven, and hand-designed (``customized'') assignment~\cite{shen2026parking}. The customized strategy, which spaces consecutive assignments by hand, performed best in the empty lot. However, the authors note that it depends on human judgment, is hard to automate or generalize, and was not applied to partially occupied lots.}

\new{Their best automatic strategy is data-driven: a small neural network predicts the parking time of the arriving vehicle for each empty spot from traffic features, such as the moving vehicles along the route and the entrance queue, and the spot with the lowest prediction is chosen~\cite{shen2026parking}. However, a vehicle's own parking time is a selfish criterion. It ignores the delay that the decision causes for later vehicles, which is exactly what spacing avoids. This is the parking analogue of selfish routing, in which each user minimizes its own travel time given the congestion caused by others, and the resulting equilibrium does not minimize the total travel time~\cite{roughgarden2002selfish}. Alternatively, a simulation-based genetic algorithm can optimize a fixed assignment sequence for a given arrival scenario~\cite{wang2023pse}. Such an open-loop sequence, however, must be re-optimized whenever the number of vehicles, the arrival times, or the initial occupancy change. Deep reinforcement learning has also been applied to spot allocation in an AVP garage with entering and leaving vehicles~\cite{xie2023drl}. There, the parking duration announced by each driver is matched to the spot location, and the interaction between vehicles is simplified: a maneuver blocks the road for a fixed time.}

\new{In our setting, vehicles interact at the level of maneuvers. A multi-point maneuver blocks an aisle for a time that depends on the geometry, and the following vehicles yield and queue, so the delay propagates back to the entrance. The effect of an assignment on the fleet, such as the waiting it causes for later vehicles, therefore appears only later. A reward based on the vehicle's own parking time is available once the vehicle has parked, but it misses this effect. A reward that includes the effect is known only after the affected vehicles have parked, often near the end of the episode, and by then it is mixed with the effects of later assignments.}

\new{To address these limitations, we define the assignment policy as choosing, at each arrival, the empty spot that minimizes an interpretable cost of the current state. We optimize the cost coefficients directly on the fleet objective by simulating complete episodes. Evaluating complete episodes avoids assigning the fleet delay to individual decisions, at the price of a small, structured policy class. The cost terms encode simple intuitions about fleet parking instead of learning them from data: the route length to a spot, interference with the targets of active vehicles in the same aisle, routes that pass these targets, zone continuity, and a demand-pressure term. The demand-pressure term shifts the preference from near to far spots as the remaining demand grows relative to the free capacity. The optimization only has to balance these terms, which keeps the search space small and the policy readable. The objective can be evaluated only by simulation and changes in steps when a selected spot changes. We therefore optimize the coefficients with the cross-entropy method (CEM)~\cite{rubinstein1999cem,deboer2005tutorial,mannor2003cem}, a derivative-free direct policy search (DPS) method~\cite{deisenroth2013survey}.}

The main contributions of this paper are summarized as follows:
\begin{enumerate}
    \item \new{A fleet-level formulation of spot assignment. The assignment policy is optimized directly on the episode-level mean parking time of the fleet by direct policy search with the cross-entropy method, so the delay a decision causes for later vehicles is part of the objective.}
    \item An interpretable cost policy whose terms encode simple intuitions about fleet parking: keeping consecutive targets apart, avoiding \new{routes past the targets} of other vehicles, and shifting the preferred spot distance with demand. Its \new{13} optimized parameters can be read as spacing and route-length preferences, and the policy covers light to saturated demand without retuning.
    \item \new{An evaluation against random, closest-spot, data-driven, and customized strategies in the same simulator. The policy is significantly faster than the best baseline in \nSigConds{} of \nTestConds{} scenarios, mostly through shorter waiting at the entrance under high demand. It remains the fastest in nearly all conditions not seen in training (whole lot, partially occupied lots, demand-prediction errors, and non-Poisson arrivals), and its ranking is unchanged in a closed-loop MPC tracking check.}
\end{enumerate}

\new{We consider only inbound traffic, i.e., vehicles entering and parking. This matches the applications above, in which many vehicles arrive within a short period. It also isolates the effect of the assignment: with outbound traffic, the results would also depend on how entering and leaving vehicles yield to each other. Mixed traffic and the design of its yielding rules are left to future work.}

\new{The rest of this paper is organized as follows. Section~\ref{sec:related} reviews related work. Section~\ref{sec:sim} describes the multi-vehicle parking simulator. Section~\ref{sec:method} formulates the fleet assignment problem and presents the cost policy and its optimization by direct policy search. Section~\ref{sec:exp} reports the results in the training region, interprets the optimized policy, and extends it to a known arrival time of the next vehicle. Section~\ref{sec:extend} evaluates the policy beyond the training conditions, and Section~\ref{sec:conclusion} concludes with limitations and future work.}

\section{Related Work}
\label{sec:related}
\textbf{Parking management and assignment.} \new{Smart parking systems allocate spaces or lots to drivers through reservation and pricing~\cite{geng2013smart,kotb2016iparker}. Multi-agent reinforcement learning has been applied to a pricing game between a lot manager and automated vehicles~\cite{boateng2025avpc} and to online assignment among lots with partially connected vehicles~\cite{zhang2022online}. These models abstract away the vehicle kinematics and the interactions inside the lot. In high-density garages, layouts and parking and retrieval sequences are designed so that vehicles can be stored and retrieved with few or no relocations of other vehicles~\cite{banzhaf2017kdeques,guo2023garage,choe2026drop}. The concern there is access in a dense layout, not interference between maneuvers in shared aisles. Multi-vehicle automated valet parking has been addressed with prioritized multi-agent path finding~\cite{okoso2019mapf,chen2026avpc}, distributed MPC on predefined routes after the target spots and paths are computed~\cite{kneissl2021multi}, a distributed Autoware stack in which each vehicle takes the first available spot~\cite{islam2026dmvavp}, and learned reactive maneuvers into assigned spots~\cite{wei2026copark}. These works plan how vehicles reach their targets, whereas we study which target each arriving vehicle should get. Spot assignment inside a lot has been optimized as a fixed sequence for a given scenario, with a simulation-based genetic algorithm in an agent-based model with a uniform maneuver time~\cite{wang2023pse}. It has also been learned with deep reinforcement learning in a SUMO model in which a maneuver blocks the road for a fixed time, so vehicles interact only through this blocking and car following~\cite{xie2023drl}. Closest to our work are the studies of Shen~et~al.~\cite{shen2020fleet,shen2026parking} discussed in Section~\ref{sec:introduction}. We build on their simulation framework and baselines, in which vehicles have kinematics and maneuver geometry and interact through yielding rules.}

\textbf{Direct policy search.} \new{Direct policy search optimizes the parameters of a policy directly from sampled episodes, without learning a value function. Model-free variants need many episodes, which is acceptable when episodes are cheap to simulate~\cite{deisenroth2013survey}. Evolution strategies~\cite{salimans2017es} and random search over static linear policies~\cite{mania2018simple} have been shown to compete with reinforcement learning on standard benchmarks. Our setting is closest to the noisy CEM for Tetris~\cite{szita2006tetris}, which optimizes the weights of a hand-crafted linear evaluation function over candidate placements. A policy with a readable structure is easier to interpret and verify~\cite{verma2018pirl}. In traffic signal control, an interpretable policy tuned with CMA-ES~\cite{hansen2016cma} was competitive with a deep Q-network policy, although it needed far more episodes~\cite{ault2020interpretable}.}

\section{Multi-Vehicle Parking Simulator}
\label{sec:sim}
\begin{figure}[t]
\centering
\includegraphics[width=\columnwidth]{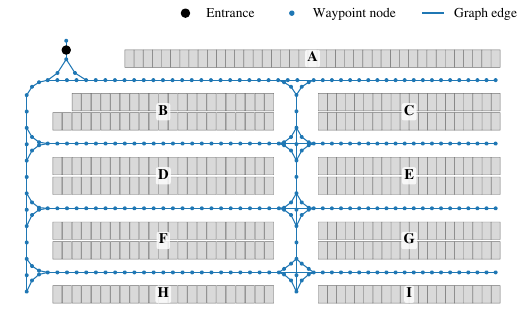}
\caption{Layout of the Dragon Lake Parking lot~\cite{shen2022parkpredict}: 340 perpendicular spots in nine zones (A--I), the entrance, and the waypoint graph of the aisles.}
\label{fig:map}
\end{figure}

We re-implemented the simulation framework of~\cite{shen2026parking} and use 340 perpendicular spots of the DLP lot~\cite{shen2022parkpredict} in nine zones (A--I) with one entrance (Fig.~\ref{fig:map}). Each vehicle is a $4.4\times1.8$\,m rectangle that moves according to the kinematic bicycle model~\cite{kong2015kinematic} with the reference point at the rear axle,
\begin{equation}
\dot x = v\cos\psi,\quad \dot y = v\sin\psi,\quad \dot\psi = \tfrac{v}{L}\tan\delta,\quad \dot v = a,
\label{eq:bicycle}
\end{equation}
where $(x,y)$ is the position of the rear axle, $\psi$ the heading, $v$ the speed, $\delta$ the steering angle, $a$ the acceleration, and $L = 2.7$\,m the wheelbase. \new{We integrate the model by the forward Euler method with a time step of $0.1$\,s. When a vehicle can enter the lot, it is assigned a spot (Section~\ref{sec:method}) and then goes through two phases. In \emph{cruising}, it drives along the aisles to the spot; in \emph{maneuvering}, it parks rear-first with a sequence of forward and reverse segments. In both phases, decentralized interaction rules resolve conflicts with other vehicles, as described below.}

\begin{figure}[t]
\centering
\includegraphics[width=\columnwidth]{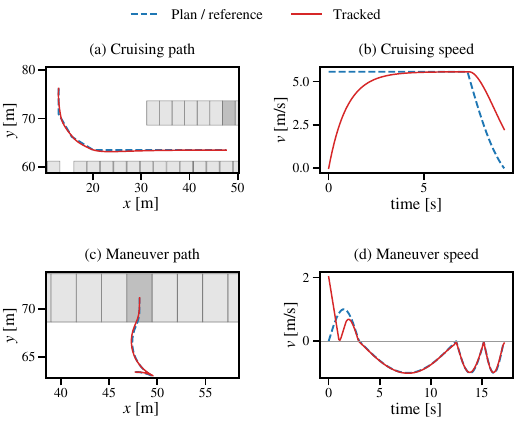}
\caption{Planning and tracking of one vehicle. (a), (b) Cruising: shifted A* route, Stanley path, and speed. (c), (d) Maneuver: Reeds--Shepp reference as executed in the replay mode, and its tracking by the nonlinear MPC (negative speed = reverse).}
\label{fig:tracking}
\end{figure}

\textbf{Cruising.} \new{As in~\cite{shen2026parking}, a vehicle plans the shortest route to its spot with A*~\cite{hart1968astar} on the waypoint graph of the aisles (Fig.~\ref{fig:map}) and follows it with a Stanley controller~\cite{hoffmann2007stanley}. In our implementation, the route is shifted 1.5\,m to the right of the aisle centerline, so vehicles driving in opposite directions keep to separate sides. The path does not depend on other vehicles, so it is computed once when the vehicle enters, by simulating the Stanley law in~\eqref{eq:cruise}. During the episode, the vehicle moves along this path with the proportional speed controller in~\eqref{eq:cruise}:}
\begin{equation}
\delta = \psi_e + \arctan(\new{k_s}\,e/v),\quad \dot v = k_v\,(v_{\mathrm{ref}} - v),
\label{eq:cruise}
\end{equation}
where $\psi_e$ and $e$ are the heading and cross-track errors at the front axle, \new{$k_s = 1$}, $|\delta| \le 0.6$\,rad, $k_v = 1\,\mathrm{s}^{-1}$, and $v_{\mathrm{ref}}$ is $20$\,km/h, reduced linearly to zero over the last 8\,m before the maneuver and modified by the yielding and gap-keeping rules below (Fig.~\ref{fig:tracking}(a), (b)).

\textbf{Maneuvering.} \new{Near its spot, the vehicle parks rear-first along a Reeds--Shepp~\cite{reeds1990optimal} path with its minimum turning radius (about 3.9\,m). The path keeps at least 0.1\,m from the vehicles in the neighbouring and facing spots, which are all assumed to be occupied. The path does not end directly at the center of the spot. It ends at a point shifted by an offset $o$ along the axis of the spot and is completed by a straight reverse segment of length $o$; $o$ is increased from 0.25\,m to 2.5\,m in steps of 0.25\,m until the clearance condition holds. Unlike the cruising speed, which must react to other vehicles, the maneuver speed is fixed in advance: a forward or reverse segment of length $L_s$ is traversed along}
\begin{equation}
s(t) = \tfrac{L_s}{2}\bigl(1-\cos(\pi t/T_s)\bigr),\quad v(t) = \new{\pm} v_{\max}\sin(\pi t/T_s),
\label{eq:sine}
\end{equation}
where $T_s = \pi L_s/(2 v_{\max})$ is the duration of the segment and $v_{\max} = 1$\,m/s, so \new{each segment starts and ends at rest. A maneuver therefore occupies the aisle for $\pi/(2v_{\max})$ times its path length} (Fig.~\ref{fig:tracking}(c), (d)).

\new{A nonlinear MPC on the model~\eqref{eq:bicycle}~\cite{kong2015kinematic} can track the reference. At every time step, it optimizes the steering angle and acceleration over a horizon of 20 steps (2\,s), minimizing the weighted deviation from the reference states and inputs subject to $|\delta| \le 0.6$\,rad, $|a| \le 2$\,m/s$^2$, and $|v| \le 3$\,m/s, and applies the first input. The problem is formulated with CasADi~\cite{andersson2019casadi} and solved with IPOPT~\cite{wachter2006ipopt}. The reference already keeps a clearance to the neighbouring vehicles, so the MPC has no separate collision-avoidance constraints and relies on tracking the reference closely. MPC tracking is too slow for the optimization: one episode takes several minutes, whereas one CEM run evaluates about 69{,}000 episodes (Section~\ref{sec:cem}). The simulator therefore has two modes that differ only in this step. In the \emph{replay mode}, used for all optimization runs and the large-scale experiments, the vehicle is assumed to follow the maneuver reference exactly, starting from rest. This neglects the deceleration from the cruising speed (about 2\,m/s at the start of the maneuver, Fig.~\ref{fig:tracking}). An episode of the training set then takes less than 1\,s on average on one CPU core. In the \emph{tracking mode}, the policies obtained in the replay mode are re-evaluated with the MPC in the loop (Section~\ref{sec:mpc}). A maneuver is complete when the vehicle is within 10\,cm and $5^\circ$ of the final reference pose at a speed below 0.05\,m/s. Cruising and the interaction rules are the same in both modes.}

\textbf{Interaction rules.} \new{Conflicts between vehicles are resolved by the yielding rules of~\cite{shen2026parking}, under which each vehicle switches between cruising and yielding. A vehicle yields when a collision with another vehicle is predicted in the near future and the other vehicle has priority. A vehicle that has started its maneuver keeps priority until the maneuver is complete. A yielding vehicle sets $v_{\mathrm{ref}} = 0$ in~\eqref{eq:cruise}. We use a prediction horizon of 3\,s and enlarge each vehicle body by 0.35\,m on every side. We also add a gap-keeping rule. Without it, vehicles arriving in quick succession could follow each other so closely that a vehicle about to start its maneuver had no room to do so, and the aisle was blocked. A cruising vehicle therefore replaces $v_{\mathrm{ref}}$ in~\eqref{eq:cruise} by $\min\{v_{\mathrm{ref}},\,k_b(d - d_{\min})\}$ (not below zero), where $d$ is the bumper-to-bumper gap to the vehicle ahead in the same lane, $d_{\min} = 5$\,m, and $k_b = 5\,\mathrm{s}^{-1}$. This bound has the form of the control barrier function condition $\dot h \ge -k_b h$~\cite{ames2019cbf} for $h = d - d_{\min}$, with the speed regarded as the input. It only filters the speed reference and gives no formal guarantee, since the actual speed follows the reference with a lag. While yielding or when this bound is active, the gain $k_v$ in~\eqref{eq:cruise} is raised to $k_b$. These rules are fixed throughout; only the assignment policy changes between experiments.}

\section{Problem Formulation and Method}
\label{sec:method}
This section formulates the fleet assignment problem, defines the interpretable cost policy, and describes its optimization by the cross-entropy method (Fig.~\ref{fig:overview}).
\input{figures/overview}
\subsection{Problem formulation}
\label{sec:problem}
\new{The lot contains a set of perpendicular parking spots $\mathcal{S}$ and a single entrance. Entering vehicles $i=1,\dots,N$ arrive at times $t_i^{\mathrm{arr}}$. Their headways (times between consecutive arrivals) are independent and exponentially distributed with mean $h$, i.e., a Poisson process; Section~\ref{sec:gamma} considers other headway distributions. Unless stated otherwise, the lot is initially empty (Section~\ref{sec:preocc}). When vehicle $i$ can physically enter (no other vehicle within 6\,m of the entrance), the central infrastructure assigns it a spot $a_i \in \mathcal{S}_{\mathrm{free}}(t)$. The choice can use the current state $s(t)$: the positions, velocities, modes, and targets of all active vehicles (those that have entered the lot but not yet parked), the set of free spots (neither occupied nor assigned to an active vehicle), the number of vehicles waiting at the entrance, and the number of vehicles still to arrive, but not their arrival times. We target facilities where many vehicles arrive within a short period and the total number of arriving vehicles is roughly known in advance, such as port terminals, event venues, and reservation-based valet parking. This number need not be exact; Section~\ref{sec:demand} examines the effect of errors in it. Of the baselines, Data-driven (Section~\ref{sec:setup}) also uses information on future demand, namely the mean arrival rate. After the assignment, the vehicle drives and parks autonomously under the rules of Section~\ref{sec:sim}. The objective is the mean parking time}
\begin{equation}
J(\pi) = \mathbb{E}\Big[\frac{1}{N}\sum_{i=1}^{N} \big(t_i^{\mathrm{park}} - t_i^{\mathrm{arr}}\big)\Big],
\label{eq:objective}
\end{equation}
where $t_i^{\mathrm{park}}$ is the time vehicle $i$ comes to rest in its spot\new{,} and the expectation is over arrival processes. Note that \eqref{eq:objective} includes the time spent queuing at the entrance, so a policy cannot hide congestion by blocking the entrance. \new{The assignments and the yielding decisions are discrete and act in closed loop among up to hundreds of vehicles. $J$ is therefore non-differentiable with respect to the policy and can only be evaluated by simulation.} We also require that all vehicles park without collision. The interaction rules do not guarantee this in every case, so policies that violate it are penalized during the optimization (Section~\ref{sec:cem}).

\subsection{Policy class}
\label{sec:policy}
The policy assigns the arriving vehicle to the free spot of lowest cost,
\begin{equation}
a = \arg\min_{j \in \mathcal{S}_{\mathrm{free}}} C_j(s;\theta),
\label{eq:policy}
\end{equation}
with
\begin{multline}
C_j = \new{c_L(D(s))}\,L_j + w_{L2}\,L_j^2 + w_I\,I_j \\
 + \new{w_{B}\,\big(1-g+g\,E(s)\big)\,B_j + w_Z\,Z_j} ,
\label{eq:cost}
\end{multline}
\new{with the demand-dependent route-length coefficient $c_L(D) = w_T - w_D\,\sigma\big(\kappa(D-D_0)\big)$,} where $\sigma(x) = 1/(1+e^{-x})$ is the logistic function. The terms encode three intuitions about fleet parking: \new{park farther from the entrance when more vehicles are still to come} ($L_j$, $D(s)$); keep spots apart so that maneuvers do not overlap ($I_j$); and \new{avoid routes on which the maneuvers of other vehicles would block the vehicle ($B_j$)}. In addition, $Z_j$ favours filling one zone at a time. All terms are computed from the current state:
\begin{itemize}
\item $L_j$: route length from the entrance to spot $j$ (per 100\,m).
\item $D(s)$: demand pressure, the number of vehicles still to be assigned relative to the number of free spots, defined as
\begin{equation}
D(s) = \frac{n_{\mathrm{remaining}}+1}{n_{\mathrm{free}}} + w_q\,\frac{n_{\mathrm{queue}}}{5},
\label{eq:demand}
\end{equation}
where $n_{\mathrm{remaining}}$ is the number of other vehicles that have not yet entered (the $+1$ counts the vehicle being assigned), $n_{\mathrm{queue}}$ the number of those already waiting at the entrance, and $n_{\mathrm{free}}$ the number of free spots. \new{Through $c_L(D)$, the preferred route length moves} away from the entrance when $D(s)$ exceeds the threshold $D_0$, with sharpness $\kappa$.
\item $I_j$: interference with the targets of active vehicles $m$, defined as
\begin{equation}
I_j = \sum_{m} c_m\,\sigma\big((d_0 - d_{jm})/\tau\big),
\label{eq:interf}
\end{equation}
where $d_{jm}$ is the distance\new{, in spots, between spot $j$ and the target of $m$ along their common aisle (one for adjacent spots; spots in the facing row count as the same aisle, and targets in other aisles do not contribute). The weight is} $c_m=1$ for waiting or maneuvering vehicles and $c_m=\rho_c$ for vehicles still cruising.
\item \new{$B_j$}: number of active vehicles whose targets lie on the route to $j$ (the new vehicle would be blocked by their maneuvers).
\item $Z_j$: fraction of active vehicles whose target lies in a different zone from spot $j$ (zero if there are no active vehicles); it favours the zone that is currently being filled.
\item $E(s)\in\{0,1\}$: indicates whether some free spot \new{$k$} has neither interference nor path blocking \new{($I_k<0.5$ and $B_k=0$), an ``escape'' option}. For $g$ close to one, the path-blocking cost is applied only when such an option exists\new{. Otherwise,} it would only push vehicles to the spots nearest the entrance and pack them densely there.
\end{itemize}
\new{The route-length cost $c_L(D)\,L_j + w_{L2}\,L_j^2$ in~\eqref{eq:cost} is, for $w_{L2}>0$, smallest at the target route length}
\begin{equation}
L^*(D) = -\frac{\new{c_L(D)}}{2w_{L2}}.
\label{eq:target}
\end{equation}
\new{Below, $L^*$ is reported in meters, i.e., 100\,m times the value of~\eqref{eq:target}.}
Since \new{$c_L(D)$} decreases with $D$, the target moves away from the entrance as demand grows. This target is a preference of the route-length terms only; the assignment balances it against the interference and blocking costs. Without the quadratic term ($w_{L2}=0$), the route-length cost would be linear in $L_j$ and could only prefer the nearest or the farthest spots.

\new{The logistic functions act as smooth switches on distance and demand, with optimized position and sharpness. The gate $g$ lets the optimizer decide whether the path-blocking cost depends on $E(s)$.} The parameter vector
\begin{equation}
\theta = (w_T, w_I, d_0, \tau, \rho_c, w_B, w_Z, w_D, \kappa, D_0, w_q, g, w_{L2})
\label{eq:theta}
\end{equation}
has \new{13} entries, each with a physical interpretation and a bounded range.

\begin{remark} \label{rem:feedback}
The policy~\eqref{eq:policy} is a feedback policy: the assignment depends only on the current state $s$. Unlike an open-loop allocation plan optimized for a given demand~\cite{wang2023pse}, the same $\theta$ \new{can} therefore \new{be} applied without re-optimization when the number of vehicles, the arrival process, or the initial occupancy change.
\end{remark}

\subsection{Cross-entropy method}
\label{sec:cem}
We use CEM~\cite{rubinstein1999cem,deboer2005tutorial,mannor2003cem} (Fig.~\ref{fig:overview}) for its simplicity; other black-box optimizers such as CMA-ES~\cite{hansen2016cma} could be used instead. CEM repeatedly samples candidate parameter vectors from a Gaussian distribution, evaluates them, and moves the distribution toward the best ones.

\new{We optimize $\theta$ in normalized coordinates $u\in[0,1]^{13}$ with a diagonal Gaussian search distribution (initial mean $0.5$, standard deviation $0.3$). In each of 80 iterations, we sample 48 candidates and evaluate each on a set of $M$ training conditions $c$ (number of vehicles, mean headway, allowed zones, arrival seed). The new mean and standard deviation $\varsigma$ are $0.7$ times those of the 10 best candidates plus $0.3$ times the previous values, with a floor of $0.02$ on $\varsigma$. The best candidate found so far is always kept. Samples are clipped to $[0,1]$ and mapped linearly to the parameter ranges of Table~\ref{tab:theta}. Following Szita and L\H{o}rincz~\cite{szita2006tetris}, we add a decaying noise term to the standard deviation in iteration $t$,}
\begin{equation}
\varsigma \leftarrow \sqrt{\varsigma^2 + z_t^2},\quad z_t = 0.1\max(0,\,1 - t/60),
\label{eq:noise}
\end{equation}
in normalized coordinates. \new{The noise keeps the search distribution from shrinking too early~\cite{szita2006tetris}} and vanishes before the end.
Candidates are ranked by
\begin{equation}
F(\theta) = 10\cdot U(\theta) + \frac{1}{M}\sum_{c=1}^{M} \frac{J_c(\theta)}{J_c^{\mathrm{ref}}},
\end{equation}
where $U$ counts conditions with a collision or an incomplete episode and $J_c^{\mathrm{ref}}$ is the parking time of the Customized rule (Section~\ref{sec:setup}), used only to normalize scales across conditions.
Each ratio $J_c(\theta)/J_c^{\mathrm{ref}}$ is capped at 9.9, so \new{a} single violation outweighs any difference in parking time. The training set $\mathcal{C}_{\mathrm{ABC}}$ covers zones A, B, and C (125 spots, Fig.~\ref{fig:map}) with 30, 60, and 125 entering vehicles, Poisson arrivals with mean headways of 4, 8, and 12\,s, and two arrival seeds per combination (18 conditions). One CEM run thus evaluates $80\times48\times18 = 69{,}120$ episodes and takes about 53\,min with 18 parallel workers on a desktop CPU (Intel Core i5-13500). All evaluation seeds are disjoint from the training seeds. \new{CEM can converge to different solutions from different random seeds. We therefore run noisy CEM four times and select the run with the lowest training cost $F$. This selection uses training conditions only, so the evaluation stays independent of it.} In the results, DPS denotes the policy obtained in this way; Section~\ref{sec:staged} examines training on larger regions.

\section{Results in the Training Region}
\label{sec:exp}
\new{This section reports results in zones A--C, where DPS is trained. It describes the setup and baselines, compares DPS with the baselines, examines the search and the cost terms, and interprets the optimized policy. It then examines light traffic and an extension that uses the arrival time of the next vehicle; this extension is evaluated on all scenarios of Sections~\ref{sec:exp} and~\ref{sec:extend}.}

\subsection{Setup and baselines}
\label{sec:setup}
\new{DPS is trained on zones A, B, and C, the rows along the entrance aisle (125 assignable spots, Fig.~\ref{fig:map}). All policies see the same arrival times, drawn from a random stream that does not depend on the policy. We therefore compare DPS with the best baseline of each scenario by an exact paired sign-flip permutation test, with Holm correction across all scenarios of both sections (Section~\ref{sec:stats}). Unless stated otherwise, the lot is initially empty and arrivals are Poisson.}\footnote{Animations of representative episodes are available at \url{https://github.com/Haewoo-Lee/parking-dps}.}

\new{We compare DPS with the four strategies of~\cite{shen2026parking}, all run in the same simulator with the same interaction rules.}
\begin{itemize}
\item \textbf{Random}: uniformly random free spot.
\item \textbf{Closest}: free spot with the smallest Euclidean distance to the entrance.
\item \textbf{Data-driven}: \new{an MLP predicts the vehicle's own parking time from the seven features of~\cite{shen2026parking} (spot coordinates, route length, moving vehicles along the route and near the spot, arrival rate, entrance queue), and the spot with the lowest prediction is chosen. The MLP has hidden layers $(84,10)$ with ReLU activations and is trained with Adam (learning rate $0.01$) on the mean-squared error. We have no human data for our simulator, so we generate training data with the Random policy: 40 episodes for each combination of 30, 60, and 125 vehicles in zones A--C or 30, 85, 170, and 340 vehicles on the whole lot, with mean headways of 4, 8, and 12\,s (as for DPS, 16\,s is not used for training). In our tests, training only on light traffic, as in~\cite{shen2026parking}, gave slower assignments under high demand. We train three networks from random initializations for 300 epochs each and keep the one with the lowest error on a random 20\% validation split.}
\item \textbf{Customized}: \new{this strategy keeps consecutive assignments a minimum distance apart while keeping them close to the entrance. We implement it as a rule that fills groups of rows in order of their distance from the entrance (zone A, then the north rows of zones B and C, then their south rows, and so on). Within a group, it chooses the farthest free spot that is at least $\Delta p = 4$ spots away from all active targets in the same aisle and not on their routes. $\Delta p = 4$ is the smallest spacing at which vehicles parking at consecutive targets in the same aisle do not block each other's maneuvers in our simulator; with $\Delta p = 3$, they still had to wait for each other. Because the rule chooses only among free spots, it also applies to partially occupied lots (Section~\ref{sec:preocc}).}
\end{itemize}

\subsection{Comparison with baselines}
\label{sec:abc}
\new{Table~\ref{tab:abc} varies the number of entering vehicles (30, 60, and 125; 125 fills the region) and the mean headway (4--16\,s; 16\,s is outside the training set). DPS is faster than all baselines in every scenario, and its mean yielding time is below 3\,s per vehicle. The gain is largest when vehicles arrive quickly. With 125 vehicles at 4\,s, DPS needs \res{abc}{125x4}{CEM}\,s, Customized (the best baseline) \res{abc}{125x4}{Customized}\,s, and Random \res{abc}{125x4}{Random}\,s. Closest and Data-driven send consecutive vehicles to adjacent spots near the entrance, and their maneuvers block the entrance aisle. In this scenario they need \res{abc}{125x4}{Closest} and \res{abc}{125x4}{DataDriven-all}\,s, of which \rese{abc}{125x4}{Closest} and \rese{abc}{125x4}{DataDriven-all}\,s are waiting at the entrance. Under congestion, the time spent driving, following, and maneuvering varies much less between policies than the waiting at the entrance. The gain of DPS therefore comes mostly from shorter waiting at the entrance (Table~\ref{tab:decomp}). Customized rarely yields, but it fills its preferred rows from the far end, while DPS uses spots closer to the entrance when demand pressure is low. With 30 vehicles at 16\,s, DPS needs \res{abc}{30x16}{CEM}\,s and Customized \res{abc}{30x16}{Customized}\,s, and almost all of the difference is in driving and maneuvering (\resm{abc}{30x16}{CEM} versus \resm{abc}{30x16}{Customized}\,s, Table~\ref{tab:decomp}). With 125 vehicles at headways of 8\,s or more, DPS is faster than Customized by less than 2\,s. Over the 20 seeds, the 95\% confidence interval of each DPS mean is within $\pm$\ciDpsAbc{}\,s, while those of the baselines reach $\pm$\ciBaseAbc{}\,s. Section~\ref{sec:stats} reports the statistical tests for all scenarios.}

\input{tables/abc}

\input{tables/decomp}

\subsection{Search variability and ablation}
\label{sec:restarts}
\new{Four restarts of noisy CEM on $\mathcal{C}_{\mathrm{ABC}}$ reach similar training costs ($F = $ \ext{rsFMin}--\ext{rsFMax}) and similar mean parking times over the 12 evaluation conditions (\ext{rsMeanMin}--\ext{rsMeanMax}\,s). Their light-demand target route lengths $L^*(0.05)$ lie between \ext{rsNoisyLMin} and \ext{rsNoisyLMax}\,m, and their interference ranges $d_0$ between \ext{rsNoisyDMin} and \ext{rsNoisyDMax} spots. The runs differ most with 125 vehicles at 4\,s (\ext{rs125Min}--\ext{rs125Max}\,s), a condition with only two arrival seeds in the training set. DPS is the run with the lowest training cost (Section~\ref{sec:cem}), although \ext{rs125Faster} other runs are faster in this condition. Selecting by the training cost keeps the evaluation independent of the selection.}

\label{sec:ablation}
\new{Table~\ref{tab:ablation} fixes one term at a time to zero and re-optimizes the other parameters with three noisy CEM runs per variant (different seeds, one of them that of DPS). The table reports means over the runs, and the conclusions below hold in each run. Under congestion, interference and path blocking matter most. With 125 vehicles at 4\,s, the mean parking time is \res{abc}{125x4}{CEM}\,s for DPS (\ext{ablAll125}\,s on average over the four noisy runs of the full policy). It rises to \res{abl3}{125x4}{abl-noI}\,s without the interference term ($w_I$), with collisions in some evaluation episodes, and to \res{abl3}{125x4}{abl-noBin}\,s without the path-blocking term ($w_B$). Without these terms, consecutive vehicles are no longer kept apart, or they are sent along routes blocked by other vehicles' maneuvers. In light traffic, the demand-dependent target route length matters. With 30 vehicles at 16\,s, the mean parking time rises from \res{abc}{30x16}{CEM}\,s to \res{abl3}{30x16}{abl-noD}\,s without the demand-pressure term ($w_D$) and to \res{abl3}{30x16}{abl-noL2}\,s without the quadratic route-length term ($w_{L2}$), though by less in one of the three runs. \new{Without $w_D$, the route-length cost no longer changes with demand. Without $w_{L2}$, it is linear in $L_j$, so the target route length~\eqref{eq:target} is undefined and the cost can prefer only the nearest or the farthest spots.} Removing the escape gate ($g$) raises the mean parking time under congestion from \res{abc}{125x4}{CEM}\,s to \res{abl3}{125x4}{abl-noGate}\,s. Removing the linear route-length term ($w_T$) or the zone-continuity term ($w_Z$) changes the results little, because the other terms can take over their role. In particular, the zone-continuity term, the only term that needs zone labels of the layout, is not essential.}

\textbf{Form of the cost.} \new{We also replace the cost with an MLP over the same features and the number of cruising vehicles that still have to pass spot~$j$ (one hidden layer of eight tanh units; 83 parameters with $d_0$, $\tau$, and $\rho_c$). We optimize it with the same procedure in four runs (three with the same population and one with twice the population). In zones A--C, it changes the mean parking time by at most \ext{mlpAbcMax}\,s on average, faster in some runs and slower in others. On the whole lot, it is \ext{mlpFullMin}--\ext{mlpFullMax}\,s slower in every run. The structured form thus performs as well in the training region and extends more reliably beyond it, and its coefficients remain interpretable.}

\input{tables/ablation}

\subsection{Interpretation of the optimized policy}
\label{sec:what}
\begin{figure}[t]
\centering
\includegraphics[width=\columnwidth]{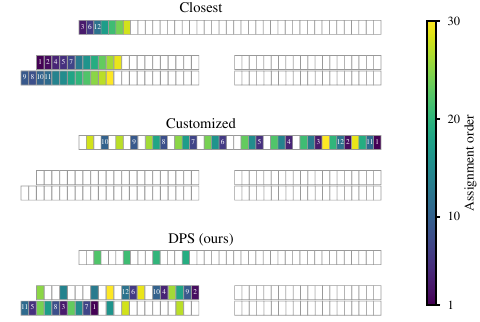}
\caption{Assignment order for 30 vehicles in zones A--C at a mean headway of 8\,s (one episode). Darker spots are assigned earlier, numbers mark the first 12 vehicles, and the entrance is at the left.}
\label{fig:pattern30}
\end{figure}

\begin{figure}[t]
\centering
\includegraphics[width=\columnwidth]{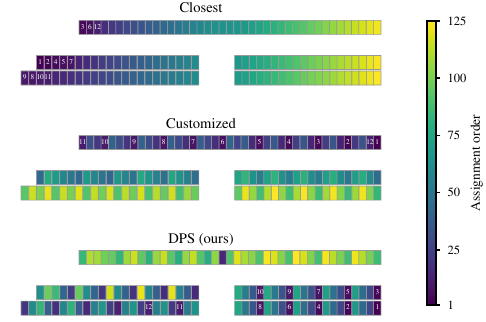}
\caption{Assignment order for 125 vehicles in zones A--C at a mean headway of 4\,s (one episode), shown as in Fig.~\ref{fig:pattern30}.}
\label{fig:pattern125}
\end{figure}

\new{Table~\ref{tab:theta} lists the optimized parameters, and Figs.~\ref{fig:pattern30} and~\ref{fig:pattern125} show the resulting assignment orders. The assignment~\eqref{eq:policy} does not change when all weights are multiplied by the same positive factor. Only their ratios are therefore meaningful, and the size of a single weight does not show the importance of its term. We thus interpret the coefficients through quantities that depend only on ratios, such as $L^*(D)$. Two mechanisms explain the assignment orders.}

\textbf{Demand-dependent target route length.} \new{The three route-length terms define the target route length $L^*(D)$ of~\eqref{eq:target}. For DPS, $w_T$ is negative and $w_D$ is large relative to $w_{L2}$ (Table~\ref{tab:theta}). As a result, $L^*$ lies at an intermediate distance in light demand (\ext{Labc0.05}\,m at $D=0.05$) and rises steeply around $D_0=\thv{D0}$, to \ext{Labc0.50}\,m at $D=0.5$ and \ext{Labc1.00}\,m at $D=1$. The farthest spots have route lengths of \ext{LmaxABC}\,m in zones A--C and \ext{LmaxAll}\,m on the whole lot. Under saturation, the target thus lies beyond every spot, and the route-length cost prefers the farthest free spots. When the remaining demand is close to the free capacity, the policy therefore fills the region from far to near, so early vehicles do not stand in the routes of later ones (Fig.~\ref{fig:pattern125}).}

\textbf{Spacing by interference and blocking.} \new{Around the preferred route length, the interference and path-blocking terms keep consecutive targets apart and avoid routes that pass the targets of active vehicles. In light traffic, the policy does not use the nearest spots but spots at an intermediate distance, with gaps between consecutive targets (Fig.~\ref{fig:pattern30}). With the optimized values $d_0=\thv{d0}$ and $\tau=\thv{tau}$, the interference cost of an active target is almost one at a distance of two spots and almost zero at four spots. This matches the spacing of about four spots that Shen~et~al.~\cite{shen2020fleet} found best on a small lot and $\Delta p=4$ of Customized. Unlike these rules, however, it is a soft cost balanced against the route-length and blocking terms, not a hard constraint, and it should not be read as a physical safety distance. These spacings were tuned separately, by a grid search in~\cite{shen2020fleet} and by trial in our simulator for Customized. The interference range of DPS is instead optimized jointly with the other coefficients and adapts to changes in the maneuver geometry or the interaction rules when the optimization is re-run. In the evaluation episodes with 30 vehicles in zones A--C, \ext{spDpsSixteenFour}\% (at 16\,s) and \ext{spDpsFourFour}\% (at 4\,s) of consecutive assignments to the same row are exactly four spots apart.}

\input{tables/theta}

\subsection{\new{Light traffic and a known next arrival}}
\label{sec:bound}\label{sec:nextarr}
\new{An interaction-free lower bound on the mean parking time is obtained by parking a single vehicle in each spot. For $n$ vehicles, no policy can be faster on average than the mean of the $n$ smallest single-vehicle parking times of the region, since this bound ignores yielding and queuing. In zones A--C at mean headways of 8\,s and more, DPS is within \ext{lbAbcSlowMin}--\ext{lbAbcSlowMax}\% of this bound. At 4\,s, the gap is larger (\ext{lbAbcFastMin}--\ext{lbAbcFastMax}\%), but the bound is loose there, because it ignores the entrance queue and the mutual yielding of closely spaced arrivals. For 30 vehicles in zones A--C at 16\,s, about \ext{gCEM16share}\% of the gap (\ext{gCEM16actual}\,s versus \ext{gCEM16lowerbound}\,s) comes from choosing spots other than the 30 fastest ones, and only \ext{gCEM16interactionloss}\,s from interaction. Assigning exactly the 30 fastest spots in a fixed order is slower (\ext{gnearfirst16actual}\,s near to far, \ext{gnearfarfirst16actual}\,s far to near), so the gap may reflect a trade-off between travel distance and interference avoidance. A likely cause of the loss in light traffic is the information available to the policy. The arrival times are unknown (Section~\ref{sec:problem}), and since another vehicle may arrive at any time, DPS keeps spacing for a following vehicle even when none comes for a while. The same holds on the whole lot, where Data-driven is faster with 30 vehicles at 16\,s (Section~\ref{sec:transfer}).}

\new{\textbf{Known next arrival.} To examine this cause, we consider facilities in which the arrival time of the next vehicle is known in advance, for example from the reservations of a valet service or from a gate upstream of the lot. We add to the state the time $T_{\mathrm{next}}$ until the scheduled arrival of the next vehicle, assumed to be known exactly (zero if vehicles are already waiting at the entrance; capped at 60\,s, which is also used after the last arrival). We then shorten the target route length~\eqref{eq:target} to}
\begin{equation}
L^*(D, T_{\mathrm{next}}) = L^*(D) - \new{\frac{\lambda\,T_{\mathrm{next}}}{100}},
\label{eq:target_next}
\end{equation}
\new{where $\lambda$ [m/s] is an additional parameter, and the factor $1/100$ converts meters to the unit of $L_j$ and $L^*$ (100\,m). The route-length terms $c_L(D)L_j + w_{L2}L_j^2$ of~\eqref{eq:cost} equal $w_{L2}\big(L_j-L^*(D)\big)^2$ up to a term that does not depend on $j$. We replace them by $w_{L2}\big(L_j - L^*(D,T_{\mathrm{next}})\big)^2$ and keep all other terms; for $\lambda=0$, the policy has the form of DPS. In this form, the route-length cost has the parameters $w_{L2}$, a base target $L_0\in[-1,1.5]$, and its demand-dependent increase $b\in[0,3]$ (in units of 100\,m), with $L^*(D)=L_0+b\,\sigma\big(\kappa(D-D_0)\big)$, which is equivalent to~\eqref{eq:cost}; $\lambda\in[0,5]$\,m/s. We optimize the resulting 14 parameters with the same procedure and training set as DPS in four noisy-CEM runs and select the run with the lowest training cost (Section~\ref{sec:cem}). In these runs, $\lambda$ lies between \ext{v6LamMin} and \ext{v6LamMax}\,m/s; in the selected one, it is \ext{v6Lam}\,m/s.}

\new{\textbf{Behavior.} With the selected coefficients, the target route length in light demand ($D=0.05$) is \ext{v6LLight}\,m for $T_{\mathrm{next}}=0$. It reaches the nearest spot of zones A--C (\ext{LminABC}\,m) when the next vehicle is more than \ext{v6TLight}\,s away, so the vehicle is sent close to the entrance instead of keeping spacing for a vehicle that is not coming soon. Near saturation ($D=0.8$), the target is \ext{v6LSat}\,m for $T_{\mathrm{next}}=0$. It stays beyond the farthest spot of zones A--C (\ext{LmaxABC}\,m) while vehicles are queuing or the next vehicle arrives within \ext{v6TSatFar}\,s, so the route-length cost keeps the far-to-near filling of DPS. For longer gaps, the target moves into the range of the region, and the assignment also depends on the interference and blocking terms. With 30 vehicles at 16\,s in zones A--C, the extension assigns consecutive vehicles in the same row less than four spots apart more often (\ext{spVsixSixteenNear}\% versus \ext{spDpsSixteenNear}\% for DPS) and closer to the entrance (mean route length \ext{spVsixSixteenLen} versus \ext{spDpsSixteenLen}\,m). At 4\,s, most of them are still four spots apart (\ext{spVsixFourFour}\%).}

\new{\textbf{Results.} Over the \ext{v6Tot} scenarios of Sections~\ref{sec:exp} and~\ref{sec:extend} (Section~\ref{sec:stats}), the extended policy is faster than DPS by \ext{v6GainMin}--\ext{v6GainMax}\,s on average in each of Tables~\ref{tab:abc}, \ref{tab:full}, and~\ref{tab:preocc} and Figs.~\ref{fig:rate} and~\ref{fig:sweep}. It is significantly faster than the best baseline in \ext{v6Sig} of the scenarios (same test and Holm correction), and no baseline is significantly faster in any scenario. The remaining scenario is 30 vehicles at 16\,s on the whole lot, where it is as fast as Data-driven (\res{rate}{30x16}{CEM-v6} versus \res{rate}{30x16}{DataDriven-all}\,s; DPS \res{rate}{30x16}{CEM}\,s). In zones A--C with 30 vehicles at 16\,s, it needs \res{abc}{30x16}{CEM-v6}\,s instead of \ext{gCEM16actual}\,s, closer to the bound of \ext{gCEM16lowerbound}\,s. The comparison with the baselines is not on equal terms: the extended policy uses the arrival time of the next vehicle, whereas Data-driven uses only the mean arrival rate. The difference from DPS also combines the effect of this information with that of re-optimizing all parameters.}

\section{Robustness Beyond the Training Conditions}
\label{sec:extend}
\new{This section evaluates the policy of Section~\ref{sec:exp} under conditions not used in training: the whole lot, partially occupied lots, errors in the predicted demand, non-Poisson arrivals, other regions of the lot, and closed-loop MPC tracking of the maneuvers.}

\subsection{Whole lot}
\label{sec:transfer}
\new{Table~\ref{tab:full} applies DPS to the whole lot (340 spots) without re-optimization. It is faster than all baselines in every scenario, and the advantage is again largest at short headways. With 340 vehicles at 4\,s, DPS needs \res{full}{340x4}{CEM}\,s and Customized \res{full}{340x4}{Customized}\,s; of these, \rese{full}{340x4}{CEM} and \rese{full}{340x4}{Customized}\,s, respectively, are spent waiting at the entrance (Table~\ref{tab:decomp}). In this scenario, the tail of the distribution also shrinks, not only the mean: the 95th percentile of the individual parking times falls from \resp{tail}{340x4}{Customized}\,s to \resp{tail}{340x4}{CEM}\,s. In light traffic, the margin is smaller (85 vehicles at 16\,s: \res{full}{85x16}{CEM}\,s versus \res{full}{85x16}{DataDriven-all}\,s for Data-driven). Over the 20 seeds, the 95\% confidence interval of each DPS mean is within $\pm$\ciDpsFull{}\,s, while those of the baselines reach $\pm$\ciBaseFull{}\,s at short headways.}

\begin{figure}[t]
\centering
\includegraphics[width=\columnwidth]{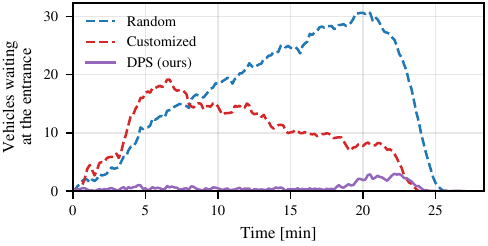}
\caption{Number of vehicles waiting at the entrance over time (340 entering vehicles on the whole lot, mean headway 4\,s, mean over 20 seeds).}
\label{fig:queue}
\end{figure}

\new{\textbf{Entrance queue.} Fig.~\ref{fig:queue} shows the entrance queue over time with 340 vehicles at 4\,s. Under DPS, fewer than one vehicle waits on average for \ext{tlFracLowDPS}\% of the episode, whereas under Customized the queue grows to about \ext{tlQ300Custom} vehicles within the first five minutes.}

\new{\textbf{Admission rate.} The same mechanism sets the rate at which the lot can admit vehicles. Suppose all 340 vehicles are waiting at the entrance at the start, as when the vehicles of a ship are unloaded at a port terminal or many vehicles arrive just before an event. DPS then fills the lot in \ext{aoMakeFullDPS}\,s, on average one vehicle every \ext{aoPerFullDPS}\,s, compared with \ext{aoMakeFullCustom}\,s (\ext{aoPerFullCustom}\,s per vehicle) for Customized, without collisions. This fill rate is a mean over one finite batch, not a steady-state capacity. It is, however, consistent with the queues of Fig.~\ref{fig:queue}: arrivals every 4\,s on average come faster than Customized filled the lot here, and slower than DPS did. In zones A--C, which have fewer aisles, DPS admits one vehicle every \ext{aoPerAbcDPS}\,s, consistent with its longer entrance wait there (Table~\ref{tab:decomp}).}

\input{tables/full}

\begin{figure}[t]
\centering
\includegraphics[width=\columnwidth]{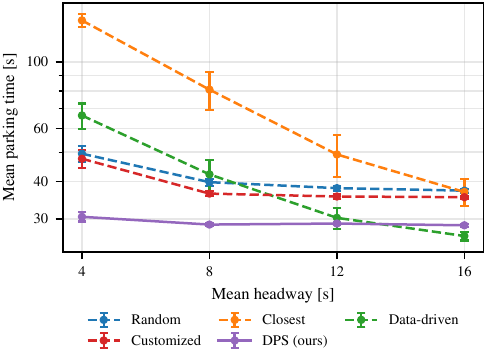}
\caption{Mean parking time versus mean headway (30 entering vehicles, whole lot, Poisson arrivals, 20 seeds, 95\% confidence intervals). Log scale.}
\label{fig:rate}
\end{figure}

\textbf{Mean headway.} \new{Fig.~\ref{fig:rate} uses 30 entering vehicles on the whole lot at the arrival rates of~\cite{shen2026parking} (3.75, 5, 7.5, and 15 vehicles per minute, i.e., mean headways of 16, 12, 8, and 4\,s). Closest and Data-driven perform best at the longest headway (\res{rate}{30x16}{Closest} and \res{rate}{30x16}{DataDriven-all}\,s at 16\,s) but degrade quickly as the headway decreases. They send consecutive vehicles to adjacent spots, and these vehicles wait for each other's maneuvers (mean yielding time \resy{rate}{30x4}{Closest}\,s per vehicle for Closest at 4\,s). Customized is robust (\res{rate}{30x16}{Customized}--\res{rate}{30x4}{Customized}\,s). DPS is the fastest from 12 to 4\,s (\res{rate}{30x12}{CEM}, \res{rate}{30x8}{CEM}, and \res{rate}{30x4}{CEM}\,s at 12, 8, and 4\,s). At 16\,s, Data-driven is significantly faster (\res{rate}{30x16}{DataDriven-all} versus \res{rate}{30x16}{CEM}\,s, Section~\ref{sec:stats}). In such light traffic, vehicles rarely interact, and taking a near spot is close to optimal. DPS, which does not know when the next vehicle arrives, keeps the spacing that pays off when vehicles follow closely. With this information, the difference is no longer significant (Section~\ref{sec:nextarr}).}

\begin{figure}[t]
\centering
\includegraphics[width=\columnwidth]{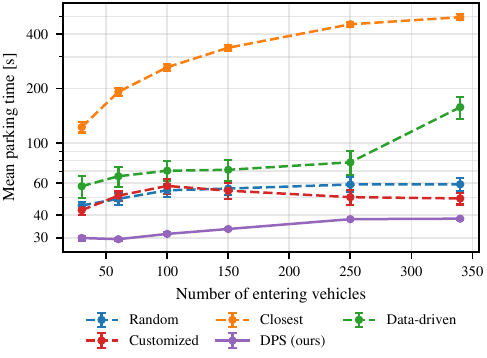}
\caption{Mean parking time versus number of entering vehicles (whole lot, Poisson arrivals with mean headway 5\,s, 20 seeds, 95\% confidence intervals). Log scale.}
\label{fig:sweep}
\end{figure}

\textbf{Demand sweep.}
\label{sec:sweep}
\new{Fig.~\ref{fig:sweep} varies the number of entering vehicles from 30 to 340 on the whole lot at a fixed mean headway of 5\,s, which is not in the training set. The selfish strategies (Closest, Data-driven) degrade monotonically with demand, to \res{sweep}{340x5}{Closest} and \res{sweep}{340x5}{DataDriven-all}\,s with 340 vehicles, while Customized and Random stay between about 40 and 60\,s. DPS stays between \res{sweep}{60x5}{CEM} and \res{sweep}{340x5}{CEM}\,s over the whole range, i.e., its mean parking time depends only weakly on demand.}

\subsection{Partially occupied lot}
\label{sec:preocc}
\new{In practice, a lot is rarely empty. We therefore occupy a random 30, 50, or 70\% of the 340 spots at the start of the episode and let 60 or 100 vehicles enter at a mean headway of 5\,s (Table~\ref{tab:preocc}). No training condition contained occupied spots, so this tests how well the policy, which only sees the current set of free spots, generalizes. Maneuvers are always planned with the neighbouring spots assumed occupied, so pre-occupation changes only which spots are available. DPS remains the fastest in all six settings (e.g., \res{preocc}{100x5p50}{CEM}\,s with 50\% occupied and 100 vehicles, compared with \res{preocc}{100x5p50}{Random}\,s for Random, the best baseline). Over the 20 seeds, the 95\% confidence interval of each DPS mean is within $\pm$\ciDpsPre{}\,s, while those of the baselines reach $\pm$\ciBasePre{}\,s. Customized degrades as occupancy increases (\res{preocc}{100x5p30}{Customized}\,s at 30\% and \res{preocc}{100x5p70}{Customized}\,s at 70\% with 100 vehicles), presumably because its fixed row order sends consecutive vehicles to the few free spots left in the preferred rows. Random spreads vehicles over the whole lot. It is nearly unaffected by the occupancy (\ext{preRndMin}--\ext{preRndMax}\,s, compared with \res{sweep}{60x5}{Random} and \res{sweep}{100x5}{Random}\,s in the empty lot with 60 and 100 vehicles) and remains the strongest baseline.}

\input{tables/preocc}

\subsection{\new{Demand errors and arrival patterns}}
\label{sec:demand}
\new{The policy uses the number of vehicles still to arrive (Section~\ref{sec:problem}), which in practice is a prediction. We fix a predicted total $\hat N = 0.8N$ or $1.2N$ (rounded) at the start of each episode, and the policy uses $\max(n_{\mathrm{remaining}} + \hat N - N, 0)$ instead of $n_{\mathrm{remaining}}$ in~\eqref{eq:demand}. Over \ext{nhatConds} scenarios (30, 60, and 125 vehicles at 4--16\,s in zones A--C; 85, 170, and 340 vehicles at 4 and 8\,s on the whole lot), this changes the mean parking time of DPS by at most \ext{nhatMax}\,s without re-optimization, with no collisions. DPS stays faster than the best baseline under both errors in \ext{nhatBeat} of them. A policy re-optimized without this number is still fast under congestion (\res{nrem}{125x4}{CEM-noN}\,s with 125 vehicles at 4\,s; DPS \res{abc}{125x4}{CEM}\,s, Customized \res{abc}{125x4}{Customized}\,s) but loses its gain in light traffic (\res{nrem}{30x16}{CEM-noN}\,s with 30 vehicles at 16\,s; DPS \res{abc}{30x16}{CEM}\,s, Customized \res{abc}{30x16}{Customized}\,s).}

\label{sec:gamma}
\new{Training uses Poisson arrivals, whose headways have a coefficient of variation (CV) of one. With gamma-distributed headways of the same mean and CV 0.5 (regular) or 2.0 (bursty), DPS is the fastest in \gammaWin{} of \gammaTot{} cases (30 and 125 vehicles in zones A--C, 340 vehicles on the whole lot). Bursty arrivals slow down all policies but widen the gap: with 340 vehicles at 4\,s, DPS needs \res{gamma}{340x4}{CEM@gamma0.25}\,s and Customized \res{gamma}{340x4}{Customized@gamma0.25}\,s.}

\subsection{Larger and unseen regions}
\label{sec:staged}
\new{DPS was trained on zones A--C only. We continued the optimization from DPS with added conditions on zones A--E (\ext{nAE} spots) and then on the whole lot, keeping the earlier conditions. This found no better parameters in any of the four runs (two stages of 30 noisy-CEM iterations, each run twice). We therefore keep DPS as the single policy.}

\new{Zones F--I (\ext{nFI} spots, Fig.~\ref{fig:map}) are disjoint from the training region and farther from the entrance. There, Customized is the best baseline in all four scenarios we tested (Table~\ref{tab:zones}). Without re-optimization, DPS remains clearly faster than Customized under congestion (\res{zones}{129x4}{CEM} versus \res{zones}{129x4}{Customized}\,s with 129 vehicles at 4\,s), but it is slower in one of the four scenarios, by \ext{fiWorst}\,s (60 vehicles at 4\,s). The route-length preference was optimized for zones A--C. The light-demand target route length of DPS (\ext{Labc0.05}\,m) therefore lies at the near edge of zones F--I, whose nearest spot has a route length of \ext{LminFI}\,m, rather than at an intermediate distance. Re-optimizing on zones F--I with the same procedure moves the target to \ext{Lfi0.05}\,m and makes the policy faster with 60 vehicles (\res{zones}{60x4}{CEM-FI} instead of \res{zones}{60x4}{CEM}\,s at 4\,s), but not with 129 vehicles (\res{zones}{129x4}{CEM-FI} versus \res{zones}{129x4}{CEM}\,s for DPS at 4\,s). The policy class thus carries over to a different region. Re-optimizing the coefficients for that region, in particular the target route length, can help in lighter demand but makes little difference under congestion.}

\input{tables/zones}

\subsection{Closed-loop MPC tracking}
\label{sec:mpc}
\new{Training and all evaluations above use the replay mode, in which each vehicle follows its maneuver reference exactly. Here, the same policies are evaluated with the maneuvers executed by the nonlinear MPC, i.e., with an execution model different from that of training. We repeated a subset of episodes in the tracking mode of Section~\ref{sec:sim} with the same arrival seeds (\nMpcRuns{} pairs: 30 vehicles at a mean headway of 8\,s on the whole lot, i.e., Parameter Set~1 of~\cite{shen2026parking}, and 125 vehicles at 4\,s in zones A--C; Table~\ref{tab:mpc}). For DPS, tracking increases the mean parking time by \mpc{30}{CEM}{diff}\,s with 30 vehicles (\mpc{30}{CEM}{replay} versus \mpc{30}{CEM}{mpc}\,s) and by \mpc{125ABC}{CEM}{diff}\,s with 125 vehicles (\mpc{125ABC}{CEM}{replay} versus \mpc{125ABC}{CEM}{mpc}\,s). The baselines change by up to \mpc{125ABC}{Customized}{diff}\,s in either direction (with 125 vehicles, Customized becomes slower and Data-driven faster). Driving and maneuvering, however, take at most \mpcRestMax{}\,s longer per vehicle. The larger changes come almost entirely from the waiting at the entrance: a small increase in the time each vehicle occupies the entrance area adds up when the queue is already long. With two or three seeds per policy, these changes also differ between seeds. In both modes and both scenarios, DPS is the fastest and Customized the best baseline, and the gap between them grows under tracking with 125 vehicles. All \nMpcRuns{} MPC episodes were collision-free and complete. These are few episodes (one run takes several minutes), so we report them as a consistency check, not a statistical comparison.}

\input{tables/mpc}

\subsection{Statistical significance}
\label{sec:stats}
\new{Over all scenarios of Tables~\ref{tab:abc}, \ref{tab:full}, and~\ref{tab:preocc} and Figs.~\ref{fig:rate} and~\ref{fig:sweep}, DPS is significantly faster than the best baseline ($p_{\mathrm{Holm}}<0.05$) in \nSigConds{} of \nTestConds{} scenarios (Table~\ref{tab:stats}). The exceptions are light traffic on the whole lot, where Data-driven is the best baseline. With 30 vehicles at 12\,s and 85 vehicles at 16\,s, DPS is faster but not significantly, and with 30 vehicles at 16\,s, Data-driven is significantly faster (Section~\ref{sec:transfer}). Comparing with the best baseline of each scenario is conservative. Holm-correcting all \nAllComp{} comparisons of DPS with each of the four baselines jointly gives the same result: DPS is significantly faster than every baseline in \nSigAllBase{} of \nTestConds{} scenarios.}

\input{tables/stats}

These \nRuns{} episodes all ran to completion. Of these, \nCollRuns{} contained a collision, all with Closest or Data-driven \new{when many vehicles enter (170 or 340 on the whole lot, 125 in zones A--C)}, and none of the DPS episodes did. \new{Collisions are avoided only by the interaction rules, which are not formally verified, so this is an observation on the evaluated episodes, not a guarantee.}

\section{Conclusion}
\label{sec:conclusion}
\new{This study proposed a parking spot assignment policy for fleets of automated vehicles that accounts for the interaction between parking maneuvers. The policy assigns each arriving vehicle the free spot with the lowest interpretable cost. The cost terms, all computed from the current state, quantify route length, interference with the targets of active vehicles, routes blocked by their maneuvers, zone continuity, and demand pressure. Instead of designing the spacing between consecutive assignments by hand or predicting each vehicle's own parking time, we optimized the 13 parameters of this state-feedback law directly on the episode-level fleet objective with the cross-entropy method.}

\new{In simulations on the Dragon Lake Parking layout, the optimized policy was significantly faster than the best re-implemented baseline in \nSigConds{} of \nTestConds{} scenarios. With 340 vehicles at a mean headway of 4\,s, it reduced the mean parking time to \res{full}{340x4}{CEM}\,s, compared with \res{full}{340x4}{Customized}\,s for the best baseline, mostly through shorter waiting at the entrance. In the demand sweep from 30 to 340 vehicles, its parking time stayed between \res{sweep}{60x5}{CEM} and \res{sweep}{340x5}{CEM}\,s, whereas the selfish strategies degraded to \res{sweep}{340x5}{DataDriven-all}\,s and more. The policy also remained the fastest in partially occupied lots, which were not in the training conditions, and in \gammaWin{} of \gammaTot{} cases with non-Poisson arrivals. A $\pm 20\%$ error in the predicted number of vehicles changed its mean parking time by at most \ext{nhatMax}\,s. Under closed-loop MPC tracking of the maneuvers, DPS remained the fastest policy and Customized the best baseline. None of the evaluated DPS episodes had a collision. When the arrival time of the next vehicle is also known, an extension with one more parameter, re-optimized with this information, was significantly faster than the best baseline in \ext{v6Sig} of \ext{v6Tot} scenarios.}

\new{The optimized coefficients are readable. They define a target route length that grows with the remaining demand, from spots at an intermediate distance in light traffic to far-to-near filling under saturation, while the interference and blocking terms space consecutive targets. The ablation showed that interference and path blocking matter most under congestion, and that the demand-dependent target route length is needed in light traffic. A single parameter vector served from light to saturated demand, on the whole lot, and in partially occupied lots, although re-optimizing the coefficients for another region can help in lighter demand. Its remaining gap to an interaction-free lower bound comes mostly from choosing spots with longer single-vehicle parking times. This may reflect a trade-off between travel distance and interference avoidance when the next arrival is unknown; knowing it reduces the gap.}

\label{sec:limitations}
\new{The results are limited to simulation on a single lot layout with inbound traffic. Collisions are avoided by interaction rules that are not formally verified, so their absence is an observation on the evaluated episodes. The coefficients depend on the region used for training and would be re-optimized for another lot; one CEM run takes about 53\,min on a desktop CPU, and DPS was selected from four runs. The cost terms were designed for a lot with a single entrance, in which vehicles reach a spot along shared aisles. Layouts with several entrances or with routes that approach spots from different directions may need further state features. The approach itself, an interpretable cost of state features optimized directly on the fleet objective, does not depend on the particular terms, so such features can be added and the coefficients re-optimized in the same way. Future work includes more detailed arrival information than the arrival time of the next vehicle, mixed inbound and outbound traffic with learned or reservation-based yielding~\cite{dresner2008aim,kneissl2021multi}, other lot layouts, and validation with real vehicles. The optimized policy could also serve as an interpretable starting point for more expressive policies.}

\bibliographystyle{IEEEtran}
\bibliography{refs}

\begin{IEEEbiography}[{\includegraphics[width=1in,height=1.25in,clip,keepaspectratio]{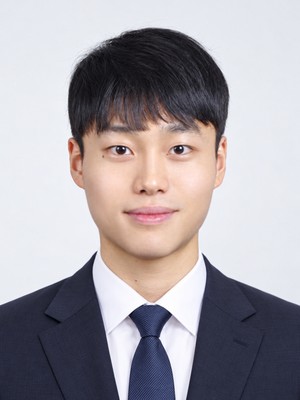}}]{Haewoo Lee}
\new{received the B.S., M.S., and Ph.D. degrees in mechanical engineering from the Korea Advanced Institute of Science and Technology (KAIST), Daejeon, Republic of Korea, in 2020, 2022, and 2026, respectively. He is currently a Postdoctoral Researcher with the Department of Mechanical Engineering, KAIST. His research interests include autonomous vehicles, vehicle dynamics and control, and heavy-duty vehicles.}
\end{IEEEbiography}

\begin{IEEEbiography}[{\includegraphics[width=1in,height=1.25in,clip,keepaspectratio]{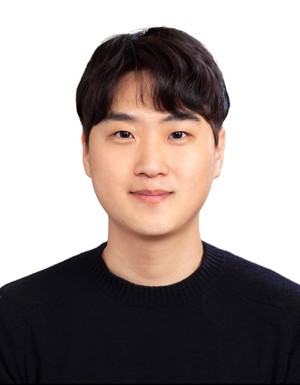}}]{Seungtaek Kim}
\new{received the B.S. degree in Mechanical Engineering from Yonsei University, Seoul, South Korea, in 2019, and the M.S. and Ph.D. degrees in Mechanical Engineering from Korea Advanced Institute of Science and Technology (KAIST), Daejeon, Korea, in 2021 and 2025, respectively. Since 2025, he has been working as a Postdoctoral Research Fellow at KAIST. His research interests include vehicle dynamics, optimal and robust control theory and its applications, and controller approximations via imitation learning.}
\end{IEEEbiography}

\begin{IEEEbiography}[{\includegraphics[width=1in,height=1.25in,clip,keepaspectratio]{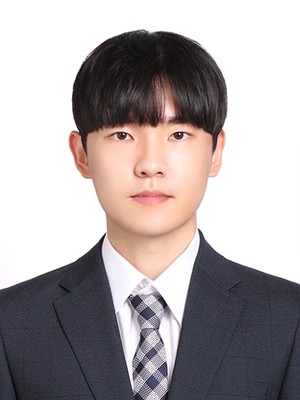}}]{Chaeho Lim}
\new{received the B.S. and M.S. degrees in mechanical engineering from the Korea Advanced Institute of Science and Technology (KAIST), Daejeon, South Korea, in 2023 and 2025, respectively, where he is currently pursuing the Ph.D. degree in mechanical engineering. His research interests include vehicle dynamics and control, electric vehicles, anti-lock braking systems, and path planning.}
\end{IEEEbiography}

\begin{IEEEbiography}[{\includegraphics[width=1in,height=1.25in,clip,keepaspectratio]{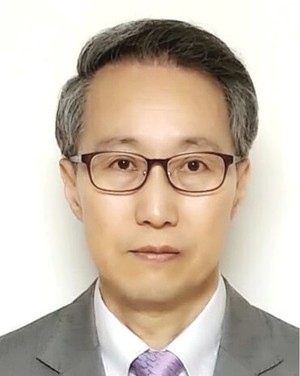}}]{Seibum Ben Choi}
\new{(Member, IEEE) received the B.S. degree in mechanical engineering from Seoul National University, Seoul, Republic of Korea, in 1985, the M.S. degree in mechanical engineering from the Korea Advanced Institute of Science and Technology (KAIST), Daejeon, Republic of Korea, in 1987, and the Ph.D. degree in control from the University of California, Berkeley, CA, USA, in 1993.}

\new{From 1993 to 1997, he was involved in the development of automated vehicle control systems at the Institute of Transportation Studies, University of California, Berkeley. From 1997 to 2006, he was with TRW Automotive, Warren, MI, USA, where he was involved in the development of advanced vehicle control systems. Since 2006, he has been with the faculty of KAIST, where he is currently a Professor with the Department of Mechanical Engineering. His current research interests include fuel-saving technology, vehicle dynamics and control, and active safety systems.}
\end{IEEEbiography}

\end{document}

%% file: numbers.tex
\providecommand{\res}[3]{\csname r@#1@#2@#3\endcsname}
\providecommand{\resy}[3]{\csname y@#1@#2@#3\endcsname}
\providecommand{\rese}[3]{\csname e@#1@#2@#3\endcsname}
\providecommand{\resm}[3]{\csname q@#1@#2@#3\endcsname}
\providecommand{\resp}[3]{\csname p@#1@#2@#3\endcsname}
\expandafter\def\csname r@set1@30x8@Random\endcsname{39.8}
\expandafter\def\csname y@set1@30x8@Random\endcsname{2.8}
\expandafter\def\csname e@set1@30x8@Random\endcsname{1.0}
\expandafter\def\csname q@set1@30x8@Random\endcsname{35.9}
\expandafter\def\csname r@set1@30x8@Closest\endcsname{80.8}
\expandafter\def\csname y@set1@30x8@Closest\endcsname{21.4}
\expandafter\def\csname e@set1@30x8@Closest\endcsname{31.8}
\expandafter\def\csname q@set1@30x8@Closest\endcsname{27.7}
\expandafter\def\csname r@set1@30x8@Customized\endcsname{36.4}
\expandafter\def\csname y@set1@30x8@Customized\endcsname{1.4}
\expandafter\def\csname e@set1@30x8@Customized\endcsname{1.4}
\expandafter\def\csname q@set1@30x8@Customized\endcsname{33.6}
\expandafter\def\csname r@set1@30x8@CEM\endcsname{28.7}
\expandafter\def\csname p@set1@30x8@CEM\endcsname{36.8}
\expandafter\def\csname y@set1@30x8@CEM\endcsname{0.1}
\expandafter\def\csname e@set1@30x8@CEM\endcsname{0.4}
\expandafter\def\csname q@set1@30x8@CEM\endcsname{28.3}
\expandafter\def\csname r@set1@30x8@CEM-full\endcsname{26.6}
\expandafter\def\csname p@set1@30x8@CEM-full\endcsname{33.0}
\expandafter\def\csname y@set1@30x8@CEM-full\endcsname{0.0}
\expandafter\def\csname e@set1@30x8@CEM-full\endcsname{0.3}
\expandafter\def\csname q@set1@30x8@CEM-full\endcsname{26.2}
\expandafter\def\csname r@set1@30x8@DataDriven\endcsname{117.4}
\expandafter\def\csname p@set1@30x8@DataDriven\endcsname{177.2}
\expandafter\def\csname y@set1@30x8@DataDriven\endcsname{21.5}
\expandafter\def\csname e@set1@30x8@DataDriven\endcsname{68.9}
\expandafter\def\csname q@set1@30x8@DataDriven\endcsname{27.0}
\expandafter\def\csname r@set1@30x8@DataDriven-all\endcsname{42.2}
\expandafter\def\csname p@set1@30x8@DataDriven-all\endcsname{65.9}
\expandafter\def\csname y@set1@30x8@DataDriven-all\endcsname{8.0}
\expandafter\def\csname e@set1@30x8@DataDriven-all\endcsname{9.2}
\expandafter\def\csname q@set1@30x8@DataDriven-all\endcsname{25.0}
\expandafter\def\csname r@set1@30x8@CEM-v6\endcsname{27.8}
\expandafter\def\csname p@set1@30x8@CEM-v6\endcsname{35.1}
\expandafter\def\csname y@set1@30x8@CEM-v6\endcsname{0.1}
\expandafter\def\csname e@set1@30x8@CEM-v6\endcsname{0.4}
\expandafter\def\csname q@set1@30x8@CEM-v6\endcsname{27.4}
\expandafter\def\csname r@rate@30x16@Random\endcsname{37.3}
\expandafter\def\csname y@rate@30x16@Random\endcsname{1.3}
\expandafter\def\csname e@rate@30x16@Random\endcsname{0.3}
\expandafter\def\csname q@rate@30x16@Random\endcsname{35.7}
\expandafter\def\csname r@rate@30x16@Closest\endcsname{36.9}
\expandafter\def\csname y@rate@30x16@Closest\endcsname{8.0}
\expandafter\def\csname e@rate@30x16@Closest\endcsname{3.1}
\expandafter\def\csname q@rate@30x16@Closest\endcsname{25.8}
\expandafter\def\csname r@rate@30x16@Customized\endcsname{35.5}
\expandafter\def\csname y@rate@30x16@Customized\endcsname{0.6}
\expandafter\def\csname e@rate@30x16@Customized\endcsname{0.3}
\expandafter\def\csname q@rate@30x16@Customized\endcsname{34.6}
\expandafter\def\csname r@rate@30x12@Random\endcsname{38.0}
\expandafter\def\csname y@rate@30x12@Random\endcsname{1.8}
\expandafter\def\csname e@rate@30x12@Random\endcsname{0.4}
\expandafter\def\csname q@rate@30x12@Random\endcsname{35.7}
\expandafter\def\csname r@rate@30x12@Closest\endcsname{49.2}
\expandafter\def\csname y@rate@30x12@Closest\endcsname{13.5}
\expandafter\def\csname e@rate@30x12@Closest\endcsname{9.3}
\expandafter\def\csname q@rate@30x12@Closest\endcsname{26.5}
\expandafter\def\csname r@rate@30x12@Customized\endcsname{35.6}
\expandafter\def\csname y@rate@30x12@Customized\endcsname{0.9}
\expandafter\def\csname e@rate@30x12@Customized\endcsname{0.5}
\expandafter\def\csname q@rate@30x12@Customized\endcsname{34.2}
\expandafter\def\csname r@rate@30x8@Random\endcsname{39.8}
\expandafter\def\csname y@rate@30x8@Random\endcsname{2.8}
\expandafter\def\csname e@rate@30x8@Random\endcsname{1.0}
\expandafter\def\csname q@rate@30x8@Random\endcsname{35.9}
\expandafter\def\csname r@rate@30x8@Closest\endcsname{80.8}
\expandafter\def\csname y@rate@30x8@Closest\endcsname{21.4}
\expandafter\def\csname e@rate@30x8@Closest\endcsname{31.8}
\expandafter\def\csname q@rate@30x8@Closest\endcsname{27.7}
\expandafter\def\csname r@rate@30x8@Customized\endcsname{36.4}
\expandafter\def\csname y@rate@30x8@Customized\endcsname{1.4}
\expandafter\def\csname e@rate@30x8@Customized\endcsname{1.4}
\expandafter\def\csname q@rate@30x8@Customized\endcsname{33.6}
\expandafter\def\csname r@rate@30x4@Random\endcsname{49.5}
\expandafter\def\csname y@rate@30x4@Random\endcsname{5.9}
\expandafter\def\csname e@rate@30x4@Random\endcsname{7.0}
\expandafter\def\csname q@rate@30x4@Random\endcsname{36.6}
\expandafter\def\csname r@rate@30x4@Closest\endcsname{137.4}
\expandafter\def\csname y@rate@30x4@Closest\endcsname{23.3}
\expandafter\def\csname e@rate@30x4@Closest\endcsname{86.0}
\expandafter\def\csname q@rate@30x4@Closest\endcsname{28.0}
\expandafter\def\csname r@rate@30x4@Customized\endcsname{47.6}
\expandafter\def\csname y@rate@30x4@Customized\endcsname{3.0}
\expandafter\def\csname e@rate@30x4@Customized\endcsname{10.8}
\expandafter\def\csname q@rate@30x4@Customized\endcsname{33.7}
\expandafter\def\csname r@rate@30x16@CEM\endcsname{28.6}
\expandafter\def\csname p@rate@30x16@CEM\endcsname{35.7}
\expandafter\def\csname y@rate@30x16@CEM\endcsname{0.0}
\expandafter\def\csname e@rate@30x16@CEM\endcsname{0.2}
\expandafter\def\csname q@rate@30x16@CEM\endcsname{28.4}
\expandafter\def\csname r@rate@30x12@CEM\endcsname{29.0}
\expandafter\def\csname p@rate@30x12@CEM\endcsname{37.0}
\expandafter\def\csname y@rate@30x12@CEM\endcsname{0.0}
\expandafter\def\csname e@rate@30x12@CEM\endcsname{0.2}
\expandafter\def\csname q@rate@30x12@CEM\endcsname{28.7}
\expandafter\def\csname r@rate@30x8@CEM\endcsname{28.7}
\expandafter\def\csname p@rate@30x8@CEM\endcsname{36.8}
\expandafter\def\csname y@rate@30x8@CEM\endcsname{0.1}
\expandafter\def\csname e@rate@30x8@CEM\endcsname{0.4}
\expandafter\def\csname q@rate@30x8@CEM\endcsname{28.3}
\expandafter\def\csname r@rate@30x4@CEM\endcsname{30.5}
\expandafter\def\csname p@rate@30x4@CEM\endcsname{41.3}
\expandafter\def\csname y@rate@30x4@CEM\endcsname{0.7}
\expandafter\def\csname e@rate@30x4@CEM\endcsname{1.5}
\expandafter\def\csname q@rate@30x4@CEM\endcsname{28.3}
\expandafter\def\csname r@rate@30x16@CEM-full\endcsname{27.1}
\expandafter\def\csname p@rate@30x16@CEM-full\endcsname{32.3}
\expandafter\def\csname y@rate@30x16@CEM-full\endcsname{0.0}
\expandafter\def\csname e@rate@30x16@CEM-full\endcsname{0.2}
\expandafter\def\csname q@rate@30x16@CEM-full\endcsname{26.9}
\expandafter\def\csname r@rate@30x12@CEM-full\endcsname{26.9}
\expandafter\def\csname p@rate@30x12@CEM-full\endcsname{32.1}
\expandafter\def\csname y@rate@30x12@CEM-full\endcsname{0.0}
\expandafter\def\csname e@rate@30x12@CEM-full\endcsname{0.2}
\expandafter\def\csname q@rate@30x12@CEM-full\endcsname{26.6}
\expandafter\def\csname r@rate@30x8@CEM-full\endcsname{26.6}
\expandafter\def\csname p@rate@30x8@CEM-full\endcsname{33.0}
\expandafter\def\csname y@rate@30x8@CEM-full\endcsname{0.0}
\expandafter\def\csname e@rate@30x8@CEM-full\endcsname{0.3}
\expandafter\def\csname q@rate@30x8@CEM-full\endcsname{26.2}
\expandafter\def\csname r@rate@30x4@CEM-full\endcsname{30.5}
\expandafter\def\csname p@rate@30x4@CEM-full\endcsname{43.8}
\expandafter\def\csname y@rate@30x4@CEM-full\endcsname{1.1}
\expandafter\def\csname e@rate@30x4@CEM-full\endcsname{2.4}
\expandafter\def\csname q@rate@30x4@CEM-full\endcsname{27.0}
\expandafter\def\csname r@rate@30x16@DataDriven\endcsname{35.1}
\expandafter\def\csname p@rate@30x16@DataDriven\endcsname{57.4}
\expandafter\def\csname y@rate@30x16@DataDriven\endcsname{6.8}
\expandafter\def\csname e@rate@30x16@DataDriven\endcsname{4.3}
\expandafter\def\csname q@rate@30x16@DataDriven\endcsname{24.1}
\expandafter\def\csname r@rate@30x16@DataDriven-all\endcsname{26.3}
\expandafter\def\csname p@rate@30x16@DataDriven-all\endcsname{39.0}
\expandafter\def\csname y@rate@30x16@DataDriven-all\endcsname{1.9}
\expandafter\def\csname e@rate@30x16@DataDriven-all\endcsname{0.6}
\expandafter\def\csname q@rate@30x16@DataDriven-all\endcsname{23.7}
\expandafter\def\csname r@rate@30x12@DataDriven\endcsname{62.5}
\expandafter\def\csname p@rate@30x12@DataDriven\endcsname{100.2}
\expandafter\def\csname y@rate@30x12@DataDriven\endcsname{12.5}
\expandafter\def\csname e@rate@30x12@DataDriven\endcsname{24.9}
\expandafter\def\csname q@rate@30x12@DataDriven\endcsname{25.1}
\expandafter\def\csname r@rate@30x12@DataDriven-all\endcsname{30.3}
\expandafter\def\csname p@rate@30x12@DataDriven-all\endcsname{46.4}
\expandafter\def\csname y@rate@30x12@DataDriven-all\endcsname{4.2}
\expandafter\def\csname e@rate@30x12@DataDriven-all\endcsname{2.1}
\expandafter\def\csname q@rate@30x12@DataDriven-all\endcsname{23.9}
\expandafter\def\csname r@rate@30x8@DataDriven\endcsname{117.4}
\expandafter\def\csname p@rate@30x8@DataDriven\endcsname{177.2}
\expandafter\def\csname y@rate@30x8@DataDriven\endcsname{21.5}
\expandafter\def\csname e@rate@30x8@DataDriven\endcsname{68.9}
\expandafter\def\csname q@rate@30x8@DataDriven\endcsname{27.0}
\expandafter\def\csname r@rate@30x8@DataDriven-all\endcsname{42.2}
\expandafter\def\csname p@rate@30x8@DataDriven-all\endcsname{65.9}
\expandafter\def\csname y@rate@30x8@DataDriven-all\endcsname{8.0}
\expandafter\def\csname e@rate@30x8@DataDriven-all\endcsname{9.2}
\expandafter\def\csname q@rate@30x8@DataDriven-all\endcsname{25.0}
\expandafter\def\csname r@rate@30x4@DataDriven\endcsname{170.9}
\expandafter\def\csname p@rate@30x4@DataDriven\endcsname{267.0}
\expandafter\def\csname y@rate@30x4@DataDriven\endcsname{19.4}
\expandafter\def\csname e@rate@30x4@DataDriven\endcsname{124.3}
\expandafter\def\csname q@rate@30x4@DataDriven\endcsname{27.1}
\expandafter\def\csname r@rate@30x4@DataDriven-all\endcsname{66.3}
\expandafter\def\csname p@rate@30x4@DataDriven-all\endcsname{102.9}
\expandafter\def\csname y@rate@30x4@DataDriven-all\endcsname{11.6}
\expandafter\def\csname e@rate@30x4@DataDriven-all\endcsname{27.0}
\expandafter\def\csname q@rate@30x4@DataDriven-all\endcsname{27.7}
\expandafter\def\csname r@rate@30x16@DataDriven-it1\endcsname{26.7}
\expandafter\def\csname p@rate@30x16@DataDriven-it1\endcsname{38.4}
\expandafter\def\csname y@rate@30x16@DataDriven-it1\endcsname{1.5}
\expandafter\def\csname e@rate@30x16@DataDriven-it1\endcsname{0.6}
\expandafter\def\csname q@rate@30x16@DataDriven-it1\endcsname{24.6}
\expandafter\def\csname r@rate@30x12@DataDriven-it1\endcsname{27.2}
\expandafter\def\csname p@rate@30x12@DataDriven-it1\endcsname{41.9}
\expandafter\def\csname y@rate@30x12@DataDriven-it1\endcsname{1.8}
\expandafter\def\csname e@rate@30x12@DataDriven-it1\endcsname{0.6}
\expandafter\def\csname q@rate@30x12@DataDriven-it1\endcsname{24.9}
\expandafter\def\csname r@rate@30x8@DataDriven-it1\endcsname{33.5}
\expandafter\def\csname p@rate@30x8@DataDriven-it1\endcsname{54.9}
\expandafter\def\csname y@rate@30x8@DataDriven-it1\endcsname{4.3}
\expandafter\def\csname e@rate@30x8@DataDriven-it1\endcsname{3.6}
\expandafter\def\csname q@rate@30x8@DataDriven-it1\endcsname{25.7}
\expandafter\def\csname r@rate@30x4@DataDriven-it1\endcsname{59.0}
\expandafter\def\csname p@rate@30x4@DataDriven-it1\endcsname{96.3}
\expandafter\def\csname y@rate@30x4@DataDriven-it1\endcsname{9.0}
\expandafter\def\csname e@rate@30x4@DataDriven-it1\endcsname{20.3}
\expandafter\def\csname q@rate@30x4@DataDriven-it1\endcsname{29.7}
\expandafter\def\csname r@rate@30x16@CEM-v6\endcsname{26.5}
\expandafter\def\csname p@rate@30x16@CEM-v6\endcsname{34.3}
\expandafter\def\csname y@rate@30x16@CEM-v6\endcsname{0.0}
\expandafter\def\csname e@rate@30x16@CEM-v6\endcsname{0.2}
\expandafter\def\csname q@rate@30x16@CEM-v6\endcsname{26.3}
\expandafter\def\csname r@rate@30x12@CEM-v6\endcsname{27.5}
\expandafter\def\csname p@rate@30x12@CEM-v6\endcsname{35.5}
\expandafter\def\csname y@rate@30x12@CEM-v6\endcsname{0.0}
\expandafter\def\csname e@rate@30x12@CEM-v6\endcsname{0.2}
\expandafter\def\csname q@rate@30x12@CEM-v6\endcsname{27.3}
\expandafter\def\csname r@rate@30x8@CEM-v6\endcsname{27.8}
\expandafter\def\csname p@rate@30x8@CEM-v6\endcsname{35.1}
\expandafter\def\csname y@rate@30x8@CEM-v6\endcsname{0.1}
\expandafter\def\csname e@rate@30x8@CEM-v6\endcsname{0.4}
\expandafter\def\csname q@rate@30x8@CEM-v6\endcsname{27.4}
\expandafter\def\csname r@rate@30x4@CEM-v6\endcsname{30.7}
\expandafter\def\csname p@rate@30x4@CEM-v6\endcsname{38.8}
\expandafter\def\csname y@rate@30x4@CEM-v6\endcsname{0.1}
\expandafter\def\csname e@rate@30x4@CEM-v6\endcsname{1.8}
\expandafter\def\csname q@rate@30x4@CEM-v6\endcsname{28.8}
\expandafter\def\csname r@abc@30x4@Random\endcsname{82.3}
\expandafter\def\csname y@abc@30x4@Random\endcsname{15.7}
\expandafter\def\csname e@abc@30x4@Random\endcsname{32.4}
\expandafter\def\csname q@abc@30x4@Random\endcsname{34.2}
\expandafter\def\csname r@abc@30x4@Closest\endcsname{138.3}
\expandafter\def\csname y@abc@30x4@Closest\endcsname{24.0}
\expandafter\def\csname e@abc@30x4@Closest\endcsname{86.0}
\expandafter\def\csname q@abc@30x4@Closest\endcsname{28.2}
\expandafter\def\csname r@abc@30x4@Customized\endcsname{47.6}
\expandafter\def\csname y@abc@30x4@Customized\endcsname{3.0}
\expandafter\def\csname e@abc@30x4@Customized\endcsname{10.8}
\expandafter\def\csname q@abc@30x4@Customized\endcsname{33.7}
\expandafter\def\csname r@abc@30x8@Random\endcsname{52.7}
\expandafter\def\csname y@abc@30x8@Random\endcsname{10.9}
\expandafter\def\csname e@abc@30x8@Random\endcsname{8.4}
\expandafter\def\csname q@abc@30x8@Random\endcsname{33.5}
\expandafter\def\csname r@abc@30x8@Closest\endcsname{81.6}
\expandafter\def\csname y@abc@30x8@Closest\endcsname{22.0}
\expandafter\def\csname e@abc@30x8@Closest\endcsname{31.8}
\expandafter\def\csname q@abc@30x8@Closest\endcsname{27.9}
\expandafter\def\csname r@abc@30x8@Customized\endcsname{36.4}
\expandafter\def\csname y@abc@30x8@Customized\endcsname{1.4}
\expandafter\def\csname e@abc@30x8@Customized\endcsname{1.4}
\expandafter\def\csname q@abc@30x8@Customized\endcsname{33.6}
\expandafter\def\csname r@abc@30x12@Random\endcsname{42.4}
\expandafter\def\csname y@abc@30x12@Random\endcsname{7.2}
\expandafter\def\csname e@abc@30x12@Random\endcsname{2.3}
\expandafter\def\csname q@abc@30x12@Random\endcsname{32.9}
\expandafter\def\csname r@abc@30x12@Closest\endcsname{49.7}
\expandafter\def\csname y@abc@30x12@Closest\endcsname{13.7}
\expandafter\def\csname e@abc@30x12@Closest\endcsname{9.3}
\expandafter\def\csname q@abc@30x12@Closest\endcsname{26.8}
\expandafter\def\csname r@abc@30x12@Customized\endcsname{35.6}
\expandafter\def\csname y@abc@30x12@Customized\endcsname{0.9}
\expandafter\def\csname e@abc@30x12@Customized\endcsname{0.5}
\expandafter\def\csname q@abc@30x12@Customized\endcsname{34.2}
\expandafter\def\csname r@abc@30x16@Random\endcsname{38.9}
\expandafter\def\csname y@abc@30x16@Random\endcsname{5.3}
\expandafter\def\csname e@abc@30x16@Random\endcsname{1.0}
\expandafter\def\csname q@abc@30x16@Random\endcsname{32.6}
\expandafter\def\csname r@abc@30x16@Closest\endcsname{37.2}
\expandafter\def\csname y@abc@30x16@Closest\endcsname{8.1}
\expandafter\def\csname e@abc@30x16@Closest\endcsname{3.1}
\expandafter\def\csname q@abc@30x16@Closest\endcsname{26.0}
\expandafter\def\csname r@abc@30x16@Customized\endcsname{35.5}
\expandafter\def\csname y@abc@30x16@Customized\endcsname{0.6}
\expandafter\def\csname e@abc@30x16@Customized\endcsname{0.3}
\expandafter\def\csname q@abc@30x16@Customized\endcsname{34.6}
\expandafter\def\csname r@abc@60x4@Random\endcsname{133.1}
\expandafter\def\csname y@abc@60x4@Random\endcsname{17.8}
\expandafter\def\csname e@abc@60x4@Random\endcsname{80.6}
\expandafter\def\csname q@abc@60x4@Random\endcsname{34.7}
\expandafter\def\csname r@abc@60x4@Closest\endcsname{248.7}
\expandafter\def\csname y@abc@60x4@Closest\endcsname{32.1}
\expandafter\def\csname e@abc@60x4@Closest\endcsname{186.0}
\expandafter\def\csname q@abc@60x4@Closest\endcsname{30.6}
\expandafter\def\csname r@abc@60x4@Customized\endcsname{61.6}
\expandafter\def\csname y@abc@60x4@Customized\endcsname{4.5}
\expandafter\def\csname e@abc@60x4@Customized\endcsname{25.2}
\expandafter\def\csname q@abc@60x4@Customized\endcsname{31.9}
\expandafter\def\csname r@abc@60x8@Random\endcsname{59.7}
\expandafter\def\csname y@abc@60x8@Random\endcsname{12.6}
\expandafter\def\csname e@abc@60x8@Random\endcsname{13.1}
\expandafter\def\csname q@abc@60x8@Random\endcsname{34.0}
\expandafter\def\csname r@abc@60x8@Closest\endcsname{130.3}
\expandafter\def\csname y@abc@60x8@Closest\endcsname{30.9}
\expandafter\def\csname e@abc@60x8@Closest\endcsname{69.0}
\expandafter\def\csname q@abc@60x8@Closest\endcsname{30.4}
\expandafter\def\csname r@abc@60x8@Customized\endcsname{37.0}
\expandafter\def\csname y@abc@60x8@Customized\endcsname{2.2}
\expandafter\def\csname e@abc@60x8@Customized\endcsname{2.8}
\expandafter\def\csname q@abc@60x8@Customized\endcsname{32.0}
\expandafter\def\csname r@abc@60x12@Random\endcsname{43.1}
\expandafter\def\csname y@abc@60x12@Random\endcsname{7.4}
\expandafter\def\csname e@abc@60x12@Random\endcsname{2.5}
\expandafter\def\csname q@abc@60x12@Random\endcsname{33.2}
\expandafter\def\csname r@abc@60x12@Closest\endcsname{59.8}
\expandafter\def\csname y@abc@60x12@Closest\endcsname{20.0}
\expandafter\def\csname e@abc@60x12@Closest\endcsname{10.5}
\expandafter\def\csname q@abc@60x12@Closest\endcsname{29.2}
\expandafter\def\csname r@abc@60x12@Customized\endcsname{34.5}
\expandafter\def\csname y@abc@60x12@Customized\endcsname{1.3}
\expandafter\def\csname e@abc@60x12@Customized\endcsname{1.0}
\expandafter\def\csname q@abc@60x12@Customized\endcsname{32.2}
\expandafter\def\csname r@abc@60x16@Random\endcsname{38.9}
\expandafter\def\csname y@abc@60x16@Random\endcsname{5.2}
\expandafter\def\csname e@abc@60x16@Random\endcsname{0.8}
\expandafter\def\csname q@abc@60x16@Random\endcsname{32.9}
\expandafter\def\csname r@abc@60x16@Closest\endcsname{39.5}
\expandafter\def\csname y@abc@60x16@Closest\endcsname{9.3}
\expandafter\def\csname e@abc@60x16@Closest\endcsname{2.0}
\expandafter\def\csname q@abc@60x16@Closest\endcsname{28.2}
\expandafter\def\csname r@abc@60x16@Customized\endcsname{33.9}
\expandafter\def\csname y@abc@60x16@Customized\endcsname{0.9}
\expandafter\def\csname e@abc@60x16@Customized\endcsname{0.5}
\expandafter\def\csname q@abc@60x16@Customized\endcsname{32.4}
\expandafter\def\csname r@abc@125x4@Random\endcsname{245.3}
\expandafter\def\csname y@abc@125x4@Random\endcsname{18.0}
\expandafter\def\csname e@abc@125x4@Random\endcsname{192.5}
\expandafter\def\csname q@abc@125x4@Random\endcsname{34.8}
\expandafter\def\csname r@abc@125x4@Closest\endcsname{561.9}
\expandafter\def\csname y@abc@125x4@Closest\endcsname{53.9}
\expandafter\def\csname e@abc@125x4@Closest\endcsname{465.7}
\expandafter\def\csname q@abc@125x4@Closest\endcsname{42.3}
\expandafter\def\csname r@abc@125x4@Customized\endcsname{83.4}
\expandafter\def\csname y@abc@125x4@Customized\endcsname{4.5}
\expandafter\def\csname e@abc@125x4@Customized\endcsname{45.7}
\expandafter\def\csname q@abc@125x4@Customized\endcsname{33.1}
\expandafter\def\csname r@abc@125x8@Random\endcsname{72.1}
\expandafter\def\csname y@abc@125x8@Random\endcsname{14.1}
\expandafter\def\csname e@abc@125x8@Random\endcsname{23.7}
\expandafter\def\csname q@abc@125x8@Random\endcsname{34.3}
\expandafter\def\csname r@abc@125x8@Closest\endcsname{317.4}
\expandafter\def\csname y@abc@125x8@Closest\endcsname{53.3}
\expandafter\def\csname e@abc@125x8@Closest\endcsname{221.9}
\expandafter\def\csname q@abc@125x8@Closest\endcsname{42.2}
\expandafter\def\csname r@abc@125x8@Customized\endcsname{36.7}
\expandafter\def\csname y@abc@125x8@Customized\endcsname{1.7}
\expandafter\def\csname e@abc@125x8@Customized\endcsname{2.3}
\expandafter\def\csname q@abc@125x8@Customized\endcsname{32.6}
\expandafter\def\csname r@abc@125x12@Random\endcsname{43.9}
\expandafter\def\csname y@abc@125x12@Random\endcsname{7.6}
\expandafter\def\csname e@abc@125x12@Random\endcsname{3.0}
\expandafter\def\csname q@abc@125x12@Random\endcsname{33.3}
\expandafter\def\csname r@abc@125x12@Closest\endcsname{137.9}
\expandafter\def\csname y@abc@125x12@Closest\endcsname{45.6}
\expandafter\def\csname e@abc@125x12@Closest\endcsname{52.0}
\expandafter\def\csname q@abc@125x12@Closest\endcsname{40.3}
\expandafter\def\csname r@abc@125x12@Customized\endcsname{34.6}
\expandafter\def\csname y@abc@125x12@Customized\endcsname{1.1}
\expandafter\def\csname e@abc@125x12@Customized\endcsname{1.0}
\expandafter\def\csname q@abc@125x12@Customized\endcsname{32.5}
\expandafter\def\csname r@abc@125x16@Random\endcsname{39.0}
\expandafter\def\csname y@abc@125x16@Random\endcsname{5.0}
\expandafter\def\csname e@abc@125x16@Random\endcsname{1.1}
\expandafter\def\csname q@abc@125x16@Random\endcsname{32.9}
\expandafter\def\csname r@abc@125x16@Closest\endcsname{61.9}
\expandafter\def\csname y@abc@125x16@Closest\endcsname{22.2}
\expandafter\def\csname e@abc@125x16@Closest\endcsname{4.4}
\expandafter\def\csname q@abc@125x16@Closest\endcsname{35.2}
\expandafter\def\csname r@abc@125x16@Customized\endcsname{33.9}
\expandafter\def\csname y@abc@125x16@Customized\endcsname{0.9}
\expandafter\def\csname e@abc@125x16@Customized\endcsname{0.5}
\expandafter\def\csname q@abc@125x16@Customized\endcsname{32.4}
\expandafter\def\csname r@abc@30x4@CEM-MLP\endcsname{33.0}
\expandafter\def\csname y@abc@30x4@CEM-MLP\endcsname{1.2}
\expandafter\def\csname e@abc@30x4@CEM-MLP\endcsname{3.4}
\expandafter\def\csname q@abc@30x4@CEM-MLP\endcsname{28.4}
\expandafter\def\csname r@abc@30x8@CEM-MLP\endcsname{28.8}
\expandafter\def\csname y@abc@30x8@CEM-MLP\endcsname{1.0}
\expandafter\def\csname e@abc@30x8@CEM-MLP\endcsname{1.0}
\expandafter\def\csname q@abc@30x8@CEM-MLP\endcsname{26.9}
\expandafter\def\csname r@abc@30x12@CEM-MLP\endcsname{27.2}
\expandafter\def\csname y@abc@30x12@CEM-MLP\endcsname{0.3}
\expandafter\def\csname e@abc@30x12@CEM-MLP\endcsname{0.3}
\expandafter\def\csname q@abc@30x12@CEM-MLP\endcsname{26.5}
\expandafter\def\csname r@abc@30x16@CEM-MLP\endcsname{27.1}
\expandafter\def\csname y@abc@30x16@CEM-MLP\endcsname{0.2}
\expandafter\def\csname e@abc@30x16@CEM-MLP\endcsname{0.3}
\expandafter\def\csname q@abc@30x16@CEM-MLP\endcsname{26.5}
\expandafter\def\csname r@abc@60x4@CEM-MLP\endcsname{37.0}
\expandafter\def\csname y@abc@60x4@CEM-MLP\endcsname{1.2}
\expandafter\def\csname e@abc@60x4@CEM-MLP\endcsname{5.7}
\expandafter\def\csname q@abc@60x4@CEM-MLP\endcsname{30.1}
\expandafter\def\csname r@abc@60x8@CEM-MLP\endcsname{30.9}
\expandafter\def\csname y@abc@60x8@CEM-MLP\endcsname{0.6}
\expandafter\def\csname e@abc@60x8@CEM-MLP\endcsname{1.3}
\expandafter\def\csname q@abc@60x8@CEM-MLP\endcsname{29.0}
\expandafter\def\csname r@abc@60x12@CEM-MLP\endcsname{29.0}
\expandafter\def\csname y@abc@60x12@CEM-MLP\endcsname{0.3}
\expandafter\def\csname e@abc@60x12@CEM-MLP\endcsname{0.5}
\expandafter\def\csname q@abc@60x12@CEM-MLP\endcsname{28.3}
\expandafter\def\csname r@abc@60x16@CEM-MLP\endcsname{28.6}
\expandafter\def\csname y@abc@60x16@CEM-MLP\endcsname{0.2}
\expandafter\def\csname e@abc@60x16@CEM-MLP\endcsname{0.3}
\expandafter\def\csname q@abc@60x16@CEM-MLP\endcsname{28.0}
\expandafter\def\csname r@abc@125x4@CEM-MLP\endcsname{52.7}
\expandafter\def\csname y@abc@125x4@CEM-MLP\endcsname{5.1}
\expandafter\def\csname e@abc@125x4@CEM-MLP\endcsname{14.2}
\expandafter\def\csname q@abc@125x4@CEM-MLP\endcsname{33.4}
\expandafter\def\csname r@abc@125x8@CEM-MLP\endcsname{34.9}
\expandafter\def\csname y@abc@125x8@CEM-MLP\endcsname{0.8}
\expandafter\def\csname e@abc@125x8@CEM-MLP\endcsname{1.4}
\expandafter\def\csname q@abc@125x8@CEM-MLP\endcsname{32.6}
\expandafter\def\csname r@abc@125x12@CEM-MLP\endcsname{33.7}
\expandafter\def\csname y@abc@125x12@CEM-MLP\endcsname{0.6}
\expandafter\def\csname e@abc@125x12@CEM-MLP\endcsname{0.6}
\expandafter\def\csname q@abc@125x12@CEM-MLP\endcsname{32.5}
\expandafter\def\csname r@abc@125x16@CEM-MLP\endcsname{33.3}
\expandafter\def\csname y@abc@125x16@CEM-MLP\endcsname{0.5}
\expandafter\def\csname e@abc@125x16@CEM-MLP\endcsname{0.4}
\expandafter\def\csname q@abc@125x16@CEM-MLP\endcsname{32.4}
\expandafter\def\csname r@abc@30x4@CEM-MLP-x2\endcsname{32.3}
\expandafter\def\csname y@abc@30x4@CEM-MLP-x2\endcsname{0.6}
\expandafter\def\csname e@abc@30x4@CEM-MLP-x2\endcsname{2.9}
\expandafter\def\csname q@abc@30x4@CEM-MLP-x2\endcsname{28.8}
\expandafter\def\csname r@abc@30x8@CEM-MLP-x2\endcsname{27.9}
\expandafter\def\csname y@abc@30x8@CEM-MLP-x2\endcsname{0.1}
\expandafter\def\csname e@abc@30x8@CEM-MLP-x2\endcsname{0.4}
\expandafter\def\csname q@abc@30x8@CEM-MLP-x2\endcsname{27.5}
\expandafter\def\csname r@abc@30x12@CEM-MLP-x2\endcsname{28.6}
\expandafter\def\csname y@abc@30x12@CEM-MLP-x2\endcsname{0.1}
\expandafter\def\csname e@abc@30x12@CEM-MLP-x2\endcsname{0.3}
\expandafter\def\csname q@abc@30x12@CEM-MLP-x2\endcsname{28.2}
\expandafter\def\csname r@abc@30x16@CEM-MLP-x2\endcsname{28.8}
\expandafter\def\csname y@abc@30x16@CEM-MLP-x2\endcsname{0.0}
\expandafter\def\csname e@abc@30x16@CEM-MLP-x2\endcsname{0.2}
\expandafter\def\csname q@abc@30x16@CEM-MLP-x2\endcsname{28.6}
\expandafter\def\csname r@abc@60x4@CEM-MLP-x2\endcsname{35.5}
\expandafter\def\csname y@abc@60x4@CEM-MLP-x2\endcsname{1.1}
\expandafter\def\csname e@abc@60x4@CEM-MLP-x2\endcsname{4.4}
\expandafter\def\csname q@abc@60x4@CEM-MLP-x2\endcsname{30.0}
\expandafter\def\csname r@abc@60x8@CEM-MLP-x2\endcsname{30.4}
\expandafter\def\csname y@abc@60x8@CEM-MLP-x2\endcsname{0.6}
\expandafter\def\csname e@abc@60x8@CEM-MLP-x2\endcsname{1.1}
\expandafter\def\csname q@abc@60x8@CEM-MLP-x2\endcsname{28.7}
\expandafter\def\csname r@abc@60x12@CEM-MLP-x2\endcsname{28.9}
\expandafter\def\csname y@abc@60x12@CEM-MLP-x2\endcsname{0.3}
\expandafter\def\csname e@abc@60x12@CEM-MLP-x2\endcsname{0.3}
\expandafter\def\csname q@abc@60x12@CEM-MLP-x2\endcsname{28.3}
\expandafter\def\csname r@abc@60x16@CEM-MLP-x2\endcsname{28.9}
\expandafter\def\csname y@abc@60x16@CEM-MLP-x2\endcsname{0.1}
\expandafter\def\csname e@abc@60x16@CEM-MLP-x2\endcsname{0.2}
\expandafter\def\csname q@abc@60x16@CEM-MLP-x2\endcsname{28.5}
\expandafter\def\csname r@abc@125x4@CEM-MLP-x2\endcsname{45.3}
\expandafter\def\csname y@abc@125x4@CEM-MLP-x2\endcsname{1.6}
\expandafter\def\csname e@abc@125x4@CEM-MLP-x2\endcsname{10.8}
\expandafter\def\csname q@abc@125x4@CEM-MLP-x2\endcsname{32.9}
\expandafter\def\csname r@abc@125x8@CEM-MLP-x2\endcsname{34.2}
\expandafter\def\csname y@abc@125x8@CEM-MLP-x2\endcsname{0.5}
\expandafter\def\csname e@abc@125x8@CEM-MLP-x2\endcsname{1.1}
\expandafter\def\csname q@abc@125x8@CEM-MLP-x2\endcsname{32.5}
\expandafter\def\csname r@abc@125x12@CEM-MLP-x2\endcsname{33.6}
\expandafter\def\csname y@abc@125x12@CEM-MLP-x2\endcsname{0.5}
\expandafter\def\csname e@abc@125x12@CEM-MLP-x2\endcsname{0.6}
\expandafter\def\csname q@abc@125x12@CEM-MLP-x2\endcsname{32.4}
\expandafter\def\csname r@abc@125x16@CEM-MLP-x2\endcsname{33.3}
\expandafter\def\csname y@abc@125x16@CEM-MLP-x2\endcsname{0.5}
\expandafter\def\csname e@abc@125x16@CEM-MLP-x2\endcsname{0.4}
\expandafter\def\csname q@abc@125x16@CEM-MLP-x2\endcsname{32.4}
\expandafter\def\csname r@abc@30x4@CEM-MLP-s83\endcsname{33.4}
\expandafter\def\csname p@abc@30x4@CEM-MLP-s83\endcsname{53.3}
\expandafter\def\csname y@abc@30x4@CEM-MLP-s83\endcsname{1.5}
\expandafter\def\csname e@abc@30x4@CEM-MLP-s83\endcsname{3.9}
\expandafter\def\csname q@abc@30x4@CEM-MLP-s83\endcsname{28.0}
\expandafter\def\csname r@abc@30x4@CEM-MLP-s84\endcsname{33.9}
\expandafter\def\csname p@abc@30x4@CEM-MLP-s84\endcsname{52.2}
\expandafter\def\csname y@abc@30x4@CEM-MLP-s84\endcsname{1.1}
\expandafter\def\csname e@abc@30x4@CEM-MLP-s84\endcsname{4.2}
\expandafter\def\csname q@abc@30x4@CEM-MLP-s84\endcsname{28.5}
\expandafter\def\csname r@abc@30x8@CEM-MLP-s83\endcsname{27.5}
\expandafter\def\csname p@abc@30x8@CEM-MLP-s83\endcsname{38.7}
\expandafter\def\csname y@abc@30x8@CEM-MLP-s83\endcsname{0.4}
\expandafter\def\csname e@abc@30x8@CEM-MLP-s83\endcsname{0.5}
\expandafter\def\csname q@abc@30x8@CEM-MLP-s83\endcsname{26.6}
\expandafter\def\csname r@abc@30x8@CEM-MLP-s84\endcsname{28.0}
\expandafter\def\csname p@abc@30x8@CEM-MLP-s84\endcsname{39.1}
\expandafter\def\csname y@abc@30x8@CEM-MLP-s84\endcsname{0.5}
\expandafter\def\csname e@abc@30x8@CEM-MLP-s84\endcsname{0.6}
\expandafter\def\csname q@abc@30x8@CEM-MLP-s84\endcsname{26.8}
\expandafter\def\csname r@abc@30x12@CEM-MLP-s83\endcsname{27.4}
\expandafter\def\csname p@abc@30x12@CEM-MLP-s83\endcsname{36.5}
\expandafter\def\csname y@abc@30x12@CEM-MLP-s83\endcsname{0.3}
\expandafter\def\csname e@abc@30x12@CEM-MLP-s83\endcsname{0.2}
\expandafter\def\csname q@abc@30x12@CEM-MLP-s83\endcsname{26.8}
\expandafter\def\csname r@abc@30x12@CEM-MLP-s84\endcsname{27.6}
\expandafter\def\csname p@abc@30x12@CEM-MLP-s84\endcsname{35.8}
\expandafter\def\csname y@abc@30x12@CEM-MLP-s84\endcsname{0.2}
\expandafter\def\csname e@abc@30x12@CEM-MLP-s84\endcsname{0.2}
\expandafter\def\csname q@abc@30x12@CEM-MLP-s84\endcsname{27.1}
\expandafter\def\csname r@abc@30x16@CEM-MLP-s83\endcsname{27.2}
\expandafter\def\csname p@abc@30x16@CEM-MLP-s83\endcsname{33.7}
\expandafter\def\csname y@abc@30x16@CEM-MLP-s83\endcsname{0.1}
\expandafter\def\csname e@abc@30x16@CEM-MLP-s83\endcsname{0.2}
\expandafter\def\csname q@abc@30x16@CEM-MLP-s83\endcsname{27.0}
\expandafter\def\csname r@abc@30x16@CEM-MLP-s84\endcsname{27.1}
\expandafter\def\csname p@abc@30x16@CEM-MLP-s84\endcsname{34.4}
\expandafter\def\csname y@abc@30x16@CEM-MLP-s84\endcsname{0.0}
\expandafter\def\csname e@abc@30x16@CEM-MLP-s84\endcsname{0.2}
\expandafter\def\csname q@abc@30x16@CEM-MLP-s84\endcsname{26.9}
\expandafter\def\csname r@abc@60x4@CEM-MLP-s83\endcsname{37.7}
\expandafter\def\csname p@abc@60x4@CEM-MLP-s83\endcsname{62.7}
\expandafter\def\csname y@abc@60x4@CEM-MLP-s83\endcsname{1.3}
\expandafter\def\csname e@abc@60x4@CEM-MLP-s83\endcsname{6.4}
\expandafter\def\csname q@abc@60x4@CEM-MLP-s83\endcsname{30.0}
\expandafter\def\csname r@abc@60x4@CEM-MLP-s84\endcsname{36.4}
\expandafter\def\csname p@abc@60x4@CEM-MLP-s84\endcsname{58.8}
\expandafter\def\csname y@abc@60x4@CEM-MLP-s84\endcsname{1.4}
\expandafter\def\csname e@abc@60x4@CEM-MLP-s84\endcsname{5.4}
\expandafter\def\csname q@abc@60x4@CEM-MLP-s84\endcsname{29.7}
\expandafter\def\csname r@abc@60x8@CEM-MLP-s83\endcsname{30.3}
\expandafter\def\csname p@abc@60x8@CEM-MLP-s83\endcsname{48.2}
\expandafter\def\csname y@abc@60x8@CEM-MLP-s83\endcsname{0.8}
\expandafter\def\csname e@abc@60x8@CEM-MLP-s83\endcsname{1.3}
\expandafter\def\csname q@abc@60x8@CEM-MLP-s83\endcsname{28.3}
\expandafter\def\csname r@abc@60x8@CEM-MLP-s84\endcsname{30.1}
\expandafter\def\csname p@abc@60x8@CEM-MLP-s84\endcsname{46.4}
\expandafter\def\csname y@abc@60x8@CEM-MLP-s84\endcsname{0.6}
\expandafter\def\csname e@abc@60x8@CEM-MLP-s84\endcsname{1.1}
\expandafter\def\csname q@abc@60x8@CEM-MLP-s84\endcsname{28.5}
\expandafter\def\csname r@abc@60x12@CEM-MLP-s83\endcsname{28.6}
\expandafter\def\csname p@abc@60x12@CEM-MLP-s83\endcsname{37.9}
\expandafter\def\csname y@abc@60x12@CEM-MLP-s83\endcsname{0.4}
\expandafter\def\csname e@abc@60x12@CEM-MLP-s83\endcsname{0.4}
\expandafter\def\csname q@abc@60x12@CEM-MLP-s83\endcsname{27.8}
\expandafter\def\csname r@abc@60x12@CEM-MLP-s84\endcsname{29.0}
\expandafter\def\csname p@abc@60x12@CEM-MLP-s84\endcsname{40.2}
\expandafter\def\csname y@abc@60x12@CEM-MLP-s84\endcsname{0.3}
\expandafter\def\csname e@abc@60x12@CEM-MLP-s84\endcsname{0.5}
\expandafter\def\csname q@abc@60x12@CEM-MLP-s84\endcsname{28.1}
\expandafter\def\csname r@abc@60x16@CEM-MLP-s83\endcsname{28.4}
\expandafter\def\csname p@abc@60x16@CEM-MLP-s83\endcsname{36.8}
\expandafter\def\csname y@abc@60x16@CEM-MLP-s83\endcsname{0.3}
\expandafter\def\csname e@abc@60x16@CEM-MLP-s83\endcsname{0.3}
\expandafter\def\csname q@abc@60x16@CEM-MLP-s83\endcsname{27.8}
\expandafter\def\csname r@abc@60x16@CEM-MLP-s84\endcsname{28.4}
\expandafter\def\csname p@abc@60x16@CEM-MLP-s84\endcsname{36.5}
\expandafter\def\csname y@abc@60x16@CEM-MLP-s84\endcsname{0.2}
\expandafter\def\csname e@abc@60x16@CEM-MLP-s84\endcsname{0.3}
\expandafter\def\csname q@abc@60x16@CEM-MLP-s84\endcsname{27.8}
\expandafter\def\csname r@abc@125x4@CEM-MLP-s83\endcsname{45.7}
\expandafter\def\csname p@abc@125x4@CEM-MLP-s83\endcsname{83.4}
\expandafter\def\csname y@abc@125x4@CEM-MLP-s83\endcsname{1.7}
\expandafter\def\csname e@abc@125x4@CEM-MLP-s83\endcsname{11.1}
\expandafter\def\csname q@abc@125x4@CEM-MLP-s83\endcsname{32.9}
\expandafter\def\csname r@abc@125x4@CEM-MLP-s84\endcsname{53.4}
\expandafter\def\csname p@abc@125x4@CEM-MLP-s84\endcsname{106.7}
\expandafter\def\csname y@abc@125x4@CEM-MLP-s84\endcsname{2.7}
\expandafter\def\csname e@abc@125x4@CEM-MLP-s84\endcsname{17.7}
\expandafter\def\csname q@abc@125x4@CEM-MLP-s84\endcsname{32.9}
\expandafter\def\csname r@abc@125x8@CEM-MLP-s83\endcsname{34.6}
\expandafter\def\csname p@abc@125x8@CEM-MLP-s83\endcsname{45.3}
\expandafter\def\csname y@abc@125x8@CEM-MLP-s83\endcsname{0.7}
\expandafter\def\csname e@abc@125x8@CEM-MLP-s83\endcsname{1.4}
\expandafter\def\csname q@abc@125x8@CEM-MLP-s83\endcsname{32.5}
\expandafter\def\csname r@abc@125x8@CEM-MLP-s84\endcsname{35.0}
\expandafter\def\csname p@abc@125x8@CEM-MLP-s84\endcsname{47.9}
\expandafter\def\csname y@abc@125x8@CEM-MLP-s84\endcsname{1.0}
\expandafter\def\csname e@abc@125x8@CEM-MLP-s84\endcsname{1.4}
\expandafter\def\csname q@abc@125x8@CEM-MLP-s84\endcsname{32.6}
\expandafter\def\csname r@abc@125x12@CEM-MLP-s83\endcsname{33.8}
\expandafter\def\csname p@abc@125x12@CEM-MLP-s83\endcsname{43.5}
\expandafter\def\csname y@abc@125x12@CEM-MLP-s83\endcsname{0.7}
\expandafter\def\csname e@abc@125x12@CEM-MLP-s83\endcsname{0.7}
\expandafter\def\csname q@abc@125x12@CEM-MLP-s83\endcsname{32.5}
\expandafter\def\csname r@abc@125x12@CEM-MLP-s84\endcsname{33.9}
\expandafter\def\csname p@abc@125x12@CEM-MLP-s84\endcsname{44.4}
\expandafter\def\csname y@abc@125x12@CEM-MLP-s84\endcsname{0.7}
\expandafter\def\csname e@abc@125x12@CEM-MLP-s84\endcsname{0.8}
\expandafter\def\csname q@abc@125x12@CEM-MLP-s84\endcsname{32.5}
\expandafter\def\csname r@abc@125x16@CEM-MLP-s83\endcsname{33.2}
\expandafter\def\csname p@abc@125x16@CEM-MLP-s83\endcsname{42.8}
\expandafter\def\csname y@abc@125x16@CEM-MLP-s83\endcsname{0.4}
\expandafter\def\csname e@abc@125x16@CEM-MLP-s83\endcsname{0.4}
\expandafter\def\csname q@abc@125x16@CEM-MLP-s83\endcsname{32.4}
\expandafter\def\csname r@abc@125x16@CEM-MLP-s84\endcsname{33.3}
\expandafter\def\csname p@abc@125x16@CEM-MLP-s84\endcsname{42.8}
\expandafter\def\csname y@abc@125x16@CEM-MLP-s84\endcsname{0.5}
\expandafter\def\csname e@abc@125x16@CEM-MLP-s84\endcsname{0.4}
\expandafter\def\csname q@abc@125x16@CEM-MLP-s84\endcsname{32.4}
\expandafter\def\csname r@abc@30x4@CEM\endcsname{34.4}
\expandafter\def\csname p@abc@30x4@CEM\endcsname{56.3}
\expandafter\def\csname y@abc@30x4@CEM\endcsname{2.4}
\expandafter\def\csname e@abc@30x4@CEM\endcsname{4.4}
\expandafter\def\csname q@abc@30x4@CEM\endcsname{27.6}
\expandafter\def\csname r@abc@30x8@CEM\endcsname{27.8}
\expandafter\def\csname p@abc@30x8@CEM\endcsname{36.4}
\expandafter\def\csname y@abc@30x8@CEM\endcsname{0.7}
\expandafter\def\csname e@abc@30x8@CEM\endcsname{0.8}
\expandafter\def\csname q@abc@30x8@CEM\endcsname{26.4}
\expandafter\def\csname r@abc@30x12@CEM\endcsname{27.4}
\expandafter\def\csname p@abc@30x12@CEM\endcsname{32.7}
\expandafter\def\csname y@abc@30x12@CEM\endcsname{0.3}
\expandafter\def\csname e@abc@30x12@CEM\endcsname{0.3}
\expandafter\def\csname q@abc@30x12@CEM\endcsname{26.8}
\expandafter\def\csname r@abc@30x16@CEM\endcsname{27.6}
\expandafter\def\csname p@abc@30x16@CEM\endcsname{31.4}
\expandafter\def\csname y@abc@30x16@CEM\endcsname{0.2}
\expandafter\def\csname e@abc@30x16@CEM\endcsname{0.2}
\expandafter\def\csname q@abc@30x16@CEM\endcsname{27.3}
\expandafter\def\csname r@abc@60x4@CEM\endcsname{36.1}
\expandafter\def\csname p@abc@60x4@CEM\endcsname{59.7}
\expandafter\def\csname y@abc@60x4@CEM\endcsname{1.1}
\expandafter\def\csname e@abc@60x4@CEM\endcsname{4.9}
\expandafter\def\csname q@abc@60x4@CEM\endcsname{30.2}
\expandafter\def\csname r@abc@60x8@CEM\endcsname{30.3}
\expandafter\def\csname p@abc@60x8@CEM\endcsname{41.4}
\expandafter\def\csname y@abc@60x8@CEM\endcsname{0.7}
\expandafter\def\csname e@abc@60x8@CEM\endcsname{0.9}
\expandafter\def\csname q@abc@60x8@CEM\endcsname{28.7}
\expandafter\def\csname r@abc@60x12@CEM\endcsname{30.1}
\expandafter\def\csname p@abc@60x12@CEM\endcsname{38.6}
\expandafter\def\csname y@abc@60x12@CEM\endcsname{0.3}
\expandafter\def\csname e@abc@60x12@CEM\endcsname{0.4}
\expandafter\def\csname q@abc@60x12@CEM\endcsname{29.4}
\expandafter\def\csname r@abc@60x16@CEM\endcsname{30.3}
\expandafter\def\csname p@abc@60x16@CEM\endcsname{37.9}
\expandafter\def\csname y@abc@60x16@CEM\endcsname{0.1}
\expandafter\def\csname e@abc@60x16@CEM\endcsname{0.2}
\expandafter\def\csname q@abc@60x16@CEM\endcsname{30.0}
\expandafter\def\csname r@abc@125x4@CEM\endcsname{48.9}
\expandafter\def\csname p@abc@125x4@CEM\endcsname{99.7}
\expandafter\def\csname y@abc@125x4@CEM\endcsname{2.4}
\expandafter\def\csname e@abc@125x4@CEM\endcsname{13.6}
\expandafter\def\csname q@abc@125x4@CEM\endcsname{32.9}
\expandafter\def\csname r@abc@125x8@CEM\endcsname{34.8}
\expandafter\def\csname p@abc@125x8@CEM\endcsname{47.7}
\expandafter\def\csname y@abc@125x8@CEM\endcsname{0.8}
\expandafter\def\csname e@abc@125x8@CEM\endcsname{1.5}
\expandafter\def\csname q@abc@125x8@CEM\endcsname{32.5}
\expandafter\def\csname r@abc@125x12@CEM\endcsname{33.8}
\expandafter\def\csname p@abc@125x12@CEM\endcsname{44.1}
\expandafter\def\csname y@abc@125x12@CEM\endcsname{0.7}
\expandafter\def\csname e@abc@125x12@CEM\endcsname{0.7}
\expandafter\def\csname q@abc@125x12@CEM\endcsname{32.4}
\expandafter\def\csname r@abc@125x16@CEM\endcsname{33.3}
\expandafter\def\csname p@abc@125x16@CEM\endcsname{42.8}
\expandafter\def\csname y@abc@125x16@CEM\endcsname{0.5}
\expandafter\def\csname e@abc@125x16@CEM\endcsname{0.4}
\expandafter\def\csname q@abc@125x16@CEM\endcsname{32.4}
\expandafter\def\csname r@abc@30x4@CEMn-s82\endcsname{34.4}
\expandafter\def\csname p@abc@30x4@CEMn-s82\endcsname{56.3}
\expandafter\def\csname y@abc@30x4@CEMn-s82\endcsname{2.4}
\expandafter\def\csname e@abc@30x4@CEMn-s82\endcsname{4.4}
\expandafter\def\csname q@abc@30x4@CEMn-s82\endcsname{27.6}
\expandafter\def\csname r@abc@30x4@CEMn-s83\endcsname{34.1}
\expandafter\def\csname p@abc@30x4@CEMn-s83\endcsname{54.8}
\expandafter\def\csname y@abc@30x4@CEMn-s83\endcsname{1.8}
\expandafter\def\csname e@abc@30x4@CEMn-s83\endcsname{4.6}
\expandafter\def\csname q@abc@30x4@CEMn-s83\endcsname{27.7}
\expandafter\def\csname r@abc@30x4@CEMn-s84\endcsname{33.7}
\expandafter\def\csname p@abc@30x4@CEMn-s84\endcsname{54.3}
\expandafter\def\csname y@abc@30x4@CEMn-s84\endcsname{1.7}
\expandafter\def\csname e@abc@30x4@CEMn-s84\endcsname{4.2}
\expandafter\def\csname q@abc@30x4@CEMn-s84\endcsname{27.8}
\expandafter\def\csname r@abc@30x4@CEMn-s85\endcsname{34.6}
\expandafter\def\csname p@abc@30x4@CEMn-s85\endcsname{56.9}
\expandafter\def\csname y@abc@30x4@CEMn-s85\endcsname{2.4}
\expandafter\def\csname e@abc@30x4@CEMn-s85\endcsname{4.3}
\expandafter\def\csname q@abc@30x4@CEMn-s85\endcsname{27.9}
\expandafter\def\csname r@abc@30x8@CEMn-s82\endcsname{27.8}
\expandafter\def\csname p@abc@30x8@CEMn-s82\endcsname{36.4}
\expandafter\def\csname y@abc@30x8@CEMn-s82\endcsname{0.7}
\expandafter\def\csname e@abc@30x8@CEMn-s82\endcsname{0.8}
\expandafter\def\csname q@abc@30x8@CEMn-s82\endcsname{26.4}
\expandafter\def\csname r@abc@30x8@CEMn-s83\endcsname{27.5}
\expandafter\def\csname p@abc@30x8@CEMn-s83\endcsname{35.5}
\expandafter\def\csname y@abc@30x8@CEMn-s83\endcsname{0.5}
\expandafter\def\csname e@abc@30x8@CEMn-s83\endcsname{0.7}
\expandafter\def\csname q@abc@30x8@CEMn-s83\endcsname{26.3}
\expandafter\def\csname r@abc@30x8@CEMn-s84\endcsname{27.5}
\expandafter\def\csname p@abc@30x8@CEMn-s84\endcsname{34.5}
\expandafter\def\csname y@abc@30x8@CEMn-s84\endcsname{0.5}
\expandafter\def\csname e@abc@30x8@CEMn-s84\endcsname{0.5}
\expandafter\def\csname q@abc@30x8@CEMn-s84\endcsname{26.5}
\expandafter\def\csname r@abc@30x8@CEMn-s85\endcsname{27.7}
\expandafter\def\csname p@abc@30x8@CEMn-s85\endcsname{35.7}
\expandafter\def\csname y@abc@30x8@CEMn-s85\endcsname{0.6}
\expandafter\def\csname e@abc@30x8@CEMn-s85\endcsname{0.6}
\expandafter\def\csname q@abc@30x8@CEMn-s85\endcsname{26.5}
\expandafter\def\csname r@abc@30x12@CEMn-s82\endcsname{27.4}
\expandafter\def\csname p@abc@30x12@CEMn-s82\endcsname{32.7}
\expandafter\def\csname y@abc@30x12@CEMn-s82\endcsname{0.3}
\expandafter\def\csname e@abc@30x12@CEMn-s82\endcsname{0.3}
\expandafter\def\csname q@abc@30x12@CEMn-s82\endcsname{26.8}
\expandafter\def\csname r@abc@30x12@CEMn-s83\endcsname{27.4}
\expandafter\def\csname p@abc@30x12@CEMn-s83\endcsname{32.4}
\expandafter\def\csname y@abc@30x12@CEMn-s83\endcsname{0.2}
\expandafter\def\csname e@abc@30x12@CEMn-s83\endcsname{0.3}
\expandafter\def\csname q@abc@30x12@CEMn-s83\endcsname{26.9}
\expandafter\def\csname r@abc@30x12@CEMn-s84\endcsname{27.2}
\expandafter\def\csname p@abc@30x12@CEMn-s84\endcsname{31.7}
\expandafter\def\csname y@abc@30x12@CEMn-s84\endcsname{0.1}
\expandafter\def\csname e@abc@30x12@CEMn-s84\endcsname{0.2}
\expandafter\def\csname q@abc@30x12@CEMn-s84\endcsname{26.8}
\expandafter\def\csname r@abc@30x12@CEMn-s85\endcsname{27.4}
\expandafter\def\csname p@abc@30x12@CEMn-s85\endcsname{31.8}
\expandafter\def\csname y@abc@30x12@CEMn-s85\endcsname{0.2}
\expandafter\def\csname e@abc@30x12@CEMn-s85\endcsname{0.2}
\expandafter\def\csname q@abc@30x12@CEMn-s85\endcsname{27.0}
\expandafter\def\csname r@abc@30x16@CEMn-s82\endcsname{27.6}
\expandafter\def\csname p@abc@30x16@CEMn-s82\endcsname{31.4}
\expandafter\def\csname y@abc@30x16@CEMn-s82\endcsname{0.2}
\expandafter\def\csname e@abc@30x16@CEMn-s82\endcsname{0.2}
\expandafter\def\csname q@abc@30x16@CEMn-s82\endcsname{27.3}
\expandafter\def\csname r@abc@30x16@CEMn-s83\endcsname{27.6}
\expandafter\def\csname p@abc@30x16@CEMn-s83\endcsname{31.3}
\expandafter\def\csname y@abc@30x16@CEMn-s83\endcsname{0.1}
\expandafter\def\csname e@abc@30x16@CEMn-s83\endcsname{0.2}
\expandafter\def\csname q@abc@30x16@CEMn-s83\endcsname{27.4}
\expandafter\def\csname r@abc@30x16@CEMn-s84\endcsname{27.8}
\expandafter\def\csname p@abc@30x16@CEMn-s84\endcsname{31.7}
\expandafter\def\csname y@abc@30x16@CEMn-s84\endcsname{0.1}
\expandafter\def\csname e@abc@30x16@CEMn-s84\endcsname{0.2}
\expandafter\def\csname q@abc@30x16@CEMn-s84\endcsname{27.5}
\expandafter\def\csname r@abc@30x16@CEMn-s85\endcsname{27.9}
\expandafter\def\csname p@abc@30x16@CEMn-s85\endcsname{31.9}
\expandafter\def\csname y@abc@30x16@CEMn-s85\endcsname{0.1}
\expandafter\def\csname e@abc@30x16@CEMn-s85\endcsname{0.2}
\expandafter\def\csname q@abc@30x16@CEMn-s85\endcsname{27.7}
\expandafter\def\csname r@abc@60x4@CEMn-s82\endcsname{36.1}
\expandafter\def\csname p@abc@60x4@CEMn-s82\endcsname{59.7}
\expandafter\def\csname y@abc@60x4@CEMn-s82\endcsname{1.1}
\expandafter\def\csname e@abc@60x4@CEMn-s82\endcsname{4.9}
\expandafter\def\csname q@abc@60x4@CEMn-s82\endcsname{30.2}
\expandafter\def\csname r@abc@60x4@CEMn-s83\endcsname{37.2}
\expandafter\def\csname p@abc@60x4@CEMn-s83\endcsname{62.6}
\expandafter\def\csname y@abc@60x4@CEMn-s83\endcsname{1.7}
\expandafter\def\csname e@abc@60x4@CEMn-s83\endcsname{5.5}
\expandafter\def\csname q@abc@60x4@CEMn-s83\endcsname{29.9}
\expandafter\def\csname r@abc@60x4@CEMn-s84\endcsname{36.8}
\expandafter\def\csname p@abc@60x4@CEMn-s84\endcsname{60.9}
\expandafter\def\csname y@abc@60x4@CEMn-s84\endcsname{1.1}
\expandafter\def\csname e@abc@60x4@CEMn-s84\endcsname{5.3}
\expandafter\def\csname q@abc@60x4@CEMn-s84\endcsname{30.4}
\expandafter\def\csname r@abc@60x4@CEMn-s85\endcsname{37.6}
\expandafter\def\csname p@abc@60x4@CEMn-s85\endcsname{62.5}
\expandafter\def\csname y@abc@60x4@CEMn-s85\endcsname{2.1}
\expandafter\def\csname e@abc@60x4@CEMn-s85\endcsname{6.1}
\expandafter\def\csname q@abc@60x4@CEMn-s85\endcsname{29.4}
\expandafter\def\csname r@abc@60x8@CEMn-s82\endcsname{30.3}
\expandafter\def\csname p@abc@60x8@CEMn-s82\endcsname{41.4}
\expandafter\def\csname y@abc@60x8@CEMn-s82\endcsname{0.7}
\expandafter\def\csname e@abc@60x8@CEMn-s82\endcsname{0.9}
\expandafter\def\csname q@abc@60x8@CEMn-s82\endcsname{28.7}
\expandafter\def\csname r@abc@60x8@CEMn-s83\endcsname{30.3}
\expandafter\def\csname p@abc@60x8@CEMn-s83\endcsname{44.9}
\expandafter\def\csname y@abc@60x8@CEMn-s83\endcsname{1.0}
\expandafter\def\csname e@abc@60x8@CEMn-s83\endcsname{1.3}
\expandafter\def\csname q@abc@60x8@CEMn-s83\endcsname{28.0}
\expandafter\def\csname r@abc@60x8@CEMn-s84\endcsname{30.3}
\expandafter\def\csname p@abc@60x8@CEMn-s84\endcsname{41.9}
\expandafter\def\csname y@abc@60x8@CEMn-s84\endcsname{0.6}
\expandafter\def\csname e@abc@60x8@CEMn-s84\endcsname{1.0}
\expandafter\def\csname q@abc@60x8@CEMn-s84\endcsname{28.7}
\expandafter\def\csname r@abc@60x8@CEMn-s85\endcsname{30.4}
\expandafter\def\csname p@abc@60x8@CEMn-s85\endcsname{46.6}
\expandafter\def\csname y@abc@60x8@CEMn-s85\endcsname{1.1}
\expandafter\def\csname e@abc@60x8@CEMn-s85\endcsname{1.4}
\expandafter\def\csname q@abc@60x8@CEMn-s85\endcsname{28.0}
\expandafter\def\csname r@abc@60x12@CEMn-s82\endcsname{30.1}
\expandafter\def\csname p@abc@60x12@CEMn-s82\endcsname{38.6}
\expandafter\def\csname y@abc@60x12@CEMn-s82\endcsname{0.3}
\expandafter\def\csname e@abc@60x12@CEMn-s82\endcsname{0.4}
\expandafter\def\csname q@abc@60x12@CEMn-s82\endcsname{29.4}
\expandafter\def\csname r@abc@60x12@CEMn-s83\endcsname{29.1}
\expandafter\def\csname p@abc@60x12@CEMn-s83\endcsname{37.3}
\expandafter\def\csname y@abc@60x12@CEMn-s83\endcsname{0.5}
\expandafter\def\csname e@abc@60x12@CEMn-s83\endcsname{0.5}
\expandafter\def\csname q@abc@60x12@CEMn-s83\endcsname{28.2}
\expandafter\def\csname r@abc@60x12@CEMn-s84\endcsname{29.7}
\expandafter\def\csname p@abc@60x12@CEMn-s84\endcsname{37.3}
\expandafter\def\csname y@abc@60x12@CEMn-s84\endcsname{0.2}
\expandafter\def\csname e@abc@60x12@CEMn-s84\endcsname{0.4}
\expandafter\def\csname q@abc@60x12@CEMn-s84\endcsname{29.1}
\expandafter\def\csname r@abc@60x12@CEMn-s85\endcsname{28.9}
\expandafter\def\csname p@abc@60x12@CEMn-s85\endcsname{37.8}
\expandafter\def\csname y@abc@60x12@CEMn-s85\endcsname{0.4}
\expandafter\def\csname e@abc@60x12@CEMn-s85\endcsname{0.6}
\expandafter\def\csname q@abc@60x12@CEMn-s85\endcsname{27.9}
\expandafter\def\csname r@abc@60x16@CEMn-s82\endcsname{30.3}
\expandafter\def\csname p@abc@60x16@CEMn-s82\endcsname{37.9}
\expandafter\def\csname y@abc@60x16@CEMn-s82\endcsname{0.1}
\expandafter\def\csname e@abc@60x16@CEMn-s82\endcsname{0.2}
\expandafter\def\csname q@abc@60x16@CEMn-s82\endcsname{30.0}
\expandafter\def\csname r@abc@60x16@CEMn-s83\endcsname{28.8}
\expandafter\def\csname p@abc@60x16@CEMn-s83\endcsname{35.1}
\expandafter\def\csname y@abc@60x16@CEMn-s83\endcsname{0.1}
\expandafter\def\csname e@abc@60x16@CEMn-s83\endcsname{0.2}
\expandafter\def\csname q@abc@60x16@CEMn-s83\endcsname{28.5}
\expandafter\def\csname r@abc@60x16@CEMn-s84\endcsname{30.1}
\expandafter\def\csname p@abc@60x16@CEMn-s84\endcsname{37.1}
\expandafter\def\csname y@abc@60x16@CEMn-s84\endcsname{0.1}
\expandafter\def\csname e@abc@60x16@CEMn-s84\endcsname{0.2}
\expandafter\def\csname q@abc@60x16@CEMn-s84\endcsname{29.8}
\expandafter\def\csname r@abc@60x16@CEMn-s85\endcsname{28.8}
\expandafter\def\csname p@abc@60x16@CEMn-s85\endcsname{35.4}
\expandafter\def\csname y@abc@60x16@CEMn-s85\endcsname{0.2}
\expandafter\def\csname e@abc@60x16@CEMn-s85\endcsname{0.3}
\expandafter\def\csname q@abc@60x16@CEMn-s85\endcsname{28.3}
\expandafter\def\csname r@abc@125x4@CEMn-s82\endcsname{48.9}
\expandafter\def\csname p@abc@125x4@CEMn-s82\endcsname{99.7}
\expandafter\def\csname y@abc@125x4@CEMn-s82\endcsname{2.4}
\expandafter\def\csname e@abc@125x4@CEMn-s82\endcsname{13.6}
\expandafter\def\csname q@abc@125x4@CEMn-s82\endcsname{32.9}
\expandafter\def\csname r@abc@125x4@CEMn-s83\endcsname{49.5}
\expandafter\def\csname p@abc@125x4@CEMn-s83\endcsname{103.7}
\expandafter\def\csname y@abc@125x4@CEMn-s83\endcsname{2.6}
\expandafter\def\csname e@abc@125x4@CEMn-s83\endcsname{13.9}
\expandafter\def\csname q@abc@125x4@CEMn-s83\endcsname{33.0}
\expandafter\def\csname r@abc@125x4@CEMn-s84\endcsname{44.2}
\expandafter\def\csname p@abc@125x4@CEMn-s84\endcsname{74.3}
\expandafter\def\csname y@abc@125x4@CEMn-s84\endcsname{1.4}
\expandafter\def\csname e@abc@125x4@CEMn-s84\endcsname{9.9}
\expandafter\def\csname q@abc@125x4@CEMn-s84\endcsname{32.8}
\expandafter\def\csname r@abc@125x4@CEMn-s85\endcsname{48.0}
\expandafter\def\csname p@abc@125x4@CEMn-s85\endcsname{91.5}
\expandafter\def\csname y@abc@125x4@CEMn-s85\endcsname{2.6}
\expandafter\def\csname e@abc@125x4@CEMn-s85\endcsname{12.5}
\expandafter\def\csname q@abc@125x4@CEMn-s85\endcsname{33.0}
\expandafter\def\csname r@abc@125x8@CEMn-s82\endcsname{34.8}
\expandafter\def\csname p@abc@125x8@CEMn-s82\endcsname{47.7}
\expandafter\def\csname y@abc@125x8@CEMn-s82\endcsname{0.8}
\expandafter\def\csname e@abc@125x8@CEMn-s82\endcsname{1.5}
\expandafter\def\csname q@abc@125x8@CEMn-s82\endcsname{32.5}
\expandafter\def\csname r@abc@125x8@CEMn-s83\endcsname{36.0}
\expandafter\def\csname p@abc@125x8@CEMn-s83\endcsname{51.9}
\expandafter\def\csname y@abc@125x8@CEMn-s83\endcsname{1.3}
\expandafter\def\csname e@abc@125x8@CEMn-s83\endcsname{2.1}
\expandafter\def\csname q@abc@125x8@CEMn-s83\endcsname{32.6}
\expandafter\def\csname r@abc@125x8@CEMn-s84\endcsname{35.5}
\expandafter\def\csname p@abc@125x8@CEMn-s84\endcsname{52.1}
\expandafter\def\csname y@abc@125x8@CEMn-s84\endcsname{1.1}
\expandafter\def\csname e@abc@125x8@CEMn-s84\endcsname{1.9}
\expandafter\def\csname q@abc@125x8@CEMn-s84\endcsname{32.6}
\expandafter\def\csname r@abc@125x8@CEMn-s85\endcsname{35.5}
\expandafter\def\csname p@abc@125x8@CEMn-s85\endcsname{51.6}
\expandafter\def\csname y@abc@125x8@CEMn-s85\endcsname{1.2}
\expandafter\def\csname e@abc@125x8@CEMn-s85\endcsname{1.8}
\expandafter\def\csname q@abc@125x8@CEMn-s85\endcsname{32.6}
\expandafter\def\csname r@abc@125x12@CEMn-s82\endcsname{33.8}
\expandafter\def\csname p@abc@125x12@CEMn-s82\endcsname{44.1}
\expandafter\def\csname y@abc@125x12@CEMn-s82\endcsname{0.7}
\expandafter\def\csname e@abc@125x12@CEMn-s82\endcsname{0.7}
\expandafter\def\csname q@abc@125x12@CEMn-s82\endcsname{32.4}
\expandafter\def\csname r@abc@125x12@CEMn-s83\endcsname{34.2}
\expandafter\def\csname p@abc@125x12@CEMn-s83\endcsname{44.8}
\expandafter\def\csname y@abc@125x12@CEMn-s83\endcsname{0.9}
\expandafter\def\csname e@abc@125x12@CEMn-s83\endcsname{0.9}
\expandafter\def\csname q@abc@125x12@CEMn-s83\endcsname{32.5}
\expandafter\def\csname r@abc@125x12@CEMn-s84\endcsname{34.0}
\expandafter\def\csname p@abc@125x12@CEMn-s84\endcsname{45.0}
\expandafter\def\csname y@abc@125x12@CEMn-s84\endcsname{0.8}
\expandafter\def\csname e@abc@125x12@CEMn-s84\endcsname{0.8}
\expandafter\def\csname q@abc@125x12@CEMn-s84\endcsname{32.4}
\expandafter\def\csname r@abc@125x12@CEMn-s85\endcsname{34.3}
\expandafter\def\csname p@abc@125x12@CEMn-s85\endcsname{45.9}
\expandafter\def\csname y@abc@125x12@CEMn-s85\endcsname{0.9}
\expandafter\def\csname e@abc@125x12@CEMn-s85\endcsname{0.9}
\expandafter\def\csname q@abc@125x12@CEMn-s85\endcsname{32.5}
\expandafter\def\csname r@abc@125x16@CEMn-s82\endcsname{33.3}
\expandafter\def\csname p@abc@125x16@CEMn-s82\endcsname{42.8}
\expandafter\def\csname y@abc@125x16@CEMn-s82\endcsname{0.5}
\expandafter\def\csname e@abc@125x16@CEMn-s82\endcsname{0.4}
\expandafter\def\csname q@abc@125x16@CEMn-s82\endcsname{32.4}
\expandafter\def\csname r@abc@125x16@CEMn-s83\endcsname{33.4}
\expandafter\def\csname p@abc@125x16@CEMn-s83\endcsname{43.0}
\expandafter\def\csname y@abc@125x16@CEMn-s83\endcsname{0.6}
\expandafter\def\csname e@abc@125x16@CEMn-s83\endcsname{0.4}
\expandafter\def\csname q@abc@125x16@CEMn-s83\endcsname{32.4}
\expandafter\def\csname r@abc@125x16@CEMn-s84\endcsname{33.2}
\expandafter\def\csname p@abc@125x16@CEMn-s84\endcsname{42.7}
\expandafter\def\csname y@abc@125x16@CEMn-s84\endcsname{0.4}
\expandafter\def\csname e@abc@125x16@CEMn-s84\endcsname{0.4}
\expandafter\def\csname q@abc@125x16@CEMn-s84\endcsname{32.4}
\expandafter\def\csname r@abc@125x16@CEMn-s85\endcsname{33.4}
\expandafter\def\csname p@abc@125x16@CEMn-s85\endcsname{43.1}
\expandafter\def\csname y@abc@125x16@CEMn-s85\endcsname{0.5}
\expandafter\def\csname e@abc@125x16@CEMn-s85\endcsname{0.4}
\expandafter\def\csname q@abc@125x16@CEMn-s85\endcsname{32.4}
\expandafter\def\csname r@abc@30x4@CEMp-s90\endcsname{35.1}
\expandafter\def\csname p@abc@30x4@CEMp-s90\endcsname{55.3}
\expandafter\def\csname y@abc@30x4@CEMp-s90\endcsname{2.2}
\expandafter\def\csname e@abc@30x4@CEMp-s90\endcsname{5.2}
\expandafter\def\csname q@abc@30x4@CEMp-s90\endcsname{27.8}
\expandafter\def\csname r@abc@30x4@CEMp-s91\endcsname{32.8}
\expandafter\def\csname p@abc@30x4@CEMp-s91\endcsname{50.7}
\expandafter\def\csname y@abc@30x4@CEMp-s91\endcsname{2.3}
\expandafter\def\csname e@abc@30x4@CEMp-s91\endcsname{3.9}
\expandafter\def\csname q@abc@30x4@CEMp-s91\endcsname{26.5}
\expandafter\def\csname r@abc@30x4@CEMp-s92\endcsname{35.0}
\expandafter\def\csname p@abc@30x4@CEMp-s92\endcsname{56.3}
\expandafter\def\csname y@abc@30x4@CEMp-s92\endcsname{2.7}
\expandafter\def\csname e@abc@30x4@CEMp-s92\endcsname{4.4}
\expandafter\def\csname q@abc@30x4@CEMp-s92\endcsname{27.8}
\expandafter\def\csname r@abc@30x4@CEMp-s93\endcsname{34.5}
\expandafter\def\csname p@abc@30x4@CEMp-s93\endcsname{53.6}
\expandafter\def\csname y@abc@30x4@CEMp-s93\endcsname{2.2}
\expandafter\def\csname e@abc@30x4@CEMp-s93\endcsname{4.6}
\expandafter\def\csname q@abc@30x4@CEMp-s93\endcsname{27.8}
\expandafter\def\csname r@abc@30x8@CEMp-s90\endcsname{28.3}
\expandafter\def\csname p@abc@30x8@CEMp-s90\endcsname{37.7}
\expandafter\def\csname y@abc@30x8@CEMp-s90\endcsname{0.6}
\expandafter\def\csname e@abc@30x8@CEMp-s90\endcsname{0.8}
\expandafter\def\csname q@abc@30x8@CEMp-s90\endcsname{26.8}
\expandafter\def\csname r@abc@30x8@CEMp-s91\endcsname{27.8}
\expandafter\def\csname p@abc@30x8@CEMp-s91\endcsname{36.1}
\expandafter\def\csname y@abc@30x8@CEMp-s91\endcsname{0.6}
\expandafter\def\csname e@abc@30x8@CEMp-s91\endcsname{0.6}
\expandafter\def\csname q@abc@30x8@CEMp-s91\endcsname{26.5}
\expandafter\def\csname r@abc@30x8@CEMp-s92\endcsname{27.6}
\expandafter\def\csname p@abc@30x8@CEMp-s92\endcsname{36.2}
\expandafter\def\csname y@abc@30x8@CEMp-s92\endcsname{0.6}
\expandafter\def\csname e@abc@30x8@CEMp-s92\endcsname{0.7}
\expandafter\def\csname q@abc@30x8@CEMp-s92\endcsname{26.3}
\expandafter\def\csname r@abc@30x8@CEMp-s93\endcsname{27.8}
\expandafter\def\csname p@abc@30x8@CEMp-s93\endcsname{34.9}
\expandafter\def\csname y@abc@30x8@CEMp-s93\endcsname{0.3}
\expandafter\def\csname e@abc@30x8@CEMp-s93\endcsname{0.6}
\expandafter\def\csname q@abc@30x8@CEMp-s93\endcsname{26.9}
\expandafter\def\csname r@abc@30x12@CEMp-s90\endcsname{27.7}
\expandafter\def\csname p@abc@30x12@CEMp-s90\endcsname{32.3}
\expandafter\def\csname y@abc@30x12@CEMp-s90\endcsname{0.1}
\expandafter\def\csname e@abc@30x12@CEMp-s90\endcsname{0.3}
\expandafter\def\csname q@abc@30x12@CEMp-s90\endcsname{27.3}
\expandafter\def\csname r@abc@30x12@CEMp-s91\endcsname{27.4}
\expandafter\def\csname p@abc@30x12@CEMp-s91\endcsname{32.5}
\expandafter\def\csname y@abc@30x12@CEMp-s91\endcsname{0.2}
\expandafter\def\csname e@abc@30x12@CEMp-s91\endcsname{0.3}
\expandafter\def\csname q@abc@30x12@CEMp-s91\endcsname{26.9}
\expandafter\def\csname r@abc@30x12@CEMp-s92\endcsname{27.2}
\expandafter\def\csname p@abc@30x12@CEMp-s92\endcsname{32.8}
\expandafter\def\csname y@abc@30x12@CEMp-s92\endcsname{0.3}
\expandafter\def\csname e@abc@30x12@CEMp-s92\endcsname{0.3}
\expandafter\def\csname q@abc@30x12@CEMp-s92\endcsname{26.6}
\expandafter\def\csname r@abc@30x12@CEMp-s93\endcsname{27.8}
\expandafter\def\csname p@abc@30x12@CEMp-s93\endcsname{32.6}
\expandafter\def\csname y@abc@30x12@CEMp-s93\endcsname{0.1}
\expandafter\def\csname e@abc@30x12@CEMp-s93\endcsname{0.3}
\expandafter\def\csname q@abc@30x12@CEMp-s93\endcsname{27.4}
\expandafter\def\csname r@abc@30x16@CEMp-s90\endcsname{28.1}
\expandafter\def\csname p@abc@30x16@CEMp-s90\endcsname{31.7}
\expandafter\def\csname y@abc@30x16@CEMp-s90\endcsname{0.0}
\expandafter\def\csname e@abc@30x16@CEMp-s90\endcsname{0.2}
\expandafter\def\csname q@abc@30x16@CEMp-s90\endcsname{28.0}
\expandafter\def\csname r@abc@30x16@CEMp-s91\endcsname{28.0}
\expandafter\def\csname p@abc@30x16@CEMp-s91\endcsname{32.2}
\expandafter\def\csname y@abc@30x16@CEMp-s91\endcsname{0.1}
\expandafter\def\csname e@abc@30x16@CEMp-s91\endcsname{0.2}
\expandafter\def\csname q@abc@30x16@CEMp-s91\endcsname{27.6}
\expandafter\def\csname r@abc@30x16@CEMp-s92\endcsname{27.5}
\expandafter\def\csname p@abc@30x16@CEMp-s92\endcsname{31.2}
\expandafter\def\csname y@abc@30x16@CEMp-s92\endcsname{0.1}
\expandafter\def\csname e@abc@30x16@CEMp-s92\endcsname{0.2}
\expandafter\def\csname q@abc@30x16@CEMp-s92\endcsname{27.2}
\expandafter\def\csname r@abc@30x16@CEMp-s93\endcsname{28.4}
\expandafter\def\csname p@abc@30x16@CEMp-s93\endcsname{32.1}
\expandafter\def\csname y@abc@30x16@CEMp-s93\endcsname{0.0}
\expandafter\def\csname e@abc@30x16@CEMp-s93\endcsname{0.2}
\expandafter\def\csname q@abc@30x16@CEMp-s93\endcsname{28.2}
\expandafter\def\csname r@abc@60x4@CEMp-s90\endcsname{36.4}
\expandafter\def\csname p@abc@60x4@CEMp-s90\endcsname{60.7}
\expandafter\def\csname y@abc@60x4@CEMp-s90\endcsname{1.5}
\expandafter\def\csname e@abc@60x4@CEMp-s90\endcsname{5.2}
\expandafter\def\csname q@abc@60x4@CEMp-s90\endcsname{29.7}
\expandafter\def\csname r@abc@60x4@CEMp-s91\endcsname{38.1}
\expandafter\def\csname p@abc@60x4@CEMp-s91\endcsname{64.1}
\expandafter\def\csname y@abc@60x4@CEMp-s91\endcsname{2.1}
\expandafter\def\csname e@abc@60x4@CEMp-s91\endcsname{6.7}
\expandafter\def\csname q@abc@60x4@CEMp-s91\endcsname{29.3}
\expandafter\def\csname r@abc@60x4@CEMp-s92\endcsname{36.7}
\expandafter\def\csname p@abc@60x4@CEMp-s92\endcsname{62.6}
\expandafter\def\csname y@abc@60x4@CEMp-s92\endcsname{1.4}
\expandafter\def\csname e@abc@60x4@CEMp-s92\endcsname{5.1}
\expandafter\def\csname q@abc@60x4@CEMp-s92\endcsname{30.2}
\expandafter\def\csname r@abc@60x4@CEMp-s93\endcsname{38.8}
\expandafter\def\csname p@abc@60x4@CEMp-s93\endcsname{65.2}
\expandafter\def\csname y@abc@60x4@CEMp-s93\endcsname{2.3}
\expandafter\def\csname e@abc@60x4@CEMp-s93\endcsname{6.3}
\expandafter\def\csname q@abc@60x4@CEMp-s93\endcsname{30.2}
\expandafter\def\csname r@abc@60x8@CEMp-s90\endcsname{30.0}
\expandafter\def\csname p@abc@60x8@CEMp-s90\endcsname{41.3}
\expandafter\def\csname y@abc@60x8@CEMp-s90\endcsname{0.5}
\expandafter\def\csname e@abc@60x8@CEMp-s90\endcsname{1.1}
\expandafter\def\csname q@abc@60x8@CEMp-s90\endcsname{28.5}
\expandafter\def\csname r@abc@60x8@CEMp-s91\endcsname{30.1}
\expandafter\def\csname p@abc@60x8@CEMp-s91\endcsname{40.4}
\expandafter\def\csname y@abc@60x8@CEMp-s91\endcsname{0.6}
\expandafter\def\csname e@abc@60x8@CEMp-s91\endcsname{1.0}
\expandafter\def\csname q@abc@60x8@CEMp-s91\endcsname{28.5}
\expandafter\def\csname r@abc@60x8@CEMp-s92\endcsname{30.4}
\expandafter\def\csname p@abc@60x8@CEMp-s92\endcsname{42.6}
\expandafter\def\csname y@abc@60x8@CEMp-s92\endcsname{0.8}
\expandafter\def\csname e@abc@60x8@CEMp-s92\endcsname{1.1}
\expandafter\def\csname q@abc@60x8@CEMp-s92\endcsname{28.5}
\expandafter\def\csname r@abc@60x8@CEMp-s93\endcsname{30.1}
\expandafter\def\csname p@abc@60x8@CEMp-s93\endcsname{41.5}
\expandafter\def\csname y@abc@60x8@CEMp-s93\endcsname{0.8}
\expandafter\def\csname e@abc@60x8@CEMp-s93\endcsname{1.1}
\expandafter\def\csname q@abc@60x8@CEMp-s93\endcsname{28.2}
\expandafter\def\csname r@abc@60x12@CEMp-s90\endcsname{29.5}
\expandafter\def\csname p@abc@60x12@CEMp-s90\endcsname{36.5}
\expandafter\def\csname y@abc@60x12@CEMp-s90\endcsname{0.2}
\expandafter\def\csname e@abc@60x12@CEMp-s90\endcsname{0.3}
\expandafter\def\csname q@abc@60x12@CEMp-s90\endcsname{29.0}
\expandafter\def\csname r@abc@60x12@CEMp-s91\endcsname{29.4}
\expandafter\def\csname p@abc@60x12@CEMp-s91\endcsname{36.9}
\expandafter\def\csname y@abc@60x12@CEMp-s91\endcsname{0.1}
\expandafter\def\csname e@abc@60x12@CEMp-s91\endcsname{0.3}
\expandafter\def\csname q@abc@60x12@CEMp-s91\endcsname{29.0}
\expandafter\def\csname r@abc@60x12@CEMp-s92\endcsname{29.5}
\expandafter\def\csname p@abc@60x12@CEMp-s92\endcsname{37.8}
\expandafter\def\csname y@abc@60x12@CEMp-s92\endcsname{0.3}
\expandafter\def\csname e@abc@60x12@CEMp-s92\endcsname{0.4}
\expandafter\def\csname q@abc@60x12@CEMp-s92\endcsname{28.9}
\expandafter\def\csname r@abc@60x12@CEMp-s93\endcsname{29.6}
\expandafter\def\csname p@abc@60x12@CEMp-s93\endcsname{37.6}
\expandafter\def\csname y@abc@60x12@CEMp-s93\endcsname{0.3}
\expandafter\def\csname e@abc@60x12@CEMp-s93\endcsname{0.4}
\expandafter\def\csname q@abc@60x12@CEMp-s93\endcsname{28.9}
\expandafter\def\csname r@abc@60x16@CEMp-s90\endcsname{29.8}
\expandafter\def\csname p@abc@60x16@CEMp-s90\endcsname{36.2}
\expandafter\def\csname y@abc@60x16@CEMp-s90\endcsname{0.0}
\expandafter\def\csname e@abc@60x16@CEMp-s90\endcsname{0.2}
\expandafter\def\csname q@abc@60x16@CEMp-s90\endcsname{29.6}
\expandafter\def\csname r@abc@60x16@CEMp-s91\endcsname{30.0}
\expandafter\def\csname p@abc@60x16@CEMp-s91\endcsname{37.0}
\expandafter\def\csname y@abc@60x16@CEMp-s91\endcsname{0.1}
\expandafter\def\csname e@abc@60x16@CEMp-s91\endcsname{0.2}
\expandafter\def\csname q@abc@60x16@CEMp-s91\endcsname{29.7}
\expandafter\def\csname r@abc@60x16@CEMp-s92\endcsname{29.7}
\expandafter\def\csname p@abc@60x16@CEMp-s92\endcsname{37.0}
\expandafter\def\csname y@abc@60x16@CEMp-s92\endcsname{0.1}
\expandafter\def\csname e@abc@60x16@CEMp-s92\endcsname{0.2}
\expandafter\def\csname q@abc@60x16@CEMp-s92\endcsname{29.5}
\expandafter\def\csname r@abc@60x16@CEMp-s93\endcsname{29.6}
\expandafter\def\csname p@abc@60x16@CEMp-s93\endcsname{36.3}
\expandafter\def\csname y@abc@60x16@CEMp-s93\endcsname{0.1}
\expandafter\def\csname e@abc@60x16@CEMp-s93\endcsname{0.2}
\expandafter\def\csname q@abc@60x16@CEMp-s93\endcsname{29.4}
\expandafter\def\csname r@abc@125x4@CEMp-s90\endcsname{46.5}
\expandafter\def\csname p@abc@125x4@CEMp-s90\endcsname{90.9}
\expandafter\def\csname y@abc@125x4@CEMp-s90\endcsname{2.5}
\expandafter\def\csname e@abc@125x4@CEMp-s90\endcsname{11.0}
\expandafter\def\csname q@abc@125x4@CEMp-s90\endcsname{33.0}
\expandafter\def\csname r@abc@125x4@CEMp-s91\endcsname{45.3}
\expandafter\def\csname p@abc@125x4@CEMp-s91\endcsname{83.3}
\expandafter\def\csname y@abc@125x4@CEMp-s91\endcsname{2.1}
\expandafter\def\csname e@abc@125x4@CEMp-s91\endcsname{10.2}
\expandafter\def\csname q@abc@125x4@CEMp-s91\endcsname{33.0}
\expandafter\def\csname r@abc@125x4@CEMp-s92\endcsname{48.5}
\expandafter\def\csname p@abc@125x4@CEMp-s92\endcsname{95.4}
\expandafter\def\csname y@abc@125x4@CEMp-s92\endcsname{2.6}
\expandafter\def\csname e@abc@125x4@CEMp-s92\endcsname{12.9}
\expandafter\def\csname q@abc@125x4@CEMp-s92\endcsname{33.0}
\expandafter\def\csname r@abc@125x4@CEMp-s93\endcsname{49.8}
\expandafter\def\csname p@abc@125x4@CEMp-s93\endcsname{103.6}
\expandafter\def\csname y@abc@125x4@CEMp-s93\endcsname{2.6}
\expandafter\def\csname e@abc@125x4@CEMp-s93\endcsname{14.2}
\expandafter\def\csname q@abc@125x4@CEMp-s93\endcsname{33.0}
\expandafter\def\csname r@abc@125x8@CEMp-s90\endcsname{35.4}
\expandafter\def\csname p@abc@125x8@CEMp-s90\endcsname{48.9}
\expandafter\def\csname y@abc@125x8@CEMp-s90\endcsname{1.0}
\expandafter\def\csname e@abc@125x8@CEMp-s90\endcsname{1.7}
\expandafter\def\csname q@abc@125x8@CEMp-s90\endcsname{32.6}
\expandafter\def\csname r@abc@125x8@CEMp-s91\endcsname{34.3}
\expandafter\def\csname p@abc@125x8@CEMp-s91\endcsname{47.9}
\expandafter\def\csname y@abc@125x8@CEMp-s91\endcsname{0.7}
\expandafter\def\csname e@abc@125x8@CEMp-s91\endcsname{1.1}
\expandafter\def\csname q@abc@125x8@CEMp-s91\endcsname{32.5}
\expandafter\def\csname r@abc@125x8@CEMp-s92\endcsname{36.6}
\expandafter\def\csname p@abc@125x8@CEMp-s92\endcsname{56.6}
\expandafter\def\csname y@abc@125x8@CEMp-s92\endcsname{1.5}
\expandafter\def\csname e@abc@125x8@CEMp-s92\endcsname{2.5}
\expandafter\def\csname q@abc@125x8@CEMp-s92\endcsname{32.6}
\expandafter\def\csname r@abc@125x8@CEMp-s93\endcsname{36.0}
\expandafter\def\csname p@abc@125x8@CEMp-s93\endcsname{51.2}
\expandafter\def\csname y@abc@125x8@CEMp-s93\endcsname{1.3}
\expandafter\def\csname e@abc@125x8@CEMp-s93\endcsname{2.1}
\expandafter\def\csname q@abc@125x8@CEMp-s93\endcsname{32.6}
\expandafter\def\csname r@abc@125x12@CEMp-s90\endcsname{34.1}
\expandafter\def\csname p@abc@125x12@CEMp-s90\endcsname{45.4}
\expandafter\def\csname y@abc@125x12@CEMp-s90\endcsname{0.8}
\expandafter\def\csname e@abc@125x12@CEMp-s90\endcsname{0.8}
\expandafter\def\csname q@abc@125x12@CEMp-s90\endcsname{32.5}
\expandafter\def\csname r@abc@125x12@CEMp-s91\endcsname{33.3}
\expandafter\def\csname p@abc@125x12@CEMp-s91\endcsname{42.9}
\expandafter\def\csname y@abc@125x12@CEMp-s91\endcsname{0.4}
\expandafter\def\csname e@abc@125x12@CEMp-s91\endcsname{0.5}
\expandafter\def\csname q@abc@125x12@CEMp-s91\endcsname{32.4}
\expandafter\def\csname r@abc@125x12@CEMp-s92\endcsname{34.2}
\expandafter\def\csname p@abc@125x12@CEMp-s92\endcsname{45.3}
\expandafter\def\csname y@abc@125x12@CEMp-s92\endcsname{0.9}
\expandafter\def\csname e@abc@125x12@CEMp-s92\endcsname{0.9}
\expandafter\def\csname q@abc@125x12@CEMp-s92\endcsname{32.5}
\expandafter\def\csname r@abc@125x12@CEMp-s93\endcsname{34.6}
\expandafter\def\csname p@abc@125x12@CEMp-s93\endcsname{48.7}
\expandafter\def\csname y@abc@125x12@CEMp-s93\endcsname{1.0}
\expandafter\def\csname e@abc@125x12@CEMp-s93\endcsname{1.1}
\expandafter\def\csname q@abc@125x12@CEMp-s93\endcsname{32.5}
\expandafter\def\csname r@abc@125x16@CEMp-s90\endcsname{33.4}
\expandafter\def\csname p@abc@125x16@CEMp-s90\endcsname{42.8}
\expandafter\def\csname y@abc@125x16@CEMp-s90\endcsname{0.5}
\expandafter\def\csname e@abc@125x16@CEMp-s90\endcsname{0.4}
\expandafter\def\csname q@abc@125x16@CEMp-s90\endcsname{32.5}
\expandafter\def\csname r@abc@125x16@CEMp-s91\endcsname{33.2}
\expandafter\def\csname p@abc@125x16@CEMp-s91\endcsname{42.5}
\expandafter\def\csname y@abc@125x16@CEMp-s91\endcsname{0.4}
\expandafter\def\csname e@abc@125x16@CEMp-s91\endcsname{0.4}
\expandafter\def\csname q@abc@125x16@CEMp-s91\endcsname{32.4}
\expandafter\def\csname r@abc@125x16@CEMp-s92\endcsname{33.3}
\expandafter\def\csname p@abc@125x16@CEMp-s92\endcsname{42.8}
\expandafter\def\csname y@abc@125x16@CEMp-s92\endcsname{0.5}
\expandafter\def\csname e@abc@125x16@CEMp-s92\endcsname{0.4}
\expandafter\def\csname q@abc@125x16@CEMp-s92\endcsname{32.4}
\expandafter\def\csname r@abc@125x16@CEMp-s93\endcsname{33.3}
\expandafter\def\csname p@abc@125x16@CEMp-s93\endcsname{42.9}
\expandafter\def\csname y@abc@125x16@CEMp-s93\endcsname{0.5}
\expandafter\def\csname e@abc@125x16@CEMp-s93\endcsname{0.4}
\expandafter\def\csname q@abc@125x16@CEMp-s93\endcsname{32.4}
\expandafter\def\csname r@abc@30x4@CEM-full\endcsname{34.6}
\expandafter\def\csname p@abc@30x4@CEM-full\endcsname{55.4}
\expandafter\def\csname y@abc@30x4@CEM-full\endcsname{2.9}
\expandafter\def\csname e@abc@30x4@CEM-full\endcsname{4.6}
\expandafter\def\csname q@abc@30x4@CEM-full\endcsname{27.1}
\expandafter\def\csname r@abc@30x8@CEM-full\endcsname{28.4}
\expandafter\def\csname p@abc@30x8@CEM-full\endcsname{42.5}
\expandafter\def\csname y@abc@30x8@CEM-full\endcsname{1.2}
\expandafter\def\csname e@abc@30x8@CEM-full\endcsname{1.3}
\expandafter\def\csname q@abc@30x8@CEM-full\endcsname{25.9}
\expandafter\def\csname r@abc@30x12@CEM-full\endcsname{26.8}
\expandafter\def\csname p@abc@30x12@CEM-full\endcsname{33.2}
\expandafter\def\csname y@abc@30x12@CEM-full\endcsname{0.4}
\expandafter\def\csname e@abc@30x12@CEM-full\endcsname{0.3}
\expandafter\def\csname q@abc@30x12@CEM-full\endcsname{26.1}
\expandafter\def\csname r@abc@30x16@CEM-full\endcsname{26.7}
\expandafter\def\csname p@abc@30x16@CEM-full\endcsname{30.2}
\expandafter\def\csname y@abc@30x16@CEM-full\endcsname{0.1}
\expandafter\def\csname e@abc@30x16@CEM-full\endcsname{0.2}
\expandafter\def\csname q@abc@30x16@CEM-full\endcsname{26.4}
\expandafter\def\csname r@abc@60x4@CEM-full\endcsname{39.4}
\expandafter\def\csname p@abc@60x4@CEM-full\endcsname{68.5}
\expandafter\def\csname y@abc@60x4@CEM-full\endcsname{2.7}
\expandafter\def\csname e@abc@60x4@CEM-full\endcsname{7.1}
\expandafter\def\csname q@abc@60x4@CEM-full\endcsname{29.6}
\expandafter\def\csname r@abc@60x8@CEM-full\endcsname{32.2}
\expandafter\def\csname p@abc@60x8@CEM-full\endcsname{57.0}
\expandafter\def\csname y@abc@60x8@CEM-full\endcsname{2.6}
\expandafter\def\csname e@abc@60x8@CEM-full\endcsname{1.9}
\expandafter\def\csname q@abc@60x8@CEM-full\endcsname{27.7}
\expandafter\def\csname r@abc@60x12@CEM-full\endcsname{28.4}
\expandafter\def\csname p@abc@60x12@CEM-full\endcsname{37.3}
\expandafter\def\csname y@abc@60x12@CEM-full\endcsname{0.6}
\expandafter\def\csname e@abc@60x12@CEM-full\endcsname{0.5}
\expandafter\def\csname q@abc@60x12@CEM-full\endcsname{27.3}
\expandafter\def\csname r@abc@60x16@CEM-full\endcsname{28.1}
\expandafter\def\csname p@abc@60x16@CEM-full\endcsname{35.5}
\expandafter\def\csname y@abc@60x16@CEM-full\endcsname{0.3}
\expandafter\def\csname e@abc@60x16@CEM-full\endcsname{0.3}
\expandafter\def\csname q@abc@60x16@CEM-full\endcsname{27.5}
\expandafter\def\csname r@abc@125x4@CEM-full\endcsname{57.4}
\expandafter\def\csname p@abc@125x4@CEM-full\endcsname{148.5}
\expandafter\def\csname y@abc@125x4@CEM-full\endcsname{4.1}
\expandafter\def\csname e@abc@125x4@CEM-full\endcsname{20.2}
\expandafter\def\csname q@abc@125x4@CEM-full\endcsname{33.1}
\expandafter\def\csname r@abc@125x8@CEM-full\endcsname{37.5}
\expandafter\def\csname p@abc@125x8@CEM-full\endcsname{64.4}
\expandafter\def\csname y@abc@125x8@CEM-full\endcsname{1.9}
\expandafter\def\csname e@abc@125x8@CEM-full\endcsname{2.9}
\expandafter\def\csname q@abc@125x8@CEM-full\endcsname{32.7}
\expandafter\def\csname r@abc@125x12@CEM-full\endcsname{34.7}
\expandafter\def\csname p@abc@125x12@CEM-full\endcsname{47.2}
\expandafter\def\csname y@abc@125x12@CEM-full\endcsname{1.1}
\expandafter\def\csname e@abc@125x12@CEM-full\endcsname{1.1}
\expandafter\def\csname q@abc@125x12@CEM-full\endcsname{32.5}
\expandafter\def\csname r@abc@125x16@CEM-full\endcsname{33.5}
\expandafter\def\csname p@abc@125x16@CEM-full\endcsname{43.0}
\expandafter\def\csname y@abc@125x16@CEM-full\endcsname{0.6}
\expandafter\def\csname e@abc@125x16@CEM-full\endcsname{0.5}
\expandafter\def\csname q@abc@125x16@CEM-full\endcsname{32.4}
\expandafter\def\csname r@abc@30x4@DataDriven\endcsname{177.6}
\expandafter\def\csname p@abc@30x4@DataDriven\endcsname{286.6}
\expandafter\def\csname y@abc@30x4@DataDriven\endcsname{21.0}
\expandafter\def\csname e@abc@30x4@DataDriven\endcsname{129.1}
\expandafter\def\csname q@abc@30x4@DataDriven\endcsname{27.5}
\expandafter\def\csname r@abc@30x4@DataDriven-all\endcsname{138.9}
\expandafter\def\csname p@abc@30x4@DataDriven-all\endcsname{221.0}
\expandafter\def\csname y@abc@30x4@DataDriven-all\endcsname{17.6}
\expandafter\def\csname e@abc@30x4@DataDriven-all\endcsname{92.2}
\expandafter\def\csname q@abc@30x4@DataDriven-all\endcsname{29.2}
\expandafter\def\csname r@abc@30x8@DataDriven\endcsname{130.3}
\expandafter\def\csname p@abc@30x8@DataDriven\endcsname{193.4}
\expandafter\def\csname y@abc@30x8@DataDriven\endcsname{22.3}
\expandafter\def\csname e@abc@30x8@DataDriven\endcsname{80.8}
\expandafter\def\csname q@abc@30x8@DataDriven\endcsname{27.2}
\expandafter\def\csname r@abc@30x8@DataDriven-all\endcsname{77.8}
\expandafter\def\csname p@abc@30x8@DataDriven-all\endcsname{115.4}
\expandafter\def\csname y@abc@30x8@DataDriven-all\endcsname{16.9}
\expandafter\def\csname e@abc@30x8@DataDriven-all\endcsname{34.2}
\expandafter\def\csname q@abc@30x8@DataDriven-all\endcsname{26.7}
\expandafter\def\csname r@abc@30x12@DataDriven\endcsname{73.5}
\expandafter\def\csname p@abc@30x12@DataDriven\endcsname{113.3}
\expandafter\def\csname y@abc@30x12@DataDriven\endcsname{17.5}
\expandafter\def\csname e@abc@30x12@DataDriven\endcsname{29.6}
\expandafter\def\csname q@abc@30x12@DataDriven\endcsname{26.4}
\expandafter\def\csname r@abc@30x12@DataDriven-all\endcsname{42.3}
\expandafter\def\csname p@abc@30x12@DataDriven-all\endcsname{67.9}
\expandafter\def\csname y@abc@30x12@DataDriven-all\endcsname{9.4}
\expandafter\def\csname e@abc@30x12@DataDriven-all\endcsname{7.6}
\expandafter\def\csname q@abc@30x12@DataDriven-all\endcsname{25.3}
\expandafter\def\csname r@abc@30x16@DataDriven\endcsname{44.8}
\expandafter\def\csname p@abc@30x16@DataDriven\endcsname{72.4}
\expandafter\def\csname y@abc@30x16@DataDriven\endcsname{11.2}
\expandafter\def\csname e@abc@30x16@DataDriven\endcsname{8.3}
\expandafter\def\csname q@abc@30x16@DataDriven\endcsname{25.3}
\expandafter\def\csname r@abc@30x16@DataDriven-all\endcsname{31.6}
\expandafter\def\csname p@abc@30x16@DataDriven-all\endcsname{49.7}
\expandafter\def\csname y@abc@30x16@DataDriven-all\endcsname{4.7}
\expandafter\def\csname e@abc@30x16@DataDriven-all\endcsname{2.1}
\expandafter\def\csname q@abc@30x16@DataDriven-all\endcsname{24.8}
\expandafter\def\csname r@abc@60x4@DataDriven\endcsname{278.6}
\expandafter\def\csname p@abc@60x4@DataDriven\endcsname{429.5}
\expandafter\def\csname y@abc@60x4@DataDriven\endcsname{25.3}
\expandafter\def\csname e@abc@60x4@DataDriven\endcsname{222.8}
\expandafter\def\csname q@abc@60x4@DataDriven\endcsname{30.5}
\expandafter\def\csname r@abc@60x4@DataDriven-all\endcsname{211.6}
\expandafter\def\csname p@abc@60x4@DataDriven-all\endcsname{349.0}
\expandafter\def\csname y@abc@60x4@DataDriven-all\endcsname{25.3}
\expandafter\def\csname e@abc@60x4@DataDriven-all\endcsname{155.4}
\expandafter\def\csname q@abc@60x4@DataDriven-all\endcsname{30.9}
\expandafter\def\csname r@abc@60x8@DataDriven\endcsname{180.5}
\expandafter\def\csname p@abc@60x8@DataDriven\endcsname{253.7}
\expandafter\def\csname y@abc@60x8@DataDriven\endcsname{26.9}
\expandafter\def\csname e@abc@60x8@DataDriven\endcsname{123.1}
\expandafter\def\csname q@abc@60x8@DataDriven\endcsname{30.5}
\expandafter\def\csname r@abc@60x8@DataDriven-all\endcsname{100.0}
\expandafter\def\csname p@abc@60x8@DataDriven-all\endcsname{154.2}
\expandafter\def\csname y@abc@60x8@DataDriven-all\endcsname{24.2}
\expandafter\def\csname e@abc@60x8@DataDriven-all\endcsname{45.4}
\expandafter\def\csname q@abc@60x8@DataDriven-all\endcsname{30.4}
\expandafter\def\csname r@abc@60x12@DataDriven\endcsname{70.4}
\expandafter\def\csname p@abc@60x12@DataDriven\endcsname{117.3}
\expandafter\def\csname y@abc@60x12@DataDriven\endcsname{17.5}
\expandafter\def\csname e@abc@60x12@DataDriven\endcsname{23.6}
\expandafter\def\csname q@abc@60x12@DataDriven\endcsname{29.3}
\expandafter\def\csname r@abc@60x12@DataDriven-all\endcsname{42.6}
\expandafter\def\csname p@abc@60x12@DataDriven-all\endcsname{73.1}
\expandafter\def\csname y@abc@60x12@DataDriven-all\endcsname{10.0}
\expandafter\def\csname e@abc@60x12@DataDriven-all\endcsname{4.4}
\expandafter\def\csname q@abc@60x12@DataDriven-all\endcsname{28.2}
\expandafter\def\csname r@abc@60x16@DataDriven\endcsname{40.6}
\expandafter\def\csname p@abc@60x16@DataDriven\endcsname{71.6}
\expandafter\def\csname y@abc@60x16@DataDriven\endcsname{8.4}
\expandafter\def\csname e@abc@60x16@DataDriven\endcsname{4.3}
\expandafter\def\csname q@abc@60x16@DataDriven\endcsname{28.0}
\expandafter\def\csname r@abc@60x16@DataDriven-all\endcsname{33.2}
\expandafter\def\csname p@abc@60x16@DataDriven-all\endcsname{53.1}
\expandafter\def\csname y@abc@60x16@DataDriven-all\endcsname{4.5}
\expandafter\def\csname e@abc@60x16@DataDriven-all\endcsname{1.1}
\expandafter\def\csname q@abc@60x16@DataDriven-all\endcsname{27.5}
\expandafter\def\csname r@abc@125x4@DataDriven\endcsname{471.6}
\expandafter\def\csname p@abc@125x4@DataDriven\endcsname{791.9}
\expandafter\def\csname y@abc@125x4@DataDriven\endcsname{41.7}
\expandafter\def\csname e@abc@125x4@DataDriven\endcsname{391.9}
\expandafter\def\csname q@abc@125x4@DataDriven\endcsname{38.0}
\expandafter\def\csname r@abc@125x4@DataDriven-all\endcsname{489.5}
\expandafter\def\csname p@abc@125x4@DataDriven-all\endcsname{1056.4}
\expandafter\def\csname y@abc@125x4@DataDriven-all\endcsname{64.2}
\expandafter\def\csname e@abc@125x4@DataDriven-all\endcsname{385.9}
\expandafter\def\csname q@abc@125x4@DataDriven-all\endcsname{39.4}
\expandafter\def\csname r@abc@125x8@DataDriven\endcsname{249.7}
\expandafter\def\csname p@abc@125x8@DataDriven\endcsname{387.2}
\expandafter\def\csname y@abc@125x8@DataDriven\endcsname{42.8}
\expandafter\def\csname e@abc@125x8@DataDriven\endcsname{168.9}
\expandafter\def\csname q@abc@125x8@DataDriven\endcsname{38.0}
\expandafter\def\csname r@abc@125x8@DataDriven-all\endcsname{239.7}
\expandafter\def\csname p@abc@125x8@DataDriven-all\endcsname{480.7}
\expandafter\def\csname y@abc@125x8@DataDriven-all\endcsname{50.9}
\expandafter\def\csname e@abc@125x8@DataDriven-all\endcsname{149.2}
\expandafter\def\csname q@abc@125x8@DataDriven-all\endcsname{39.6}
\expandafter\def\csname r@abc@125x12@DataDriven\endcsname{73.9}
\expandafter\def\csname p@abc@125x12@DataDriven\endcsname{140.6}
\expandafter\def\csname y@abc@125x12@DataDriven\endcsname{23.0}
\expandafter\def\csname e@abc@125x12@DataDriven\endcsname{15.6}
\expandafter\def\csname q@abc@125x12@DataDriven\endcsname{35.3}
\expandafter\def\csname r@abc@125x12@DataDriven-all\endcsname{66.8}
\expandafter\def\csname p@abc@125x12@DataDriven-all\endcsname{134.0}
\expandafter\def\csname y@abc@125x12@DataDriven-all\endcsname{23.8}
\expandafter\def\csname e@abc@125x12@DataDriven-all\endcsname{7.6}
\expandafter\def\csname q@abc@125x12@DataDriven-all\endcsname{35.3}
\expandafter\def\csname r@abc@125x16@DataDriven\endcsname{45.4}
\expandafter\def\csname p@abc@125x16@DataDriven\endcsname{82.2}
\expandafter\def\csname y@abc@125x16@DataDriven\endcsname{9.5}
\expandafter\def\csname e@abc@125x16@DataDriven\endcsname{2.2}
\expandafter\def\csname q@abc@125x16@DataDriven\endcsname{33.7}
\expandafter\def\csname r@abc@125x16@DataDriven-all\endcsname{45.0}
\expandafter\def\csname p@abc@125x16@DataDriven-all\endcsname{86.4}
\expandafter\def\csname y@abc@125x16@DataDriven-all\endcsname{10.2}
\expandafter\def\csname e@abc@125x16@DataDriven-all\endcsname{1.3}
\expandafter\def\csname q@abc@125x16@DataDriven-all\endcsname{33.5}
\expandafter\def\csname r@abc@30x4@DataDriven-it1\endcsname{113.6}
\expandafter\def\csname p@abc@30x4@DataDriven-it1\endcsname{187.9}
\expandafter\def\csname y@abc@30x4@DataDriven-it1\endcsname{18.0}
\expandafter\def\csname e@abc@30x4@DataDriven-it1\endcsname{66.5}
\expandafter\def\csname q@abc@30x4@DataDriven-it1\endcsname{29.2}
\expandafter\def\csname r@abc@30x8@DataDriven-it1\endcsname{56.1}
\expandafter\def\csname p@abc@30x8@DataDriven-it1\endcsname{92.9}
\expandafter\def\csname y@abc@30x8@DataDriven-it1\endcsname{11.4}
\expandafter\def\csname e@abc@30x8@DataDriven-it1\endcsname{17.4}
\expandafter\def\csname q@abc@30x8@DataDriven-it1\endcsname{27.3}
\expandafter\def\csname r@abc@30x12@DataDriven-it1\endcsname{35.6}
\expandafter\def\csname p@abc@30x12@DataDriven-it1\endcsname{61.7}
\expandafter\def\csname y@abc@30x12@DataDriven-it1\endcsname{5.3}
\expandafter\def\csname e@abc@30x12@DataDriven-it1\endcsname{4.7}
\expandafter\def\csname q@abc@30x12@DataDriven-it1\endcsname{25.6}
\expandafter\def\csname r@abc@30x16@DataDriven-it1\endcsname{30.1}
\expandafter\def\csname p@abc@30x16@DataDriven-it1\endcsname{46.8}
\expandafter\def\csname y@abc@30x16@DataDriven-it1\endcsname{3.3}
\expandafter\def\csname e@abc@30x16@DataDriven-it1\endcsname{1.6}
\expandafter\def\csname q@abc@30x16@DataDriven-it1\endcsname{25.2}
\expandafter\def\csname r@abc@60x4@DataDriven-it1\endcsname{178.8}
\expandafter\def\csname p@abc@60x4@DataDriven-it1\endcsname{287.6}
\expandafter\def\csname y@abc@60x4@DataDriven-it1\endcsname{21.9}
\expandafter\def\csname e@abc@60x4@DataDriven-it1\endcsname{125.9}
\expandafter\def\csname q@abc@60x4@DataDriven-it1\endcsname{31.0}
\expandafter\def\csname r@abc@60x8@DataDriven-it1\endcsname{68.8}
\expandafter\def\csname p@abc@60x8@DataDriven-it1\endcsname{117.9}
\expandafter\def\csname y@abc@60x8@DataDriven-it1\endcsname{15.9}
\expandafter\def\csname e@abc@60x8@DataDriven-it1\endcsname{22.7}
\expandafter\def\csname q@abc@60x8@DataDriven-it1\endcsname{30.1}
\expandafter\def\csname r@abc@60x12@DataDriven-it1\endcsname{37.2}
\expandafter\def\csname p@abc@60x12@DataDriven-it1\endcsname{66.1}
\expandafter\def\csname y@abc@60x12@DataDriven-it1\endcsname{6.0}
\expandafter\def\csname e@abc@60x12@DataDriven-it1\endcsname{3.0}
\expandafter\def\csname q@abc@60x12@DataDriven-it1\endcsname{28.1}
\expandafter\def\csname r@abc@60x16@DataDriven-it1\endcsname{32.9}
\expandafter\def\csname p@abc@60x16@DataDriven-it1\endcsname{53.5}
\expandafter\def\csname y@abc@60x16@DataDriven-it1\endcsname{4.1}
\expandafter\def\csname e@abc@60x16@DataDriven-it1\endcsname{1.0}
\expandafter\def\csname q@abc@60x16@DataDriven-it1\endcsname{27.9}
\expandafter\def\csname r@abc@125x4@DataDriven-it1\endcsname{368.0}
\expandafter\def\csname p@abc@125x4@DataDriven-it1\endcsname{711.4}
\expandafter\def\csname y@abc@125x4@DataDriven-it1\endcsname{37.6}
\expandafter\def\csname e@abc@125x4@DataDriven-it1\endcsname{293.5}
\expandafter\def\csname q@abc@125x4@DataDriven-it1\endcsname{36.9}
\expandafter\def\csname r@abc@125x8@DataDriven-it1\endcsname{137.3}
\expandafter\def\csname p@abc@125x8@DataDriven-it1\endcsname{272.6}
\expandafter\def\csname y@abc@125x8@DataDriven-it1\endcsname{34.7}
\expandafter\def\csname e@abc@125x8@DataDriven-it1\endcsname{65.8}
\expandafter\def\csname q@abc@125x8@DataDriven-it1\endcsname{36.8}
\expandafter\def\csname r@abc@125x12@DataDriven-it1\endcsname{60.4}
\expandafter\def\csname p@abc@125x12@DataDriven-it1\endcsname{127.3}
\expandafter\def\csname y@abc@125x12@DataDriven-it1\endcsname{19.8}
\expandafter\def\csname e@abc@125x12@DataDriven-it1\endcsname{5.7}
\expandafter\def\csname q@abc@125x12@DataDriven-it1\endcsname{34.9}
\expandafter\def\csname r@abc@125x16@DataDriven-it1\endcsname{43.6}
\expandafter\def\csname p@abc@125x16@DataDriven-it1\endcsname{82.8}
\expandafter\def\csname y@abc@125x16@DataDriven-it1\endcsname{9.1}
\expandafter\def\csname e@abc@125x16@DataDriven-it1\endcsname{0.9}
\expandafter\def\csname q@abc@125x16@DataDriven-it1\endcsname{33.5}
\expandafter\def\csname r@abc@30x4@CEM-v6\endcsname{34.0}
\expandafter\def\csname p@abc@30x4@CEM-v6\endcsname{49.5}
\expandafter\def\csname y@abc@30x4@CEM-v6\endcsname{1.3}
\expandafter\def\csname e@abc@30x4@CEM-v6\endcsname{4.7}
\expandafter\def\csname q@abc@30x4@CEM-v6\endcsname{28.0}
\expandafter\def\csname r@abc@30x8@CEM-v6\endcsname{27.5}
\expandafter\def\csname p@abc@30x8@CEM-v6\endcsname{36.8}
\expandafter\def\csname y@abc@30x8@CEM-v6\endcsname{0.5}
\expandafter\def\csname e@abc@30x8@CEM-v6\endcsname{0.8}
\expandafter\def\csname q@abc@30x8@CEM-v6\endcsname{26.2}
\expandafter\def\csname r@abc@30x12@CEM-v6\endcsname{26.0}
\expandafter\def\csname p@abc@30x12@CEM-v6\endcsname{32.5}
\expandafter\def\csname y@abc@30x12@CEM-v6\endcsname{0.1}
\expandafter\def\csname e@abc@30x12@CEM-v6\endcsname{0.2}
\expandafter\def\csname q@abc@30x12@CEM-v6\endcsname{25.7}
\expandafter\def\csname r@abc@30x16@CEM-v6\endcsname{25.7}
\expandafter\def\csname p@abc@30x16@CEM-v6\endcsname{32.2}
\expandafter\def\csname y@abc@30x16@CEM-v6\endcsname{0.1}
\expandafter\def\csname e@abc@30x16@CEM-v6\endcsname{0.2}
\expandafter\def\csname q@abc@30x16@CEM-v6\endcsname{25.4}
\expandafter\def\csname r@abc@60x4@CEM-v6\endcsname{36.2}
\expandafter\def\csname p@abc@60x4@CEM-v6\endcsname{58.1}
\expandafter\def\csname y@abc@60x4@CEM-v6\endcsname{1.1}
\expandafter\def\csname e@abc@60x4@CEM-v6\endcsname{4.9}
\expandafter\def\csname q@abc@60x4@CEM-v6\endcsname{30.2}
\expandafter\def\csname r@abc@60x8@CEM-v6\endcsname{30.3}
\expandafter\def\csname p@abc@60x8@CEM-v6\endcsname{42.8}
\expandafter\def\csname y@abc@60x8@CEM-v6\endcsname{0.8}
\expandafter\def\csname e@abc@60x8@CEM-v6\endcsname{0.9}
\expandafter\def\csname q@abc@60x8@CEM-v6\endcsname{28.7}
\expandafter\def\csname r@abc@60x12@CEM-v6\endcsname{29.0}
\expandafter\def\csname p@abc@60x12@CEM-v6\endcsname{38.8}
\expandafter\def\csname y@abc@60x12@CEM-v6\endcsname{0.4}
\expandafter\def\csname e@abc@60x12@CEM-v6\endcsname{0.3}
\expandafter\def\csname q@abc@60x12@CEM-v6\endcsname{28.3}
\expandafter\def\csname r@abc@60x16@CEM-v6\endcsname{28.5}
\expandafter\def\csname p@abc@60x16@CEM-v6\endcsname{37.6}
\expandafter\def\csname y@abc@60x16@CEM-v6\endcsname{0.2}
\expandafter\def\csname e@abc@60x16@CEM-v6\endcsname{0.2}
\expandafter\def\csname q@abc@60x16@CEM-v6\endcsname{28.1}
\expandafter\def\csname r@abc@125x4@CEM-v6\endcsname{47.0}
\expandafter\def\csname p@abc@125x4@CEM-v6\endcsname{88.0}
\expandafter\def\csname y@abc@125x4@CEM-v6\endcsname{2.5}
\expandafter\def\csname e@abc@125x4@CEM-v6\endcsname{11.6}
\expandafter\def\csname q@abc@125x4@CEM-v6\endcsname{32.9}
\expandafter\def\csname r@abc@125x8@CEM-v6\endcsname{35.4}
\expandafter\def\csname p@abc@125x8@CEM-v6\endcsname{48.8}
\expandafter\def\csname y@abc@125x8@CEM-v6\endcsname{1.2}
\expandafter\def\csname e@abc@125x8@CEM-v6\endcsname{1.6}
\expandafter\def\csname q@abc@125x8@CEM-v6\endcsname{32.6}
\expandafter\def\csname r@abc@125x12@CEM-v6\endcsname{34.0}
\expandafter\def\csname p@abc@125x12@CEM-v6\endcsname{43.7}
\expandafter\def\csname y@abc@125x12@CEM-v6\endcsname{0.8}
\expandafter\def\csname e@abc@125x12@CEM-v6\endcsname{0.7}
\expandafter\def\csname q@abc@125x12@CEM-v6\endcsname{32.5}
\expandafter\def\csname r@abc@125x16@CEM-v6\endcsname{33.4}
\expandafter\def\csname p@abc@125x16@CEM-v6\endcsname{43.3}
\expandafter\def\csname y@abc@125x16@CEM-v6\endcsname{0.6}
\expandafter\def\csname e@abc@125x16@CEM-v6\endcsname{0.4}
\expandafter\def\csname q@abc@125x16@CEM-v6\endcsname{32.4}
\expandafter\def\csname r@full@85x4@Random\endcsname{68.3}
\expandafter\def\csname y@full@85x4@Random\endcsname{8.0}
\expandafter\def\csname e@full@85x4@Random\endcsname{23.8}
\expandafter\def\csname q@full@85x4@Random\endcsname{36.6}
\expandafter\def\csname r@full@85x4@Closest\endcsname{280.2}
\expandafter\def\csname y@full@85x4@Closest\endcsname{25.9}
\expandafter\def\csname e@full@85x4@Closest\endcsname{223.6}
\expandafter\def\csname q@full@85x4@Closest\endcsname{30.7}
\expandafter\def\csname r@full@85x4@Customized\endcsname{74.7}
\expandafter\def\csname y@full@85x4@Customized\endcsname{4.1}
\expandafter\def\csname e@full@85x4@Customized\endcsname{38.6}
\expandafter\def\csname q@full@85x4@Customized\endcsname{31.9}
\expandafter\def\csname r@full@85x8@Random\endcsname{41.5}
\expandafter\def\csname y@full@85x8@Random\endcsname{3.8}
\expandafter\def\csname e@full@85x8@Random\endcsname{1.8}
\expandafter\def\csname q@full@85x8@Random\endcsname{35.8}
\expandafter\def\csname r@full@85x8@Closest\endcsname{113.9}
\expandafter\def\csname y@full@85x8@Closest\endcsname{24.6}
\expandafter\def\csname e@full@85x8@Closest\endcsname{58.7}
\expandafter\def\csname q@full@85x8@Closest\endcsname{30.5}
\expandafter\def\csname r@full@85x8@Customized\endcsname{36.3}
\expandafter\def\csname y@full@85x8@Customized\endcsname{1.9}
\expandafter\def\csname e@full@85x8@Customized\endcsname{3.0}
\expandafter\def\csname q@full@85x8@Customized\endcsname{31.4}
\expandafter\def\csname r@full@85x12@Random\endcsname{38.5}
\expandafter\def\csname y@full@85x12@Random\endcsname{2.3}
\expandafter\def\csname e@full@85x12@Random\endcsname{0.6}
\expandafter\def\csname q@full@85x12@Random\endcsname{35.6}
\expandafter\def\csname r@full@85x12@Closest\endcsname{43.5}
\expandafter\def\csname y@full@85x12@Closest\endcsname{9.8}
\expandafter\def\csname e@full@85x12@Closest\endcsname{4.9}
\expandafter\def\csname q@full@85x12@Closest\endcsname{28.8}
\expandafter\def\csname r@full@85x12@Customized\endcsname{33.6}
\expandafter\def\csname y@full@85x12@Customized\endcsname{1.2}
\expandafter\def\csname e@full@85x12@Customized\endcsname{1.2}
\expandafter\def\csname q@full@85x12@Customized\endcsname{31.2}
\expandafter\def\csname r@full@85x16@Random\endcsname{37.5}
\expandafter\def\csname y@full@85x16@Random\endcsname{1.7}
\expandafter\def\csname e@full@85x16@Random\endcsname{0.3}
\expandafter\def\csname q@full@85x16@Random\endcsname{35.5}
\expandafter\def\csname r@full@85x16@Closest\endcsname{34.7}
\expandafter\def\csname y@full@85x16@Closest\endcsname{5.2}
\expandafter\def\csname e@full@85x16@Closest\endcsname{1.3}
\expandafter\def\csname q@full@85x16@Closest\endcsname{28.2}
\expandafter\def\csname r@full@85x16@Customized\endcsname{32.8}
\expandafter\def\csname y@full@85x16@Customized\endcsname{0.9}
\expandafter\def\csname e@full@85x16@Customized\endcsname{0.7}
\expandafter\def\csname q@full@85x16@Customized\endcsname{31.1}
\expandafter\def\csname r@full@170x4@Random\endcsname{91.1}
\expandafter\def\csname y@full@170x4@Random\endcsname{8.8}
\expandafter\def\csname e@full@170x4@Random\endcsname{45.3}
\expandafter\def\csname q@full@170x4@Random\endcsname{37.0}
\expandafter\def\csname r@full@170x4@Closest\endcsname{451.8}
\expandafter\def\csname y@full@170x4@Closest\endcsname{31.1}
\expandafter\def\csname e@full@170x4@Closest\endcsname{386.4}
\expandafter\def\csname q@full@170x4@Closest\endcsname{34.3}
\expandafter\def\csname r@full@170x4@Customized\endcsname{86.6}
\expandafter\def\csname y@full@170x4@Customized\endcsname{5.4}
\expandafter\def\csname e@full@170x4@Customized\endcsname{47.8}
\expandafter\def\csname q@full@170x4@Customized\endcsname{33.4}
\expandafter\def\csname r@full@170x8@Random\endcsname{42.2}
\expandafter\def\csname y@full@170x8@Random\endcsname{3.8}
\expandafter\def\csname e@full@170x8@Random\endcsname{2.2}
\expandafter\def\csname q@full@170x8@Random\endcsname{36.1}
\expandafter\def\csname r@full@170x8@Closest\endcsname{123.6}
\expandafter\def\csname y@full@170x8@Closest\endcsname{28.7}
\expandafter\def\csname e@full@170x8@Closest\endcsname{60.8}
\expandafter\def\csname q@full@170x8@Closest\endcsname{34.0}
\expandafter\def\csname r@full@170x8@Customized\endcsname{36.5}
\expandafter\def\csname y@full@170x8@Customized\endcsname{1.7}
\expandafter\def\csname e@full@170x8@Customized\endcsname{2.0}
\expandafter\def\csname q@full@170x8@Customized\endcsname{32.8}
\expandafter\def\csname r@full@170x12@Random\endcsname{39.0}
\expandafter\def\csname y@full@170x12@Random\endcsname{2.4}
\expandafter\def\csname e@full@170x12@Random\endcsname{0.7}
\expandafter\def\csname q@full@170x12@Random\endcsname{35.9}
\expandafter\def\csname r@full@170x12@Closest\endcsname{43.5}
\expandafter\def\csname y@full@170x12@Closest\endcsname{9.0}
\expandafter\def\csname e@full@170x12@Closest\endcsname{2.7}
\expandafter\def\csname q@full@170x12@Closest\endcsname{31.8}
\expandafter\def\csname r@full@170x12@Customized\endcsname{34.5}
\expandafter\def\csname y@full@170x12@Customized\endcsname{1.0}
\expandafter\def\csname e@full@170x12@Customized\endcsname{0.9}
\expandafter\def\csname q@full@170x12@Customized\endcsname{32.6}
\expandafter\def\csname r@full@170x16@Random\endcsname{37.8}
\expandafter\def\csname y@full@170x16@Random\endcsname{1.7}
\expandafter\def\csname e@full@170x16@Random\endcsname{0.4}
\expandafter\def\csname q@full@170x16@Random\endcsname{35.8}
\expandafter\def\csname r@full@170x16@Closest\endcsname{36.8}
\expandafter\def\csname y@full@170x16@Closest\endcsname{4.8}
\expandafter\def\csname e@full@170x16@Closest\endcsname{0.8}
\expandafter\def\csname q@full@170x16@Closest\endcsname{31.3}
\expandafter\def\csname r@full@170x16@Customized\endcsname{33.9}
\expandafter\def\csname y@full@170x16@Customized\endcsname{0.8}
\expandafter\def\csname e@full@170x16@Customized\endcsname{0.5}
\expandafter\def\csname q@full@170x16@Customized\endcsname{32.6}
\expandafter\def\csname r@full@340x4@Random\endcsname{124.7}
\expandafter\def\csname y@full@340x4@Random\endcsname{9.1}
\expandafter\def\csname e@full@340x4@Random\endcsname{78.4}
\expandafter\def\csname q@full@340x4@Random\endcsname{37.2}
\expandafter\def\csname r@full@340x4@Closest\endcsname{663.9}
\expandafter\def\csname y@full@340x4@Closest\endcsname{30.4}
\expandafter\def\csname e@full@340x4@Closest\endcsname{593.4}
\expandafter\def\csname q@full@340x4@Closest\endcsname{40.1}
\expandafter\def\csname r@full@340x4@Customized\endcsname{89.3}
\expandafter\def\csname y@full@340x4@Customized\endcsname{8.2}
\expandafter\def\csname e@full@340x4@Customized\endcsname{43.8}
\expandafter\def\csname q@full@340x4@Customized\endcsname{37.3}
\expandafter\def\csname r@full@340x8@Random\endcsname{41.8}
\expandafter\def\csname y@full@340x8@Random\endcsname{3.7}
\expandafter\def\csname e@full@340x8@Random\endcsname{1.9}
\expandafter\def\csname q@full@340x8@Random\endcsname{36.2}
\expandafter\def\csname r@full@340x8@Closest\endcsname{93.2}
\expandafter\def\csname y@full@340x8@Closest\endcsname{18.8}
\expandafter\def\csname e@full@340x8@Closest\endcsname{36.3}
\expandafter\def\csname q@full@340x8@Closest\endcsname{38.1}
\expandafter\def\csname r@full@340x8@Customized\endcsname{38.6}
\expandafter\def\csname y@full@340x8@Customized\endcsname{1.4}
\expandafter\def\csname e@full@340x8@Customized\endcsname{1.3}
\expandafter\def\csname q@full@340x8@Customized\endcsname{35.9}
\expandafter\def\csname r@full@340x12@Random\endcsname{38.8}
\expandafter\def\csname y@full@340x12@Random\endcsname{2.2}
\expandafter\def\csname e@full@340x12@Random\endcsname{0.6}
\expandafter\def\csname q@full@340x12@Random\endcsname{35.9}
\expandafter\def\csname r@full@340x12@Closest\endcsname{43.4}
\expandafter\def\csname y@full@340x12@Closest\endcsname{5.4}
\expandafter\def\csname e@full@340x12@Closest\endcsname{1.5}
\expandafter\def\csname q@full@340x12@Closest\endcsname{36.4}
\expandafter\def\csname r@full@340x12@Customized\endcsname{37.5}
\expandafter\def\csname y@full@340x12@Customized\endcsname{1.1}
\expandafter\def\csname e@full@340x12@Customized\endcsname{0.6}
\expandafter\def\csname q@full@340x12@Customized\endcsname{35.9}
\expandafter\def\csname r@full@85x4@CEM-MLP\endcsname{32.0}
\expandafter\def\csname y@full@85x4@CEM-MLP\endcsname{0.6}
\expandafter\def\csname e@full@85x4@CEM-MLP\endcsname{1.9}
\expandafter\def\csname q@full@85x4@CEM-MLP\endcsname{29.5}
\expandafter\def\csname r@full@85x8@CEM-MLP\endcsname{29.2}
\expandafter\def\csname y@full@85x8@CEM-MLP\endcsname{0.3}
\expandafter\def\csname e@full@85x8@CEM-MLP\endcsname{0.4}
\expandafter\def\csname q@full@85x8@CEM-MLP\endcsname{28.5}
\expandafter\def\csname r@full@85x12@CEM-MLP\endcsname{28.5}
\expandafter\def\csname y@full@85x12@CEM-MLP\endcsname{0.1}
\expandafter\def\csname e@full@85x12@CEM-MLP\endcsname{0.3}
\expandafter\def\csname q@full@85x12@CEM-MLP\endcsname{28.1}
\expandafter\def\csname r@full@85x16@CEM-MLP\endcsname{28.2}
\expandafter\def\csname y@full@85x16@CEM-MLP\endcsname{0.0}
\expandafter\def\csname e@full@85x16@CEM-MLP\endcsname{0.2}
\expandafter\def\csname q@full@85x16@CEM-MLP\endcsname{28.0}
\expandafter\def\csname r@full@170x4@CEM-MLP\endcsname{36.6}
\expandafter\def\csname y@full@170x4@CEM-MLP\endcsname{1.1}
\expandafter\def\csname e@full@170x4@CEM-MLP\endcsname{3.3}
\expandafter\def\csname q@full@170x4@CEM-MLP\endcsname{32.3}
\expandafter\def\csname r@full@170x8@CEM-MLP\endcsname{32.1}
\expandafter\def\csname y@full@170x8@CEM-MLP\endcsname{0.3}
\expandafter\def\csname e@full@170x8@CEM-MLP\endcsname{0.5}
\expandafter\def\csname q@full@170x8@CEM-MLP\endcsname{31.3}
\expandafter\def\csname r@full@170x12@CEM-MLP\endcsname{31.3}
\expandafter\def\csname y@full@170x12@CEM-MLP\endcsname{0.1}
\expandafter\def\csname e@full@170x12@CEM-MLP\endcsname{0.3}
\expandafter\def\csname q@full@170x12@CEM-MLP\endcsname{30.9}
\expandafter\def\csname r@full@170x16@CEM-MLP\endcsname{31.0}
\expandafter\def\csname y@full@170x16@CEM-MLP\endcsname{0.1}
\expandafter\def\csname e@full@170x16@CEM-MLP\endcsname{0.2}
\expandafter\def\csname q@full@170x16@CEM-MLP\endcsname{30.7}
\expandafter\def\csname r@full@340x4@CEM-MLP\endcsname{40.2}
\expandafter\def\csname y@full@340x4@CEM-MLP\endcsname{0.9}
\expandafter\def\csname e@full@340x4@CEM-MLP\endcsname{3.2}
\expandafter\def\csname q@full@340x4@CEM-MLP\endcsname{36.1}
\expandafter\def\csname r@full@340x8@CEM-MLP\endcsname{37.1}
\expandafter\def\csname y@full@340x8@CEM-MLP\endcsname{0.5}
\expandafter\def\csname e@full@340x8@CEM-MLP\endcsname{0.7}
\expandafter\def\csname q@full@340x8@CEM-MLP\endcsname{35.9}
\expandafter\def\csname r@full@340x12@CEM-MLP\endcsname{36.8}
\expandafter\def\csname y@full@340x12@CEM-MLP\endcsname{0.6}
\expandafter\def\csname e@full@340x12@CEM-MLP\endcsname{0.4}
\expandafter\def\csname q@full@340x12@CEM-MLP\endcsname{35.8}
\expandafter\def\csname r@full@85x4@CEM-MLP-x2\endcsname{33.4}
\expandafter\def\csname y@full@85x4@CEM-MLP-x2\endcsname{0.2}
\expandafter\def\csname e@full@85x4@CEM-MLP-x2\endcsname{2.0}
\expandafter\def\csname q@full@85x4@CEM-MLP-x2\endcsname{31.2}
\expandafter\def\csname r@full@85x8@CEM-MLP-x2\endcsname{30.5}
\expandafter\def\csname y@full@85x8@CEM-MLP-x2\endcsname{0.0}
\expandafter\def\csname e@full@85x8@CEM-MLP-x2\endcsname{0.4}
\expandafter\def\csname q@full@85x8@CEM-MLP-x2\endcsname{30.1}
\expandafter\def\csname r@full@85x12@CEM-MLP-x2\endcsname{30.3}
\expandafter\def\csname y@full@85x12@CEM-MLP-x2\endcsname{0.0}
\expandafter\def\csname e@full@85x12@CEM-MLP-x2\endcsname{0.2}
\expandafter\def\csname q@full@85x12@CEM-MLP-x2\endcsname{30.0}
\expandafter\def\csname r@full@85x16@CEM-MLP-x2\endcsname{30.0}
\expandafter\def\csname y@full@85x16@CEM-MLP-x2\endcsname{0.0}
\expandafter\def\csname e@full@85x16@CEM-MLP-x2\endcsname{0.2}
\expandafter\def\csname q@full@85x16@CEM-MLP-x2\endcsname{29.8}
\expandafter\def\csname r@full@170x4@CEM-MLP-x2\endcsname{34.6}
\expandafter\def\csname y@full@170x4@CEM-MLP-x2\endcsname{0.1}
\expandafter\def\csname e@full@170x4@CEM-MLP-x2\endcsname{1.9}
\expandafter\def\csname q@full@170x4@CEM-MLP-x2\endcsname{32.6}
\expandafter\def\csname r@full@170x8@CEM-MLP-x2\endcsname{32.0}
\expandafter\def\csname y@full@170x8@CEM-MLP-x2\endcsname{0.0}
\expandafter\def\csname e@full@170x8@CEM-MLP-x2\endcsname{0.4}
\expandafter\def\csname q@full@170x8@CEM-MLP-x2\endcsname{31.6}
\expandafter\def\csname r@full@170x12@CEM-MLP-x2\endcsname{31.6}
\expandafter\def\csname y@full@170x12@CEM-MLP-x2\endcsname{0.0}
\expandafter\def\csname e@full@170x12@CEM-MLP-x2\endcsname{0.3}
\expandafter\def\csname q@full@170x12@CEM-MLP-x2\endcsname{31.3}
\expandafter\def\csname r@full@170x16@CEM-MLP-x2\endcsname{31.4}
\expandafter\def\csname y@full@170x16@CEM-MLP-x2\endcsname{0.0}
\expandafter\def\csname e@full@170x16@CEM-MLP-x2\endcsname{0.2}
\expandafter\def\csname q@full@170x16@CEM-MLP-x2\endcsname{31.2}
\expandafter\def\csname r@full@340x4@CEM-MLP-x2\endcsname{39.3}
\expandafter\def\csname y@full@340x4@CEM-MLP-x2\endcsname{0.4}
\expandafter\def\csname e@full@340x4@CEM-MLP-x2\endcsname{2.8}
\expandafter\def\csname q@full@340x4@CEM-MLP-x2\endcsname{36.0}
\expandafter\def\csname r@full@340x8@CEM-MLP-x2\endcsname{36.7}
\expandafter\def\csname y@full@340x8@CEM-MLP-x2\endcsname{0.2}
\expandafter\def\csname e@full@340x8@CEM-MLP-x2\endcsname{0.7}
\expandafter\def\csname q@full@340x8@CEM-MLP-x2\endcsname{35.8}
\expandafter\def\csname r@full@340x12@CEM-MLP-x2\endcsname{36.2}
\expandafter\def\csname y@full@340x12@CEM-MLP-x2\endcsname{0.1}
\expandafter\def\csname e@full@340x12@CEM-MLP-x2\endcsname{0.4}
\expandafter\def\csname q@full@340x12@CEM-MLP-x2\endcsname{35.7}
\expandafter\def\csname r@full@85x4@CEM-MLP-s83\endcsname{32.3}
\expandafter\def\csname p@full@85x4@CEM-MLP-s83\endcsname{46.3}
\expandafter\def\csname y@full@85x4@CEM-MLP-s83\endcsname{0.3}
\expandafter\def\csname e@full@85x4@CEM-MLP-s83\endcsname{1.9}
\expandafter\def\csname q@full@85x4@CEM-MLP-s83\endcsname{30.1}
\expandafter\def\csname r@full@85x4@CEM-MLP-s84\endcsname{37.6}
\expandafter\def\csname p@full@85x4@CEM-MLP-s84\endcsname{49.3}
\expandafter\def\csname y@full@85x4@CEM-MLP-s84\endcsname{0.0}
\expandafter\def\csname e@full@85x4@CEM-MLP-s84\endcsname{1.5}
\expandafter\def\csname q@full@85x4@CEM-MLP-s84\endcsname{36.1}
\expandafter\def\csname r@full@85x8@CEM-MLP-s83\endcsname{30.7}
\expandafter\def\csname p@full@85x8@CEM-MLP-s83\endcsname{43.5}
\expandafter\def\csname y@full@85x8@CEM-MLP-s83\endcsname{0.0}
\expandafter\def\csname e@full@85x8@CEM-MLP-s83\endcsname{0.4}
\expandafter\def\csname q@full@85x8@CEM-MLP-s83\endcsname{30.2}
\expandafter\def\csname r@full@85x8@CEM-MLP-s84\endcsname{35.9}
\expandafter\def\csname p@full@85x8@CEM-MLP-s84\endcsname{48.5}
\expandafter\def\csname y@full@85x8@CEM-MLP-s84\endcsname{0.0}
\expandafter\def\csname e@full@85x8@CEM-MLP-s84\endcsname{0.4}
\expandafter\def\csname q@full@85x8@CEM-MLP-s84\endcsname{35.5}
\expandafter\def\csname r@full@85x12@CEM-MLP-s83\endcsname{30.4}
\expandafter\def\csname p@full@85x12@CEM-MLP-s83\endcsname{43.3}
\expandafter\def\csname y@full@85x12@CEM-MLP-s83\endcsname{0.0}
\expandafter\def\csname e@full@85x12@CEM-MLP-s83\endcsname{0.2}
\expandafter\def\csname q@full@85x12@CEM-MLP-s83\endcsname{30.2}
\expandafter\def\csname r@full@85x12@CEM-MLP-s84\endcsname{33.1}
\expandafter\def\csname p@full@85x12@CEM-MLP-s84\endcsname{47.0}
\expandafter\def\csname y@full@85x12@CEM-MLP-s84\endcsname{0.0}
\expandafter\def\csname e@full@85x12@CEM-MLP-s84\endcsname{0.2}
\expandafter\def\csname q@full@85x12@CEM-MLP-s84\endcsname{32.8}
\expandafter\def\csname r@full@85x16@CEM-MLP-s83\endcsname{30.0}
\expandafter\def\csname p@full@85x16@CEM-MLP-s83\endcsname{41.8}
\expandafter\def\csname y@full@85x16@CEM-MLP-s83\endcsname{0.0}
\expandafter\def\csname e@full@85x16@CEM-MLP-s83\endcsname{0.2}
\expandafter\def\csname q@full@85x16@CEM-MLP-s83\endcsname{29.8}
\expandafter\def\csname r@full@85x16@CEM-MLP-s84\endcsname{31.9}
\expandafter\def\csname p@full@85x16@CEM-MLP-s84\endcsname{45.8}
\expandafter\def\csname y@full@85x16@CEM-MLP-s84\endcsname{0.0}
\expandafter\def\csname e@full@85x16@CEM-MLP-s84\endcsname{0.2}
\expandafter\def\csname q@full@85x16@CEM-MLP-s84\endcsname{31.7}
\expandafter\def\csname r@full@170x4@CEM-MLP-s83\endcsname{34.6}
\expandafter\def\csname p@full@170x4@CEM-MLP-s83\endcsname{49.2}
\expandafter\def\csname y@full@170x4@CEM-MLP-s83\endcsname{0.3}
\expandafter\def\csname e@full@170x4@CEM-MLP-s83\endcsname{1.8}
\expandafter\def\csname q@full@170x4@CEM-MLP-s83\endcsname{32.5}
\expandafter\def\csname r@full@170x4@CEM-MLP-s84\endcsname{39.6}
\expandafter\def\csname p@full@170x4@CEM-MLP-s84\endcsname{50.3}
\expandafter\def\csname y@full@170x4@CEM-MLP-s84\endcsname{0.0}
\expandafter\def\csname e@full@170x4@CEM-MLP-s84\endcsname{1.7}
\expandafter\def\csname q@full@170x4@CEM-MLP-s84\endcsname{37.9}
\expandafter\def\csname r@full@170x8@CEM-MLP-s83\endcsname{33.6}
\expandafter\def\csname p@full@170x8@CEM-MLP-s83\endcsname{47.3}
\expandafter\def\csname y@full@170x8@CEM-MLP-s83\endcsname{0.0}
\expandafter\def\csname e@full@170x8@CEM-MLP-s83\endcsname{0.4}
\expandafter\def\csname q@full@170x8@CEM-MLP-s83\endcsname{33.1}
\expandafter\def\csname r@full@170x8@CEM-MLP-s84\endcsname{38.1}
\expandafter\def\csname p@full@170x8@CEM-MLP-s84\endcsname{48.6}
\expandafter\def\csname y@full@170x8@CEM-MLP-s84\endcsname{0.0}
\expandafter\def\csname e@full@170x8@CEM-MLP-s84\endcsname{0.4}
\expandafter\def\csname q@full@170x8@CEM-MLP-s84\endcsname{37.7}
\expandafter\def\csname r@full@170x12@CEM-MLP-s83\endcsname{33.6}
\expandafter\def\csname p@full@170x12@CEM-MLP-s83\endcsname{47.1}
\expandafter\def\csname y@full@170x12@CEM-MLP-s83\endcsname{0.0}
\expandafter\def\csname e@full@170x12@CEM-MLP-s83\endcsname{0.3}
\expandafter\def\csname q@full@170x12@CEM-MLP-s83\endcsname{33.3}
\expandafter\def\csname r@full@170x12@CEM-MLP-s84\endcsname{35.5}
\expandafter\def\csname p@full@170x12@CEM-MLP-s84\endcsname{48.1}
\expandafter\def\csname y@full@170x12@CEM-MLP-s84\endcsname{0.0}
\expandafter\def\csname e@full@170x12@CEM-MLP-s84\endcsname{0.3}
\expandafter\def\csname q@full@170x12@CEM-MLP-s84\endcsname{35.2}
\expandafter\def\csname r@full@170x16@CEM-MLP-s83\endcsname{33.2}
\expandafter\def\csname p@full@170x16@CEM-MLP-s83\endcsname{47.2}
\expandafter\def\csname y@full@170x16@CEM-MLP-s83\endcsname{0.0}
\expandafter\def\csname e@full@170x16@CEM-MLP-s83\endcsname{0.2}
\expandafter\def\csname q@full@170x16@CEM-MLP-s83\endcsname{33.0}
\expandafter\def\csname r@full@170x16@CEM-MLP-s84\endcsname{33.9}
\expandafter\def\csname p@full@170x16@CEM-MLP-s84\endcsname{47.8}
\expandafter\def\csname y@full@170x16@CEM-MLP-s84\endcsname{0.0}
\expandafter\def\csname e@full@170x16@CEM-MLP-s84\endcsname{0.2}
\expandafter\def\csname q@full@170x16@CEM-MLP-s84\endcsname{33.7}
\expandafter\def\csname r@full@340x4@CEM-MLP-s83\endcsname{38.9}
\expandafter\def\csname p@full@340x4@CEM-MLP-s83\endcsname{50.6}
\expandafter\def\csname y@full@340x4@CEM-MLP-s83\endcsname{0.4}
\expandafter\def\csname e@full@340x4@CEM-MLP-s83\endcsname{2.6}
\expandafter\def\csname q@full@340x4@CEM-MLP-s83\endcsname{35.9}
\expandafter\def\csname r@full@340x4@CEM-MLP-s84\endcsname{40.0}
\expandafter\def\csname p@full@340x4@CEM-MLP-s84\endcsname{55.0}
\expandafter\def\csname y@full@340x4@CEM-MLP-s84\endcsname{0.5}
\expandafter\def\csname e@full@340x4@CEM-MLP-s84\endcsname{3.5}
\expandafter\def\csname q@full@340x4@CEM-MLP-s84\endcsname{36.0}
\expandafter\def\csname r@full@340x8@CEM-MLP-s83\endcsname{36.7}
\expandafter\def\csname p@full@340x8@CEM-MLP-s83\endcsname{47.6}
\expandafter\def\csname y@full@340x8@CEM-MLP-s83\endcsname{0.2}
\expandafter\def\csname e@full@340x8@CEM-MLP-s83\endcsname{0.7}
\expandafter\def\csname q@full@340x8@CEM-MLP-s83\endcsname{35.7}
\expandafter\def\csname r@full@340x8@CEM-MLP-s84\endcsname{37.0}
\expandafter\def\csname p@full@340x8@CEM-MLP-s84\endcsname{48.0}
\expandafter\def\csname y@full@340x8@CEM-MLP-s84\endcsname{0.3}
\expandafter\def\csname e@full@340x8@CEM-MLP-s84\endcsname{0.9}
\expandafter\def\csname q@full@340x8@CEM-MLP-s84\endcsname{35.8}
\expandafter\def\csname r@full@340x12@CEM-MLP-s83\endcsname{36.3}
\expandafter\def\csname p@full@340x12@CEM-MLP-s83\endcsname{47.2}
\expandafter\def\csname y@full@340x12@CEM-MLP-s83\endcsname{0.2}
\expandafter\def\csname e@full@340x12@CEM-MLP-s83\endcsname{0.4}
\expandafter\def\csname q@full@340x12@CEM-MLP-s83\endcsname{35.7}
\expandafter\def\csname r@full@340x12@CEM-MLP-s84\endcsname{36.3}
\expandafter\def\csname p@full@340x12@CEM-MLP-s84\endcsname{47.2}
\expandafter\def\csname y@full@340x12@CEM-MLP-s84\endcsname{0.2}
\expandafter\def\csname e@full@340x12@CEM-MLP-s84\endcsname{0.4}
\expandafter\def\csname q@full@340x12@CEM-MLP-s84\endcsname{35.7}
\expandafter\def\csname r@full@85x4@CEM\endcsname{32.8}
\expandafter\def\csname p@full@85x4@CEM\endcsname{52.4}
\expandafter\def\csname y@full@85x4@CEM\endcsname{1.2}
\expandafter\def\csname e@full@85x4@CEM\endcsname{2.3}
\expandafter\def\csname q@full@85x4@CEM\endcsname{29.2}
\expandafter\def\csname r@full@85x8@CEM\endcsname{28.8}
\expandafter\def\csname p@full@85x8@CEM\endcsname{37.7}
\expandafter\def\csname y@full@85x8@CEM\endcsname{0.2}
\expandafter\def\csname e@full@85x8@CEM\endcsname{0.5}
\expandafter\def\csname q@full@85x8@CEM\endcsname{28.1}
\expandafter\def\csname r@full@85x12@CEM\endcsname{28.7}
\expandafter\def\csname p@full@85x12@CEM\endcsname{36.7}
\expandafter\def\csname y@full@85x12@CEM\endcsname{0.1}
\expandafter\def\csname e@full@85x12@CEM\endcsname{0.2}
\expandafter\def\csname q@full@85x12@CEM\endcsname{28.4}
\expandafter\def\csname r@full@85x16@CEM\endcsname{28.7}
\expandafter\def\csname p@full@85x16@CEM\endcsname{35.9}
\expandafter\def\csname y@full@85x16@CEM\endcsname{0.0}
\expandafter\def\csname e@full@85x16@CEM\endcsname{0.2}
\expandafter\def\csname q@full@85x16@CEM\endcsname{28.5}
\expandafter\def\csname r@full@170x4@CEM\endcsname{35.5}
\expandafter\def\csname p@full@170x4@CEM\endcsname{53.2}
\expandafter\def\csname y@full@170x4@CEM\endcsname{0.6}
\expandafter\def\csname e@full@170x4@CEM\endcsname{2.4}
\expandafter\def\csname q@full@170x4@CEM\endcsname{32.5}
\expandafter\def\csname r@full@170x8@CEM\endcsname{31.7}
\expandafter\def\csname p@full@170x8@CEM\endcsname{40.7}
\expandafter\def\csname y@full@170x8@CEM\endcsname{0.1}
\expandafter\def\csname e@full@170x8@CEM\endcsname{0.4}
\expandafter\def\csname q@full@170x8@CEM\endcsname{31.1}
\expandafter\def\csname r@full@170x12@CEM\endcsname{31.4}
\expandafter\def\csname p@full@170x12@CEM\endcsname{40.0}
\expandafter\def\csname y@full@170x12@CEM\endcsname{0.0}
\expandafter\def\csname e@full@170x12@CEM\endcsname{0.3}
\expandafter\def\csname q@full@170x12@CEM\endcsname{31.2}
\expandafter\def\csname r@full@170x16@CEM\endcsname{31.5}
\expandafter\def\csname p@full@170x16@CEM\endcsname{39.7}
\expandafter\def\csname y@full@170x16@CEM\endcsname{0.0}
\expandafter\def\csname e@full@170x16@CEM\endcsname{0.2}
\expandafter\def\csname q@full@170x16@CEM\endcsname{31.3}
\expandafter\def\csname r@full@340x4@CEM\endcsname{39.7}
\expandafter\def\csname p@full@340x4@CEM\endcsname{53.2}
\expandafter\def\csname y@full@340x4@CEM\endcsname{0.5}
\expandafter\def\csname e@full@340x4@CEM\endcsname{3.3}
\expandafter\def\csname q@full@340x4@CEM\endcsname{35.9}
\expandafter\def\csname r@full@340x8@CEM\endcsname{36.8}
\expandafter\def\csname p@full@340x8@CEM\endcsname{47.8}
\expandafter\def\csname y@full@340x8@CEM\endcsname{0.3}
\expandafter\def\csname e@full@340x8@CEM\endcsname{0.8}
\expandafter\def\csname q@full@340x8@CEM\endcsname{35.7}
\expandafter\def\csname r@full@340x12@CEM\endcsname{36.2}
\expandafter\def\csname p@full@340x12@CEM\endcsname{47.2}
\expandafter\def\csname y@full@340x12@CEM\endcsname{0.2}
\expandafter\def\csname e@full@340x12@CEM\endcsname{0.4}
\expandafter\def\csname q@full@340x12@CEM\endcsname{35.7}
\expandafter\def\csname r@full@340x16@Random\endcsname{37.7}
\expandafter\def\csname p@full@340x16@Random\endcsname{54.8}
\expandafter\def\csname y@full@340x16@Random\endcsname{1.6}
\expandafter\def\csname e@full@340x16@Random\endcsname{0.3}
\expandafter\def\csname q@full@340x16@Random\endcsname{35.8}
\expandafter\def\csname r@full@340x16@Closest\endcsname{39.5}
\expandafter\def\csname p@full@340x16@Closest\endcsname{59.2}
\expandafter\def\csname y@full@340x16@Closest\endcsname{2.9}
\expandafter\def\csname e@full@340x16@Closest\endcsname{0.5}
\expandafter\def\csname q@full@340x16@Closest\endcsname{36.1}
\expandafter\def\csname r@full@340x16@Customized\endcsname{37.0}
\expandafter\def\csname p@full@340x16@Customized\endcsname{48.9}
\expandafter\def\csname y@full@340x16@Customized\endcsname{0.9}
\expandafter\def\csname e@full@340x16@Customized\endcsname{0.3}
\expandafter\def\csname q@full@340x16@Customized\endcsname{35.8}
\expandafter\def\csname r@full@340x16@CEM\endcsname{36.1}
\expandafter\def\csname p@full@340x16@CEM\endcsname{46.9}
\expandafter\def\csname y@full@340x16@CEM\endcsname{0.2}
\expandafter\def\csname e@full@340x16@CEM\endcsname{0.3}
\expandafter\def\csname q@full@340x16@CEM\endcsname{35.6}
\expandafter\def\csname r@full@85x4@CEM-full\endcsname{33.5}
\expandafter\def\csname p@full@85x4@CEM-full\endcsname{52.3}
\expandafter\def\csname y@full@85x4@CEM-full\endcsname{1.4}
\expandafter\def\csname e@full@85x4@CEM-full\endcsname{3.4}
\expandafter\def\csname q@full@85x4@CEM-full\endcsname{28.7}
\expandafter\def\csname r@full@85x8@CEM-full\endcsname{28.2}
\expandafter\def\csname p@full@85x8@CEM-full\endcsname{36.6}
\expandafter\def\csname y@full@85x8@CEM-full\endcsname{0.4}
\expandafter\def\csname e@full@85x8@CEM-full\endcsname{0.5}
\expandafter\def\csname q@full@85x8@CEM-full\endcsname{27.3}
\expandafter\def\csname r@full@85x12@CEM-full\endcsname{27.7}
\expandafter\def\csname p@full@85x12@CEM-full\endcsname{34.4}
\expandafter\def\csname y@full@85x12@CEM-full\endcsname{0.1}
\expandafter\def\csname e@full@85x12@CEM-full\endcsname{0.3}
\expandafter\def\csname q@full@85x12@CEM-full\endcsname{27.4}
\expandafter\def\csname r@full@85x16@CEM-full\endcsname{27.7}
\expandafter\def\csname p@full@85x16@CEM-full\endcsname{34.0}
\expandafter\def\csname y@full@85x16@CEM-full\endcsname{0.0}
\expandafter\def\csname e@full@85x16@CEM-full\endcsname{0.2}
\expandafter\def\csname q@full@85x16@CEM-full\endcsname{27.5}
\expandafter\def\csname r@full@170x4@CEM-full\endcsname{35.4}
\expandafter\def\csname p@full@170x4@CEM-full\endcsname{55.0}
\expandafter\def\csname y@full@170x4@CEM-full\endcsname{1.1}
\expandafter\def\csname e@full@170x4@CEM-full\endcsname{2.7}
\expandafter\def\csname q@full@170x4@CEM-full\endcsname{31.6}
\expandafter\def\csname r@full@170x8@CEM-full\endcsname{31.4}
\expandafter\def\csname p@full@170x8@CEM-full\endcsname{40.6}
\expandafter\def\csname y@full@170x8@CEM-full\endcsname{0.3}
\expandafter\def\csname e@full@170x8@CEM-full\endcsname{0.5}
\expandafter\def\csname q@full@170x8@CEM-full\endcsname{30.7}
\expandafter\def\csname r@full@170x12@CEM-full\endcsname{30.8}
\expandafter\def\csname p@full@170x12@CEM-full\endcsname{38.0}
\expandafter\def\csname y@full@170x12@CEM-full\endcsname{0.0}
\expandafter\def\csname e@full@170x12@CEM-full\endcsname{0.3}
\expandafter\def\csname q@full@170x12@CEM-full\endcsname{30.5}
\expandafter\def\csname r@full@170x16@CEM-full\endcsname{30.6}
\expandafter\def\csname p@full@170x16@CEM-full\endcsname{37.3}
\expandafter\def\csname y@full@170x16@CEM-full\endcsname{0.0}
\expandafter\def\csname e@full@170x16@CEM-full\endcsname{0.2}
\expandafter\def\csname q@full@170x16@CEM-full\endcsname{30.4}
\expandafter\def\csname r@full@340x4@CEM-full\endcsname{39.3}
\expandafter\def\csname p@full@340x4@CEM-full\endcsname{51.1}
\expandafter\def\csname y@full@340x4@CEM-full\endcsname{0.6}
\expandafter\def\csname e@full@340x4@CEM-full\endcsname{2.8}
\expandafter\def\csname q@full@340x4@CEM-full\endcsname{36.0}
\expandafter\def\csname r@full@340x8@CEM-full\endcsname{36.9}
\expandafter\def\csname p@full@340x8@CEM-full\endcsname{47.7}
\expandafter\def\csname y@full@340x8@CEM-full\endcsname{0.4}
\expandafter\def\csname e@full@340x8@CEM-full\endcsname{0.8}
\expandafter\def\csname q@full@340x8@CEM-full\endcsname{35.8}
\expandafter\def\csname r@full@340x12@CEM-full\endcsname{36.4}
\expandafter\def\csname p@full@340x12@CEM-full\endcsname{47.3}
\expandafter\def\csname y@full@340x12@CEM-full\endcsname{0.3}
\expandafter\def\csname e@full@340x12@CEM-full\endcsname{0.5}
\expandafter\def\csname q@full@340x12@CEM-full\endcsname{35.7}
\expandafter\def\csname r@full@340x16@CEM-full\endcsname{36.1}
\expandafter\def\csname p@full@340x16@CEM-full\endcsname{47.1}
\expandafter\def\csname y@full@340x16@CEM-full\endcsname{0.2}
\expandafter\def\csname e@full@340x16@CEM-full\endcsname{0.3}
\expandafter\def\csname q@full@340x16@CEM-full\endcsname{35.6}
\expandafter\def\csname r@full@85x4@DataDriven\endcsname{254.4}
\expandafter\def\csname p@full@85x4@DataDriven\endcsname{386.3}
\expandafter\def\csname y@full@85x4@DataDriven\endcsname{19.0}
\expandafter\def\csname e@full@85x4@DataDriven\endcsname{205.0}
\expandafter\def\csname q@full@85x4@DataDriven\endcsname{30.4}
\expandafter\def\csname r@full@85x4@DataDriven-all\endcsname{93.2}
\expandafter\def\csname p@full@85x4@DataDriven-all\endcsname{140.9}
\expandafter\def\csname y@full@85x4@DataDriven-all\endcsname{14.4}
\expandafter\def\csname e@full@85x4@DataDriven-all\endcsname{46.6}
\expandafter\def\csname q@full@85x4@DataDriven-all\endcsname{32.2}
\expandafter\def\csname r@full@85x8@DataDriven\endcsname{137.1}
\expandafter\def\csname p@full@85x8@DataDriven\endcsname{195.1}
\expandafter\def\csname y@full@85x8@DataDriven\endcsname{20.5}
\expandafter\def\csname e@full@85x8@DataDriven\endcsname{86.2}
\expandafter\def\csname q@full@85x8@DataDriven\endcsname{30.4}
\expandafter\def\csname r@full@85x8@DataDriven-all\endcsname{38.6}
\expandafter\def\csname p@full@85x8@DataDriven-all\endcsname{64.8}
\expandafter\def\csname y@full@85x8@DataDriven-all\endcsname{6.6}
\expandafter\def\csname e@full@85x8@DataDriven-all\endcsname{4.1}
\expandafter\def\csname q@full@85x8@DataDriven-all\endcsname{28.0}
\expandafter\def\csname r@full@85x12@DataDriven\endcsname{47.2}
\expandafter\def\csname p@full@85x12@DataDriven\endcsname{94.3}
\expandafter\def\csname y@full@85x12@DataDriven\endcsname{7.7}
\expandafter\def\csname e@full@85x12@DataDriven\endcsname{11.7}
\expandafter\def\csname q@full@85x12@DataDriven\endcsname{27.8}
\expandafter\def\csname r@full@85x12@DataDriven-all\endcsname{31.0}
\expandafter\def\csname p@full@85x12@DataDriven-all\endcsname{48.2}
\expandafter\def\csname y@full@85x12@DataDriven-all\endcsname{3.0}
\expandafter\def\csname e@full@85x12@DataDriven-all\endcsname{0.9}
\expandafter\def\csname q@full@85x12@DataDriven-all\endcsname{27.1}
\expandafter\def\csname r@full@85x16@DataDriven\endcsname{32.4}
\expandafter\def\csname p@full@85x16@DataDriven\endcsname{53.7}
\expandafter\def\csname y@full@85x16@DataDriven\endcsname{3.6}
\expandafter\def\csname e@full@85x16@DataDriven\endcsname{1.7}
\expandafter\def\csname q@full@85x16@DataDriven\endcsname{27.2}
\expandafter\def\csname r@full@85x16@DataDriven-all\endcsname{28.9}
\expandafter\def\csname p@full@85x16@DataDriven-all\endcsname{42.3}
\expandafter\def\csname y@full@85x16@DataDriven-all\endcsname{1.5}
\expandafter\def\csname e@full@85x16@DataDriven-all\endcsname{0.3}
\expandafter\def\csname q@full@85x16@DataDriven-all\endcsname{27.1}
\expandafter\def\csname r@full@170x4@DataDriven\endcsname{337.3}
\expandafter\def\csname p@full@170x4@DataDriven\endcsname{452.3}
\expandafter\def\csname y@full@170x4@DataDriven\endcsname{21.7}
\expandafter\def\csname e@full@170x4@DataDriven\endcsname{282.0}
\expandafter\def\csname q@full@170x4@DataDriven\endcsname{33.6}
\expandafter\def\csname r@full@170x4@DataDriven-all\endcsname{119.4}
\expandafter\def\csname p@full@170x4@DataDriven-all\endcsname{177.5}
\expandafter\def\csname y@full@170x4@DataDriven-all\endcsname{17.5}
\expandafter\def\csname e@full@170x4@DataDriven-all\endcsname{66.7}
\expandafter\def\csname q@full@170x4@DataDriven-all\endcsname{35.2}
\expandafter\def\csname r@full@170x8@DataDriven\endcsname{100.9}
\expandafter\def\csname p@full@170x8@DataDriven\endcsname{185.8}
\expandafter\def\csname y@full@170x8@DataDriven\endcsname{15.8}
\expandafter\def\csname e@full@170x8@DataDriven\endcsname{52.5}
\expandafter\def\csname q@full@170x8@DataDriven\endcsname{32.5}
\expandafter\def\csname r@full@170x8@DataDriven-all\endcsname{38.5}
\expandafter\def\csname p@full@170x8@DataDriven-all\endcsname{62.1}
\expandafter\def\csname y@full@170x8@DataDriven-all\endcsname{5.2}
\expandafter\def\csname e@full@170x8@DataDriven-all\endcsname{2.3}
\expandafter\def\csname q@full@170x8@DataDriven-all\endcsname{31.0}
\expandafter\def\csname r@full@170x12@DataDriven\endcsname{41.8}
\expandafter\def\csname p@full@170x12@DataDriven\endcsname{87.4}
\expandafter\def\csname y@full@170x12@DataDriven\endcsname{4.9}
\expandafter\def\csname e@full@170x12@DataDriven\endcsname{6.0}
\expandafter\def\csname q@full@170x12@DataDriven\endcsname{30.9}
\expandafter\def\csname r@full@170x12@DataDriven-all\endcsname{33.1}
\expandafter\def\csname p@full@170x12@DataDriven-all\endcsname{48.2}
\expandafter\def\csname y@full@170x12@DataDriven-all\endcsname{2.1}
\expandafter\def\csname e@full@170x12@DataDriven-all\endcsname{0.6}
\expandafter\def\csname q@full@170x12@DataDriven-all\endcsname{30.4}
\expandafter\def\csname r@full@170x16@DataDriven\endcsname{34.1}
\expandafter\def\csname p@full@170x16@DataDriven\endcsname{52.1}
\expandafter\def\csname y@full@170x16@DataDriven\endcsname{2.6}
\expandafter\def\csname e@full@170x16@DataDriven\endcsname{0.9}
\expandafter\def\csname q@full@170x16@DataDriven\endcsname{30.6}
\expandafter\def\csname r@full@170x16@DataDriven-all\endcsname{31.8}
\expandafter\def\csname p@full@170x16@DataDriven-all\endcsname{43.5}
\expandafter\def\csname y@full@170x16@DataDriven-all\endcsname{1.1}
\expandafter\def\csname e@full@170x16@DataDriven-all\endcsname{0.3}
\expandafter\def\csname q@full@170x16@DataDriven-all\endcsname{30.4}
\expandafter\def\csname r@full@340x4@DataDriven\endcsname{465.5}
\expandafter\def\csname p@full@340x4@DataDriven\endcsname{840.1}
\expandafter\def\csname y@full@340x4@DataDriven\endcsname{39.0}
\expandafter\def\csname e@full@340x4@DataDriven\endcsname{386.0}
\expandafter\def\csname q@full@340x4@DataDriven\endcsname{40.5}
\expandafter\def\csname r@full@340x4@DataDriven-all\endcsname{259.9}
\expandafter\def\csname p@full@340x4@DataDriven-all\endcsname{776.0}
\expandafter\def\csname y@full@340x4@DataDriven-all\endcsname{36.1}
\expandafter\def\csname e@full@340x4@DataDriven-all\endcsname{183.6}
\expandafter\def\csname q@full@340x4@DataDriven-all\endcsname{40.2}
\expandafter\def\csname r@full@340x8@DataDriven\endcsname{93.8}
\expandafter\def\csname p@full@340x8@DataDriven\endcsname{219.8}
\expandafter\def\csname y@full@340x8@DataDriven\endcsname{22.9}
\expandafter\def\csname e@full@340x8@DataDriven\endcsname{32.4}
\expandafter\def\csname q@full@340x8@DataDriven\endcsname{38.5}
\expandafter\def\csname r@full@340x8@DataDriven-all\endcsname{53.6}
\expandafter\def\csname p@full@340x8@DataDriven-all\endcsname{130.1}
\expandafter\def\csname y@full@340x8@DataDriven-all\endcsname{12.1}
\expandafter\def\csname e@full@340x8@DataDriven-all\endcsname{4.2}
\expandafter\def\csname q@full@340x8@DataDriven-all\endcsname{37.3}
\expandafter\def\csname r@full@340x12@DataDriven\endcsname{49.1}
\expandafter\def\csname p@full@340x12@DataDriven\endcsname{106.5}
\expandafter\def\csname y@full@340x12@DataDriven\endcsname{9.1}
\expandafter\def\csname e@full@340x12@DataDriven\endcsname{3.2}
\expandafter\def\csname q@full@340x12@DataDriven\endcsname{36.8}
\expandafter\def\csname r@full@340x12@DataDriven-all\endcsname{41.2}
\expandafter\def\csname p@full@340x12@DataDriven-all\endcsname{72.7}
\expandafter\def\csname y@full@340x12@DataDriven-all\endcsname{4.5}
\expandafter\def\csname e@full@340x12@DataDriven-all\endcsname{0.4}
\expandafter\def\csname q@full@340x12@DataDriven-all\endcsname{36.2}
\expandafter\def\csname r@full@340x16@DataDriven\endcsname{42.1}
\expandafter\def\csname p@full@340x16@DataDriven\endcsname{73.4}
\expandafter\def\csname y@full@340x16@DataDriven\endcsname{5.2}
\expandafter\def\csname e@full@340x16@DataDriven\endcsname{0.6}
\expandafter\def\csname q@full@340x16@DataDriven\endcsname{36.3}
\expandafter\def\csname r@full@340x16@DataDriven-all\endcsname{38.3}
\expandafter\def\csname p@full@340x16@DataDriven-all\endcsname{59.6}
\expandafter\def\csname y@full@340x16@DataDriven-all\endcsname{2.1}
\expandafter\def\csname e@full@340x16@DataDriven-all\endcsname{0.2}
\expandafter\def\csname q@full@340x16@DataDriven-all\endcsname{35.9}
\expandafter\def\csname r@full@85x4@DataDriven-it1\endcsname{88.0}
\expandafter\def\csname p@full@85x4@DataDriven-it1\endcsname{135.7}
\expandafter\def\csname y@full@85x4@DataDriven-it1\endcsname{11.5}
\expandafter\def\csname e@full@85x4@DataDriven-it1\endcsname{44.1}
\expandafter\def\csname q@full@85x4@DataDriven-it1\endcsname{32.4}
\expandafter\def\csname r@full@85x8@DataDriven-it1\endcsname{34.6}
\expandafter\def\csname p@full@85x8@DataDriven-it1\endcsname{57.1}
\expandafter\def\csname y@full@85x8@DataDriven-it1\endcsname{4.6}
\expandafter\def\csname e@full@85x8@DataDriven-it1\endcsname{2.0}
\expandafter\def\csname q@full@85x8@DataDriven-it1\endcsname{28.0}
\expandafter\def\csname r@full@85x12@DataDriven-it1\endcsname{29.8}
\expandafter\def\csname p@full@85x12@DataDriven-it1\endcsname{46.0}
\expandafter\def\csname y@full@85x12@DataDriven-it1\endcsname{2.0}
\expandafter\def\csname e@full@85x12@DataDriven-it1\endcsname{0.4}
\expandafter\def\csname q@full@85x12@DataDriven-it1\endcsname{27.4}
\expandafter\def\csname r@full@85x16@DataDriven-it1\endcsname{29.3}
\expandafter\def\csname p@full@85x16@DataDriven-it1\endcsname{43.4}
\expandafter\def\csname y@full@85x16@DataDriven-it1\endcsname{1.5}
\expandafter\def\csname e@full@85x16@DataDriven-it1\endcsname{0.3}
\expandafter\def\csname q@full@85x16@DataDriven-it1\endcsname{27.4}
\expandafter\def\csname r@full@170x4@DataDriven-it1\endcsname{111.5}
\expandafter\def\csname p@full@170x4@DataDriven-it1\endcsname{172.0}
\expandafter\def\csname y@full@170x4@DataDriven-it1\endcsname{15.1}
\expandafter\def\csname e@full@170x4@DataDriven-it1\endcsname{61.5}
\expandafter\def\csname q@full@170x4@DataDriven-it1\endcsname{35.0}
\expandafter\def\csname r@full@170x8@DataDriven-it1\endcsname{36.2}
\expandafter\def\csname p@full@170x8@DataDriven-it1\endcsname{56.9}
\expandafter\def\csname y@full@170x8@DataDriven-it1\endcsname{3.8}
\expandafter\def\csname e@full@170x8@DataDriven-it1\endcsname{1.2}
\expandafter\def\csname q@full@170x8@DataDriven-it1\endcsname{31.1}
\expandafter\def\csname r@full@170x12@DataDriven-it1\endcsname{32.5}
\expandafter\def\csname p@full@170x12@DataDriven-it1\endcsname{48.0}
\expandafter\def\csname y@full@170x12@DataDriven-it1\endcsname{1.6}
\expandafter\def\csname e@full@170x12@DataDriven-it1\endcsname{0.3}
\expandafter\def\csname q@full@170x12@DataDriven-it1\endcsname{30.5}
\expandafter\def\csname r@full@170x16@DataDriven-it1\endcsname{32.4}
\expandafter\def\csname p@full@170x16@DataDriven-it1\endcsname{47.6}
\expandafter\def\csname y@full@170x16@DataDriven-it1\endcsname{1.4}
\expandafter\def\csname e@full@170x16@DataDriven-it1\endcsname{0.3}
\expandafter\def\csname q@full@170x16@DataDriven-it1\endcsname{30.7}
\expandafter\def\csname r@full@340x4@DataDriven-it1\endcsname{199.1}
\expandafter\def\csname p@full@340x4@DataDriven-it1\endcsname{503.5}
\expandafter\def\csname y@full@340x4@DataDriven-it1\endcsname{25.7}
\expandafter\def\csname e@full@340x4@DataDriven-it1\endcsname{134.2}
\expandafter\def\csname q@full@340x4@DataDriven-it1\endcsname{39.3}
\expandafter\def\csname r@full@340x8@DataDriven-it1\endcsname{46.0}
\expandafter\def\csname p@full@340x8@DataDriven-it1\endcsname{88.8}
\expandafter\def\csname y@full@340x8@DataDriven-it1\endcsname{8.2}
\expandafter\def\csname e@full@340x8@DataDriven-it1\endcsname{1.0}
\expandafter\def\csname q@full@340x8@DataDriven-it1\endcsname{36.7}
\expandafter\def\csname r@full@340x12@DataDriven-it1\endcsname{41.5}
\expandafter\def\csname p@full@340x12@DataDriven-it1\endcsname{72.5}
\expandafter\def\csname y@full@340x12@DataDriven-it1\endcsname{4.9}
\expandafter\def\csname e@full@340x12@DataDriven-it1\endcsname{0.3}
\expandafter\def\csname q@full@340x12@DataDriven-it1\endcsname{36.3}
\expandafter\def\csname r@full@340x16@DataDriven-it1\endcsname{38.7}
\expandafter\def\csname p@full@340x16@DataDriven-it1\endcsname{60.6}
\expandafter\def\csname y@full@340x16@DataDriven-it1\endcsname{2.5}
\expandafter\def\csname e@full@340x16@DataDriven-it1\endcsname{0.2}
\expandafter\def\csname q@full@340x16@DataDriven-it1\endcsname{36.0}
\expandafter\def\csname r@full@85x4@CEM-v6\endcsname{31.2}
\expandafter\def\csname p@full@85x4@CEM-v6\endcsname{43.0}
\expandafter\def\csname y@full@85x4@CEM-v6\endcsname{0.3}
\expandafter\def\csname e@full@85x4@CEM-v6\endcsname{2.0}
\expandafter\def\csname q@full@85x4@CEM-v6\endcsname{29.0}
\expandafter\def\csname r@full@85x8@CEM-v6\endcsname{28.8}
\expandafter\def\csname p@full@85x8@CEM-v6\endcsname{36.9}
\expandafter\def\csname y@full@85x8@CEM-v6\endcsname{0.1}
\expandafter\def\csname e@full@85x8@CEM-v6\endcsname{0.4}
\expandafter\def\csname q@full@85x8@CEM-v6\endcsname{28.3}
\expandafter\def\csname r@full@85x12@CEM-v6\endcsname{28.3}
\expandafter\def\csname p@full@85x12@CEM-v6\endcsname{36.1}
\expandafter\def\csname y@full@85x12@CEM-v6\endcsname{0.1}
\expandafter\def\csname e@full@85x12@CEM-v6\endcsname{0.2}
\expandafter\def\csname q@full@85x12@CEM-v6\endcsname{28.0}
\expandafter\def\csname r@full@85x16@CEM-v6\endcsname{27.8}
\expandafter\def\csname p@full@85x16@CEM-v6\endcsname{35.0}
\expandafter\def\csname y@full@85x16@CEM-v6\endcsname{0.0}
\expandafter\def\csname e@full@85x16@CEM-v6\endcsname{0.2}
\expandafter\def\csname q@full@85x16@CEM-v6\endcsname{27.7}
\expandafter\def\csname r@full@170x4@CEM-v6\endcsname{34.8}
\expandafter\def\csname p@full@170x4@CEM-v6\endcsname{49.2}
\expandafter\def\csname y@full@170x4@CEM-v6\endcsname{0.3}
\expandafter\def\csname e@full@170x4@CEM-v6\endcsname{2.0}
\expandafter\def\csname q@full@170x4@CEM-v6\endcsname{32.5}
\expandafter\def\csname r@full@170x8@CEM-v6\endcsname{31.7}
\expandafter\def\csname p@full@170x8@CEM-v6\endcsname{41.4}
\expandafter\def\csname y@full@170x8@CEM-v6\endcsname{0.2}
\expandafter\def\csname e@full@170x8@CEM-v6\endcsname{0.4}
\expandafter\def\csname q@full@170x8@CEM-v6\endcsname{31.1}
\expandafter\def\csname r@full@170x12@CEM-v6\endcsname{31.2}
\expandafter\def\csname p@full@170x12@CEM-v6\endcsname{40.0}
\expandafter\def\csname y@full@170x12@CEM-v6\endcsname{0.0}
\expandafter\def\csname e@full@170x12@CEM-v6\endcsname{0.3}
\expandafter\def\csname q@full@170x12@CEM-v6\endcsname{30.9}
\expandafter\def\csname r@full@170x16@CEM-v6\endcsname{31.0}
\expandafter\def\csname p@full@170x16@CEM-v6\endcsname{39.3}
\expandafter\def\csname y@full@170x16@CEM-v6\endcsname{0.0}
\expandafter\def\csname e@full@170x16@CEM-v6\endcsname{0.2}
\expandafter\def\csname q@full@170x16@CEM-v6\endcsname{30.8}
\expandafter\def\csname r@full@340x4@CEM-v6\endcsname{39.2}
\expandafter\def\csname p@full@340x4@CEM-v6\endcsname{51.7}
\expandafter\def\csname y@full@340x4@CEM-v6\endcsname{0.5}
\expandafter\def\csname e@full@340x4@CEM-v6\endcsname{2.8}
\expandafter\def\csname q@full@340x4@CEM-v6\endcsname{35.9}
\expandafter\def\csname r@full@340x8@CEM-v6\endcsname{36.8}
\expandafter\def\csname p@full@340x8@CEM-v6\endcsname{47.6}
\expandafter\def\csname y@full@340x8@CEM-v6\endcsname{0.3}
\expandafter\def\csname e@full@340x8@CEM-v6\endcsname{0.8}
\expandafter\def\csname q@full@340x8@CEM-v6\endcsname{35.7}
\expandafter\def\csname r@full@340x12@CEM-v6\endcsname{36.3}
\expandafter\def\csname p@full@340x12@CEM-v6\endcsname{47.2}
\expandafter\def\csname y@full@340x12@CEM-v6\endcsname{0.2}
\expandafter\def\csname e@full@340x12@CEM-v6\endcsname{0.4}
\expandafter\def\csname q@full@340x12@CEM-v6\endcsname{35.7}
\expandafter\def\csname r@full@340x16@CEM-v6\endcsname{36.0}
\expandafter\def\csname p@full@340x16@CEM-v6\endcsname{47.0}
\expandafter\def\csname y@full@340x16@CEM-v6\endcsname{0.1}
\expandafter\def\csname e@full@340x16@CEM-v6\endcsname{0.3}
\expandafter\def\csname q@full@340x16@CEM-v6\endcsname{35.6}
\expandafter\def\csname r@sweep@30x5@Random\endcsname{45.2}
\expandafter\def\csname y@sweep@30x5@Random\endcsname{4.8}
\expandafter\def\csname e@sweep@30x5@Random\endcsname{4.1}
\expandafter\def\csname q@sweep@30x5@Random\endcsname{36.3}
\expandafter\def\csname r@sweep@30x5@Closest\endcsname{122.6}
\expandafter\def\csname y@sweep@30x5@Closest\endcsname{23.3}
\expandafter\def\csname e@sweep@30x5@Closest\endcsname{71.3}
\expandafter\def\csname q@sweep@30x5@Closest\endcsname{28.0}
\expandafter\def\csname r@sweep@30x5@Customized\endcsname{42.6}
\expandafter\def\csname y@sweep@30x5@Customized\endcsname{2.4}
\expandafter\def\csname e@sweep@30x5@Customized\endcsname{6.6}
\expandafter\def\csname q@sweep@30x5@Customized\endcsname{33.6}
\expandafter\def\csname r@sweep@60x5@Random\endcsname{49.2}
\expandafter\def\csname y@sweep@60x5@Random\endcsname{6.4}
\expandafter\def\csname e@sweep@60x5@Random\endcsname{6.5}
\expandafter\def\csname q@sweep@60x5@Random\endcsname{36.3}
\expandafter\def\csname r@sweep@60x5@Closest\endcsname{191.8}
\expandafter\def\csname y@sweep@60x5@Closest\endcsname{25.1}
\expandafter\def\csname e@sweep@60x5@Closest\endcsname{137.3}
\expandafter\def\csname q@sweep@60x5@Closest\endcsname{29.5}
\expandafter\def\csname r@sweep@60x5@Customized\endcsname{51.3}
\expandafter\def\csname y@sweep@60x5@Customized\endcsname{4.6}
\expandafter\def\csname e@sweep@60x5@Customized\endcsname{14.8}
\expandafter\def\csname q@sweep@60x5@Customized\endcsname{31.9}
\expandafter\def\csname r@sweep@100x5@Random\endcsname{54.8}
\expandafter\def\csname y@sweep@100x5@Random\endcsname{7.0}
\expandafter\def\csname e@sweep@100x5@Random\endcsname{11.4}
\expandafter\def\csname q@sweep@100x5@Random\endcsname{36.5}
\expandafter\def\csname r@sweep@100x5@Closest\endcsname{262.5}
\expandafter\def\csname y@sweep@100x5@Closest\endcsname{26.6}
\expandafter\def\csname e@sweep@100x5@Closest\endcsname{204.6}
\expandafter\def\csname q@sweep@100x5@Closest\endcsname{31.3}
\expandafter\def\csname r@sweep@100x5@Customized\endcsname{58.0}
\expandafter\def\csname y@sweep@100x5@Customized\endcsname{3.8}
\expandafter\def\csname e@sweep@100x5@Customized\endcsname{22.0}
\expandafter\def\csname q@sweep@100x5@Customized\endcsname{32.2}
\expandafter\def\csname r@sweep@150x5@Random\endcsname{56.1}
\expandafter\def\csname y@sweep@150x5@Random\endcsname{7.3}
\expandafter\def\csname e@sweep@150x5@Random\endcsname{12.1}
\expandafter\def\csname q@sweep@150x5@Random\endcsname{36.7}
\expandafter\def\csname r@sweep@150x5@Closest\endcsname{336.6}
\expandafter\def\csname y@sweep@150x5@Closest\endcsname{29.5}
\expandafter\def\csname e@sweep@150x5@Closest\endcsname{273.5}
\expandafter\def\csname q@sweep@150x5@Closest\endcsname{33.6}
\expandafter\def\csname r@sweep@150x5@Customized\endcsname{54.6}
\expandafter\def\csname y@sweep@150x5@Customized\endcsname{3.8}
\expandafter\def\csname e@sweep@150x5@Customized\endcsname{17.9}
\expandafter\def\csname q@sweep@150x5@Customized\endcsname{33.0}
\expandafter\def\csname r@sweep@250x5@Random\endcsname{59.0}
\expandafter\def\csname y@sweep@250x5@Random\endcsname{7.4}
\expandafter\def\csname e@sweep@250x5@Random\endcsname{14.8}
\expandafter\def\csname q@sweep@250x5@Random\endcsname{36.8}
\expandafter\def\csname r@sweep@250x5@Closest\endcsname{453.5}
\expandafter\def\csname y@sweep@250x5@Closest\endcsname{30.5}
\expandafter\def\csname e@sweep@250x5@Closest\endcsname{386.3}
\expandafter\def\csname q@sweep@250x5@Closest\endcsname{36.8}
\expandafter\def\csname r@sweep@250x5@Customized\endcsname{50.3}
\expandafter\def\csname y@sweep@250x5@Customized\endcsname{3.4}
\expandafter\def\csname e@sweep@250x5@Customized\endcsname{12.3}
\expandafter\def\csname q@sweep@250x5@Customized\endcsname{34.5}
\expandafter\def\csname r@sweep@340x5@Random\endcsname{59.2}
\expandafter\def\csname y@sweep@340x5@Random\endcsname{7.4}
\expandafter\def\csname e@sweep@340x5@Random\endcsname{15.0}
\expandafter\def\csname q@sweep@340x5@Random\endcsname{36.8}
\expandafter\def\csname r@sweep@340x5@Closest\endcsname{496.5}
\expandafter\def\csname y@sweep@340x5@Closest\endcsname{30.4}
\expandafter\def\csname e@sweep@340x5@Closest\endcsname{426.0}
\expandafter\def\csname q@sweep@340x5@Closest\endcsname{40.1}
\expandafter\def\csname r@sweep@340x5@Customized\endcsname{49.4}
\expandafter\def\csname y@sweep@340x5@Customized\endcsname{3.6}
\expandafter\def\csname e@sweep@340x5@Customized\endcsname{9.5}
\expandafter\def\csname q@sweep@340x5@Customized\endcsname{36.3}
\expandafter\def\csname r@sweep@30x5@CEM\endcsname{29.9}
\expandafter\def\csname p@sweep@30x5@CEM\endcsname{40.2}
\expandafter\def\csname y@sweep@30x5@CEM\endcsname{0.5}
\expandafter\def\csname e@sweep@30x5@CEM\endcsname{1.0}
\expandafter\def\csname q@sweep@30x5@CEM\endcsname{28.3}
\expandafter\def\csname r@sweep@60x5@CEM\endcsname{29.4}
\expandafter\def\csname p@sweep@60x5@CEM\endcsname{41.0}
\expandafter\def\csname y@sweep@60x5@CEM\endcsname{0.7}
\expandafter\def\csname e@sweep@60x5@CEM\endcsname{1.0}
\expandafter\def\csname q@sweep@60x5@CEM\endcsname{27.7}
\expandafter\def\csname r@sweep@100x5@CEM\endcsname{31.5}
\expandafter\def\csname p@sweep@100x5@CEM\endcsname{47.9}
\expandafter\def\csname y@sweep@100x5@CEM\endcsname{1.1}
\expandafter\def\csname e@sweep@100x5@CEM\endcsname{1.5}
\expandafter\def\csname q@sweep@100x5@CEM\endcsname{28.9}
\expandafter\def\csname r@sweep@150x5@CEM\endcsname{33.5}
\expandafter\def\csname p@sweep@150x5@CEM\endcsname{52.9}
\expandafter\def\csname y@sweep@150x5@CEM\endcsname{1.1}
\expandafter\def\csname e@sweep@150x5@CEM\endcsname{1.6}
\expandafter\def\csname q@sweep@150x5@CEM\endcsname{30.8}
\expandafter\def\csname r@sweep@250x5@CEM\endcsname{38.0}
\expandafter\def\csname p@sweep@250x5@CEM\endcsname{48.8}
\expandafter\def\csname y@sweep@250x5@CEM\endcsname{0.1}
\expandafter\def\csname e@sweep@250x5@CEM\endcsname{1.0}
\expandafter\def\csname q@sweep@250x5@CEM\endcsname{36.9}
\expandafter\def\csname r@sweep@340x5@CEM\endcsname{38.2}
\expandafter\def\csname p@sweep@340x5@CEM\endcsname{50.5}
\expandafter\def\csname y@sweep@340x5@CEM\endcsname{0.5}
\expandafter\def\csname e@sweep@340x5@CEM\endcsname{1.9}
\expandafter\def\csname q@sweep@340x5@CEM\endcsname{35.8}
\expandafter\def\csname r@sweep@30x5@CEM-full\endcsname{28.0}
\expandafter\def\csname p@sweep@30x5@CEM-full\endcsname{37.6}
\expandafter\def\csname y@sweep@30x5@CEM-full\endcsname{0.4}
\expandafter\def\csname e@sweep@30x5@CEM-full\endcsname{1.1}
\expandafter\def\csname q@sweep@30x5@CEM-full\endcsname{26.5}
\expandafter\def\csname r@sweep@60x5@CEM-full\endcsname{29.2}
\expandafter\def\csname p@sweep@60x5@CEM-full\endcsname{41.2}
\expandafter\def\csname y@sweep@60x5@CEM-full\endcsname{0.9}
\expandafter\def\csname e@sweep@60x5@CEM-full\endcsname{1.4}
\expandafter\def\csname q@sweep@60x5@CEM-full\endcsname{27.0}
\expandafter\def\csname r@sweep@100x5@CEM-full\endcsname{32.0}
\expandafter\def\csname p@sweep@100x5@CEM-full\endcsname{50.2}
\expandafter\def\csname y@sweep@100x5@CEM-full\endcsname{1.7}
\expandafter\def\csname e@sweep@100x5@CEM-full\endcsname{1.6}
\expandafter\def\csname q@sweep@100x5@CEM-full\endcsname{28.7}
\expandafter\def\csname r@sweep@150x5@CEM-full\endcsname{33.2}
\expandafter\def\csname p@sweep@150x5@CEM-full\endcsname{50.8}
\expandafter\def\csname y@sweep@150x5@CEM-full\endcsname{1.1}
\expandafter\def\csname e@sweep@150x5@CEM-full\endcsname{1.6}
\expandafter\def\csname q@sweep@150x5@CEM-full\endcsname{30.5}
\expandafter\def\csname r@sweep@250x5@CEM-full\endcsname{36.4}
\expandafter\def\csname p@sweep@250x5@CEM-full\endcsname{47.1}
\expandafter\def\csname y@sweep@250x5@CEM-full\endcsname{0.2}
\expandafter\def\csname e@sweep@250x5@CEM-full\endcsname{1.1}
\expandafter\def\csname q@sweep@250x5@CEM-full\endcsname{35.1}
\expandafter\def\csname r@sweep@340x5@CEM-full\endcsname{38.5}
\expandafter\def\csname p@sweep@340x5@CEM-full\endcsname{49.5}
\expandafter\def\csname y@sweep@340x5@CEM-full\endcsname{0.6}
\expandafter\def\csname e@sweep@340x5@CEM-full\endcsname{2.0}
\expandafter\def\csname q@sweep@340x5@CEM-full\endcsname{35.9}
\expandafter\def\csname r@sweep@30x5@DataDriven\endcsname{161.8}
\expandafter\def\csname p@sweep@30x5@DataDriven\endcsname{266.6}
\expandafter\def\csname y@sweep@30x5@DataDriven\endcsname{22.1}
\expandafter\def\csname e@sweep@30x5@DataDriven\endcsname{113.4}
\expandafter\def\csname q@sweep@30x5@DataDriven\endcsname{26.2}
\expandafter\def\csname r@sweep@30x5@DataDriven-all\endcsname{57.8}
\expandafter\def\csname p@sweep@30x5@DataDriven-all\endcsname{89.8}
\expandafter\def\csname y@sweep@30x5@DataDriven-all\endcsname{11.3}
\expandafter\def\csname e@sweep@30x5@DataDriven-all\endcsname{19.7}
\expandafter\def\csname q@sweep@30x5@DataDriven-all\endcsname{26.8}
\expandafter\def\csname r@sweep@60x5@DataDriven\endcsname{230.9}
\expandafter\def\csname p@sweep@60x5@DataDriven\endcsname{336.2}
\expandafter\def\csname y@sweep@60x5@DataDriven\endcsname{21.5}
\expandafter\def\csname e@sweep@60x5@DataDriven\endcsname{180.1}
\expandafter\def\csname q@sweep@60x5@DataDriven\endcsname{29.3}
\expandafter\def\csname r@sweep@60x5@DataDriven-all\endcsname{65.6}
\expandafter\def\csname p@sweep@60x5@DataDriven-all\endcsname{99.9}
\expandafter\def\csname y@sweep@60x5@DataDriven-all\endcsname{13.0}
\expandafter\def\csname e@sweep@60x5@DataDriven-all\endcsname{23.4}
\expandafter\def\csname q@sweep@60x5@DataDriven-all\endcsname{29.2}
\expandafter\def\csname r@sweep@100x5@DataDriven\endcsname{271.7}
\expandafter\def\csname p@sweep@100x5@DataDriven\endcsname{367.1}
\expandafter\def\csname y@sweep@100x5@DataDriven\endcsname{21.2}
\expandafter\def\csname e@sweep@100x5@DataDriven\endcsname{219.1}
\expandafter\def\csname q@sweep@100x5@DataDriven\endcsname{31.3}
\expandafter\def\csname r@sweep@100x5@DataDriven-all\endcsname{70.4}
\expandafter\def\csname p@sweep@100x5@DataDriven-all\endcsname{110.0}
\expandafter\def\csname y@sweep@100x5@DataDriven-all\endcsname{13.6}
\expandafter\def\csname e@sweep@100x5@DataDriven-all\endcsname{25.8}
\expandafter\def\csname q@sweep@100x5@DataDriven-all\endcsname{31.0}
\expandafter\def\csname r@sweep@150x5@DataDriven\endcsname{294.3}
\expandafter\def\csname p@sweep@150x5@DataDriven\endcsname{380.7}
\expandafter\def\csname y@sweep@150x5@DataDriven\endcsname{22.8}
\expandafter\def\csname e@sweep@150x5@DataDriven\endcsname{238.1}
\expandafter\def\csname q@sweep@150x5@DataDriven\endcsname{33.3}
\expandafter\def\csname r@sweep@150x5@DataDriven-all\endcsname{71.2}
\expandafter\def\csname p@sweep@150x5@DataDriven-all\endcsname{112.2}
\expandafter\def\csname y@sweep@150x5@DataDriven-all\endcsname{15.0}
\expandafter\def\csname e@sweep@150x5@DataDriven-all\endcsname{23.6}
\expandafter\def\csname q@sweep@150x5@DataDriven-all\endcsname{32.6}
\expandafter\def\csname r@sweep@250x5@DataDriven\endcsname{289.5}
\expandafter\def\csname p@sweep@250x5@DataDriven\endcsname{379.1}
\expandafter\def\csname y@sweep@250x5@DataDriven\endcsname{24.8}
\expandafter\def\csname e@sweep@250x5@DataDriven\endcsname{228.4}
\expandafter\def\csname q@sweep@250x5@DataDriven\endcsname{36.4}
\expandafter\def\csname r@sweep@250x5@DataDriven-all\endcsname{78.3}
\expandafter\def\csname p@sweep@250x5@DataDriven-all\endcsname{169.5}
\expandafter\def\csname y@sweep@250x5@DataDriven-all\endcsname{19.7}
\expandafter\def\csname e@sweep@250x5@DataDriven-all\endcsname{22.4}
\expandafter\def\csname q@sweep@250x5@DataDriven-all\endcsname{36.3}
\expandafter\def\csname r@sweep@340x5@DataDriven\endcsname{311.9}
\expandafter\def\csname p@sweep@340x5@DataDriven\endcsname{496.4}
\expandafter\def\csname y@sweep@340x5@DataDriven\endcsname{37.7}
\expandafter\def\csname e@sweep@340x5@DataDriven\endcsname{233.7}
\expandafter\def\csname q@sweep@340x5@DataDriven\endcsname{40.5}
\expandafter\def\csname r@sweep@340x5@DataDriven-all\endcsname{158.0}
\expandafter\def\csname p@sweep@340x5@DataDriven-all\endcsname{468.9}
\expandafter\def\csname y@sweep@340x5@DataDriven-all\endcsname{31.4}
\expandafter\def\csname e@sweep@340x5@DataDriven-all\endcsname{86.6}
\expandafter\def\csname q@sweep@340x5@DataDriven-all\endcsname{40.0}
\expandafter\def\csname r@sweep@30x5@CEM-v6\endcsname{29.7}
\expandafter\def\csname p@sweep@30x5@CEM-v6\endcsname{38.6}
\expandafter\def\csname y@sweep@30x5@CEM-v6\endcsname{0.2}
\expandafter\def\csname e@sweep@30x5@CEM-v6\endcsname{1.1}
\expandafter\def\csname q@sweep@30x5@CEM-v6\endcsname{28.4}
\expandafter\def\csname r@sweep@60x5@CEM-v6\endcsname{29.5}
\expandafter\def\csname p@sweep@60x5@CEM-v6\endcsname{37.8}
\expandafter\def\csname y@sweep@60x5@CEM-v6\endcsname{0.2}
\expandafter\def\csname e@sweep@60x5@CEM-v6\endcsname{0.9}
\expandafter\def\csname q@sweep@60x5@CEM-v6\endcsname{28.4}
\expandafter\def\csname r@sweep@100x5@CEM-v6\endcsname{30.2}
\expandafter\def\csname p@sweep@100x5@CEM-v6\endcsname{40.9}
\expandafter\def\csname y@sweep@100x5@CEM-v6\endcsname{0.2}
\expandafter\def\csname e@sweep@100x5@CEM-v6\endcsname{1.1}
\expandafter\def\csname q@sweep@100x5@CEM-v6\endcsname{28.8}
\expandafter\def\csname r@sweep@150x5@CEM-v6\endcsname{32.5}
\expandafter\def\csname p@sweep@150x5@CEM-v6\endcsname{45.1}
\expandafter\def\csname y@sweep@150x5@CEM-v6\endcsname{0.7}
\expandafter\def\csname e@sweep@150x5@CEM-v6\endcsname{1.2}
\expandafter\def\csname q@sweep@150x5@CEM-v6\endcsname{30.6}
\expandafter\def\csname r@sweep@250x5@CEM-v6\endcsname{38.0}
\expandafter\def\csname p@sweep@250x5@CEM-v6\endcsname{48.6}
\expandafter\def\csname y@sweep@250x5@CEM-v6\endcsname{0.0}
\expandafter\def\csname e@sweep@250x5@CEM-v6\endcsname{1.0}
\expandafter\def\csname q@sweep@250x5@CEM-v6\endcsname{37.0}
\expandafter\def\csname r@sweep@340x5@CEM-v6\endcsname{38.1}
\expandafter\def\csname p@sweep@340x5@CEM-v6\endcsname{49.1}
\expandafter\def\csname y@sweep@340x5@CEM-v6\endcsname{0.4}
\expandafter\def\csname e@sweep@340x5@CEM-v6\endcsname{1.8}
\expandafter\def\csname q@sweep@340x5@CEM-v6\endcsname{35.9}
\expandafter\def\csname r@preocc@60x5p30@Random\endcsname{49.2}
\expandafter\def\csname y@preocc@60x5p30@Random\endcsname{6.3}
\expandafter\def\csname e@preocc@60x5p30@Random\endcsname{6.6}
\expandafter\def\csname q@preocc@60x5p30@Random\endcsname{36.3}
\expandafter\def\csname r@preocc@60x5p30@Closest\endcsname{165.1}
\expandafter\def\csname y@preocc@60x5p30@Closest\endcsname{25.9}
\expandafter\def\csname e@preocc@60x5p30@Closest\endcsname{108.4}
\expandafter\def\csname q@preocc@60x5p30@Closest\endcsname{30.9}
\expandafter\def\csname r@preocc@60x5p30@Customized\endcsname{60.5}
\expandafter\def\csname y@preocc@60x5p30@Customized\endcsname{6.0}
\expandafter\def\csname e@preocc@60x5p30@Customized\endcsname{22.5}
\expandafter\def\csname q@preocc@60x5p30@Customized\endcsname{32.0}
\expandafter\def\csname r@preocc@100x5p30@Random\endcsname{53.2}
\expandafter\def\csname y@preocc@100x5p30@Random\endcsname{6.7}
\expandafter\def\csname e@preocc@100x5p30@Random\endcsname{10.0}
\expandafter\def\csname q@preocc@100x5p30@Random\endcsname{36.5}
\expandafter\def\csname r@preocc@100x5p30@Closest\endcsname{222.3}
\expandafter\def\csname y@preocc@100x5p30@Closest\endcsname{27.7}
\expandafter\def\csname e@preocc@100x5p30@Closest\endcsname{161.0}
\expandafter\def\csname q@preocc@100x5p30@Closest\endcsname{33.6}
\expandafter\def\csname r@preocc@100x5p30@Customized\endcsname{69.4}
\expandafter\def\csname y@preocc@100x5p30@Customized\endcsname{7.6}
\expandafter\def\csname e@preocc@100x5p30@Customized\endcsname{28.1}
\expandafter\def\csname q@preocc@100x5p30@Customized\endcsname{33.7}
\expandafter\def\csname r@preocc@60x5p50@Random\endcsname{49.6}
\expandafter\def\csname y@preocc@60x5p50@Random\endcsname{6.4}
\expandafter\def\csname e@preocc@60x5p50@Random\endcsname{6.9}
\expandafter\def\csname q@preocc@60x5p50@Random\endcsname{36.3}
\expandafter\def\csname r@preocc@60x5p50@Closest\endcsname{151.4}
\expandafter\def\csname y@preocc@60x5p50@Closest\endcsname{26.4}
\expandafter\def\csname e@preocc@60x5p50@Closest\endcsname{92.6}
\expandafter\def\csname q@preocc@60x5p50@Closest\endcsname{32.5}
\expandafter\def\csname r@preocc@60x5p50@Customized\endcsname{66.2}
\expandafter\def\csname y@preocc@60x5p50@Customized\endcsname{7.4}
\expandafter\def\csname e@preocc@60x5p50@Customized\endcsname{25.3}
\expandafter\def\csname q@preocc@60x5p50@Customized\endcsname{33.5}
\expandafter\def\csname r@preocc@100x5p50@Random\endcsname{53.9}
\expandafter\def\csname y@preocc@100x5p50@Random\endcsname{6.8}
\expandafter\def\csname e@preocc@100x5p50@Random\endcsname{10.4}
\expandafter\def\csname q@preocc@100x5p50@Random\endcsname{36.7}
\expandafter\def\csname r@preocc@100x5p50@Closest\endcsname{197.8}
\expandafter\def\csname y@preocc@100x5p50@Closest\endcsname{29.1}
\expandafter\def\csname e@preocc@100x5p50@Closest\endcsname{133.2}
\expandafter\def\csname q@preocc@100x5p50@Closest\endcsname{35.5}
\expandafter\def\csname r@preocc@100x5p50@Customized\endcsname{74.2}
\expandafter\def\csname y@preocc@100x5p50@Customized\endcsname{9.1}
\expandafter\def\csname e@preocc@100x5p50@Customized\endcsname{30.0}
\expandafter\def\csname q@preocc@100x5p50@Customized\endcsname{35.0}
\expandafter\def\csname r@preocc@60x5p70@Random\endcsname{48.3}
\expandafter\def\csname y@preocc@60x5p70@Random\endcsname{6.2}
\expandafter\def\csname e@preocc@60x5p70@Random\endcsname{5.5}
\expandafter\def\csname q@preocc@60x5p70@Random\endcsname{36.6}
\expandafter\def\csname r@preocc@60x5p70@Closest\endcsname{119.4}
\expandafter\def\csname y@preocc@60x5p70@Closest\endcsname{26.8}
\expandafter\def\csname e@preocc@60x5p70@Closest\endcsname{57.1}
\expandafter\def\csname q@preocc@60x5p70@Closest\endcsname{35.6}
\expandafter\def\csname r@preocc@60x5p70@Customized\endcsname{74.0}
\expandafter\def\csname y@preocc@60x5p70@Customized\endcsname{11.9}
\expandafter\def\csname e@preocc@60x5p70@Customized\endcsname{26.6}
\expandafter\def\csname q@preocc@60x5p70@Customized\endcsname{35.5}
\expandafter\def\csname r@preocc@100x5p70@Random\endcsname{53.8}
\expandafter\def\csname y@preocc@100x5p70@Random\endcsname{6.7}
\expandafter\def\csname e@preocc@100x5p70@Random\endcsname{10.3}
\expandafter\def\csname q@preocc@100x5p70@Random\endcsname{36.8}
\expandafter\def\csname r@preocc@100x5p70@Closest\endcsname{149.5}
\expandafter\def\csname y@preocc@100x5p70@Closest\endcsname{29.9}
\expandafter\def\csname e@preocc@100x5p70@Closest\endcsname{79.1}
\expandafter\def\csname q@preocc@100x5p70@Closest\endcsname{40.5}
\expandafter\def\csname r@preocc@100x5p70@Customized\endcsname{79.2}
\expandafter\def\csname y@preocc@100x5p70@Customized\endcsname{14.3}
\expandafter\def\csname e@preocc@100x5p70@Customized\endcsname{27.0}
\expandafter\def\csname q@preocc@100x5p70@Customized\endcsname{37.9}
\expandafter\def\csname r@preocc@60x5p30@CEM-MLP\endcsname{30.3}
\expandafter\def\csname p@preocc@60x5p30@CEM-MLP\endcsname{42.4}
\expandafter\def\csname y@preocc@60x5p30@CEM-MLP\endcsname{0.3}
\expandafter\def\csname e@preocc@60x5p30@CEM-MLP\endcsname{0.8}
\expandafter\def\csname q@preocc@60x5p30@CEM-MLP\endcsname{29.1}
\expandafter\def\csname r@preocc@100x5p30@CEM-MLP\endcsname{33.1}
\expandafter\def\csname p@preocc@100x5p30@CEM-MLP\endcsname{50.7}
\expandafter\def\csname y@preocc@100x5p30@CEM-MLP\endcsname{0.6}
\expandafter\def\csname e@preocc@100x5p30@CEM-MLP\endcsname{1.4}
\expandafter\def\csname q@preocc@100x5p30@CEM-MLP\endcsname{31.1}
\expandafter\def\csname r@preocc@60x5p50@CEM-MLP\endcsname{32.2}
\expandafter\def\csname p@preocc@60x5p50@CEM-MLP\endcsname{46.4}
\expandafter\def\csname y@preocc@60x5p50@CEM-MLP\endcsname{0.5}
\expandafter\def\csname e@preocc@60x5p50@CEM-MLP\endcsname{1.1}
\expandafter\def\csname q@preocc@60x5p50@CEM-MLP\endcsname{30.6}
\expandafter\def\csname r@preocc@100x5p50@CEM-MLP\endcsname{36.4}
\expandafter\def\csname p@preocc@100x5p50@CEM-MLP\endcsname{57.9}
\expandafter\def\csname y@preocc@100x5p50@CEM-MLP\endcsname{1.0}
\expandafter\def\csname e@preocc@100x5p50@CEM-MLP\endcsname{2.1}
\expandafter\def\csname q@preocc@100x5p50@CEM-MLP\endcsname{33.3}
\expandafter\def\csname r@preocc@60x5p70@CEM-MLP\endcsname{36.1}
\expandafter\def\csname p@preocc@60x5p70@CEM-MLP\endcsname{55.1}
\expandafter\def\csname y@preocc@60x5p70@CEM-MLP\endcsname{0.9}
\expandafter\def\csname e@preocc@60x5p70@CEM-MLP\endcsname{1.7}
\expandafter\def\csname q@preocc@60x5p70@CEM-MLP\endcsname{33.6}
\expandafter\def\csname r@preocc@100x5p70@CEM-MLP\endcsname{38.1}
\expandafter\def\csname p@preocc@100x5p70@CEM-MLP\endcsname{51.0}
\expandafter\def\csname y@preocc@100x5p70@CEM-MLP\endcsname{0.7}
\expandafter\def\csname e@preocc@100x5p70@CEM-MLP\endcsname{1.1}
\expandafter\def\csname q@preocc@100x5p70@CEM-MLP\endcsname{36.3}
\expandafter\def\csname r@preocc@60x5p30@CEM\endcsname{30.8}
\expandafter\def\csname p@preocc@60x5p30@CEM\endcsname{44.6}
\expandafter\def\csname y@preocc@60x5p30@CEM\endcsname{0.8}
\expandafter\def\csname e@preocc@60x5p30@CEM\endcsname{1.5}
\expandafter\def\csname q@preocc@60x5p30@CEM\endcsname{28.5}
\expandafter\def\csname r@preocc@100x5p30@CEM\endcsname{33.8}
\expandafter\def\csname p@preocc@100x5p30@CEM\endcsname{53.8}
\expandafter\def\csname y@preocc@100x5p30@CEM\endcsname{1.0}
\expandafter\def\csname e@preocc@100x5p30@CEM\endcsname{2.0}
\expandafter\def\csname q@preocc@100x5p30@CEM\endcsname{30.8}
\expandafter\def\csname r@preocc@60x5p50@CEM\endcsname{32.6}
\expandafter\def\csname p@preocc@60x5p50@CEM\endcsname{49.5}
\expandafter\def\csname y@preocc@60x5p50@CEM\endcsname{1.2}
\expandafter\def\csname e@preocc@60x5p50@CEM\endcsname{1.4}
\expandafter\def\csname q@preocc@60x5p50@CEM\endcsname{30.0}
\expandafter\def\csname r@preocc@100x5p50@CEM\endcsname{35.6}
\expandafter\def\csname p@preocc@100x5p50@CEM\endcsname{48.8}
\expandafter\def\csname y@preocc@100x5p50@CEM\endcsname{0.4}
\expandafter\def\csname e@preocc@100x5p50@CEM\endcsname{1.2}
\expandafter\def\csname q@preocc@100x5p50@CEM\endcsname{34.1}
\expandafter\def\csname r@preocc@60x5p70@CEM\endcsname{36.2}
\expandafter\def\csname p@preocc@60x5p70@CEM\endcsname{49.1}
\expandafter\def\csname y@preocc@60x5p70@CEM\endcsname{0.6}
\expandafter\def\csname e@preocc@60x5p70@CEM\endcsname{1.1}
\expandafter\def\csname q@preocc@60x5p70@CEM\endcsname{34.5}
\expandafter\def\csname r@preocc@100x5p70@CEM\endcsname{38.0}
\expandafter\def\csname p@preocc@100x5p70@CEM\endcsname{48.8}
\expandafter\def\csname y@preocc@100x5p70@CEM\endcsname{0.5}
\expandafter\def\csname e@preocc@100x5p70@CEM\endcsname{1.4}
\expandafter\def\csname q@preocc@100x5p70@CEM\endcsname{36.1}
\expandafter\def\csname r@preocc@60x5p30@CEM-FI\endcsname{32.4}
\expandafter\def\csname p@preocc@60x5p30@CEM-FI\endcsname{38.8}
\expandafter\def\csname y@preocc@60x5p30@CEM-FI\endcsname{0.0}
\expandafter\def\csname e@preocc@60x5p30@CEM-FI\endcsname{0.7}
\expandafter\def\csname q@preocc@60x5p30@CEM-FI\endcsname{31.7}
\expandafter\def\csname r@preocc@100x5p30@CEM-FI\endcsname{32.5}
\expandafter\def\csname p@preocc@100x5p30@CEM-FI\endcsname{39.9}
\expandafter\def\csname y@preocc@100x5p30@CEM-FI\endcsname{0.0}
\expandafter\def\csname e@preocc@100x5p30@CEM-FI\endcsname{0.9}
\expandafter\def\csname q@preocc@100x5p30@CEM-FI\endcsname{31.6}
\expandafter\def\csname r@preocc@60x5p50@CEM-FI\endcsname{32.4}
\expandafter\def\csname p@preocc@60x5p50@CEM-FI\endcsname{39.8}
\expandafter\def\csname y@preocc@60x5p50@CEM-FI\endcsname{0.1}
\expandafter\def\csname e@preocc@60x5p50@CEM-FI\endcsname{0.7}
\expandafter\def\csname q@preocc@60x5p50@CEM-FI\endcsname{31.6}
\expandafter\def\csname r@preocc@100x5p50@CEM-FI\endcsname{34.0}
\expandafter\def\csname p@preocc@100x5p50@CEM-FI\endcsname{43.2}
\expandafter\def\csname y@preocc@100x5p50@CEM-FI\endcsname{0.1}
\expandafter\def\csname e@preocc@100x5p50@CEM-FI\endcsname{0.9}
\expandafter\def\csname q@preocc@100x5p50@CEM-FI\endcsname{33.0}
\expandafter\def\csname r@preocc@60x5p70@CEM-FI\endcsname{34.3}
\expandafter\def\csname p@preocc@60x5p70@CEM-FI\endcsname{43.6}
\expandafter\def\csname y@preocc@60x5p70@CEM-FI\endcsname{0.1}
\expandafter\def\csname e@preocc@60x5p70@CEM-FI\endcsname{0.8}
\expandafter\def\csname q@preocc@60x5p70@CEM-FI\endcsname{33.4}
\expandafter\def\csname r@preocc@100x5p70@CEM-FI\endcsname{37.8}
\expandafter\def\csname p@preocc@100x5p70@CEM-FI\endcsname{48.2}
\expandafter\def\csname y@preocc@100x5p70@CEM-FI\endcsname{0.4}
\expandafter\def\csname e@preocc@100x5p70@CEM-FI\endcsname{1.1}
\expandafter\def\csname q@preocc@100x5p70@CEM-FI\endcsname{36.3}
\expandafter\def\csname r@preocc@60x5p30@CEM-full\endcsname{30.7}
\expandafter\def\csname p@preocc@60x5p30@CEM-full\endcsname{45.5}
\expandafter\def\csname y@preocc@60x5p30@CEM-full\endcsname{1.2}
\expandafter\def\csname e@preocc@60x5p30@CEM-full\endcsname{1.5}
\expandafter\def\csname q@preocc@60x5p30@CEM-full\endcsname{28.0}
\expandafter\def\csname r@preocc@100x5p30@CEM-full\endcsname{33.3}
\expandafter\def\csname p@preocc@100x5p30@CEM-full\endcsname{50.8}
\expandafter\def\csname y@preocc@100x5p30@CEM-full\endcsname{1.3}
\expandafter\def\csname e@preocc@100x5p30@CEM-full\endcsname{1.7}
\expandafter\def\csname q@preocc@100x5p30@CEM-full\endcsname{30.3}
\expandafter\def\csname r@preocc@60x5p50@CEM-full\endcsname{32.4}
\expandafter\def\csname p@preocc@60x5p50@CEM-full\endcsname{48.6}
\expandafter\def\csname y@preocc@60x5p50@CEM-full\endcsname{1.6}
\expandafter\def\csname e@preocc@60x5p50@CEM-full\endcsname{1.3}
\expandafter\def\csname q@preocc@60x5p50@CEM-full\endcsname{29.5}
\expandafter\def\csname r@preocc@100x5p50@CEM-full\endcsname{34.8}
\expandafter\def\csname p@preocc@100x5p50@CEM-full\endcsname{50.7}
\expandafter\def\csname y@preocc@100x5p50@CEM-full\endcsname{0.9}
\expandafter\def\csname e@preocc@100x5p50@CEM-full\endcsname{1.5}
\expandafter\def\csname q@preocc@100x5p50@CEM-full\endcsname{32.4}
\expandafter\def\csname r@preocc@60x5p70@CEM-full\endcsname{35.1}
\expandafter\def\csname p@preocc@60x5p70@CEM-full\endcsname{50.0}
\expandafter\def\csname y@preocc@60x5p70@CEM-full\endcsname{1.1}
\expandafter\def\csname e@preocc@60x5p70@CEM-full\endcsname{1.4}
\expandafter\def\csname q@preocc@60x5p70@CEM-full\endcsname{32.6}
\expandafter\def\csname r@preocc@100x5p70@CEM-full\endcsname{37.7}
\expandafter\def\csname p@preocc@100x5p70@CEM-full\endcsname{47.6}
\expandafter\def\csname y@preocc@100x5p70@CEM-full\endcsname{0.4}
\expandafter\def\csname e@preocc@100x5p70@CEM-full\endcsname{1.2}
\expandafter\def\csname q@preocc@100x5p70@CEM-full\endcsname{36.1}
\expandafter\def\csname r@preocc@60x5p30@DataDriven\endcsname{186.3}
\expandafter\def\csname p@preocc@60x5p30@DataDriven\endcsname{256.9}
\expandafter\def\csname y@preocc@60x5p30@DataDriven\endcsname{19.8}
\expandafter\def\csname e@preocc@60x5p30@DataDriven\endcsname{135.9}
\expandafter\def\csname q@preocc@60x5p30@DataDriven\endcsname{30.6}
\expandafter\def\csname r@preocc@60x5p30@DataDriven-all\endcsname{57.2}
\expandafter\def\csname p@preocc@60x5p30@DataDriven-all\endcsname{88.2}
\expandafter\def\csname y@preocc@60x5p30@DataDriven-all\endcsname{12.2}
\expandafter\def\csname e@preocc@60x5p30@DataDriven-all\endcsname{15.0}
\expandafter\def\csname q@preocc@60x5p30@DataDriven-all\endcsname{30.0}
\expandafter\def\csname r@preocc@100x5p30@DataDriven\endcsname{205.8}
\expandafter\def\csname p@preocc@100x5p30@DataDriven\endcsname{272.7}
\expandafter\def\csname y@preocc@100x5p30@DataDriven\endcsname{20.4}
\expandafter\def\csname e@preocc@100x5p30@DataDriven\endcsname{152.4}
\expandafter\def\csname q@preocc@100x5p30@DataDriven\endcsname{33.0}
\expandafter\def\csname r@preocc@100x5p30@DataDriven-all\endcsname{62.7}
\expandafter\def\csname p@preocc@100x5p30@DataDriven-all\endcsname{101.1}
\expandafter\def\csname y@preocc@100x5p30@DataDriven-all\endcsname{13.8}
\expandafter\def\csname e@preocc@100x5p30@DataDriven-all\endcsname{16.6}
\expandafter\def\csname q@preocc@100x5p30@DataDriven-all\endcsname{32.2}
\expandafter\def\csname r@preocc@60x5p50@DataDriven\endcsname{138.6}
\expandafter\def\csname p@preocc@60x5p50@DataDriven\endcsname{191.7}
\expandafter\def\csname y@preocc@60x5p50@DataDriven\endcsname{18.0}
\expandafter\def\csname e@preocc@60x5p50@DataDriven\endcsname{88.6}
\expandafter\def\csname q@preocc@60x5p50@DataDriven\endcsname{31.9}
\expandafter\def\csname r@preocc@60x5p50@DataDriven-all\endcsname{55.9}
\expandafter\def\csname p@preocc@60x5p50@DataDriven-all\endcsname{86.8}
\expandafter\def\csname y@preocc@60x5p50@DataDriven-all\endcsname{11.5}
\expandafter\def\csname e@preocc@60x5p50@DataDriven-all\endcsname{13.4}
\expandafter\def\csname q@preocc@60x5p50@DataDriven-all\endcsname{31.0}
\expandafter\def\csname r@preocc@100x5p50@DataDriven\endcsname{146.6}
\expandafter\def\csname p@preocc@100x5p50@DataDriven\endcsname{199.4}
\expandafter\def\csname y@preocc@100x5p50@DataDriven\endcsname{19.6}
\expandafter\def\csname e@preocc@100x5p50@DataDriven\endcsname{92.3}
\expandafter\def\csname q@preocc@100x5p50@DataDriven\endcsname{34.7}
\expandafter\def\csname r@preocc@100x5p50@DataDriven-all\endcsname{58.6}
\expandafter\def\csname p@preocc@100x5p50@DataDriven-all\endcsname{92.6}
\expandafter\def\csname y@preocc@100x5p50@DataDriven-all\endcsname{12.8}
\expandafter\def\csname e@preocc@100x5p50@DataDriven-all\endcsname{12.0}
\expandafter\def\csname q@preocc@100x5p50@DataDriven-all\endcsname{33.9}
\expandafter\def\csname r@preocc@60x5p70@DataDriven\endcsname{84.6}
\expandafter\def\csname p@preocc@60x5p70@DataDriven\endcsname{124.9}
\expandafter\def\csname y@preocc@60x5p70@DataDriven\endcsname{15.9}
\expandafter\def\csname e@preocc@60x5p70@DataDriven\endcsname{34.7}
\expandafter\def\csname q@preocc@60x5p70@DataDriven\endcsname{34.1}
\expandafter\def\csname r@preocc@60x5p70@DataDriven-all\endcsname{49.7}
\expandafter\def\csname p@preocc@60x5p70@DataDriven-all\endcsname{77.6}
\expandafter\def\csname y@preocc@60x5p70@DataDriven-all\endcsname{10.0}
\expandafter\def\csname e@preocc@60x5p70@DataDriven-all\endcsname{6.3}
\expandafter\def\csname q@preocc@60x5p70@DataDriven-all\endcsname{33.5}
\expandafter\def\csname r@preocc@100x5p70@DataDriven\endcsname{94.0}
\expandafter\def\csname p@preocc@100x5p70@DataDriven\endcsname{153.3}
\expandafter\def\csname y@preocc@100x5p70@DataDriven\endcsname{21.2}
\expandafter\def\csname e@preocc@100x5p70@DataDriven\endcsname{34.3}
\expandafter\def\csname q@preocc@100x5p70@DataDriven\endcsname{38.5}
\expandafter\def\csname r@preocc@100x5p70@DataDriven-all\endcsname{71.2}
\expandafter\def\csname p@preocc@100x5p70@DataDriven-all\endcsname{144.7}
\expandafter\def\csname y@preocc@100x5p70@DataDriven-all\endcsname{19.7}
\expandafter\def\csname e@preocc@100x5p70@DataDriven-all\endcsname{13.2}
\expandafter\def\csname q@preocc@100x5p70@DataDriven-all\endcsname{38.3}
\expandafter\def\csname r@preocc@60x5p30@CEM-v6\endcsname{29.9}
\expandafter\def\csname p@preocc@60x5p30@CEM-v6\endcsname{38.3}
\expandafter\def\csname y@preocc@60x5p30@CEM-v6\endcsname{0.3}
\expandafter\def\csname e@preocc@60x5p30@CEM-v6\endcsname{0.9}
\expandafter\def\csname q@preocc@60x5p30@CEM-v6\endcsname{28.7}
\expandafter\def\csname r@preocc@100x5p30@CEM-v6\endcsname{32.5}
\expandafter\def\csname p@preocc@100x5p30@CEM-v6\endcsname{45.0}
\expandafter\def\csname y@preocc@100x5p30@CEM-v6\endcsname{0.6}
\expandafter\def\csname e@preocc@100x5p30@CEM-v6\endcsname{1.3}
\expandafter\def\csname q@preocc@100x5p30@CEM-v6\endcsname{30.5}
\expandafter\def\csname r@preocc@60x5p50@CEM-v6\endcsname{31.5}
\expandafter\def\csname p@preocc@60x5p50@CEM-v6\endcsname{43.6}
\expandafter\def\csname y@preocc@60x5p50@CEM-v6\endcsname{0.8}
\expandafter\def\csname e@preocc@60x5p50@CEM-v6\endcsname{1.1}
\expandafter\def\csname q@preocc@60x5p50@CEM-v6\endcsname{29.6}
\expandafter\def\csname r@preocc@100x5p50@CEM-v6\endcsname{35.6}
\expandafter\def\csname p@preocc@100x5p50@CEM-v6\endcsname{47.6}
\expandafter\def\csname y@preocc@100x5p50@CEM-v6\endcsname{0.2}
\expandafter\def\csname e@preocc@100x5p50@CEM-v6\endcsname{1.0}
\expandafter\def\csname q@preocc@100x5p50@CEM-v6\endcsname{34.3}
\expandafter\def\csname r@preocc@60x5p70@CEM-v6\endcsname{35.6}
\expandafter\def\csname p@preocc@60x5p70@CEM-v6\endcsname{47.5}
\expandafter\def\csname y@preocc@60x5p70@CEM-v6\endcsname{0.3}
\expandafter\def\csname e@preocc@60x5p70@CEM-v6\endcsname{0.9}
\expandafter\def\csname q@preocc@60x5p70@CEM-v6\endcsname{34.4}
\expandafter\def\csname r@preocc@100x5p70@CEM-v6\endcsname{37.8}
\expandafter\def\csname p@preocc@100x5p70@CEM-v6\endcsname{48.3}
\expandafter\def\csname y@preocc@100x5p70@CEM-v6\endcsname{0.4}
\expandafter\def\csname e@preocc@100x5p70@CEM-v6\endcsname{1.3}
\expandafter\def\csname q@preocc@100x5p70@CEM-v6\endcsname{36.1}
\expandafter\def\csname r@abl@30x16@abl-noI\endcsname{34.6}
\expandafter\def\csname p@abl@30x16@abl-noI\endcsname{56.6}
\expandafter\def\csname y@abl@30x16@abl-noI\endcsname{6.2}
\expandafter\def\csname e@abl@30x16@abl-noI\endcsname{3.2}
\expandafter\def\csname q@abl@30x16@abl-noI\endcsname{25.2}
\expandafter\def\csname r@abl@30x4@abl-noI\endcsname{126.4}
\expandafter\def\csname p@abl@30x4@abl-noI\endcsname{198.3}
\expandafter\def\csname y@abl@30x4@abl-noI\endcsname{15.9}
\expandafter\def\csname e@abl@30x4@abl-noI\endcsname{84.6}
\expandafter\def\csname q@abl@30x4@abl-noI\endcsname{25.9}
\expandafter\def\csname r@abl@60x8@abl-noI\endcsname{94.0}
\expandafter\def\csname p@abl@60x8@abl-noI\endcsname{166.6}
\expandafter\def\csname y@abl@60x8@abl-noI\endcsname{24.4}
\expandafter\def\csname e@abl@60x8@abl-noI\endcsname{39.8}
\expandafter\def\csname q@abl@60x8@abl-noI\endcsname{29.8}
\expandafter\def\csname r@abl@125x4@abl-noI\endcsname{464.1}
\expandafter\def\csname p@abl@125x4@abl-noI\endcsname{905.3}
\expandafter\def\csname y@abl@125x4@abl-noI\endcsname{49.1}
\expandafter\def\csname e@abl@125x4@abl-noI\endcsname{375.2}
\expandafter\def\csname q@abl@125x4@abl-noI\endcsname{39.9}
\expandafter\def\csname r@abl@125x12@abl-noI\endcsname{83.4}
\expandafter\def\csname p@abl@125x12@abl-noI\endcsname{166.6}
\expandafter\def\csname y@abl@125x12@abl-noI\endcsname{31.0}
\expandafter\def\csname e@abl@125x12@abl-noI\endcsname{16.0}
\expandafter\def\csname q@abl@125x12@abl-noI\endcsname{36.4}
\expandafter\def\csname r@abl@30x16@abl-noBin\endcsname{40.2}
\expandafter\def\csname p@abl@30x16@abl-noBin\endcsname{45.5}
\expandafter\def\csname y@abl@30x16@abl-noBin\endcsname{0.4}
\expandafter\def\csname e@abl@30x16@abl-noBin\endcsname{0.2}
\expandafter\def\csname q@abl@30x16@abl-noBin\endcsname{39.7}
\expandafter\def\csname r@abl@30x4@abl-noBin\endcsname{42.9}
\expandafter\def\csname p@abl@30x4@abl-noBin\endcsname{57.8}
\expandafter\def\csname y@abl@30x4@abl-noBin\endcsname{2.6}
\expandafter\def\csname e@abl@30x4@abl-noBin\endcsname{2.3}
\expandafter\def\csname q@abl@30x4@abl-noBin\endcsname{37.9}
\expandafter\def\csname r@abl@60x8@abl-noBin\endcsname{39.7}
\expandafter\def\csname p@abl@60x8@abl-noBin\endcsname{52.4}
\expandafter\def\csname y@abl@60x8@abl-noBin\endcsname{1.7}
\expandafter\def\csname e@abl@60x8@abl-noBin\endcsname{0.4}
\expandafter\def\csname q@abl@60x8@abl-noBin\endcsname{37.7}
\expandafter\def\csname r@abl@125x4@abl-noBin\endcsname{71.9}
\expandafter\def\csname p@abl@125x4@abl-noBin\endcsname{149.2}
\expandafter\def\csname y@abl@125x4@abl-noBin\endcsname{6.3}
\expandafter\def\csname e@abl@125x4@abl-noBin\endcsname{32.3}
\expandafter\def\csname q@abl@125x4@abl-noBin\endcsname{33.3}
\expandafter\def\csname r@abl@125x12@abl-noBin\endcsname{35.4}
\expandafter\def\csname p@abl@125x12@abl-noBin\endcsname{49.1}
\expandafter\def\csname y@abl@125x12@abl-noBin\endcsname{1.7}
\expandafter\def\csname e@abl@125x12@abl-noBin\endcsname{1.2}
\expandafter\def\csname q@abl@125x12@abl-noBin\endcsname{32.5}
\expandafter\def\csname r@abl@30x16@abl-noZ\endcsname{28.1}
\expandafter\def\csname p@abl@30x16@abl-noZ\endcsname{32.0}
\expandafter\def\csname y@abl@30x16@abl-noZ\endcsname{0.0}
\expandafter\def\csname e@abl@30x16@abl-noZ\endcsname{0.2}
\expandafter\def\csname q@abl@30x16@abl-noZ\endcsname{27.9}
\expandafter\def\csname r@abl@30x4@abl-noZ\endcsname{37.4}
\expandafter\def\csname p@abl@30x4@abl-noZ\endcsname{59.1}
\expandafter\def\csname y@abl@30x4@abl-noZ\endcsname{2.4}
\expandafter\def\csname e@abl@30x4@abl-noZ\endcsname{6.9}
\expandafter\def\csname q@abl@30x4@abl-noZ\endcsname{28.1}
\expandafter\def\csname r@abl@60x8@abl-noZ\endcsname{30.9}
\expandafter\def\csname p@abl@60x8@abl-noZ\endcsname{48.6}
\expandafter\def\csname y@abl@60x8@abl-noZ\endcsname{1.5}
\expandafter\def\csname e@abl@60x8@abl-noZ\endcsname{1.5}
\expandafter\def\csname q@abl@60x8@abl-noZ\endcsname{27.8}
\expandafter\def\csname r@abl@125x4@abl-noZ\endcsname{47.9}
\expandafter\def\csname p@abl@125x4@abl-noZ\endcsname{92.1}
\expandafter\def\csname y@abl@125x4@abl-noZ\endcsname{2.1}
\expandafter\def\csname e@abl@125x4@abl-noZ\endcsname{12.8}
\expandafter\def\csname q@abl@125x4@abl-noZ\endcsname{33.0}
\expandafter\def\csname r@abl@125x12@abl-noZ\endcsname{34.3}
\expandafter\def\csname p@abl@125x12@abl-noZ\endcsname{45.8}
\expandafter\def\csname y@abl@125x12@abl-noZ\endcsname{0.9}
\expandafter\def\csname e@abl@125x12@abl-noZ\endcsname{1.0}
\expandafter\def\csname q@abl@125x12@abl-noZ\endcsname{32.5}
\expandafter\def\csname r@abl@30x16@abl-noD\endcsname{36.3}
\expandafter\def\csname p@abl@30x16@abl-noD\endcsname{41.5}
\expandafter\def\csname y@abl@30x16@abl-noD\endcsname{0.0}
\expandafter\def\csname e@abl@30x16@abl-noD\endcsname{0.2}
\expandafter\def\csname q@abl@30x16@abl-noD\endcsname{36.2}
\expandafter\def\csname r@abl@30x4@abl-noD\endcsname{33.7}
\expandafter\def\csname p@abl@30x4@abl-noD\endcsname{48.7}
\expandafter\def\csname y@abl@30x4@abl-noD\endcsname{0.6}
\expandafter\def\csname e@abl@30x4@abl-noD\endcsname{2.7}
\expandafter\def\csname q@abl@30x4@abl-noD\endcsname{30.4}
\expandafter\def\csname r@abl@60x8@abl-noD\endcsname{32.5}
\expandafter\def\csname p@abl@60x8@abl-noD\endcsname{42.0}
\expandafter\def\csname y@abl@60x8@abl-noD\endcsname{0.1}
\expandafter\def\csname e@abl@60x8@abl-noD\endcsname{0.5}
\expandafter\def\csname q@abl@60x8@abl-noD\endcsname{31.9}
\expandafter\def\csname r@abl@125x4@abl-noD\endcsname{57.8}
\expandafter\def\csname p@abl@125x4@abl-noD\endcsname{127.0}
\expandafter\def\csname y@abl@125x4@abl-noD\endcsname{6.2}
\expandafter\def\csname e@abl@125x4@abl-noD\endcsname{18.2}
\expandafter\def\csname q@abl@125x4@abl-noD\endcsname{33.4}
\expandafter\def\csname r@abl@125x12@abl-noD\endcsname{33.8}
\expandafter\def\csname p@abl@125x12@abl-noD\endcsname{45.3}
\expandafter\def\csname y@abl@125x12@abl-noD\endcsname{0.6}
\expandafter\def\csname e@abl@125x12@abl-noD\endcsname{0.7}
\expandafter\def\csname q@abl@125x12@abl-noD\endcsname{32.4}
\expandafter\def\csname r@abl@30x16@abl-noT\endcsname{27.0}
\expandafter\def\csname p@abl@30x16@abl-noT\endcsname{32.4}
\expandafter\def\csname y@abl@30x16@abl-noT\endcsname{0.2}
\expandafter\def\csname e@abl@30x16@abl-noT\endcsname{0.3}
\expandafter\def\csname q@abl@30x16@abl-noT\endcsname{26.5}
\expandafter\def\csname r@abl@30x4@abl-noT\endcsname{33.8}
\expandafter\def\csname p@abl@30x4@abl-noT\endcsname{51.3}
\expandafter\def\csname y@abl@30x4@abl-noT\endcsname{1.6}
\expandafter\def\csname e@abl@30x4@abl-noT\endcsname{5.1}
\expandafter\def\csname q@abl@30x4@abl-noT\endcsname{27.1}
\expandafter\def\csname r@abl@60x8@abl-noT\endcsname{30.9}
\expandafter\def\csname p@abl@60x8@abl-noT\endcsname{40.2}
\expandafter\def\csname y@abl@60x8@abl-noT\endcsname{0.5}
\expandafter\def\csname e@abl@60x8@abl-noT\endcsname{0.8}
\expandafter\def\csname q@abl@60x8@abl-noT\endcsname{29.6}
\expandafter\def\csname r@abl@125x4@abl-noT\endcsname{49.1}
\expandafter\def\csname p@abl@125x4@abl-noT\endcsname{96.7}
\expandafter\def\csname y@abl@125x4@abl-noT\endcsname{3.0}
\expandafter\def\csname e@abl@125x4@abl-noT\endcsname{13.0}
\expandafter\def\csname q@abl@125x4@abl-noT\endcsname{33.1}
\expandafter\def\csname r@abl@125x12@abl-noT\endcsname{33.6}
\expandafter\def\csname p@abl@125x12@abl-noT\endcsname{43.7}
\expandafter\def\csname y@abl@125x12@abl-noT\endcsname{0.5}
\expandafter\def\csname e@abl@125x12@abl-noT\endcsname{0.6}
\expandafter\def\csname q@abl@125x12@abl-noT\endcsname{32.4}
\expandafter\def\csname r@abl@30x16@abl-noGate\endcsname{28.6}
\expandafter\def\csname p@abl@30x16@abl-noGate\endcsname{33.5}
\expandafter\def\csname y@abl@30x16@abl-noGate\endcsname{0.3}
\expandafter\def\csname e@abl@30x16@abl-noGate\endcsname{0.2}
\expandafter\def\csname q@abl@30x16@abl-noGate\endcsname{28.1}
\expandafter\def\csname r@abl@30x4@abl-noGate\endcsname{34.0}
\expandafter\def\csname p@abl@30x4@abl-noGate\endcsname{55.1}
\expandafter\def\csname y@abl@30x4@abl-noGate\endcsname{2.9}
\expandafter\def\csname e@abl@30x4@abl-noGate\endcsname{4.0}
\expandafter\def\csname q@abl@30x4@abl-noGate\endcsname{27.1}
\expandafter\def\csname r@abl@60x8@abl-noGate\endcsname{30.6}
\expandafter\def\csname p@abl@60x8@abl-noGate\endcsname{43.7}
\expandafter\def\csname y@abl@60x8@abl-noGate\endcsname{0.9}
\expandafter\def\csname e@abl@60x8@abl-noGate\endcsname{1.2}
\expandafter\def\csname q@abl@60x8@abl-noGate\endcsname{28.6}
\expandafter\def\csname r@abl@125x4@abl-noGate\endcsname{56.0}
\expandafter\def\csname p@abl@125x4@abl-noGate\endcsname{132.8}
\expandafter\def\csname y@abl@125x4@abl-noGate\endcsname{3.8}
\expandafter\def\csname e@abl@125x4@abl-noGate\endcsname{19.1}
\expandafter\def\csname q@abl@125x4@abl-noGate\endcsname{33.1}
\expandafter\def\csname r@abl@125x12@abl-noGate\endcsname{34.3}
\expandafter\def\csname p@abl@125x12@abl-noGate\endcsname{46.0}
\expandafter\def\csname y@abl@125x12@abl-noGate\endcsname{0.9}
\expandafter\def\csname e@abl@125x12@abl-noGate\endcsname{0.9}
\expandafter\def\csname q@abl@125x12@abl-noGate\endcsname{32.5}
\expandafter\def\csname r@abl@30x16@abl-noL2\endcsname{38.3}
\expandafter\def\csname p@abl@30x16@abl-noL2\endcsname{44.0}
\expandafter\def\csname y@abl@30x16@abl-noL2\endcsname{0.0}
\expandafter\def\csname e@abl@30x16@abl-noL2\endcsname{0.2}
\expandafter\def\csname q@abl@30x16@abl-noL2\endcsname{38.2}
\expandafter\def\csname r@abl@30x4@abl-noL2\endcsname{34.7}
\expandafter\def\csname p@abl@30x4@abl-noL2\endcsname{47.7}
\expandafter\def\csname y@abl@30x4@abl-noL2\endcsname{0.4}
\expandafter\def\csname e@abl@30x4@abl-noL2\endcsname{2.6}
\expandafter\def\csname q@abl@30x4@abl-noL2\endcsname{31.7}
\expandafter\def\csname r@abl@60x8@abl-noL2\endcsname{33.7}
\expandafter\def\csname p@abl@60x8@abl-noL2\endcsname{43.4}
\expandafter\def\csname y@abl@60x8@abl-noL2\endcsname{0.1}
\expandafter\def\csname e@abl@60x8@abl-noL2\endcsname{0.4}
\expandafter\def\csname q@abl@60x8@abl-noL2\endcsname{33.2}
\expandafter\def\csname r@abl@125x4@abl-noL2\endcsname{46.6}
\expandafter\def\csname p@abl@125x4@abl-noL2\endcsname{87.9}
\expandafter\def\csname y@abl@125x4@abl-noL2\endcsname{2.2}
\expandafter\def\csname e@abl@125x4@abl-noL2\endcsname{11.4}
\expandafter\def\csname q@abl@125x4@abl-noL2\endcsname{33.0}
\expandafter\def\csname r@abl@125x12@abl-noL2\endcsname{33.2}
\expandafter\def\csname p@abl@125x12@abl-noL2\endcsname{43.0}
\expandafter\def\csname y@abl@125x12@abl-noL2\endcsname{0.3}
\expandafter\def\csname e@abl@125x12@abl-noL2\endcsname{0.5}
\expandafter\def\csname q@abl@125x12@abl-noL2\endcsname{32.4}
\expandafter\def\csname r@nrem@30x4@CEM-nrem0\endcsname{35.9}
\expandafter\def\csname p@nrem@30x4@CEM-nrem0\endcsname{55.4}
\expandafter\def\csname y@nrem@30x4@CEM-nrem0\endcsname{2.9}
\expandafter\def\csname e@nrem@30x4@CEM-nrem0\endcsname{5.2}
\expandafter\def\csname q@nrem@30x4@CEM-nrem0\endcsname{27.7}
\expandafter\def\csname r@nrem@30x4@CEM-nrem0.5\endcsname{35.6}
\expandafter\def\csname p@nrem@30x4@CEM-nrem0.5\endcsname{54.1}
\expandafter\def\csname y@nrem@30x4@CEM-nrem0.5\endcsname{2.3}
\expandafter\def\csname e@nrem@30x4@CEM-nrem0.5\endcsname{5.5}
\expandafter\def\csname q@nrem@30x4@CEM-nrem0.5\endcsname{27.9}
\expandafter\def\csname r@nrem@30x4@CEM-nrem0.8\endcsname{35.5}
\expandafter\def\csname p@nrem@30x4@CEM-nrem0.8\endcsname{57.2}
\expandafter\def\csname y@nrem@30x4@CEM-nrem0.8\endcsname{2.4}
\expandafter\def\csname e@nrem@30x4@CEM-nrem0.8\endcsname{5.1}
\expandafter\def\csname q@nrem@30x4@CEM-nrem0.8\endcsname{28.0}
\expandafter\def\csname r@nrem@30x4@CEM-nrem1.2\endcsname{37.1}
\expandafter\def\csname p@nrem@30x4@CEM-nrem1.2\endcsname{56.5}
\expandafter\def\csname y@nrem@30x4@CEM-nrem1.2\endcsname{1.7}
\expandafter\def\csname e@nrem@30x4@CEM-nrem1.2\endcsname{6.7}
\expandafter\def\csname q@nrem@30x4@CEM-nrem1.2\endcsname{28.7}
\expandafter\def\csname r@nrem@30x4@CEM-nrem1.5\endcsname{34.4}
\expandafter\def\csname p@nrem@30x4@CEM-nrem1.5\endcsname{52.0}
\expandafter\def\csname y@nrem@30x4@CEM-nrem1.5\endcsname{1.4}
\expandafter\def\csname e@nrem@30x4@CEM-nrem1.5\endcsname{4.7}
\expandafter\def\csname q@nrem@30x4@CEM-nrem1.5\endcsname{28.3}
\expandafter\def\csname r@nrem@30x4@CEM-nrem2\endcsname{34.3}
\expandafter\def\csname p@nrem@30x4@CEM-nrem2\endcsname{51.0}
\expandafter\def\csname y@nrem@30x4@CEM-nrem2\endcsname{1.2}
\expandafter\def\csname e@nrem@30x4@CEM-nrem2\endcsname{3.3}
\expandafter\def\csname q@nrem@30x4@CEM-nrem2\endcsname{29.8}
\expandafter\def\csname r@nrem@30x8@CEM-nrem0\endcsname{27.8}
\expandafter\def\csname p@nrem@30x8@CEM-nrem0\endcsname{36.9}
\expandafter\def\csname y@nrem@30x8@CEM-nrem0\endcsname{0.7}
\expandafter\def\csname e@nrem@30x8@CEM-nrem0\endcsname{0.8}
\expandafter\def\csname q@nrem@30x8@CEM-nrem0\endcsname{26.3}
\expandafter\def\csname r@nrem@30x8@CEM-nrem0.5\endcsname{28.2}
\expandafter\def\csname p@nrem@30x8@CEM-nrem0.5\endcsname{38.2}
\expandafter\def\csname y@nrem@30x8@CEM-nrem0.5\endcsname{0.9}
\expandafter\def\csname e@nrem@30x8@CEM-nrem0.5\endcsname{0.8}
\expandafter\def\csname q@nrem@30x8@CEM-nrem0.5\endcsname{26.5}
\expandafter\def\csname r@nrem@30x8@CEM-nrem0.8\endcsname{27.9}
\expandafter\def\csname p@nrem@30x8@CEM-nrem0.8\endcsname{36.6}
\expandafter\def\csname y@nrem@30x8@CEM-nrem0.8\endcsname{0.8}
\expandafter\def\csname e@nrem@30x8@CEM-nrem0.8\endcsname{0.8}
\expandafter\def\csname q@nrem@30x8@CEM-nrem0.8\endcsname{26.3}
\expandafter\def\csname r@nrem@30x8@CEM-nrem1.2\endcsname{28.2}
\expandafter\def\csname p@nrem@30x8@CEM-nrem1.2\endcsname{37.0}
\expandafter\def\csname y@nrem@30x8@CEM-nrem1.2\endcsname{0.6}
\expandafter\def\csname e@nrem@30x8@CEM-nrem1.2\endcsname{0.9}
\expandafter\def\csname q@nrem@30x8@CEM-nrem1.2\endcsname{26.7}
\expandafter\def\csname r@nrem@30x8@CEM-nrem1.5\endcsname{28.8}
\expandafter\def\csname p@nrem@30x8@CEM-nrem1.5\endcsname{38.5}
\expandafter\def\csname y@nrem@30x8@CEM-nrem1.5\endcsname{0.6}
\expandafter\def\csname e@nrem@30x8@CEM-nrem1.5\endcsname{0.9}
\expandafter\def\csname q@nrem@30x8@CEM-nrem1.5\endcsname{27.3}
\expandafter\def\csname r@nrem@30x8@CEM-nrem2\endcsname{30.1}
\expandafter\def\csname p@nrem@30x8@CEM-nrem2\endcsname{40.7}
\expandafter\def\csname y@nrem@30x8@CEM-nrem2\endcsname{0.6}
\expandafter\def\csname e@nrem@30x8@CEM-nrem2\endcsname{0.5}
\expandafter\def\csname q@nrem@30x8@CEM-nrem2\endcsname{28.9}
\expandafter\def\csname r@nrem@30x12@CEM-nrem0\endcsname{27.2}
\expandafter\def\csname p@nrem@30x12@CEM-nrem0\endcsname{32.3}
\expandafter\def\csname y@nrem@30x12@CEM-nrem0\endcsname{0.2}
\expandafter\def\csname e@nrem@30x12@CEM-nrem0\endcsname{0.3}
\expandafter\def\csname q@nrem@30x12@CEM-nrem0\endcsname{26.7}
\expandafter\def\csname r@nrem@30x12@CEM-nrem0.5\endcsname{27.4}
\expandafter\def\csname p@nrem@30x12@CEM-nrem0.5\endcsname{33.0}
\expandafter\def\csname y@nrem@30x12@CEM-nrem0.5\endcsname{0.2}
\expandafter\def\csname e@nrem@30x12@CEM-nrem0.5\endcsname{0.3}
\expandafter\def\csname q@nrem@30x12@CEM-nrem0.5\endcsname{26.8}
\expandafter\def\csname r@nrem@30x12@CEM-nrem0.8\endcsname{27.4}
\expandafter\def\csname p@nrem@30x12@CEM-nrem0.8\endcsname{32.7}
\expandafter\def\csname y@nrem@30x12@CEM-nrem0.8\endcsname{0.3}
\expandafter\def\csname e@nrem@30x12@CEM-nrem0.8\endcsname{0.4}
\expandafter\def\csname q@nrem@30x12@CEM-nrem0.8\endcsname{26.8}
\expandafter\def\csname r@nrem@30x12@CEM-nrem1.2\endcsname{27.5}
\expandafter\def\csname p@nrem@30x12@CEM-nrem1.2\endcsname{33.2}
\expandafter\def\csname y@nrem@30x12@CEM-nrem1.2\endcsname{0.2}
\expandafter\def\csname e@nrem@30x12@CEM-nrem1.2\endcsname{0.3}
\expandafter\def\csname q@nrem@30x12@CEM-nrem1.2\endcsname{27.0}
\expandafter\def\csname r@nrem@30x12@CEM-nrem1.5\endcsname{27.9}
\expandafter\def\csname p@nrem@30x12@CEM-nrem1.5\endcsname{33.5}
\expandafter\def\csname y@nrem@30x12@CEM-nrem1.5\endcsname{0.1}
\expandafter\def\csname e@nrem@30x12@CEM-nrem1.5\endcsname{0.4}
\expandafter\def\csname q@nrem@30x12@CEM-nrem1.5\endcsname{27.5}
\expandafter\def\csname r@nrem@30x12@CEM-nrem2\endcsname{29.6}
\expandafter\def\csname p@nrem@30x12@CEM-nrem2\endcsname{38.1}
\expandafter\def\csname y@nrem@30x12@CEM-nrem2\endcsname{0.1}
\expandafter\def\csname e@nrem@30x12@CEM-nrem2\endcsname{0.2}
\expandafter\def\csname q@nrem@30x12@CEM-nrem2\endcsname{29.2}
\expandafter\def\csname r@nrem@30x16@CEM-nrem0\endcsname{27.5}
\expandafter\def\csname p@nrem@30x16@CEM-nrem0\endcsname{32.3}
\expandafter\def\csname y@nrem@30x16@CEM-nrem0\endcsname{0.2}
\expandafter\def\csname e@nrem@30x16@CEM-nrem0\endcsname{0.2}
\expandafter\def\csname q@nrem@30x16@CEM-nrem0\endcsname{27.1}
\expandafter\def\csname r@nrem@30x16@CEM-nrem0.5\endcsname{27.3}
\expandafter\def\csname p@nrem@30x16@CEM-nrem0.5\endcsname{30.8}
\expandafter\def\csname y@nrem@30x16@CEM-nrem0.5\endcsname{0.0}
\expandafter\def\csname e@nrem@30x16@CEM-nrem0.5\endcsname{0.2}
\expandafter\def\csname q@nrem@30x16@CEM-nrem0.5\endcsname{27.1}
\expandafter\def\csname r@nrem@30x16@CEM-nrem0.8\endcsname{27.5}
\expandafter\def\csname p@nrem@30x16@CEM-nrem0.8\endcsname{31.3}
\expandafter\def\csname y@nrem@30x16@CEM-nrem0.8\endcsname{0.1}
\expandafter\def\csname e@nrem@30x16@CEM-nrem0.8\endcsname{0.2}
\expandafter\def\csname q@nrem@30x16@CEM-nrem0.8\endcsname{27.2}
\expandafter\def\csname r@nrem@30x16@CEM-nrem1.2\endcsname{27.7}
\expandafter\def\csname p@nrem@30x16@CEM-nrem1.2\endcsname{31.6}
\expandafter\def\csname y@nrem@30x16@CEM-nrem1.2\endcsname{0.1}
\expandafter\def\csname e@nrem@30x16@CEM-nrem1.2\endcsname{0.2}
\expandafter\def\csname q@nrem@30x16@CEM-nrem1.2\endcsname{27.5}
\expandafter\def\csname r@nrem@30x16@CEM-nrem1.5\endcsname{28.1}
\expandafter\def\csname p@nrem@30x16@CEM-nrem1.5\endcsname{32.4}
\expandafter\def\csname y@nrem@30x16@CEM-nrem1.5\endcsname{0.1}
\expandafter\def\csname e@nrem@30x16@CEM-nrem1.5\endcsname{0.2}
\expandafter\def\csname q@nrem@30x16@CEM-nrem1.5\endcsname{27.9}
\expandafter\def\csname r@nrem@30x16@CEM-nrem2\endcsname{29.9}
\expandafter\def\csname p@nrem@30x16@CEM-nrem2\endcsname{37.4}
\expandafter\def\csname y@nrem@30x16@CEM-nrem2\endcsname{0.0}
\expandafter\def\csname e@nrem@30x16@CEM-nrem2\endcsname{0.2}
\expandafter\def\csname q@nrem@30x16@CEM-nrem2\endcsname{29.7}
\expandafter\def\csname r@nrem@60x4@CEM-nrem0\endcsname{44.6}
\expandafter\def\csname p@nrem@60x4@CEM-nrem0\endcsname{78.0}
\expandafter\def\csname y@nrem@60x4@CEM-nrem0\endcsname{4.3}
\expandafter\def\csname e@nrem@60x4@CEM-nrem0\endcsname{10.5}
\expandafter\def\csname q@nrem@60x4@CEM-nrem0\endcsname{29.8}
\expandafter\def\csname r@nrem@60x4@CEM-nrem0.5\endcsname{41.1}
\expandafter\def\csname p@nrem@60x4@CEM-nrem0.5\endcsname{70.8}
\expandafter\def\csname y@nrem@60x4@CEM-nrem0.5\endcsname{3.3}
\expandafter\def\csname e@nrem@60x4@CEM-nrem0.5\endcsname{7.9}
\expandafter\def\csname q@nrem@60x4@CEM-nrem0.5\endcsname{29.8}
\expandafter\def\csname r@nrem@60x4@CEM-nrem0.8\endcsname{37.7}
\expandafter\def\csname p@nrem@60x4@CEM-nrem0.8\endcsname{63.3}
\expandafter\def\csname y@nrem@60x4@CEM-nrem0.8\endcsname{2.0}
\expandafter\def\csname e@nrem@60x4@CEM-nrem0.8\endcsname{6.0}
\expandafter\def\csname q@nrem@60x4@CEM-nrem0.8\endcsname{29.6}
\expandafter\def\csname r@nrem@60x4@CEM-nrem1.2\endcsname{35.9}
\expandafter\def\csname p@nrem@60x4@CEM-nrem1.2\endcsname{53.7}
\expandafter\def\csname y@nrem@60x4@CEM-nrem1.2\endcsname{0.8}
\expandafter\def\csname e@nrem@60x4@CEM-nrem1.2\endcsname{4.1}
\expandafter\def\csname q@nrem@60x4@CEM-nrem1.2\endcsname{30.9}
\expandafter\def\csname r@nrem@60x4@CEM-nrem1.5\endcsname{35.6}
\expandafter\def\csname p@nrem@60x4@CEM-nrem1.5\endcsname{54.4}
\expandafter\def\csname y@nrem@60x4@CEM-nrem1.5\endcsname{0.8}
\expandafter\def\csname e@nrem@60x4@CEM-nrem1.5\endcsname{3.8}
\expandafter\def\csname q@nrem@60x4@CEM-nrem1.5\endcsname{31.0}
\expandafter\def\csname r@nrem@60x4@CEM-nrem2\endcsname{35.6}
\expandafter\def\csname p@nrem@60x4@CEM-nrem2\endcsname{53.3}
\expandafter\def\csname y@nrem@60x4@CEM-nrem2\endcsname{0.6}
\expandafter\def\csname e@nrem@60x4@CEM-nrem2\endcsname{3.4}
\expandafter\def\csname q@nrem@60x4@CEM-nrem2\endcsname{31.6}
\expandafter\def\csname r@nrem@60x8@CEM-nrem0\endcsname{32.2}
\expandafter\def\csname p@nrem@60x8@CEM-nrem0\endcsname{56.5}
\expandafter\def\csname y@nrem@60x8@CEM-nrem0\endcsname{2.8}
\expandafter\def\csname e@nrem@60x8@CEM-nrem0\endcsname{1.9}
\expandafter\def\csname q@nrem@60x8@CEM-nrem0\endcsname{27.5}
\expandafter\def\csname r@nrem@60x8@CEM-nrem0.5\endcsname{31.5}
\expandafter\def\csname p@nrem@60x8@CEM-nrem0.5\endcsname{53.3}
\expandafter\def\csname y@nrem@60x8@CEM-nrem0.5\endcsname{2.2}
\expandafter\def\csname e@nrem@60x8@CEM-nrem0.5\endcsname{1.7}
\expandafter\def\csname q@nrem@60x8@CEM-nrem0.5\endcsname{27.6}
\expandafter\def\csname r@nrem@60x8@CEM-nrem0.8\endcsname{31.0}
\expandafter\def\csname p@nrem@60x8@CEM-nrem0.8\endcsname{49.5}
\expandafter\def\csname y@nrem@60x8@CEM-nrem0.8\endcsname{1.5}
\expandafter\def\csname e@nrem@60x8@CEM-nrem0.8\endcsname{1.7}
\expandafter\def\csname q@nrem@60x8@CEM-nrem0.8\endcsname{27.8}
\expandafter\def\csname r@nrem@60x8@CEM-nrem1.2\endcsname{31.4}
\expandafter\def\csname p@nrem@60x8@CEM-nrem1.2\endcsname{43.1}
\expandafter\def\csname y@nrem@60x8@CEM-nrem1.2\endcsname{0.5}
\expandafter\def\csname e@nrem@60x8@CEM-nrem1.2\endcsname{0.7}
\expandafter\def\csname q@nrem@60x8@CEM-nrem1.2\endcsname{30.2}
\expandafter\def\csname r@nrem@60x8@CEM-nrem1.5\endcsname{32.5}
\expandafter\def\csname p@nrem@60x8@CEM-nrem1.5\endcsname{44.0}
\expandafter\def\csname y@nrem@60x8@CEM-nrem1.5\endcsname{0.3}
\expandafter\def\csname e@nrem@60x8@CEM-nrem1.5\endcsname{0.7}
\expandafter\def\csname q@nrem@60x8@CEM-nrem1.5\endcsname{31.6}
\expandafter\def\csname r@nrem@60x8@CEM-nrem2\endcsname{34.1}
\expandafter\def\csname p@nrem@60x8@CEM-nrem2\endcsname{43.8}
\expandafter\def\csname y@nrem@60x8@CEM-nrem2\endcsname{0.2}
\expandafter\def\csname e@nrem@60x8@CEM-nrem2\endcsname{0.4}
\expandafter\def\csname q@nrem@60x8@CEM-nrem2\endcsname{33.4}
\expandafter\def\csname r@nrem@60x12@CEM-nrem0\endcsname{28.7}
\expandafter\def\csname p@nrem@60x12@CEM-nrem0\endcsname{39.6}
\expandafter\def\csname y@nrem@60x12@CEM-nrem0\endcsname{0.9}
\expandafter\def\csname e@nrem@60x12@CEM-nrem0\endcsname{0.5}
\expandafter\def\csname q@nrem@60x12@CEM-nrem0\endcsname{27.2}
\expandafter\def\csname r@nrem@60x12@CEM-nrem0.5\endcsname{28.9}
\expandafter\def\csname p@nrem@60x12@CEM-nrem0.5\endcsname{42.3}
\expandafter\def\csname y@nrem@60x12@CEM-nrem0.5\endcsname{1.0}
\expandafter\def\csname e@nrem@60x12@CEM-nrem0.5\endcsname{0.6}
\expandafter\def\csname q@nrem@60x12@CEM-nrem0.5\endcsname{27.3}
\expandafter\def\csname r@nrem@60x12@CEM-nrem0.8\endcsname{28.7}
\expandafter\def\csname p@nrem@60x12@CEM-nrem0.8\endcsname{37.6}
\expandafter\def\csname y@nrem@60x12@CEM-nrem0.8\endcsname{0.5}
\expandafter\def\csname e@nrem@60x12@CEM-nrem0.8\endcsname{0.6}
\expandafter\def\csname q@nrem@60x12@CEM-nrem0.8\endcsname{27.7}
\expandafter\def\csname r@nrem@60x12@CEM-nrem1.2\endcsname{32.2}
\expandafter\def\csname p@nrem@60x12@CEM-nrem1.2\endcsname{42.5}
\expandafter\def\csname y@nrem@60x12@CEM-nrem1.2\endcsname{0.1}
\expandafter\def\csname e@nrem@60x12@CEM-nrem1.2\endcsname{0.3}
\expandafter\def\csname q@nrem@60x12@CEM-nrem1.2\endcsname{31.8}
\expandafter\def\csname r@nrem@60x12@CEM-nrem1.5\endcsname{33.6}
\expandafter\def\csname p@nrem@60x12@CEM-nrem1.5\endcsname{43.3}
\expandafter\def\csname y@nrem@60x12@CEM-nrem1.5\endcsname{0.0}
\expandafter\def\csname e@nrem@60x12@CEM-nrem1.5\endcsname{0.3}
\expandafter\def\csname q@nrem@60x12@CEM-nrem1.5\endcsname{33.3}
\expandafter\def\csname r@nrem@60x12@CEM-nrem2\endcsname{34.7}
\expandafter\def\csname p@nrem@60x12@CEM-nrem2\endcsname{43.4}
\expandafter\def\csname y@nrem@60x12@CEM-nrem2\endcsname{0.0}
\expandafter\def\csname e@nrem@60x12@CEM-nrem2\endcsname{0.2}
\expandafter\def\csname q@nrem@60x12@CEM-nrem2\endcsname{34.5}
\expandafter\def\csname r@nrem@60x16@CEM-nrem0\endcsname{28.0}
\expandafter\def\csname p@nrem@60x16@CEM-nrem0\endcsname{35.4}
\expandafter\def\csname y@nrem@60x16@CEM-nrem0\endcsname{0.4}
\expandafter\def\csname e@nrem@60x16@CEM-nrem0\endcsname{0.3}
\expandafter\def\csname q@nrem@60x16@CEM-nrem0\endcsname{27.4}
\expandafter\def\csname r@nrem@60x16@CEM-nrem0.5\endcsname{28.1}
\expandafter\def\csname p@nrem@60x16@CEM-nrem0.5\endcsname{35.3}
\expandafter\def\csname y@nrem@60x16@CEM-nrem0.5\endcsname{0.4}
\expandafter\def\csname e@nrem@60x16@CEM-nrem0.5\endcsname{0.3}
\expandafter\def\csname q@nrem@60x16@CEM-nrem0.5\endcsname{27.4}
\expandafter\def\csname r@nrem@60x16@CEM-nrem0.8\endcsname{28.5}
\expandafter\def\csname p@nrem@60x16@CEM-nrem0.8\endcsname{34.9}
\expandafter\def\csname y@nrem@60x16@CEM-nrem0.8\endcsname{0.3}
\expandafter\def\csname e@nrem@60x16@CEM-nrem0.8\endcsname{0.2}
\expandafter\def\csname q@nrem@60x16@CEM-nrem0.8\endcsname{28.0}
\expandafter\def\csname r@nrem@60x16@CEM-nrem1.2\endcsname{32.6}
\expandafter\def\csname p@nrem@60x16@CEM-nrem1.2\endcsname{42.8}
\expandafter\def\csname y@nrem@60x16@CEM-nrem1.2\endcsname{0.0}
\expandafter\def\csname e@nrem@60x16@CEM-nrem1.2\endcsname{0.2}
\expandafter\def\csname q@nrem@60x16@CEM-nrem1.2\endcsname{32.4}
\expandafter\def\csname r@nrem@60x16@CEM-nrem1.5\endcsname{34.2}
\expandafter\def\csname p@nrem@60x16@CEM-nrem1.5\endcsname{43.4}
\expandafter\def\csname y@nrem@60x16@CEM-nrem1.5\endcsname{0.1}
\expandafter\def\csname e@nrem@60x16@CEM-nrem1.5\endcsname{0.2}
\expandafter\def\csname q@nrem@60x16@CEM-nrem1.5\endcsname{34.0}
\expandafter\def\csname r@nrem@60x16@CEM-nrem2\endcsname{35.0}
\expandafter\def\csname p@nrem@60x16@CEM-nrem2\endcsname{43.4}
\expandafter\def\csname y@nrem@60x16@CEM-nrem2\endcsname{0.0}
\expandafter\def\csname e@nrem@60x16@CEM-nrem2\endcsname{0.2}
\expandafter\def\csname q@nrem@60x16@CEM-nrem2\endcsname{34.8}
\expandafter\def\csname r@nrem@125x4@CEM-nrem0\endcsname{76.8}
\expandafter\def\csname p@nrem@125x4@CEM-nrem0\endcsname{177.7}
\expandafter\def\csname y@nrem@125x4@CEM-nrem0\endcsname{10.6}
\expandafter\def\csname e@nrem@125x4@CEM-nrem0\endcsname{32.4}
\expandafter\def\csname q@nrem@125x4@CEM-nrem0\endcsname{33.7}
\expandafter\def\csname r@nrem@125x4@CEM-nrem0.5\endcsname{49.1}
\expandafter\def\csname p@nrem@125x4@CEM-nrem0.5\endcsname{100.1}
\expandafter\def\csname y@nrem@125x4@CEM-nrem0.5\endcsname{3.1}
\expandafter\def\csname e@nrem@125x4@CEM-nrem0.5\endcsname{13.0}
\expandafter\def\csname q@nrem@125x4@CEM-nrem0.5\endcsname{33.0}
\expandafter\def\csname r@nrem@125x4@CEM-nrem0.8\endcsname{49.1}
\expandafter\def\csname p@nrem@125x4@CEM-nrem0.8\endcsname{100.2}
\expandafter\def\csname y@nrem@125x4@CEM-nrem0.8\endcsname{2.4}
\expandafter\def\csname e@nrem@125x4@CEM-nrem0.8\endcsname{13.8}
\expandafter\def\csname q@nrem@125x4@CEM-nrem0.8\endcsname{32.9}
\expandafter\def\csname r@nrem@125x4@CEM-nrem1.2\endcsname{49.1}
\expandafter\def\csname p@nrem@125x4@CEM-nrem1.2\endcsname{99.9}
\expandafter\def\csname y@nrem@125x4@CEM-nrem1.2\endcsname{2.5}
\expandafter\def\csname e@nrem@125x4@CEM-nrem1.2\endcsname{13.8}
\expandafter\def\csname q@nrem@125x4@CEM-nrem1.2\endcsname{32.9}
\expandafter\def\csname r@nrem@125x4@CEM-nrem1.5\endcsname{49.1}
\expandafter\def\csname p@nrem@125x4@CEM-nrem1.5\endcsname{99.9}
\expandafter\def\csname y@nrem@125x4@CEM-nrem1.5\endcsname{2.5}
\expandafter\def\csname e@nrem@125x4@CEM-nrem1.5\endcsname{13.8}
\expandafter\def\csname q@nrem@125x4@CEM-nrem1.5\endcsname{32.9}
\expandafter\def\csname r@nrem@125x4@CEM-nrem2\endcsname{49.1}
\expandafter\def\csname p@nrem@125x4@CEM-nrem2\endcsname{99.9}
\expandafter\def\csname y@nrem@125x4@CEM-nrem2\endcsname{2.5}
\expandafter\def\csname e@nrem@125x4@CEM-nrem2\endcsname{13.8}
\expandafter\def\csname q@nrem@125x4@CEM-nrem2\endcsname{32.9}
\expandafter\def\csname r@nrem@125x8@CEM-nrem0\endcsname{56.4}
\expandafter\def\csname p@nrem@125x8@CEM-nrem0\endcsname{114.9}
\expandafter\def\csname y@nrem@125x8@CEM-nrem0\endcsname{14.9}
\expandafter\def\csname e@nrem@125x8@CEM-nrem0\endcsname{7.2}
\expandafter\def\csname q@nrem@125x8@CEM-nrem0\endcsname{34.2}
\expandafter\def\csname r@nrem@125x8@CEM-nrem0.5\endcsname{35.5}
\expandafter\def\csname p@nrem@125x8@CEM-nrem0.5\endcsname{54.7}
\expandafter\def\csname y@nrem@125x8@CEM-nrem0.5\endcsname{1.2}
\expandafter\def\csname e@nrem@125x8@CEM-nrem0.5\endcsname{1.7}
\expandafter\def\csname q@nrem@125x8@CEM-nrem0.5\endcsname{32.5}
\expandafter\def\csname r@nrem@125x8@CEM-nrem0.8\endcsname{34.9}
\expandafter\def\csname p@nrem@125x8@CEM-nrem0.8\endcsname{47.8}
\expandafter\def\csname y@nrem@125x8@CEM-nrem0.8\endcsname{0.9}
\expandafter\def\csname e@nrem@125x8@CEM-nrem0.8\endcsname{1.5}
\expandafter\def\csname q@nrem@125x8@CEM-nrem0.8\endcsname{32.5}
\expandafter\def\csname r@nrem@125x8@CEM-nrem1.2\endcsname{34.8}
\expandafter\def\csname p@nrem@125x8@CEM-nrem1.2\endcsname{47.8}
\expandafter\def\csname y@nrem@125x8@CEM-nrem1.2\endcsname{0.8}
\expandafter\def\csname e@nrem@125x8@CEM-nrem1.2\endcsname{1.5}
\expandafter\def\csname q@nrem@125x8@CEM-nrem1.2\endcsname{32.5}
\expandafter\def\csname r@nrem@125x8@CEM-nrem1.5\endcsname{34.8}
\expandafter\def\csname p@nrem@125x8@CEM-nrem1.5\endcsname{47.8}
\expandafter\def\csname y@nrem@125x8@CEM-nrem1.5\endcsname{0.8}
\expandafter\def\csname e@nrem@125x8@CEM-nrem1.5\endcsname{1.5}
\expandafter\def\csname q@nrem@125x8@CEM-nrem1.5\endcsname{32.5}
\expandafter\def\csname r@nrem@125x8@CEM-nrem2\endcsname{34.8}
\expandafter\def\csname p@nrem@125x8@CEM-nrem2\endcsname{47.8}
\expandafter\def\csname y@nrem@125x8@CEM-nrem2\endcsname{0.8}
\expandafter\def\csname e@nrem@125x8@CEM-nrem2\endcsname{1.5}
\expandafter\def\csname q@nrem@125x8@CEM-nrem2\endcsname{32.5}
\expandafter\def\csname r@nrem@125x12@CEM-nrem0\endcsname{40.8}
\expandafter\def\csname p@nrem@125x12@CEM-nrem0\endcsname{78.3}
\expandafter\def\csname y@nrem@125x12@CEM-nrem0\endcsname{6.7}
\expandafter\def\csname e@nrem@125x12@CEM-nrem0\endcsname{0.8}
\expandafter\def\csname q@nrem@125x12@CEM-nrem0\endcsname{33.3}
\expandafter\def\csname r@nrem@125x12@CEM-nrem0.5\endcsname{33.4}
\expandafter\def\csname p@nrem@125x12@CEM-nrem0.5\endcsname{43.8}
\expandafter\def\csname y@nrem@125x12@CEM-nrem0.5\endcsname{0.5}
\expandafter\def\csname e@nrem@125x12@CEM-nrem0.5\endcsname{0.5}
\expandafter\def\csname q@nrem@125x12@CEM-nrem0.5\endcsname{32.4}
\expandafter\def\csname r@nrem@125x12@CEM-nrem0.8\endcsname{33.8}
\expandafter\def\csname p@nrem@125x12@CEM-nrem0.8\endcsname{44.2}
\expandafter\def\csname y@nrem@125x12@CEM-nrem0.8\endcsname{0.6}
\expandafter\def\csname e@nrem@125x12@CEM-nrem0.8\endcsname{0.7}
\expandafter\def\csname q@nrem@125x12@CEM-nrem0.8\endcsname{32.4}
\expandafter\def\csname r@nrem@125x12@CEM-nrem1.2\endcsname{33.8}
\expandafter\def\csname p@nrem@125x12@CEM-nrem1.2\endcsname{44.1}
\expandafter\def\csname y@nrem@125x12@CEM-nrem1.2\endcsname{0.7}
\expandafter\def\csname e@nrem@125x12@CEM-nrem1.2\endcsname{0.7}
\expandafter\def\csname q@nrem@125x12@CEM-nrem1.2\endcsname{32.4}
\expandafter\def\csname r@nrem@125x12@CEM-nrem1.5\endcsname{33.8}
\expandafter\def\csname p@nrem@125x12@CEM-nrem1.5\endcsname{44.1}
\expandafter\def\csname y@nrem@125x12@CEM-nrem1.5\endcsname{0.7}
\expandafter\def\csname e@nrem@125x12@CEM-nrem1.5\endcsname{0.7}
\expandafter\def\csname q@nrem@125x12@CEM-nrem1.5\endcsname{32.4}
\expandafter\def\csname r@nrem@125x12@CEM-nrem2\endcsname{33.8}
\expandafter\def\csname p@nrem@125x12@CEM-nrem2\endcsname{44.1}
\expandafter\def\csname y@nrem@125x12@CEM-nrem2\endcsname{0.7}
\expandafter\def\csname e@nrem@125x12@CEM-nrem2\endcsname{0.7}
\expandafter\def\csname q@nrem@125x12@CEM-nrem2\endcsname{32.4}
\expandafter\def\csname r@nrem@125x16@CEM-nrem0\endcsname{36.0}
\expandafter\def\csname p@nrem@125x16@CEM-nrem0\endcsname{60.7}
\expandafter\def\csname y@nrem@125x16@CEM-nrem0\endcsname{2.9}
\expandafter\def\csname e@nrem@125x16@CEM-nrem0\endcsname{0.3}
\expandafter\def\csname q@nrem@125x16@CEM-nrem0\endcsname{32.7}
\expandafter\def\csname r@nrem@125x16@CEM-nrem0.5\endcsname{33.1}
\expandafter\def\csname p@nrem@125x16@CEM-nrem0.5\endcsname{42.5}
\expandafter\def\csname y@nrem@125x16@CEM-nrem0.5\endcsname{0.4}
\expandafter\def\csname e@nrem@125x16@CEM-nrem0.5\endcsname{0.4}
\expandafter\def\csname q@nrem@125x16@CEM-nrem0.5\endcsname{32.4}
\expandafter\def\csname r@nrem@125x16@CEM-nrem0.8\endcsname{33.4}
\expandafter\def\csname p@nrem@125x16@CEM-nrem0.8\endcsname{42.9}
\expandafter\def\csname y@nrem@125x16@CEM-nrem0.8\endcsname{0.5}
\expandafter\def\csname e@nrem@125x16@CEM-nrem0.8\endcsname{0.5}
\expandafter\def\csname q@nrem@125x16@CEM-nrem0.8\endcsname{32.4}
\expandafter\def\csname r@nrem@125x16@CEM-nrem1.2\endcsname{33.3}
\expandafter\def\csname p@nrem@125x16@CEM-nrem1.2\endcsname{42.8}
\expandafter\def\csname y@nrem@125x16@CEM-nrem1.2\endcsname{0.5}
\expandafter\def\csname e@nrem@125x16@CEM-nrem1.2\endcsname{0.4}
\expandafter\def\csname q@nrem@125x16@CEM-nrem1.2\endcsname{32.4}
\expandafter\def\csname r@nrem@125x16@CEM-nrem1.5\endcsname{33.3}
\expandafter\def\csname p@nrem@125x16@CEM-nrem1.5\endcsname{42.8}
\expandafter\def\csname y@nrem@125x16@CEM-nrem1.5\endcsname{0.5}
\expandafter\def\csname e@nrem@125x16@CEM-nrem1.5\endcsname{0.4}
\expandafter\def\csname q@nrem@125x16@CEM-nrem1.5\endcsname{32.4}
\expandafter\def\csname r@nrem@125x16@CEM-nrem2\endcsname{33.3}
\expandafter\def\csname p@nrem@125x16@CEM-nrem2\endcsname{42.8}
\expandafter\def\csname y@nrem@125x16@CEM-nrem2\endcsname{0.5}
\expandafter\def\csname e@nrem@125x16@CEM-nrem2\endcsname{0.4}
\expandafter\def\csname q@nrem@125x16@CEM-nrem2\endcsname{32.4}
\expandafter\def\csname r@nrem@85x4@CEM-nrem0\endcsname{34.7}
\expandafter\def\csname p@nrem@85x4@CEM-nrem0\endcsname{55.4}
\expandafter\def\csname y@nrem@85x4@CEM-nrem0\endcsname{1.8}
\expandafter\def\csname e@nrem@85x4@CEM-nrem0\endcsname{3.5}
\expandafter\def\csname q@nrem@85x4@CEM-nrem0\endcsname{29.4}
\expandafter\def\csname r@nrem@85x4@CEM-nrem0.5\endcsname{34.1}
\expandafter\def\csname p@nrem@85x4@CEM-nrem0.5\endcsname{54.1}
\expandafter\def\csname y@nrem@85x4@CEM-nrem0.5\endcsname{1.3}
\expandafter\def\csname e@nrem@85x4@CEM-nrem0.5\endcsname{3.3}
\expandafter\def\csname q@nrem@85x4@CEM-nrem0.5\endcsname{29.5}
\expandafter\def\csname r@nrem@85x4@CEM-nrem0.8\endcsname{33.6}
\expandafter\def\csname p@nrem@85x4@CEM-nrem0.8\endcsname{52.5}
\expandafter\def\csname y@nrem@85x4@CEM-nrem0.8\endcsname{1.2}
\expandafter\def\csname e@nrem@85x4@CEM-nrem0.8\endcsname{3.1}
\expandafter\def\csname q@nrem@85x4@CEM-nrem0.8\endcsname{29.3}
\expandafter\def\csname r@nrem@85x4@CEM-nrem1.2\endcsname{32.6}
\expandafter\def\csname p@nrem@85x4@CEM-nrem1.2\endcsname{48.9}
\expandafter\def\csname y@nrem@85x4@CEM-nrem1.2\endcsname{0.7}
\expandafter\def\csname e@nrem@85x4@CEM-nrem1.2\endcsname{2.5}
\expandafter\def\csname q@nrem@85x4@CEM-nrem1.2\endcsname{29.4}
\expandafter\def\csname r@nrem@85x4@CEM-nrem1.5\endcsname{32.8}
\expandafter\def\csname p@nrem@85x4@CEM-nrem1.5\endcsname{48.8}
\expandafter\def\csname y@nrem@85x4@CEM-nrem1.5\endcsname{0.8}
\expandafter\def\csname e@nrem@85x4@CEM-nrem1.5\endcsname{2.2}
\expandafter\def\csname q@nrem@85x4@CEM-nrem1.5\endcsname{29.8}
\expandafter\def\csname r@nrem@85x4@CEM-nrem2\endcsname{34.9}
\expandafter\def\csname p@nrem@85x4@CEM-nrem2\endcsname{51.5}
\expandafter\def\csname y@nrem@85x4@CEM-nrem2\endcsname{0.4}
\expandafter\def\csname e@nrem@85x4@CEM-nrem2\endcsname{2.5}
\expandafter\def\csname q@nrem@85x4@CEM-nrem2\endcsname{32.0}
\expandafter\def\csname r@nrem@85x8@CEM-nrem0\endcsname{28.9}
\expandafter\def\csname p@nrem@85x8@CEM-nrem0\endcsname{38.8}
\expandafter\def\csname y@nrem@85x8@CEM-nrem0\endcsname{0.3}
\expandafter\def\csname e@nrem@85x8@CEM-nrem0\endcsname{0.5}
\expandafter\def\csname q@nrem@85x8@CEM-nrem0\endcsname{28.1}
\expandafter\def\csname r@nrem@85x8@CEM-nrem0.5\endcsname{29.0}
\expandafter\def\csname p@nrem@85x8@CEM-nrem0.5\endcsname{38.3}
\expandafter\def\csname y@nrem@85x8@CEM-nrem0.5\endcsname{0.3}
\expandafter\def\csname e@nrem@85x8@CEM-nrem0.5\endcsname{0.6}
\expandafter\def\csname q@nrem@85x8@CEM-nrem0.5\endcsname{28.2}
\expandafter\def\csname r@nrem@85x8@CEM-nrem0.8\endcsname{28.9}
\expandafter\def\csname p@nrem@85x8@CEM-nrem0.8\endcsname{38.4}
\expandafter\def\csname y@nrem@85x8@CEM-nrem0.8\endcsname{0.3}
\expandafter\def\csname e@nrem@85x8@CEM-nrem0.8\endcsname{0.5}
\expandafter\def\csname q@nrem@85x8@CEM-nrem0.8\endcsname{28.1}
\expandafter\def\csname r@nrem@85x8@CEM-nrem1.2\endcsname{29.0}
\expandafter\def\csname p@nrem@85x8@CEM-nrem1.2\endcsname{38.1}
\expandafter\def\csname y@nrem@85x8@CEM-nrem1.2\endcsname{0.2}
\expandafter\def\csname e@nrem@85x8@CEM-nrem1.2\endcsname{0.5}
\expandafter\def\csname q@nrem@85x8@CEM-nrem1.2\endcsname{28.3}
\expandafter\def\csname r@nrem@85x8@CEM-nrem1.5\endcsname{29.1}
\expandafter\def\csname p@nrem@85x8@CEM-nrem1.5\endcsname{37.7}
\expandafter\def\csname y@nrem@85x8@CEM-nrem1.5\endcsname{0.1}
\expandafter\def\csname e@nrem@85x8@CEM-nrem1.5\endcsname{0.4}
\expandafter\def\csname q@nrem@85x8@CEM-nrem1.5\endcsname{28.6}
\expandafter\def\csname r@nrem@85x8@CEM-nrem2\endcsname{30.4}
\expandafter\def\csname p@nrem@85x8@CEM-nrem2\endcsname{39.0}
\expandafter\def\csname y@nrem@85x8@CEM-nrem2\endcsname{0.0}
\expandafter\def\csname e@nrem@85x8@CEM-nrem2\endcsname{0.4}
\expandafter\def\csname q@nrem@85x8@CEM-nrem2\endcsname{30.0}
\expandafter\def\csname r@nrem@170x4@CEM-nrem0\endcsname{40.8}
\expandafter\def\csname p@nrem@170x4@CEM-nrem0\endcsname{68.7}
\expandafter\def\csname y@nrem@170x4@CEM-nrem0\endcsname{3.1}
\expandafter\def\csname e@nrem@170x4@CEM-nrem0\endcsname{5.4}
\expandafter\def\csname q@nrem@170x4@CEM-nrem0\endcsname{32.4}
\expandafter\def\csname r@nrem@170x4@CEM-nrem0.5\endcsname{40.5}
\expandafter\def\csname p@nrem@170x4@CEM-nrem0.5\endcsname{71.8}
\expandafter\def\csname y@nrem@170x4@CEM-nrem0.5\endcsname{2.5}
\expandafter\def\csname e@nrem@170x4@CEM-nrem0.5\endcsname{5.4}
\expandafter\def\csname q@nrem@170x4@CEM-nrem0.5\endcsname{32.5}
\expandafter\def\csname r@nrem@170x4@CEM-nrem0.8\endcsname{36.5}
\expandafter\def\csname p@nrem@170x4@CEM-nrem0.8\endcsname{61.8}
\expandafter\def\csname y@nrem@170x4@CEM-nrem0.8\endcsname{1.5}
\expandafter\def\csname e@nrem@170x4@CEM-nrem0.8\endcsname{3.0}
\expandafter\def\csname q@nrem@170x4@CEM-nrem0.8\endcsname{32.0}
\expandafter\def\csname r@nrem@170x4@CEM-nrem1.2\endcsname{36.7}
\expandafter\def\csname p@nrem@170x4@CEM-nrem1.2\endcsname{51.1}
\expandafter\def\csname y@nrem@170x4@CEM-nrem1.2\endcsname{0.3}
\expandafter\def\csname e@nrem@170x4@CEM-nrem1.2\endcsname{2.0}
\expandafter\def\csname q@nrem@170x4@CEM-nrem1.2\endcsname{34.4}
\expandafter\def\csname r@nrem@170x4@CEM-nrem1.5\endcsname{38.5}
\expandafter\def\csname p@nrem@170x4@CEM-nrem1.5\endcsname{50.8}
\expandafter\def\csname y@nrem@170x4@CEM-nrem1.5\endcsname{0.2}
\expandafter\def\csname e@nrem@170x4@CEM-nrem1.5\endcsname{1.8}
\expandafter\def\csname q@nrem@170x4@CEM-nrem1.5\endcsname{36.5}
\expandafter\def\csname r@nrem@170x4@CEM-nrem2\endcsname{40.2}
\expandafter\def\csname p@nrem@170x4@CEM-nrem2\endcsname{51.1}
\expandafter\def\csname y@nrem@170x4@CEM-nrem2\endcsname{0.1}
\expandafter\def\csname e@nrem@170x4@CEM-nrem2\endcsname{2.0}
\expandafter\def\csname q@nrem@170x4@CEM-nrem2\endcsname{38.1}
\expandafter\def\csname r@nrem@170x8@CEM-nrem0\endcsname{32.2}
\expandafter\def\csname p@nrem@170x8@CEM-nrem0\endcsname{45.8}
\expandafter\def\csname y@nrem@170x8@CEM-nrem0\endcsname{0.6}
\expandafter\def\csname e@nrem@170x8@CEM-nrem0\endcsname{0.7}
\expandafter\def\csname q@nrem@170x8@CEM-nrem0\endcsname{30.9}
\expandafter\def\csname r@nrem@170x8@CEM-nrem0.5\endcsname{31.7}
\expandafter\def\csname p@nrem@170x8@CEM-nrem0.5\endcsname{41.6}
\expandafter\def\csname y@nrem@170x8@CEM-nrem0.5\endcsname{0.4}
\expandafter\def\csname e@nrem@170x8@CEM-nrem0.5\endcsname{0.5}
\expandafter\def\csname q@nrem@170x8@CEM-nrem0.5\endcsname{30.8}
\expandafter\def\csname r@nrem@170x8@CEM-nrem0.8\endcsname{31.6}
\expandafter\def\csname p@nrem@170x8@CEM-nrem0.8\endcsname{41.5}
\expandafter\def\csname y@nrem@170x8@CEM-nrem0.8\endcsname{0.3}
\expandafter\def\csname e@nrem@170x8@CEM-nrem0.8\endcsname{0.5}
\expandafter\def\csname q@nrem@170x8@CEM-nrem0.8\endcsname{30.8}
\expandafter\def\csname r@nrem@170x8@CEM-nrem1.2\endcsname{33.7}
\expandafter\def\csname p@nrem@170x8@CEM-nrem1.2\endcsname{45.2}
\expandafter\def\csname y@nrem@170x8@CEM-nrem1.2\endcsname{0.0}
\expandafter\def\csname e@nrem@170x8@CEM-nrem1.2\endcsname{0.4}
\expandafter\def\csname q@nrem@170x8@CEM-nrem1.2\endcsname{33.3}
\expandafter\def\csname r@nrem@170x8@CEM-nrem1.5\endcsname{36.2}
\expandafter\def\csname p@nrem@170x8@CEM-nrem1.5\endcsname{47.9}
\expandafter\def\csname y@nrem@170x8@CEM-nrem1.5\endcsname{0.0}
\expandafter\def\csname e@nrem@170x8@CEM-nrem1.5\endcsname{0.4}
\expandafter\def\csname q@nrem@170x8@CEM-nrem1.5\endcsname{35.7}
\expandafter\def\csname r@nrem@170x8@CEM-nrem2\endcsname{38.2}
\expandafter\def\csname p@nrem@170x8@CEM-nrem2\endcsname{48.5}
\expandafter\def\csname y@nrem@170x8@CEM-nrem2\endcsname{0.0}
\expandafter\def\csname e@nrem@170x8@CEM-nrem2\endcsname{0.4}
\expandafter\def\csname q@nrem@170x8@CEM-nrem2\endcsname{37.8}
\expandafter\def\csname r@nrem@340x4@CEM-nrem0\endcsname{48.8}
\expandafter\def\csname p@nrem@340x4@CEM-nrem0\endcsname{86.1}
\expandafter\def\csname y@nrem@340x4@CEM-nrem0\endcsname{6.5}
\expandafter\def\csname e@nrem@340x4@CEM-nrem0\endcsname{5.4}
\expandafter\def\csname q@nrem@340x4@CEM-nrem0\endcsname{36.9}
\expandafter\def\csname r@nrem@340x4@CEM-nrem0.5\endcsname{40.0}
\expandafter\def\csname p@nrem@340x4@CEM-nrem0.5\endcsname{59.2}
\expandafter\def\csname y@nrem@340x4@CEM-nrem0.5\endcsname{0.7}
\expandafter\def\csname e@nrem@340x4@CEM-nrem0.5\endcsname{3.3}
\expandafter\def\csname q@nrem@340x4@CEM-nrem0.5\endcsname{35.9}
\expandafter\def\csname r@nrem@340x4@CEM-nrem0.8\endcsname{39.6}
\expandafter\def\csname p@nrem@340x4@CEM-nrem0.8\endcsname{52.4}
\expandafter\def\csname y@nrem@340x4@CEM-nrem0.8\endcsname{0.5}
\expandafter\def\csname e@nrem@340x4@CEM-nrem0.8\endcsname{3.2}
\expandafter\def\csname q@nrem@340x4@CEM-nrem0.8\endcsname{35.9}
\expandafter\def\csname r@nrem@340x4@CEM-nrem1.2\endcsname{39.7}
\expandafter\def\csname p@nrem@340x4@CEM-nrem1.2\endcsname{53.2}
\expandafter\def\csname y@nrem@340x4@CEM-nrem1.2\endcsname{0.5}
\expandafter\def\csname e@nrem@340x4@CEM-nrem1.2\endcsname{3.3}
\expandafter\def\csname q@nrem@340x4@CEM-nrem1.2\endcsname{35.9}
\expandafter\def\csname r@nrem@340x4@CEM-nrem1.5\endcsname{39.7}
\expandafter\def\csname p@nrem@340x4@CEM-nrem1.5\endcsname{53.2}
\expandafter\def\csname y@nrem@340x4@CEM-nrem1.5\endcsname{0.5}
\expandafter\def\csname e@nrem@340x4@CEM-nrem1.5\endcsname{3.3}
\expandafter\def\csname q@nrem@340x4@CEM-nrem1.5\endcsname{35.9}
\expandafter\def\csname r@nrem@340x4@CEM-nrem2\endcsname{39.7}
\expandafter\def\csname p@nrem@340x4@CEM-nrem2\endcsname{53.2}
\expandafter\def\csname y@nrem@340x4@CEM-nrem2\endcsname{0.5}
\expandafter\def\csname e@nrem@340x4@CEM-nrem2\endcsname{3.3}
\expandafter\def\csname q@nrem@340x4@CEM-nrem2\endcsname{35.9}
\expandafter\def\csname r@nrem@340x8@CEM-nrem0\endcsname{38.8}
\expandafter\def\csname p@nrem@340x8@CEM-nrem0\endcsname{63.3}
\expandafter\def\csname y@nrem@340x8@CEM-nrem0\endcsname{2.3}
\expandafter\def\csname e@nrem@340x8@CEM-nrem0\endcsname{0.6}
\expandafter\def\csname q@nrem@340x8@CEM-nrem0\endcsname{36.0}
\expandafter\def\csname r@nrem@340x8@CEM-nrem0.5\endcsname{37.9}
\expandafter\def\csname p@nrem@340x8@CEM-nrem0.5\endcsname{59.9}
\expandafter\def\csname y@nrem@340x8@CEM-nrem0.5\endcsname{1.4}
\expandafter\def\csname e@nrem@340x8@CEM-nrem0.5\endcsname{0.7}
\expandafter\def\csname q@nrem@340x8@CEM-nrem0.5\endcsname{35.9}
\expandafter\def\csname r@nrem@340x8@CEM-nrem0.8\endcsname{36.7}
\expandafter\def\csname p@nrem@340x8@CEM-nrem0.8\endcsname{47.8}
\expandafter\def\csname y@nrem@340x8@CEM-nrem0.8\endcsname{0.2}
\expandafter\def\csname e@nrem@340x8@CEM-nrem0.8\endcsname{0.8}
\expandafter\def\csname q@nrem@340x8@CEM-nrem0.8\endcsname{35.7}
\expandafter\def\csname r@nrem@340x8@CEM-nrem1.2\endcsname{36.8}
\expandafter\def\csname p@nrem@340x8@CEM-nrem1.2\endcsname{47.8}
\expandafter\def\csname y@nrem@340x8@CEM-nrem1.2\endcsname{0.3}
\expandafter\def\csname e@nrem@340x8@CEM-nrem1.2\endcsname{0.8}
\expandafter\def\csname q@nrem@340x8@CEM-nrem1.2\endcsname{35.7}
\expandafter\def\csname r@nrem@340x8@CEM-nrem1.5\endcsname{36.8}
\expandafter\def\csname p@nrem@340x8@CEM-nrem1.5\endcsname{47.8}
\expandafter\def\csname y@nrem@340x8@CEM-nrem1.5\endcsname{0.3}
\expandafter\def\csname e@nrem@340x8@CEM-nrem1.5\endcsname{0.8}
\expandafter\def\csname q@nrem@340x8@CEM-nrem1.5\endcsname{35.7}
\expandafter\def\csname r@nrem@340x8@CEM-nrem2\endcsname{36.8}
\expandafter\def\csname p@nrem@340x8@CEM-nrem2\endcsname{47.8}
\expandafter\def\csname y@nrem@340x8@CEM-nrem2\endcsname{0.3}
\expandafter\def\csname e@nrem@340x8@CEM-nrem2\endcsname{0.8}
\expandafter\def\csname q@nrem@340x8@CEM-nrem2\endcsname{35.7}
\expandafter\def\csname r@nrem@30x4@CEM-noN\endcsname{35.1}
\expandafter\def\csname p@nrem@30x4@CEM-noN\endcsname{49.8}
\expandafter\def\csname y@nrem@30x4@CEM-noN\endcsname{0.7}
\expandafter\def\csname e@nrem@30x4@CEM-noN\endcsname{3.6}
\expandafter\def\csname q@nrem@30x4@CEM-noN\endcsname{30.8}
\expandafter\def\csname r@nrem@30x8@CEM-noN\endcsname{33.2}
\expandafter\def\csname p@nrem@30x8@CEM-noN\endcsname{41.6}
\expandafter\def\csname y@nrem@30x8@CEM-noN\endcsname{0.1}
\expandafter\def\csname e@nrem@30x8@CEM-noN\endcsname{0.4}
\expandafter\def\csname q@nrem@30x8@CEM-noN\endcsname{32.7}
\expandafter\def\csname r@nrem@30x12@CEM-noN\endcsname{35.4}
\expandafter\def\csname p@nrem@30x12@CEM-noN\endcsname{41.2}
\expandafter\def\csname y@nrem@30x12@CEM-noN\endcsname{0.0}
\expandafter\def\csname e@nrem@30x12@CEM-noN\endcsname{0.2}
\expandafter\def\csname q@nrem@30x12@CEM-noN\endcsname{35.2}
\expandafter\def\csname r@nrem@30x16@CEM-noN\endcsname{36.5}
\expandafter\def\csname p@nrem@30x16@CEM-noN\endcsname{41.6}
\expandafter\def\csname y@nrem@30x16@CEM-noN\endcsname{0.0}
\expandafter\def\csname e@nrem@30x16@CEM-noN\endcsname{0.2}
\expandafter\def\csname q@nrem@30x16@CEM-noN\endcsname{36.3}
\expandafter\def\csname r@nrem@60x4@CEM-noN\endcsname{38.0}
\expandafter\def\csname p@nrem@60x4@CEM-noN\endcsname{60.9}
\expandafter\def\csname y@nrem@60x4@CEM-noN\endcsname{0.7}
\expandafter\def\csname e@nrem@60x4@CEM-noN\endcsname{6.1}
\expandafter\def\csname q@nrem@60x4@CEM-noN\endcsname{31.2}
\expandafter\def\csname r@nrem@60x8@CEM-noN\endcsname{32.6}
\expandafter\def\csname p@nrem@60x8@CEM-noN\endcsname{42.5}
\expandafter\def\csname y@nrem@60x8@CEM-noN\endcsname{0.2}
\expandafter\def\csname e@nrem@60x8@CEM-noN\endcsname{0.6}
\expandafter\def\csname q@nrem@60x8@CEM-noN\endcsname{31.8}
\expandafter\def\csname r@nrem@60x12@CEM-noN\endcsname{35.1}
\expandafter\def\csname p@nrem@60x12@CEM-noN\endcsname{41.6}
\expandafter\def\csname y@nrem@60x12@CEM-noN\endcsname{0.0}
\expandafter\def\csname e@nrem@60x12@CEM-noN\endcsname{0.2}
\expandafter\def\csname q@nrem@60x12@CEM-noN\endcsname{34.9}
\expandafter\def\csname r@nrem@60x16@CEM-noN\endcsname{36.0}
\expandafter\def\csname p@nrem@60x16@CEM-noN\endcsname{42.0}
\expandafter\def\csname y@nrem@60x16@CEM-noN\endcsname{0.0}
\expandafter\def\csname e@nrem@60x16@CEM-noN\endcsname{0.2}
\expandafter\def\csname q@nrem@60x16@CEM-noN\endcsname{35.8}
\expandafter\def\csname r@nrem@125x4@CEM-noN\endcsname{51.0}
\expandafter\def\csname p@nrem@125x4@CEM-noN\endcsname{99.5}
\expandafter\def\csname y@nrem@125x4@CEM-noN\endcsname{3.6}
\expandafter\def\csname e@nrem@125x4@CEM-noN\endcsname{14.4}
\expandafter\def\csname q@nrem@125x4@CEM-noN\endcsname{33.0}
\expandafter\def\csname r@nrem@125x8@CEM-noN\endcsname{34.8}
\expandafter\def\csname p@nrem@125x8@CEM-noN\endcsname{53.4}
\expandafter\def\csname y@nrem@125x8@CEM-noN\endcsname{0.9}
\expandafter\def\csname e@nrem@125x8@CEM-noN\endcsname{1.3}
\expandafter\def\csname q@nrem@125x8@CEM-noN\endcsname{32.5}
\expandafter\def\csname r@nrem@125x12@CEM-noN\endcsname{33.4}
\expandafter\def\csname p@nrem@125x12@CEM-noN\endcsname{43.8}
\expandafter\def\csname y@nrem@125x12@CEM-noN\endcsname{0.5}
\expandafter\def\csname e@nrem@125x12@CEM-noN\endcsname{0.5}
\expandafter\def\csname q@nrem@125x12@CEM-noN\endcsname{32.4}
\expandafter\def\csname r@nrem@125x16@CEM-noN\endcsname{33.1}
\expandafter\def\csname p@nrem@125x16@CEM-noN\endcsname{42.4}
\expandafter\def\csname y@nrem@125x16@CEM-noN\endcsname{0.3}
\expandafter\def\csname e@nrem@125x16@CEM-noN\endcsname{0.3}
\expandafter\def\csname q@nrem@125x16@CEM-noN\endcsname{32.4}
\expandafter\def\csname r@nrem@85x4@CEM-noN\endcsname{38.1}
\expandafter\def\csname p@nrem@85x4@CEM-noN\endcsname{49.0}
\expandafter\def\csname y@nrem@85x4@CEM-noN\endcsname{0.0}
\expandafter\def\csname e@nrem@85x4@CEM-noN\endcsname{1.6}
\expandafter\def\csname q@nrem@85x4@CEM-noN\endcsname{36.5}
\expandafter\def\csname r@nrem@85x8@CEM-noN\endcsname{36.9}
\expandafter\def\csname p@nrem@85x8@CEM-noN\endcsname{43.8}
\expandafter\def\csname y@nrem@85x8@CEM-noN\endcsname{0.2}
\expandafter\def\csname e@nrem@85x8@CEM-noN\endcsname{0.4}
\expandafter\def\csname q@nrem@85x8@CEM-noN\endcsname{36.2}
\expandafter\def\csname r@nrem@170x4@CEM-noN\endcsname{37.7}
\expandafter\def\csname p@nrem@170x4@CEM-noN\endcsname{49.3}
\expandafter\def\csname y@nrem@170x4@CEM-noN\endcsname{0.1}
\expandafter\def\csname e@nrem@170x4@CEM-noN\endcsname{1.7}
\expandafter\def\csname q@nrem@170x4@CEM-noN\endcsname{36.0}
\expandafter\def\csname r@nrem@170x8@CEM-noN\endcsname{36.4}
\expandafter\def\csname p@nrem@170x8@CEM-noN\endcsname{43.7}
\expandafter\def\csname y@nrem@170x8@CEM-noN\endcsname{0.2}
\expandafter\def\csname e@nrem@170x8@CEM-noN\endcsname{0.4}
\expandafter\def\csname q@nrem@170x8@CEM-noN\endcsname{35.8}
\expandafter\def\csname r@nrem@340x4@CEM-noN\endcsname{42.6}
\expandafter\def\csname p@nrem@340x4@CEM-noN\endcsname{84.4}
\expandafter\def\csname y@nrem@340x4@CEM-noN\endcsname{2.3}
\expandafter\def\csname e@nrem@340x4@CEM-noN\endcsname{4.0}
\expandafter\def\csname q@nrem@340x4@CEM-noN\endcsname{36.3}
\expandafter\def\csname r@nrem@340x8@CEM-noN\endcsname{38.5}
\expandafter\def\csname p@nrem@340x8@CEM-noN\endcsname{64.3}
\expandafter\def\csname y@nrem@340x8@CEM-noN\endcsname{1.9}
\expandafter\def\csname e@nrem@340x8@CEM-noN\endcsname{0.7}
\expandafter\def\csname q@nrem@340x8@CEM-noN\endcsname{36.0}
\expandafter\def\csname r@zones@40x4@Random\endcsname{53.2}
\expandafter\def\csname y@zones@40x4@Random\endcsname{10.4}
\expandafter\def\csname e@zones@40x4@Random\endcsname{5.6}
\expandafter\def\csname q@zones@40x4@Random\endcsname{37.3}
\expandafter\def\csname r@zones@40x4@Closest\endcsname{226.8}
\expandafter\def\csname y@zones@40x4@Closest\endcsname{49.2}
\expandafter\def\csname e@zones@40x4@Closest\endcsname{139.7}
\expandafter\def\csname q@zones@40x4@Closest\endcsname{37.8}
\expandafter\def\csname r@zones@40x4@Customized\endcsname{36.5}
\expandafter\def\csname y@zones@40x4@Customized\endcsname{1.3}
\expandafter\def\csname e@zones@40x4@Customized\endcsname{2.5}
\expandafter\def\csname q@zones@40x4@Customized\endcsname{32.8}
\expandafter\def\csname r@zones@40x8@Random\endcsname{40.3}
\expandafter\def\csname y@zones@40x8@Random\endcsname{3.5}
\expandafter\def\csname e@zones@40x8@Random\endcsname{0.5}
\expandafter\def\csname q@zones@40x8@Random\endcsname{36.2}
\expandafter\def\csname r@zones@40x8@Closest\endcsname{148.5}
\expandafter\def\csname y@zones@40x8@Closest\endcsname{48.0}
\expandafter\def\csname e@zones@40x8@Closest\endcsname{63.2}
\expandafter\def\csname q@zones@40x8@Closest\endcsname{37.4}
\expandafter\def\csname r@zones@40x8@Customized\endcsname{33.5}
\expandafter\def\csname y@zones@40x8@Customized\endcsname{0.3}
\expandafter\def\csname e@zones@40x8@Customized\endcsname{0.3}
\expandafter\def\csname q@zones@40x8@Customized\endcsname{32.9}
\expandafter\def\csname r@zones@86x4@Random\endcsname{63.5}
\expandafter\def\csname y@zones@86x4@Random\endcsname{13.1}
\expandafter\def\csname e@zones@86x4@Random\endcsname{12.6}
\expandafter\def\csname q@zones@86x4@Random\endcsname{37.9}
\expandafter\def\csname r@zones@86x4@Closest\endcsname{363.8}
\expandafter\def\csname y@zones@86x4@Closest\endcsname{55.1}
\expandafter\def\csname e@zones@86x4@Closest\endcsname{265.6}
\expandafter\def\csname q@zones@86x4@Closest\endcsname{43.1}
\expandafter\def\csname r@zones@86x4@Customized\endcsname{43.5}
\expandafter\def\csname y@zones@86x4@Customized\endcsname{3.4}
\expandafter\def\csname e@zones@86x4@Customized\endcsname{3.5}
\expandafter\def\csname q@zones@86x4@Customized\endcsname{36.6}
\expandafter\def\csname r@zones@86x8@Random\endcsname{40.8}
\expandafter\def\csname y@zones@86x8@Random\endcsname{4.0}
\expandafter\def\csname e@zones@86x8@Random\endcsname{0.5}
\expandafter\def\csname q@zones@86x8@Random\endcsname{36.3}
\expandafter\def\csname r@zones@86x8@Closest\endcsname{193.1}
\expandafter\def\csname y@zones@86x8@Closest\endcsname{54.5}
\expandafter\def\csname e@zones@86x8@Closest\endcsname{95.8}
\expandafter\def\csname q@zones@86x8@Closest\endcsname{42.9}
\expandafter\def\csname r@zones@86x8@Customized\endcsname{37.2}
\expandafter\def\csname y@zones@86x8@Customized\endcsname{0.8}
\expandafter\def\csname e@zones@86x8@Customized\endcsname{0.5}
\expandafter\def\csname q@zones@86x8@Customized\endcsname{35.8}
\expandafter\def\csname r@zones@60x4@Random\endcsname{61.4}
\expandafter\def\csname y@zones@60x4@Random\endcsname{14.8}
\expandafter\def\csname e@zones@60x4@Random\endcsname{5.4}
\expandafter\def\csname q@zones@60x4@Random\endcsname{41.2}
\expandafter\def\csname r@zones@60x4@Closest\endcsname{325.0}
\expandafter\def\csname y@zones@60x4@Closest\endcsname{61.6}
\expandafter\def\csname e@zones@60x4@Closest\endcsname{221.6}
\expandafter\def\csname q@zones@60x4@Closest\endcsname{41.8}
\expandafter\def\csname r@zones@60x4@Customized\endcsname{42.4}
\expandafter\def\csname y@zones@60x4@Customized\endcsname{2.5}
\expandafter\def\csname e@zones@60x4@Customized\endcsname{1.9}
\expandafter\def\csname q@zones@60x4@Customized\endcsname{37.9}
\expandafter\def\csname r@zones@60x8@Random\endcsname{43.9}
\expandafter\def\csname y@zones@60x8@Random\endcsname{4.1}
\expandafter\def\csname e@zones@60x8@Random\endcsname{0.4}
\expandafter\def\csname q@zones@60x8@Random\endcsname{39.4}
\expandafter\def\csname r@zones@60x8@Closest\endcsname{205.2}
\expandafter\def\csname y@zones@60x8@Closest\endcsname{60.0}
\expandafter\def\csname e@zones@60x8@Closest\endcsname{103.7}
\expandafter\def\csname q@zones@60x8@Closest\endcsname{41.5}
\expandafter\def\csname r@zones@60x8@Customized\endcsname{38.9}
\expandafter\def\csname y@zones@60x8@Customized\endcsname{0.5}
\expandafter\def\csname e@zones@60x8@Customized\endcsname{0.4}
\expandafter\def\csname q@zones@60x8@Customized\endcsname{38.0}
\expandafter\def\csname r@zones@129x4@Random\endcsname{85.6}
\expandafter\def\csname y@zones@129x4@Random\endcsname{19.9}
\expandafter\def\csname e@zones@129x4@Random\endcsname{23.5}
\expandafter\def\csname q@zones@129x4@Random\endcsname{42.2}
\expandafter\def\csname r@zones@129x4@Closest\endcsname{496.3}
\expandafter\def\csname y@zones@129x4@Closest\endcsname{57.2}
\expandafter\def\csname e@zones@129x4@Closest\endcsname{393.4}
\expandafter\def\csname q@zones@129x4@Closest\endcsname{45.7}
\expandafter\def\csname r@zones@129x4@Customized\endcsname{54.5}
\expandafter\def\csname y@zones@129x4@Customized\endcsname{7.8}
\expandafter\def\csname e@zones@129x4@Customized\endcsname{5.9}
\expandafter\def\csname q@zones@129x4@Customized\endcsname{40.8}
\expandafter\def\csname r@zones@129x8@Random\endcsname{45.3}
\expandafter\def\csname y@zones@129x8@Random\endcsname{5.0}
\expandafter\def\csname e@zones@129x8@Random\endcsname{0.5}
\expandafter\def\csname q@zones@129x8@Random\endcsname{39.8}
\expandafter\def\csname r@zones@129x8@Closest\endcsname{241.9}
\expandafter\def\csname y@zones@129x8@Closest\endcsname{56.5}
\expandafter\def\csname e@zones@129x8@Closest\endcsname{139.9}
\expandafter\def\csname q@zones@129x8@Closest\endcsname{45.5}
\expandafter\def\csname r@zones@129x8@Customized\endcsname{40.4}
\expandafter\def\csname y@zones@129x8@Customized\endcsname{0.9}
\expandafter\def\csname e@zones@129x8@Customized\endcsname{0.4}
\expandafter\def\csname q@zones@129x8@Customized\endcsname{39.1}
\expandafter\def\csname r@zones@40x4@CEM-MLP\endcsname{37.2}
\expandafter\def\csname y@zones@40x4@CEM-MLP\endcsname{2.3}
\expandafter\def\csname e@zones@40x4@CEM-MLP\endcsname{1.2}
\expandafter\def\csname q@zones@40x4@CEM-MLP\endcsname{33.7}
\expandafter\def\csname r@zones@40x8@CEM-MLP\endcsname{33.6}
\expandafter\def\csname y@zones@40x8@CEM-MLP\endcsname{1.1}
\expandafter\def\csname e@zones@40x8@CEM-MLP\endcsname{0.3}
\expandafter\def\csname q@zones@40x8@CEM-MLP\endcsname{32.2}
\expandafter\def\csname r@zones@86x4@CEM-MLP\endcsname{40.4}
\expandafter\def\csname y@zones@86x4@CEM-MLP\endcsname{2.2}
\expandafter\def\csname e@zones@86x4@CEM-MLP\endcsname{2.0}
\expandafter\def\csname q@zones@86x4@CEM-MLP\endcsname{36.2}
\expandafter\def\csname r@zones@86x8@CEM-MLP\endcsname{38.0}
\expandafter\def\csname y@zones@86x8@CEM-MLP\endcsname{1.5}
\expandafter\def\csname e@zones@86x8@CEM-MLP\endcsname{0.4}
\expandafter\def\csname q@zones@86x8@CEM-MLP\endcsname{36.0}
\expandafter\def\csname r@zones@60x4@CEM-MLP\endcsname{44.3}
\expandafter\def\csname y@zones@60x4@CEM-MLP\endcsname{4.5}
\expandafter\def\csname e@zones@60x4@CEM-MLP\endcsname{1.5}
\expandafter\def\csname q@zones@60x4@CEM-MLP\endcsname{38.3}
\expandafter\def\csname r@zones@60x8@CEM-MLP\endcsname{38.6}
\expandafter\def\csname y@zones@60x8@CEM-MLP\endcsname{1.5}
\expandafter\def\csname e@zones@60x8@CEM-MLP\endcsname{0.4}
\expandafter\def\csname q@zones@60x8@CEM-MLP\endcsname{36.7}
\expandafter\def\csname r@zones@129x4@CEM-MLP\endcsname{51.4}
\expandafter\def\csname y@zones@129x4@CEM-MLP\endcsname{8.8}
\expandafter\def\csname e@zones@129x4@CEM-MLP\endcsname{2.4}
\expandafter\def\csname q@zones@129x4@CEM-MLP\endcsname{40.2}
\expandafter\def\csname r@zones@129x8@CEM-MLP\endcsname{43.1}
\expandafter\def\csname y@zones@129x8@CEM-MLP\endcsname{3.2}
\expandafter\def\csname e@zones@129x8@CEM-MLP\endcsname{0.4}
\expandafter\def\csname q@zones@129x8@CEM-MLP\endcsname{39.5}
\expandafter\def\csname r@zones@40x4@CEM-MLP-x2\endcsname{36.1}
\expandafter\def\csname y@zones@40x4@CEM-MLP-x2\endcsname{1.5}
\expandafter\def\csname e@zones@40x4@CEM-MLP-x2\endcsname{1.2}
\expandafter\def\csname q@zones@40x4@CEM-MLP-x2\endcsname{33.3}
\expandafter\def\csname r@zones@40x8@CEM-MLP-x2\endcsname{33.3}
\expandafter\def\csname y@zones@40x8@CEM-MLP-x2\endcsname{0.8}
\expandafter\def\csname e@zones@40x8@CEM-MLP-x2\endcsname{0.3}
\expandafter\def\csname q@zones@40x8@CEM-MLP-x2\endcsname{32.2}
\expandafter\def\csname r@zones@86x4@CEM-MLP-x2\endcsname{40.9}
\expandafter\def\csname y@zones@86x4@CEM-MLP-x2\endcsname{1.5}
\expandafter\def\csname e@zones@86x4@CEM-MLP-x2\endcsname{3.3}
\expandafter\def\csname q@zones@86x4@CEM-MLP-x2\endcsname{36.1}
\expandafter\def\csname r@zones@86x8@CEM-MLP-x2\endcsname{37.0}
\expandafter\def\csname y@zones@86x8@CEM-MLP-x2\endcsname{0.7}
\expandafter\def\csname e@zones@86x8@CEM-MLP-x2\endcsname{0.6}
\expandafter\def\csname q@zones@86x8@CEM-MLP-x2\endcsname{35.8}
\expandafter\def\csname r@zones@60x4@CEM-MLP-x2\endcsname{41.5}
\expandafter\def\csname y@zones@60x4@CEM-MLP-x2\endcsname{2.1}
\expandafter\def\csname e@zones@60x4@CEM-MLP-x2\endcsname{1.4}
\expandafter\def\csname q@zones@60x4@CEM-MLP-x2\endcsname{38.0}
\expandafter\def\csname r@zones@60x8@CEM-MLP-x2\endcsname{37.6}
\expandafter\def\csname y@zones@60x8@CEM-MLP-x2\endcsname{0.8}
\expandafter\def\csname e@zones@60x8@CEM-MLP-x2\endcsname{0.4}
\expandafter\def\csname q@zones@60x8@CEM-MLP-x2\endcsname{36.5}
\expandafter\def\csname r@zones@129x4@CEM-MLP-x2\endcsname{45.1}
\expandafter\def\csname y@zones@129x4@CEM-MLP-x2\endcsname{3.8}
\expandafter\def\csname e@zones@129x4@CEM-MLP-x2\endcsname{1.7}
\expandafter\def\csname q@zones@129x4@CEM-MLP-x2\endcsname{39.6}
\expandafter\def\csname r@zones@129x8@CEM-MLP-x2\endcsname{40.1}
\expandafter\def\csname y@zones@129x8@CEM-MLP-x2\endcsname{0.7}
\expandafter\def\csname e@zones@129x8@CEM-MLP-x2\endcsname{0.4}
\expandafter\def\csname q@zones@129x8@CEM-MLP-x2\endcsname{39.1}
\expandafter\def\csname r@zones@40x4@CEM-MLP-s83\endcsname{36.3}
\expandafter\def\csname p@zones@40x4@CEM-MLP-s83\endcsname{55.3}
\expandafter\def\csname y@zones@40x4@CEM-MLP-s83\endcsname{1.2}
\expandafter\def\csname e@zones@40x4@CEM-MLP-s83\endcsname{1.2}
\expandafter\def\csname q@zones@40x4@CEM-MLP-s83\endcsname{33.9}
\expandafter\def\csname r@zones@40x4@CEM-MLP-s84\endcsname{35.2}
\expandafter\def\csname p@zones@40x4@CEM-MLP-s84\endcsname{48.3}
\expandafter\def\csname y@zones@40x4@CEM-MLP-s84\endcsname{0.2}
\expandafter\def\csname e@zones@40x4@CEM-MLP-s84\endcsname{1.2}
\expandafter\def\csname q@zones@40x4@CEM-MLP-s84\endcsname{33.8}
\expandafter\def\csname r@zones@40x8@CEM-MLP-s83\endcsname{33.6}
\expandafter\def\csname p@zones@40x8@CEM-MLP-s83\endcsname{48.2}
\expandafter\def\csname y@zones@40x8@CEM-MLP-s83\endcsname{0.2}
\expandafter\def\csname e@zones@40x8@CEM-MLP-s83\endcsname{0.3}
\expandafter\def\csname q@zones@40x8@CEM-MLP-s83\endcsname{33.1}
\expandafter\def\csname r@zones@40x8@CEM-MLP-s84\endcsname{33.8}
\expandafter\def\csname p@zones@40x8@CEM-MLP-s84\endcsname{48.2}
\expandafter\def\csname y@zones@40x8@CEM-MLP-s84\endcsname{0.2}
\expandafter\def\csname e@zones@40x8@CEM-MLP-s84\endcsname{0.3}
\expandafter\def\csname q@zones@40x8@CEM-MLP-s84\endcsname{33.2}
\expandafter\def\csname r@zones@86x4@CEM-MLP-s83\endcsname{41.2}
\expandafter\def\csname p@zones@86x4@CEM-MLP-s83\endcsname{61.8}
\expandafter\def\csname y@zones@86x4@CEM-MLP-s83\endcsname{1.7}
\expandafter\def\csname e@zones@86x4@CEM-MLP-s83\endcsname{3.5}
\expandafter\def\csname q@zones@86x4@CEM-MLP-s83\endcsname{36.0}
\expandafter\def\csname r@zones@86x4@CEM-MLP-s84\endcsname{40.1}
\expandafter\def\csname p@zones@86x4@CEM-MLP-s84\endcsname{55.5}
\expandafter\def\csname y@zones@86x4@CEM-MLP-s84\endcsname{1.4}
\expandafter\def\csname e@zones@86x4@CEM-MLP-s84\endcsname{2.6}
\expandafter\def\csname q@zones@86x4@CEM-MLP-s84\endcsname{36.0}
\expandafter\def\csname r@zones@86x8@CEM-MLP-s83\endcsname{37.0}
\expandafter\def\csname p@zones@86x8@CEM-MLP-s83\endcsname{48.2}
\expandafter\def\csname y@zones@86x8@CEM-MLP-s83\endcsname{0.7}
\expandafter\def\csname e@zones@86x8@CEM-MLP-s83\endcsname{0.5}
\expandafter\def\csname q@zones@86x8@CEM-MLP-s83\endcsname{35.7}
\expandafter\def\csname r@zones@86x8@CEM-MLP-s84\endcsname{36.9}
\expandafter\def\csname p@zones@86x8@CEM-MLP-s84\endcsname{48.2}
\expandafter\def\csname y@zones@86x8@CEM-MLP-s84\endcsname{0.6}
\expandafter\def\csname e@zones@86x8@CEM-MLP-s84\endcsname{0.6}
\expandafter\def\csname q@zones@86x8@CEM-MLP-s84\endcsname{35.7}
\expandafter\def\csname r@zones@60x4@CEM-MLP-s83\endcsname{41.7}
\expandafter\def\csname p@zones@60x4@CEM-MLP-s83\endcsname{60.5}
\expandafter\def\csname y@zones@60x4@CEM-MLP-s83\endcsname{2.0}
\expandafter\def\csname e@zones@60x4@CEM-MLP-s83\endcsname{1.4}
\expandafter\def\csname q@zones@60x4@CEM-MLP-s83\endcsname{38.2}
\expandafter\def\csname r@zones@60x4@CEM-MLP-s84\endcsname{39.4}
\expandafter\def\csname p@zones@60x4@CEM-MLP-s84\endcsname{51.3}
\expandafter\def\csname y@zones@60x4@CEM-MLP-s84\endcsname{0.3}
\expandafter\def\csname e@zones@60x4@CEM-MLP-s84\endcsname{1.3}
\expandafter\def\csname q@zones@60x4@CEM-MLP-s84\endcsname{37.8}
\expandafter\def\csname r@zones@60x8@CEM-MLP-s83\endcsname{38.1}
\expandafter\def\csname p@zones@60x8@CEM-MLP-s83\endcsname{50.4}
\expandafter\def\csname y@zones@60x8@CEM-MLP-s83\endcsname{0.2}
\expandafter\def\csname e@zones@60x8@CEM-MLP-s83\endcsname{0.4}
\expandafter\def\csname q@zones@60x8@CEM-MLP-s83\endcsname{37.5}
\expandafter\def\csname r@zones@60x8@CEM-MLP-s84\endcsname{37.9}
\expandafter\def\csname p@zones@60x8@CEM-MLP-s84\endcsname{49.1}
\expandafter\def\csname y@zones@60x8@CEM-MLP-s84\endcsname{0.1}
\expandafter\def\csname e@zones@60x8@CEM-MLP-s84\endcsname{0.4}
\expandafter\def\csname q@zones@60x8@CEM-MLP-s84\endcsname{37.5}
\expandafter\def\csname r@zones@129x4@CEM-MLP-s83\endcsname{43.9}
\expandafter\def\csname p@zones@129x4@CEM-MLP-s83\endcsname{69.5}
\expandafter\def\csname y@zones@129x4@CEM-MLP-s83\endcsname{2.7}
\expandafter\def\csname e@zones@129x4@CEM-MLP-s83\endcsname{1.8}
\expandafter\def\csname q@zones@129x4@CEM-MLP-s83\endcsname{39.4}
\expandafter\def\csname r@zones@129x4@CEM-MLP-s84\endcsname{44.5}
\expandafter\def\csname p@zones@129x4@CEM-MLP-s84\endcsname{73.0}
\expandafter\def\csname y@zones@129x4@CEM-MLP-s84\endcsname{3.2}
\expandafter\def\csname e@zones@129x4@CEM-MLP-s84\endcsname{1.9}
\expandafter\def\csname q@zones@129x4@CEM-MLP-s84\endcsname{39.5}
\expandafter\def\csname r@zones@129x8@CEM-MLP-s83\endcsname{39.7}
\expandafter\def\csname p@zones@129x8@CEM-MLP-s83\endcsname{49.6}
\expandafter\def\csname y@zones@129x8@CEM-MLP-s83\endcsname{0.3}
\expandafter\def\csname e@zones@129x8@CEM-MLP-s83\endcsname{0.4}
\expandafter\def\csname q@zones@129x8@CEM-MLP-s83\endcsname{39.0}
\expandafter\def\csname r@zones@129x8@CEM-MLP-s84\endcsname{39.9}
\expandafter\def\csname p@zones@129x8@CEM-MLP-s84\endcsname{49.9}
\expandafter\def\csname y@zones@129x8@CEM-MLP-s84\endcsname{0.5}
\expandafter\def\csname e@zones@129x8@CEM-MLP-s84\endcsname{0.4}
\expandafter\def\csname q@zones@129x8@CEM-MLP-s84\endcsname{39.0}
\expandafter\def\csname r@zones@40x4@CEM\endcsname{35.8}
\expandafter\def\csname p@zones@40x4@CEM\endcsname{51.0}
\expandafter\def\csname y@zones@40x4@CEM\endcsname{1.8}
\expandafter\def\csname e@zones@40x4@CEM\endcsname{1.4}
\expandafter\def\csname q@zones@40x4@CEM\endcsname{32.5}
\expandafter\def\csname r@zones@40x8@CEM\endcsname{32.2}
\expandafter\def\csname p@zones@40x8@CEM\endcsname{40.7}
\expandafter\def\csname y@zones@40x8@CEM\endcsname{0.3}
\expandafter\def\csname e@zones@40x8@CEM\endcsname{0.4}
\expandafter\def\csname q@zones@40x8@CEM\endcsname{31.5}
\expandafter\def\csname r@zones@86x4@CEM\endcsname{40.0}
\expandafter\def\csname p@zones@86x4@CEM\endcsname{55.5}
\expandafter\def\csname y@zones@86x4@CEM\endcsname{1.5}
\expandafter\def\csname e@zones@86x4@CEM\endcsname{2.6}
\expandafter\def\csname q@zones@86x4@CEM\endcsname{35.9}
\expandafter\def\csname r@zones@86x8@CEM\endcsname{36.8}
\expandafter\def\csname p@zones@86x8@CEM\endcsname{48.0}
\expandafter\def\csname y@zones@86x8@CEM\endcsname{0.6}
\expandafter\def\csname e@zones@86x8@CEM\endcsname{0.6}
\expandafter\def\csname q@zones@86x8@CEM\endcsname{35.7}
\expandafter\def\csname r@zones@60x4@CEM\endcsname{44.8}
\expandafter\def\csname p@zones@60x4@CEM\endcsname{70.3}
\expandafter\def\csname y@zones@60x4@CEM\endcsname{5.1}
\expandafter\def\csname e@zones@60x4@CEM\endcsname{2.5}
\expandafter\def\csname q@zones@60x4@CEM\endcsname{37.1}
\expandafter\def\csname r@zones@60x8@CEM\endcsname{37.4}
\expandafter\def\csname p@zones@60x8@CEM\endcsname{52.3}
\expandafter\def\csname y@zones@60x8@CEM\endcsname{1.8}
\expandafter\def\csname e@zones@60x8@CEM\endcsname{0.4}
\expandafter\def\csname q@zones@60x8@CEM\endcsname{35.3}
\expandafter\def\csname r@zones@129x4@CEM\endcsname{42.6}
\expandafter\def\csname p@zones@129x4@CEM\endcsname{59.2}
\expandafter\def\csname y@zones@129x4@CEM\endcsname{1.5}
\expandafter\def\csname e@zones@129x4@CEM\endcsname{1.9}
\expandafter\def\csname q@zones@129x4@CEM\endcsname{39.2}
\expandafter\def\csname r@zones@129x8@CEM\endcsname{40.0}
\expandafter\def\csname p@zones@129x8@CEM\endcsname{49.6}
\expandafter\def\csname y@zones@129x8@CEM\endcsname{0.6}
\expandafter\def\csname e@zones@129x8@CEM\endcsname{0.4}
\expandafter\def\csname q@zones@129x8@CEM\endcsname{39.0}
\expandafter\def\csname r@zones@40x4@CEM-FI\endcsname{34.5}
\expandafter\def\csname p@zones@40x4@CEM-FI\endcsname{44.8}
\expandafter\def\csname y@zones@40x4@CEM-FI\endcsname{0.7}
\expandafter\def\csname e@zones@40x4@CEM-FI\endcsname{1.2}
\expandafter\def\csname q@zones@40x4@CEM-FI\endcsname{32.6}
\expandafter\def\csname r@zones@40x8@CEM-FI\endcsname{32.8}
\expandafter\def\csname p@zones@40x8@CEM-FI\endcsname{39.3}
\expandafter\def\csname y@zones@40x8@CEM-FI\endcsname{0.1}
\expandafter\def\csname e@zones@40x8@CEM-FI\endcsname{0.3}
\expandafter\def\csname q@zones@40x8@CEM-FI\endcsname{32.3}
\expandafter\def\csname r@zones@86x4@CEM-FI\endcsname{40.0}
\expandafter\def\csname p@zones@86x4@CEM-FI\endcsname{53.9}
\expandafter\def\csname y@zones@86x4@CEM-FI\endcsname{1.3}
\expandafter\def\csname e@zones@86x4@CEM-FI\endcsname{2.2}
\expandafter\def\csname q@zones@86x4@CEM-FI\endcsname{36.6}
\expandafter\def\csname r@zones@86x8@CEM-FI\endcsname{36.9}
\expandafter\def\csname p@zones@86x8@CEM-FI\endcsname{47.2}
\expandafter\def\csname y@zones@86x8@CEM-FI\endcsname{0.5}
\expandafter\def\csname e@zones@86x8@CEM-FI\endcsname{0.5}
\expandafter\def\csname q@zones@86x8@CEM-FI\endcsname{36.0}
\expandafter\def\csname r@zones@60x4@CEM-FI\endcsname{39.8}
\expandafter\def\csname p@zones@60x4@CEM-FI\endcsname{58.7}
\expandafter\def\csname y@zones@60x4@CEM-FI\endcsname{2.2}
\expandafter\def\csname e@zones@60x4@CEM-FI\endcsname{1.4}
\expandafter\def\csname q@zones@60x4@CEM-FI\endcsname{36.3}
\expandafter\def\csname r@zones@60x8@CEM-FI\endcsname{35.6}
\expandafter\def\csname p@zones@60x8@CEM-FI\endcsname{46.3}
\expandafter\def\csname y@zones@60x8@CEM-FI\endcsname{0.4}
\expandafter\def\csname e@zones@60x8@CEM-FI\endcsname{0.4}
\expandafter\def\csname q@zones@60x8@CEM-FI\endcsname{34.8}
\expandafter\def\csname r@zones@129x4@CEM-FI\endcsname{44.1}
\expandafter\def\csname p@zones@129x4@CEM-FI\endcsname{61.8}
\expandafter\def\csname y@zones@129x4@CEM-FI\endcsname{2.1}
\expandafter\def\csname e@zones@129x4@CEM-FI\endcsname{2.1}
\expandafter\def\csname q@zones@129x4@CEM-FI\endcsname{39.9}
\expandafter\def\csname r@zones@129x8@CEM-FI\endcsname{40.0}
\expandafter\def\csname p@zones@129x8@CEM-FI\endcsname{50.2}
\expandafter\def\csname y@zones@129x8@CEM-FI\endcsname{0.4}
\expandafter\def\csname e@zones@129x8@CEM-FI\endcsname{0.4}
\expandafter\def\csname q@zones@129x8@CEM-FI\endcsname{39.2}
\expandafter\def\csname r@zones@40x4@DataDriven-all\endcsname{63.8}
\expandafter\def\csname p@zones@40x4@DataDriven-all\endcsname{99.7}
\expandafter\def\csname y@zones@40x4@DataDriven-all\endcsname{14.3}
\expandafter\def\csname e@zones@40x4@DataDriven-all\endcsname{15.7}
\expandafter\def\csname q@zones@40x4@DataDriven-all\endcsname{33.8}
\expandafter\def\csname r@zones@40x8@DataDriven-all\endcsname{46.5}
\expandafter\def\csname p@zones@40x8@DataDriven-all\endcsname{69.0}
\expandafter\def\csname y@zones@40x8@DataDriven-all\endcsname{11.4}
\expandafter\def\csname e@zones@40x8@DataDriven-all\endcsname{3.1}
\expandafter\def\csname q@zones@40x8@DataDriven-all\endcsname{32.0}
\expandafter\def\csname r@zones@86x4@DataDriven-all\endcsname{99.6}
\expandafter\def\csname p@zones@86x4@DataDriven-all\endcsname{199.2}
\expandafter\def\csname y@zones@86x4@DataDriven-all\endcsname{29.6}
\expandafter\def\csname e@zones@86x4@DataDriven-all\endcsname{30.5}
\expandafter\def\csname q@zones@86x4@DataDriven-all\endcsname{39.5}
\expandafter\def\csname r@zones@86x8@DataDriven-all\endcsname{64.7}
\expandafter\def\csname p@zones@86x8@DataDriven-all\endcsname{170.1}
\expandafter\def\csname y@zones@86x8@DataDriven-all\endcsname{24.2}
\expandafter\def\csname e@zones@86x8@DataDriven-all\endcsname{2.3}
\expandafter\def\csname q@zones@86x8@DataDriven-all\endcsname{38.2}
\expandafter\def\csname r@zones@60x4@DataDriven-all\endcsname{82.8}
\expandafter\def\csname p@zones@60x4@DataDriven-all\endcsname{130.7}
\expandafter\def\csname y@zones@60x4@DataDriven-all\endcsname{21.4}
\expandafter\def\csname e@zones@60x4@DataDriven-all\endcsname{22.9}
\expandafter\def\csname q@zones@60x4@DataDriven-all\endcsname{38.5}
\expandafter\def\csname r@zones@60x8@DataDriven-all\endcsname{45.5}
\expandafter\def\csname p@zones@60x8@DataDriven-all\endcsname{69.4}
\expandafter\def\csname y@zones@60x8@DataDriven-all\endcsname{9.2}
\expandafter\def\csname e@zones@60x8@DataDriven-all\endcsname{0.8}
\expandafter\def\csname q@zones@60x8@DataDriven-all\endcsname{35.4}
\expandafter\def\csname r@zones@129x4@DataDriven-all\endcsname{147.3}
\expandafter\def\csname p@zones@129x4@DataDriven-all\endcsname{305.3}
\expandafter\def\csname y@zones@129x4@DataDriven-all\endcsname{44.1}
\expandafter\def\csname e@zones@129x4@DataDriven-all\endcsname{58.6}
\expandafter\def\csname q@zones@129x4@DataDriven-all\endcsname{44.5}
\expandafter\def\csname r@zones@129x8@DataDriven-all\endcsname{72.4}
\expandafter\def\csname p@zones@129x8@DataDriven-all\endcsname{200.7}
\expandafter\def\csname y@zones@129x8@DataDriven-all\endcsname{27.4}
\expandafter\def\csname e@zones@129x8@DataDriven-all\endcsname{2.8}
\expandafter\def\csname q@zones@129x8@DataDriven-all\endcsname{42.2}
\expandafter\def\csname r@zones@40x4@CEM-v6\endcsname{35.3}
\expandafter\def\csname p@zones@40x4@CEM-v6\endcsname{49.7}
\expandafter\def\csname y@zones@40x4@CEM-v6\endcsname{1.3}
\expandafter\def\csname e@zones@40x4@CEM-v6\endcsname{1.4}
\expandafter\def\csname q@zones@40x4@CEM-v6\endcsname{32.5}
\expandafter\def\csname r@zones@40x8@CEM-v6\endcsname{32.2}
\expandafter\def\csname p@zones@40x8@CEM-v6\endcsname{41.1}
\expandafter\def\csname y@zones@40x8@CEM-v6\endcsname{0.3}
\expandafter\def\csname e@zones@40x8@CEM-v6\endcsname{0.3}
\expandafter\def\csname q@zones@40x8@CEM-v6\endcsname{31.5}
\expandafter\def\csname r@zones@86x4@CEM-v6\endcsname{41.3}
\expandafter\def\csname p@zones@86x4@CEM-v6\endcsname{58.8}
\expandafter\def\csname y@zones@86x4@CEM-v6\endcsname{1.8}
\expandafter\def\csname e@zones@86x4@CEM-v6\endcsname{3.4}
\expandafter\def\csname q@zones@86x4@CEM-v6\endcsname{36.1}
\expandafter\def\csname r@zones@86x8@CEM-v6\endcsname{36.8}
\expandafter\def\csname p@zones@86x8@CEM-v6\endcsname{47.4}
\expandafter\def\csname y@zones@86x8@CEM-v6\endcsname{0.6}
\expandafter\def\csname e@zones@86x8@CEM-v6\endcsname{0.5}
\expandafter\def\csname q@zones@86x8@CEM-v6\endcsname{35.7}
\expandafter\def\csname r@zones@60x4@CEM-v6\endcsname{42.9}
\expandafter\def\csname p@zones@60x4@CEM-v6\endcsname{65.6}
\expandafter\def\csname y@zones@60x4@CEM-v6\endcsname{4.1}
\expandafter\def\csname e@zones@60x4@CEM-v6\endcsname{2.1}
\expandafter\def\csname q@zones@60x4@CEM-v6\endcsname{36.6}
\expandafter\def\csname r@zones@60x8@CEM-v6\endcsname{36.9}
\expandafter\def\csname p@zones@60x8@CEM-v6\endcsname{50.2}
\expandafter\def\csname y@zones@60x8@CEM-v6\endcsname{1.5}
\expandafter\def\csname e@zones@60x8@CEM-v6\endcsname{0.4}
\expandafter\def\csname q@zones@60x8@CEM-v6\endcsname{35.1}
\expandafter\def\csname r@zones@129x4@CEM-v6\endcsname{43.9}
\expandafter\def\csname p@zones@129x4@CEM-v6\endcsname{62.2}
\expandafter\def\csname y@zones@129x4@CEM-v6\endcsname{2.3}
\expandafter\def\csname e@zones@129x4@CEM-v6\endcsname{2.1}
\expandafter\def\csname q@zones@129x4@CEM-v6\endcsname{39.5}
\expandafter\def\csname r@zones@129x8@CEM-v6\endcsname{40.3}
\expandafter\def\csname p@zones@129x8@CEM-v6\endcsname{50.6}
\expandafter\def\csname y@zones@129x8@CEM-v6\endcsname{0.8}
\expandafter\def\csname e@zones@129x8@CEM-v6\endcsname{0.5}
\expandafter\def\csname q@zones@129x8@CEM-v6\endcsname{39.1}
\expandafter\def\csname r@tail@340x4@CEM\endcsname{39.7}
\expandafter\def\csname p@tail@340x4@CEM\endcsname{53.2}
\expandafter\def\csname r@tail@340x4@Customized\endcsname{89.3}
\expandafter\def\csname p@tail@340x4@Customized\endcsname{135.9}
\expandafter\def\csname r@tail@340x4@DataDriven-all\endcsname{259.9}
\expandafter\def\csname p@tail@340x4@DataDriven-all\endcsname{776.0}
\expandafter\def\csname r@tail@340x4@Random\endcsname{124.7}
\expandafter\def\csname p@tail@340x4@Random\endcsname{204.6}
\expandafter\def\csname r@tail@340x8@CEM\endcsname{36.8}
\expandafter\def\csname p@tail@340x8@CEM\endcsname{47.8}
\expandafter\def\csname r@tail@340x8@Customized\endcsname{38.6}
\expandafter\def\csname p@tail@340x8@Customized\endcsname{53.3}
\expandafter\def\csname r@tail@340x8@DataDriven-all\endcsname{53.6}
\expandafter\def\csname p@tail@340x8@DataDriven-all\endcsname{130.1}
\expandafter\def\csname r@tail@340x8@Random\endcsname{41.8}
\expandafter\def\csname p@tail@340x8@Random\endcsname{67.3}
\expandafter\def\csname r@tail@125x4@CEM\endcsname{48.9}
\expandafter\def\csname p@tail@125x4@CEM\endcsname{99.7}
\expandafter\def\csname r@tail@125x4@Customized\endcsname{83.4}
\expandafter\def\csname p@tail@125x4@Customized\endcsname{126.9}
\expandafter\def\csname r@tail@125x4@DataDriven-all\endcsname{489.5}
\expandafter\def\csname p@tail@125x4@DataDriven-all\endcsname{1056.4}
\expandafter\def\csname r@tail@125x4@Random\endcsname{245.3}
\expandafter\def\csname p@tail@125x4@Random\endcsname{438.1}
\expandafter\def\csname r@tail@30x16@CEM\endcsname{27.6}
\expandafter\def\csname p@tail@30x16@CEM\endcsname{31.4}
\expandafter\def\csname r@tail@30x16@Customized\endcsname{35.5}
\expandafter\def\csname p@tail@30x16@Customized\endcsname{45.5}
\expandafter\def\csname r@tail@30x16@DataDriven-all\endcsname{31.6}
\expandafter\def\csname p@tail@30x16@DataDriven-all\endcsname{49.7}
\expandafter\def\csname r@tail@30x16@Random\endcsname{38.9}
\expandafter\def\csname p@tail@30x16@Random\endcsname{62.4}
\expandafter\def\csname r@nhat@30x4@CEM-Nhat0.8\endcsname{35.9}
\expandafter\def\csname p@nhat@30x4@CEM-Nhat0.8\endcsname{58.4}
\expandafter\def\csname y@nhat@30x4@CEM-Nhat0.8\endcsname{2.6}
\expandafter\def\csname e@nhat@30x4@CEM-Nhat0.8\endcsname{5.3}
\expandafter\def\csname q@nhat@30x4@CEM-Nhat0.8\endcsname{28.1}
\expandafter\def\csname r@nhat@30x8@CEM-Nhat0.8\endcsname{28.1}
\expandafter\def\csname p@nhat@30x8@CEM-Nhat0.8\endcsname{37.1}
\expandafter\def\csname y@nhat@30x8@CEM-Nhat0.8\endcsname{0.8}
\expandafter\def\csname e@nhat@30x8@CEM-Nhat0.8\endcsname{0.9}
\expandafter\def\csname q@nhat@30x8@CEM-Nhat0.8\endcsname{26.4}
\expandafter\def\csname r@nhat@30x12@CEM-Nhat0.8\endcsname{27.4}
\expandafter\def\csname p@nhat@30x12@CEM-Nhat0.8\endcsname{32.7}
\expandafter\def\csname y@nhat@30x12@CEM-Nhat0.8\endcsname{0.3}
\expandafter\def\csname e@nhat@30x12@CEM-Nhat0.8\endcsname{0.3}
\expandafter\def\csname q@nhat@30x12@CEM-Nhat0.8\endcsname{26.8}
\expandafter\def\csname r@nhat@30x16@CEM-Nhat0.8\endcsname{27.5}
\expandafter\def\csname p@nhat@30x16@CEM-Nhat0.8\endcsname{31.6}
\expandafter\def\csname y@nhat@30x16@CEM-Nhat0.8\endcsname{0.1}
\expandafter\def\csname e@nhat@30x16@CEM-Nhat0.8\endcsname{0.2}
\expandafter\def\csname q@nhat@30x16@CEM-Nhat0.8\endcsname{27.2}
\expandafter\def\csname r@nhat@60x4@CEM-Nhat0.8\endcsname{38.8}
\expandafter\def\csname p@nhat@60x4@CEM-Nhat0.8\endcsname{67.1}
\expandafter\def\csname y@nhat@60x4@CEM-Nhat0.8\endcsname{2.5}
\expandafter\def\csname e@nhat@60x4@CEM-Nhat0.8\endcsname{6.7}
\expandafter\def\csname q@nhat@60x4@CEM-Nhat0.8\endcsname{29.5}
\expandafter\def\csname r@nhat@60x8@CEM-Nhat0.8\endcsname{31.7}
\expandafter\def\csname p@nhat@60x8@CEM-Nhat0.8\endcsname{52.6}
\expandafter\def\csname y@nhat@60x8@CEM-Nhat0.8\endcsname{2.1}
\expandafter\def\csname e@nhat@60x8@CEM-Nhat0.8\endcsname{1.8}
\expandafter\def\csname q@nhat@60x8@CEM-Nhat0.8\endcsname{27.7}
\expandafter\def\csname r@nhat@60x12@CEM-Nhat0.8\endcsname{28.5}
\expandafter\def\csname p@nhat@60x12@CEM-Nhat0.8\endcsname{37.5}
\expandafter\def\csname y@nhat@60x12@CEM-Nhat0.8\endcsname{0.4}
\expandafter\def\csname e@nhat@60x12@CEM-Nhat0.8\endcsname{0.6}
\expandafter\def\csname q@nhat@60x12@CEM-Nhat0.8\endcsname{27.5}
\expandafter\def\csname r@nhat@60x16@CEM-Nhat0.8\endcsname{28.2}
\expandafter\def\csname p@nhat@60x16@CEM-Nhat0.8\endcsname{34.5}
\expandafter\def\csname y@nhat@60x16@CEM-Nhat0.8\endcsname{0.2}
\expandafter\def\csname e@nhat@60x16@CEM-Nhat0.8\endcsname{0.2}
\expandafter\def\csname q@nhat@60x16@CEM-Nhat0.8\endcsname{27.8}
\expandafter\def\csname r@nhat@125x4@CEM-Nhat0.8\endcsname{52.1}
\expandafter\def\csname p@nhat@125x4@CEM-Nhat0.8\endcsname{115.8}
\expandafter\def\csname y@nhat@125x4@CEM-Nhat0.8\endcsname{3.5}
\expandafter\def\csname e@nhat@125x4@CEM-Nhat0.8\endcsname{15.6}
\expandafter\def\csname q@nhat@125x4@CEM-Nhat0.8\endcsname{33.0}
\expandafter\def\csname r@nhat@125x8@CEM-Nhat0.8\endcsname{42.5}
\expandafter\def\csname p@nhat@125x8@CEM-Nhat0.8\endcsname{100.1}
\expandafter\def\csname y@nhat@125x8@CEM-Nhat0.8\endcsname{5.5}
\expandafter\def\csname e@nhat@125x8@CEM-Nhat0.8\endcsname{4.0}
\expandafter\def\csname q@nhat@125x8@CEM-Nhat0.8\endcsname{33.0}
\expandafter\def\csname r@nhat@125x12@CEM-Nhat0.8\endcsname{34.7}
\expandafter\def\csname p@nhat@125x12@CEM-Nhat0.8\endcsname{50.8}
\expandafter\def\csname y@nhat@125x12@CEM-Nhat0.8\endcsname{1.3}
\expandafter\def\csname e@nhat@125x12@CEM-Nhat0.8\endcsname{0.9}
\expandafter\def\csname q@nhat@125x12@CEM-Nhat0.8\endcsname{32.5}
\expandafter\def\csname r@nhat@125x16@CEM-Nhat0.8\endcsname{33.3}
\expandafter\def\csname p@nhat@125x16@CEM-Nhat0.8\endcsname{43.3}
\expandafter\def\csname y@nhat@125x16@CEM-Nhat0.8\endcsname{0.5}
\expandafter\def\csname e@nhat@125x16@CEM-Nhat0.8\endcsname{0.4}
\expandafter\def\csname q@nhat@125x16@CEM-Nhat0.8\endcsname{32.4}
\expandafter\def\csname r@nhat@85x4@CEM-Nhat0.8\endcsname{33.9}
\expandafter\def\csname p@nhat@85x4@CEM-Nhat0.8\endcsname{54.5}
\expandafter\def\csname y@nhat@85x4@CEM-Nhat0.8\endcsname{1.3}
\expandafter\def\csname e@nhat@85x4@CEM-Nhat0.8\endcsname{3.3}
\expandafter\def\csname q@nhat@85x4@CEM-Nhat0.8\endcsname{29.3}
\expandafter\def\csname r@nhat@85x8@CEM-Nhat0.8\endcsname{28.8}
\expandafter\def\csname p@nhat@85x8@CEM-Nhat0.8\endcsname{37.9}
\expandafter\def\csname y@nhat@85x8@CEM-Nhat0.8\endcsname{0.2}
\expandafter\def\csname e@nhat@85x8@CEM-Nhat0.8\endcsname{0.5}
\expandafter\def\csname q@nhat@85x8@CEM-Nhat0.8\endcsname{28.1}
\expandafter\def\csname r@nhat@170x4@CEM-Nhat0.8\endcsname{38.5}
\expandafter\def\csname p@nhat@170x4@CEM-Nhat0.8\endcsname{67.1}
\expandafter\def\csname y@nhat@170x4@CEM-Nhat0.8\endcsname{2.0}
\expandafter\def\csname e@nhat@170x4@CEM-Nhat0.8\endcsname{4.4}
\expandafter\def\csname q@nhat@170x4@CEM-Nhat0.8\endcsname{32.1}
\expandafter\def\csname r@nhat@170x8@CEM-Nhat0.8\endcsname{32.0}
\expandafter\def\csname p@nhat@170x8@CEM-Nhat0.8\endcsname{42.8}
\expandafter\def\csname y@nhat@170x8@CEM-Nhat0.8\endcsname{0.6}
\expandafter\def\csname e@nhat@170x8@CEM-Nhat0.8\endcsname{0.6}
\expandafter\def\csname q@nhat@170x8@CEM-Nhat0.8\endcsname{30.8}
\expandafter\def\csname r@nhat@340x4@CEM-Nhat0.8\endcsname{40.1}
\expandafter\def\csname p@nhat@340x4@CEM-Nhat0.8\endcsname{56.2}
\expandafter\def\csname y@nhat@340x4@CEM-Nhat0.8\endcsname{1.4}
\expandafter\def\csname e@nhat@340x4@CEM-Nhat0.8\endcsname{2.7}
\expandafter\def\csname q@nhat@340x4@CEM-Nhat0.8\endcsname{36.0}
\expandafter\def\csname r@nhat@340x8@CEM-Nhat0.8\endcsname{36.8}
\expandafter\def\csname p@nhat@340x8@CEM-Nhat0.8\endcsname{48.6}
\expandafter\def\csname y@nhat@340x8@CEM-Nhat0.8\endcsname{0.6}
\expandafter\def\csname e@nhat@340x8@CEM-Nhat0.8\endcsname{0.4}
\expandafter\def\csname q@nhat@340x8@CEM-Nhat0.8\endcsname{35.8}
\expandafter\def\csname r@nhat@30x4@CEM-Nhat1.2\endcsname{37.4}
\expandafter\def\csname p@nhat@30x4@CEM-Nhat1.2\endcsname{56.1}
\expandafter\def\csname y@nhat@30x4@CEM-Nhat1.2\endcsname{1.5}
\expandafter\def\csname e@nhat@30x4@CEM-Nhat1.2\endcsname{6.8}
\expandafter\def\csname q@nhat@30x4@CEM-Nhat1.2\endcsname{29.0}
\expandafter\def\csname r@nhat@30x8@CEM-Nhat1.2\endcsname{28.2}
\expandafter\def\csname p@nhat@30x8@CEM-Nhat1.2\endcsname{36.7}
\expandafter\def\csname y@nhat@30x8@CEM-Nhat1.2\endcsname{0.5}
\expandafter\def\csname e@nhat@30x8@CEM-Nhat1.2\endcsname{0.9}
\expandafter\def\csname q@nhat@30x8@CEM-Nhat1.2\endcsname{26.8}
\expandafter\def\csname r@nhat@30x12@CEM-Nhat1.2\endcsname{27.7}
\expandafter\def\csname p@nhat@30x12@CEM-Nhat1.2\endcsname{33.2}
\expandafter\def\csname y@nhat@30x12@CEM-Nhat1.2\endcsname{0.3}
\expandafter\def\csname e@nhat@30x12@CEM-Nhat1.2\endcsname{0.3}
\expandafter\def\csname q@nhat@30x12@CEM-Nhat1.2\endcsname{27.1}
\expandafter\def\csname r@nhat@30x16@CEM-Nhat1.2\endcsname{27.8}
\expandafter\def\csname p@nhat@30x16@CEM-Nhat1.2\endcsname{31.6}
\expandafter\def\csname y@nhat@30x16@CEM-Nhat1.2\endcsname{0.1}
\expandafter\def\csname e@nhat@30x16@CEM-Nhat1.2\endcsname{0.2}
\expandafter\def\csname q@nhat@30x16@CEM-Nhat1.2\endcsname{27.6}
\expandafter\def\csname r@nhat@60x4@CEM-Nhat1.2\endcsname{35.9}
\expandafter\def\csname p@nhat@60x4@CEM-Nhat1.2\endcsname{54.2}
\expandafter\def\csname y@nhat@60x4@CEM-Nhat1.2\endcsname{0.6}
\expandafter\def\csname e@nhat@60x4@CEM-Nhat1.2\endcsname{3.9}
\expandafter\def\csname q@nhat@60x4@CEM-Nhat1.2\endcsname{31.4}
\expandafter\def\csname r@nhat@60x8@CEM-Nhat1.2\endcsname{32.0}
\expandafter\def\csname p@nhat@60x8@CEM-Nhat1.2\endcsname{43.2}
\expandafter\def\csname y@nhat@60x8@CEM-Nhat1.2\endcsname{0.3}
\expandafter\def\csname e@nhat@60x8@CEM-Nhat1.2\endcsname{0.6}
\expandafter\def\csname q@nhat@60x8@CEM-Nhat1.2\endcsname{31.0}
\expandafter\def\csname r@nhat@60x12@CEM-Nhat1.2\endcsname{33.4}
\expandafter\def\csname p@nhat@60x12@CEM-Nhat1.2\endcsname{42.8}
\expandafter\def\csname y@nhat@60x12@CEM-Nhat1.2\endcsname{0.0}
\expandafter\def\csname e@nhat@60x12@CEM-Nhat1.2\endcsname{0.2}
\expandafter\def\csname q@nhat@60x12@CEM-Nhat1.2\endcsname{33.1}
\expandafter\def\csname r@nhat@60x16@CEM-Nhat1.2\endcsname{34.1}
\expandafter\def\csname p@nhat@60x16@CEM-Nhat1.2\endcsname{43.1}
\expandafter\def\csname y@nhat@60x16@CEM-Nhat1.2\endcsname{0.0}
\expandafter\def\csname e@nhat@60x16@CEM-Nhat1.2\endcsname{0.2}
\expandafter\def\csname q@nhat@60x16@CEM-Nhat1.2\endcsname{33.9}
\expandafter\def\csname r@nhat@125x4@CEM-Nhat1.2\endcsname{49.1}
\expandafter\def\csname p@nhat@125x4@CEM-Nhat1.2\endcsname{99.9}
\expandafter\def\csname y@nhat@125x4@CEM-Nhat1.2\endcsname{2.5}
\expandafter\def\csname e@nhat@125x4@CEM-Nhat1.2\endcsname{13.8}
\expandafter\def\csname q@nhat@125x4@CEM-Nhat1.2\endcsname{32.9}
\expandafter\def\csname r@nhat@125x8@CEM-Nhat1.2\endcsname{34.8}
\expandafter\def\csname p@nhat@125x8@CEM-Nhat1.2\endcsname{47.8}
\expandafter\def\csname y@nhat@125x8@CEM-Nhat1.2\endcsname{0.8}
\expandafter\def\csname e@nhat@125x8@CEM-Nhat1.2\endcsname{1.5}
\expandafter\def\csname q@nhat@125x8@CEM-Nhat1.2\endcsname{32.5}
\expandafter\def\csname r@nhat@125x12@CEM-Nhat1.2\endcsname{33.8}
\expandafter\def\csname p@nhat@125x12@CEM-Nhat1.2\endcsname{44.1}
\expandafter\def\csname y@nhat@125x12@CEM-Nhat1.2\endcsname{0.7}
\expandafter\def\csname e@nhat@125x12@CEM-Nhat1.2\endcsname{0.7}
\expandafter\def\csname q@nhat@125x12@CEM-Nhat1.2\endcsname{32.4}
\expandafter\def\csname r@nhat@125x16@CEM-Nhat1.2\endcsname{33.3}
\expandafter\def\csname p@nhat@125x16@CEM-Nhat1.2\endcsname{42.8}
\expandafter\def\csname y@nhat@125x16@CEM-Nhat1.2\endcsname{0.5}
\expandafter\def\csname e@nhat@125x16@CEM-Nhat1.2\endcsname{0.4}
\expandafter\def\csname q@nhat@125x16@CEM-Nhat1.2\endcsname{32.4}
\expandafter\def\csname r@nhat@85x4@CEM-Nhat1.2\endcsname{33.7}
\expandafter\def\csname p@nhat@85x4@CEM-Nhat1.2\endcsname{52.1}
\expandafter\def\csname y@nhat@85x4@CEM-Nhat1.2\endcsname{0.8}
\expandafter\def\csname e@nhat@85x4@CEM-Nhat1.2\endcsname{3.0}
\expandafter\def\csname q@nhat@85x4@CEM-Nhat1.2\endcsname{29.9}
\expandafter\def\csname r@nhat@85x8@CEM-Nhat1.2\endcsname{29.0}
\expandafter\def\csname p@nhat@85x8@CEM-Nhat1.2\endcsname{38.0}
\expandafter\def\csname y@nhat@85x8@CEM-Nhat1.2\endcsname{0.1}
\expandafter\def\csname e@nhat@85x8@CEM-Nhat1.2\endcsname{0.5}
\expandafter\def\csname q@nhat@85x8@CEM-Nhat1.2\endcsname{28.4}
\expandafter\def\csname r@nhat@170x4@CEM-Nhat1.2\endcsname{37.8}
\expandafter\def\csname p@nhat@170x4@CEM-Nhat1.2\endcsname{50.6}
\expandafter\def\csname y@nhat@170x4@CEM-Nhat1.2\endcsname{0.1}
\expandafter\def\csname e@nhat@170x4@CEM-Nhat1.2\endcsname{1.8}
\expandafter\def\csname q@nhat@170x4@CEM-Nhat1.2\endcsname{35.9}
\expandafter\def\csname r@nhat@170x8@CEM-Nhat1.2\endcsname{35.4}
\expandafter\def\csname p@nhat@170x8@CEM-Nhat1.2\endcsname{45.8}
\expandafter\def\csname y@nhat@170x8@CEM-Nhat1.2\endcsname{0.0}
\expandafter\def\csname e@nhat@170x8@CEM-Nhat1.2\endcsname{0.4}
\expandafter\def\csname q@nhat@170x8@CEM-Nhat1.2\endcsname{35.0}
\expandafter\def\csname r@nhat@340x4@CEM-Nhat1.2\endcsname{39.7}
\expandafter\def\csname p@nhat@340x4@CEM-Nhat1.2\endcsname{53.2}
\expandafter\def\csname y@nhat@340x4@CEM-Nhat1.2\endcsname{0.5}
\expandafter\def\csname e@nhat@340x4@CEM-Nhat1.2\endcsname{3.3}
\expandafter\def\csname q@nhat@340x4@CEM-Nhat1.2\endcsname{35.9}
\expandafter\def\csname r@nhat@340x8@CEM-Nhat1.2\endcsname{36.8}
\expandafter\def\csname p@nhat@340x8@CEM-Nhat1.2\endcsname{47.8}
\expandafter\def\csname y@nhat@340x8@CEM-Nhat1.2\endcsname{0.3}
\expandafter\def\csname e@nhat@340x8@CEM-Nhat1.2\endcsname{0.8}
\expandafter\def\csname q@nhat@340x8@CEM-Nhat1.2\endcsname{35.7}
\expandafter\def\csname r@fixed@30x4@Random\endcsname{82.8}
\expandafter\def\csname y@fixed@30x4@Random\endcsname{15.9}
\expandafter\def\csname e@fixed@30x4@Random\endcsname{32.9}
\expandafter\def\csname q@fixed@30x4@Random\endcsname{34.1}
\expandafter\def\csname r@fixed@30x4@Closest\endcsname{139.4}
\expandafter\def\csname y@fixed@30x4@Closest\endcsname{24.0}
\expandafter\def\csname e@fixed@30x4@Closest\endcsname{87.1}
\expandafter\def\csname q@fixed@30x4@Closest\endcsname{28.2}
\expandafter\def\csname r@fixed@30x4@Customized\endcsname{45.5}
\expandafter\def\csname y@fixed@30x4@Customized\endcsname{2.7}
\expandafter\def\csname e@fixed@30x4@Customized\endcsname{9.1}
\expandafter\def\csname q@fixed@30x4@Customized\endcsname{33.7}
\expandafter\def\csname r@fixed@30x8@Random\endcsname{45.0}
\expandafter\def\csname y@fixed@30x8@Random\endcsname{9.6}
\expandafter\def\csname e@fixed@30x8@Random\endcsname{2.1}
\expandafter\def\csname q@fixed@30x8@Random\endcsname{33.3}
\expandafter\def\csname r@fixed@30x8@Closest\endcsname{81.4}
\expandafter\def\csname y@fixed@30x8@Closest\endcsname{23.9}
\expandafter\def\csname e@fixed@30x8@Closest\endcsname{29.2}
\expandafter\def\csname q@fixed@30x8@Closest\endcsname{28.2}
\expandafter\def\csname r@fixed@30x8@Customized\endcsname{35.0}
\expandafter\def\csname y@fixed@30x8@Customized\endcsname{1.5}
\expandafter\def\csname e@fixed@30x8@Customized\endcsname{0.3}
\expandafter\def\csname q@fixed@30x8@Customized\endcsname{33.2}
\expandafter\def\csname r@fixed@125x4@Random\endcsname{245.7}
\expandafter\def\csname y@fixed@125x4@Random\endcsname{18.1}
\expandafter\def\csname e@fixed@125x4@Random\endcsname{192.8}
\expandafter\def\csname q@fixed@125x4@Random\endcsname{34.8}
\expandafter\def\csname r@fixed@125x4@Closest\endcsname{562.8}
\expandafter\def\csname y@fixed@125x4@Closest\endcsname{53.9}
\expandafter\def\csname e@fixed@125x4@Closest\endcsname{466.6}
\expandafter\def\csname q@fixed@125x4@Closest\endcsname{42.3}
\expandafter\def\csname r@fixed@125x4@Customized\endcsname{71.6}
\expandafter\def\csname y@fixed@125x4@Customized\endcsname{3.9}
\expandafter\def\csname e@fixed@125x4@Customized\endcsname{34.7}
\expandafter\def\csname q@fixed@125x4@Customized\endcsname{33.0}
\expandafter\def\csname r@fixed@125x8@Random\endcsname{52.7}
\expandafter\def\csname y@fixed@125x8@Random\endcsname{12.3}
\expandafter\def\csname e@fixed@125x8@Random\endcsname{6.4}
\expandafter\def\csname q@fixed@125x8@Random\endcsname{34.0}
\expandafter\def\csname r@fixed@125x8@Closest\endcsname{314.8}
\expandafter\def\csname y@fixed@125x8@Closest\endcsname{53.9}
\expandafter\def\csname e@fixed@125x8@Closest\endcsname{218.7}
\expandafter\def\csname q@fixed@125x8@Closest\endcsname{42.3}
\expandafter\def\csname r@fixed@125x8@Customized\endcsname{35.3}
\expandafter\def\csname y@fixed@125x8@Customized\endcsname{1.9}
\expandafter\def\csname e@fixed@125x8@Customized\endcsname{0.7}
\expandafter\def\csname q@fixed@125x8@Customized\endcsname{32.6}
\expandafter\def\csname r@fixed@85x4@Random\endcsname{64.2}
\expandafter\def\csname y@fixed@85x4@Random\endcsname{8.0}
\expandafter\def\csname e@fixed@85x4@Random\endcsname{19.6}
\expandafter\def\csname q@fixed@85x4@Random\endcsname{36.6}
\expandafter\def\csname r@fixed@85x4@Closest\endcsname{282.9}
\expandafter\def\csname y@fixed@85x4@Closest\endcsname{25.9}
\expandafter\def\csname e@fixed@85x4@Closest\endcsname{226.3}
\expandafter\def\csname q@fixed@85x4@Closest\endcsname{30.7}
\expandafter\def\csname r@fixed@85x4@Customized\endcsname{67.6}
\expandafter\def\csname y@fixed@85x4@Customized\endcsname{3.0}
\expandafter\def\csname e@fixed@85x4@Customized\endcsname{32.7}
\expandafter\def\csname q@fixed@85x4@Customized\endcsname{31.8}
\expandafter\def\csname r@fixed@85x8@Random\endcsname{38.2}
\expandafter\def\csname y@fixed@85x8@Random\endcsname{2.4}
\expandafter\def\csname e@fixed@85x8@Random\endcsname{0.3}
\expandafter\def\csname q@fixed@85x8@Random\endcsname{35.5}
\expandafter\def\csname r@fixed@85x8@Closest\endcsname{114.9}
\expandafter\def\csname y@fixed@85x8@Closest\endcsname{25.8}
\expandafter\def\csname e@fixed@85x8@Closest\endcsname{58.3}
\expandafter\def\csname q@fixed@85x8@Closest\endcsname{30.7}
\expandafter\def\csname r@fixed@85x8@Customized\endcsname{34.2}
\expandafter\def\csname y@fixed@85x8@Customized\endcsname{2.0}
\expandafter\def\csname e@fixed@85x8@Customized\endcsname{1.1}
\expandafter\def\csname q@fixed@85x8@Customized\endcsname{31.2}
\expandafter\def\csname r@fixed@340x4@Random\endcsname{105.9}
\expandafter\def\csname y@fixed@340x4@Random\endcsname{9.1}
\expandafter\def\csname e@fixed@340x4@Random\endcsname{59.6}
\expandafter\def\csname q@fixed@340x4@Random\endcsname{37.2}
\expandafter\def\csname r@fixed@340x4@Closest\endcsname{655.5}
\expandafter\def\csname y@fixed@340x4@Closest\endcsname{30.4}
\expandafter\def\csname e@fixed@340x4@Closest\endcsname{585.0}
\expandafter\def\csname q@fixed@340x4@Closest\endcsname{40.1}
\expandafter\def\csname r@fixed@340x4@Customized\endcsname{61.4}
\expandafter\def\csname y@fixed@340x4@Customized\endcsname{6.4}
\expandafter\def\csname e@fixed@340x4@Customized\endcsname{18.2}
\expandafter\def\csname q@fixed@340x4@Customized\endcsname{36.7}
\expandafter\def\csname r@fixed@340x8@Random\endcsname{38.3}
\expandafter\def\csname y@fixed@340x8@Random\endcsname{2.2}
\expandafter\def\csname e@fixed@340x8@Random\endcsname{0.2}
\expandafter\def\csname q@fixed@340x8@Random\endcsname{35.8}
\expandafter\def\csname r@fixed@340x8@Closest\endcsname{80.0}
\expandafter\def\csname y@fixed@340x8@Closest\endcsname{17.9}
\expandafter\def\csname e@fixed@340x8@Closest\endcsname{24.3}
\expandafter\def\csname q@fixed@340x8@Closest\endcsname{37.8}
\expandafter\def\csname r@fixed@340x8@Customized\endcsname{37.4}
\expandafter\def\csname y@fixed@340x8@Customized\endcsname{1.1}
\expandafter\def\csname e@fixed@340x8@Customized\endcsname{0.4}
\expandafter\def\csname q@fixed@340x8@Customized\endcsname{35.9}
\expandafter\def\csname r@fixed@30x4@CEM\endcsname{25.7}
\expandafter\def\csname p@fixed@30x4@CEM\endcsname{31.3}
\expandafter\def\csname y@fixed@30x4@CEM\endcsname{0.0}
\expandafter\def\csname e@fixed@30x4@CEM\endcsname{0.0}
\expandafter\def\csname q@fixed@30x4@CEM\endcsname{25.7}
\expandafter\def\csname r@fixed@30x8@CEM\endcsname{25.6}
\expandafter\def\csname p@fixed@30x8@CEM\endcsname{30.9}
\expandafter\def\csname y@fixed@30x8@CEM\endcsname{0.0}
\expandafter\def\csname e@fixed@30x8@CEM\endcsname{0.1}
\expandafter\def\csname q@fixed@30x8@CEM\endcsname{25.6}
\expandafter\def\csname r@fixed@125x4@CEM\endcsname{37.6}
\expandafter\def\csname p@fixed@125x4@CEM\endcsname{58.5}
\expandafter\def\csname y@fixed@125x4@CEM\endcsname{1.6}
\expandafter\def\csname e@fixed@125x4@CEM\endcsname{3.4}
\expandafter\def\csname q@fixed@125x4@CEM\endcsname{32.6}
\expandafter\def\csname r@fixed@125x8@CEM\endcsname{33.7}
\expandafter\def\csname p@fixed@125x8@CEM\endcsname{43.2}
\expandafter\def\csname y@fixed@125x8@CEM\endcsname{0.9}
\expandafter\def\csname e@fixed@125x8@CEM\endcsname{0.4}
\expandafter\def\csname q@fixed@125x8@CEM\endcsname{32.3}
\expandafter\def\csname r@fixed@85x4@CEM\endcsname{29.7}
\expandafter\def\csname p@fixed@85x4@CEM\endcsname{44.8}
\expandafter\def\csname y@fixed@85x4@CEM\endcsname{1.3}
\expandafter\def\csname e@fixed@85x4@CEM\endcsname{0.6}
\expandafter\def\csname q@fixed@85x4@CEM\endcsname{27.8}
\expandafter\def\csname r@fixed@85x8@CEM\endcsname{28.0}
\expandafter\def\csname p@fixed@85x8@CEM\endcsname{35.6}
\expandafter\def\csname y@fixed@85x8@CEM\endcsname{0.0}
\expandafter\def\csname e@fixed@85x8@CEM\endcsname{0.0}
\expandafter\def\csname q@fixed@85x8@CEM\endcsname{27.9}
\expandafter\def\csname r@fixed@340x4@CEM\endcsname{37.4}
\expandafter\def\csname p@fixed@340x4@CEM\endcsname{49.2}
\expandafter\def\csname y@fixed@340x4@CEM\endcsname{0.5}
\expandafter\def\csname e@fixed@340x4@CEM\endcsname{1.3}
\expandafter\def\csname q@fixed@340x4@CEM\endcsname{35.6}
\expandafter\def\csname r@fixed@340x8@CEM\endcsname{35.8}
\expandafter\def\csname p@fixed@340x8@CEM\endcsname{46.6}
\expandafter\def\csname y@fixed@340x8@CEM\endcsname{0.1}
\expandafter\def\csname e@fixed@340x8@CEM\endcsname{0.1}
\expandafter\def\csname q@fixed@340x8@CEM\endcsname{35.6}
\expandafter\def\csname r@fixed@30x4@DataDriven-all\endcsname{119.9}
\expandafter\def\csname p@fixed@30x4@DataDriven-all\endcsname{225.5}
\expandafter\def\csname y@fixed@30x4@DataDriven-all\endcsname{18.9}
\expandafter\def\csname e@fixed@30x4@DataDriven-all\endcsname{72.9}
\expandafter\def\csname q@fixed@30x4@DataDriven-all\endcsname{28.1}
\expandafter\def\csname r@fixed@30x8@DataDriven-all\endcsname{83.5}
\expandafter\def\csname p@fixed@30x8@DataDriven-all\endcsname{124.3}
\expandafter\def\csname y@fixed@30x8@DataDriven-all\endcsname{19.3}
\expandafter\def\csname e@fixed@30x8@DataDriven-all\endcsname{37.0}
\expandafter\def\csname q@fixed@30x8@DataDriven-all\endcsname{27.2}
\expandafter\def\csname r@fixed@125x4@DataDriven-all\endcsname{432.8}
\expandafter\def\csname p@fixed@125x4@DataDriven-all\endcsname{933.6}
\expandafter\def\csname y@fixed@125x4@DataDriven-all\endcsname{58.9}
\expandafter\def\csname e@fixed@125x4@DataDriven-all\endcsname{335.6}
\expandafter\def\csname q@fixed@125x4@DataDriven-all\endcsname{38.3}
\expandafter\def\csname r@fixed@125x8@DataDriven-all\endcsname{272.8}
\expandafter\def\csname p@fixed@125x8@DataDriven-all\endcsname{532.3}
\expandafter\def\csname y@fixed@125x8@DataDriven-all\endcsname{54.1}
\expandafter\def\csname e@fixed@125x8@DataDriven-all\endcsname{179.0}
\expandafter\def\csname q@fixed@125x8@DataDriven-all\endcsname{39.7}
\expandafter\def\csname r@fixed@85x4@DataDriven-all\endcsname{112.2}
\expandafter\def\csname p@fixed@85x4@DataDriven-all\endcsname{158.0}
\expandafter\def\csname y@fixed@85x4@DataDriven-all\endcsname{15.9}
\expandafter\def\csname e@fixed@85x4@DataDriven-all\endcsname{62.4}
\expandafter\def\csname q@fixed@85x4@DataDriven-all\endcsname{33.8}
\expandafter\def\csname r@fixed@85x8@DataDriven-all\endcsname{33.9}
\expandafter\def\csname p@fixed@85x8@DataDriven-all\endcsname{59.5}
\expandafter\def\csname y@fixed@85x8@DataDriven-all\endcsname{3.6}
\expandafter\def\csname e@fixed@85x8@DataDriven-all\endcsname{2.8}
\expandafter\def\csname q@fixed@85x8@DataDriven-all\endcsname{27.4}
\expandafter\def\csname r@fixed@340x4@DataDriven-all\endcsname{264.2}
\expandafter\def\csname p@fixed@340x4@DataDriven-all\endcsname{770.6}
\expandafter\def\csname y@fixed@340x4@DataDriven-all\endcsname{35.8}
\expandafter\def\csname e@fixed@340x4@DataDriven-all\endcsname{188.4}
\expandafter\def\csname q@fixed@340x4@DataDriven-all\endcsname{40.1}
\expandafter\def\csname r@fixed@340x8@DataDriven-all\endcsname{42.2}
\expandafter\def\csname p@fixed@340x8@DataDriven-all\endcsname{71.0}
\expandafter\def\csname y@fixed@340x8@DataDriven-all\endcsname{5.1}
\expandafter\def\csname e@fixed@340x8@DataDriven-all\endcsname{0.8}
\expandafter\def\csname q@fixed@340x8@DataDriven-all\endcsname{36.3}
\expandafter\def\csname r@fixed@30x4@CEM-v6\endcsname{28.8}
\expandafter\def\csname p@fixed@30x4@CEM-v6\endcsname{38.4}
\expandafter\def\csname y@fixed@30x4@CEM-v6\endcsname{0.5}
\expandafter\def\csname e@fixed@30x4@CEM-v6\endcsname{1.8}
\expandafter\def\csname q@fixed@30x4@CEM-v6\endcsname{26.5}
\expandafter\def\csname r@fixed@30x8@CEM-v6\endcsname{26.4}
\expandafter\def\csname p@fixed@30x8@CEM-v6\endcsname{38.0}
\expandafter\def\csname y@fixed@30x8@CEM-v6\endcsname{0.5}
\expandafter\def\csname e@fixed@30x8@CEM-v6\endcsname{0.4}
\expandafter\def\csname q@fixed@30x8@CEM-v6\endcsname{25.6}
\expandafter\def\csname r@fixed@125x4@CEM-v6\endcsname{41.6}
\expandafter\def\csname p@fixed@125x4@CEM-v6\endcsname{76.9}
\expandafter\def\csname y@fixed@125x4@CEM-v6\endcsname{2.7}
\expandafter\def\csname e@fixed@125x4@CEM-v6\endcsname{6.3}
\expandafter\def\csname q@fixed@125x4@CEM-v6\endcsname{32.7}
\expandafter\def\csname r@fixed@125x8@CEM-v6\endcsname{33.5}
\expandafter\def\csname p@fixed@125x8@CEM-v6\endcsname{43.7}
\expandafter\def\csname y@fixed@125x8@CEM-v6\endcsname{0.9}
\expandafter\def\csname e@fixed@125x8@CEM-v6\endcsname{0.2}
\expandafter\def\csname q@fixed@125x8@CEM-v6\endcsname{32.4}
\expandafter\def\csname r@fixed@85x4@CEM-v6\endcsname{28.1}
\expandafter\def\csname p@fixed@85x4@CEM-v6\endcsname{36.1}
\expandafter\def\csname y@fixed@85x4@CEM-v6\endcsname{0.1}
\expandafter\def\csname e@fixed@85x4@CEM-v6\endcsname{0.1}
\expandafter\def\csname q@fixed@85x4@CEM-v6\endcsname{27.9}
\expandafter\def\csname r@fixed@85x8@CEM-v6\endcsname{27.7}
\expandafter\def\csname p@fixed@85x8@CEM-v6\endcsname{35.2}
\expandafter\def\csname y@fixed@85x8@CEM-v6\endcsname{0.0}
\expandafter\def\csname e@fixed@85x8@CEM-v6\endcsname{0.0}
\expandafter\def\csname q@fixed@85x8@CEM-v6\endcsname{27.7}
\expandafter\def\csname r@fixed@340x4@CEM-v6\endcsname{36.7}
\expandafter\def\csname p@fixed@340x4@CEM-v6\endcsname{47.4}
\expandafter\def\csname y@fixed@340x4@CEM-v6\endcsname{0.4}
\expandafter\def\csname e@fixed@340x4@CEM-v6\endcsname{0.7}
\expandafter\def\csname q@fixed@340x4@CEM-v6\endcsname{35.6}
\expandafter\def\csname r@fixed@340x8@CEM-v6\endcsname{36.1}
\expandafter\def\csname p@fixed@340x8@CEM-v6\endcsname{47.0}
\expandafter\def\csname y@fixed@340x8@CEM-v6\endcsname{0.3}
\expandafter\def\csname e@fixed@340x8@CEM-v6\endcsname{0.2}
\expandafter\def\csname q@fixed@340x8@CEM-v6\endcsname{35.6}
\expandafter\def\csname r@abl3@30x16@abl-noI\endcsname{35.2}
\expandafter\def\csname p@abl3@30x16@abl-noI\endcsname{57.8}
\expandafter\def\csname y@abl3@30x16@abl-noI\endcsname{6.5}
\expandafter\def\csname e@abl3@30x16@abl-noI\endcsname{2.6}
\expandafter\def\csname q@abl3@30x16@abl-noI\endcsname{26.1}
\expandafter\def\csname r@abl3@30x4@abl-noI\endcsname{107.4}
\expandafter\def\csname p@abl3@30x4@abl-noI\endcsname{171.7}
\expandafter\def\csname y@abl3@30x4@abl-noI\endcsname{16.0}
\expandafter\def\csname e@abl3@30x4@abl-noI\endcsname{64.4}
\expandafter\def\csname q@abl3@30x4@abl-noI\endcsname{27.1}
\expandafter\def\csname r@abl3@60x8@abl-noI\endcsname{88.5}
\expandafter\def\csname p@abl3@60x8@abl-noI\endcsname{168.5}
\expandafter\def\csname y@abl3@60x8@abl-noI\endcsname{23.6}
\expandafter\def\csname e@abl3@60x8@abl-noI\endcsname{34.6}
\expandafter\def\csname q@abl3@60x8@abl-noI\endcsname{30.2}
\expandafter\def\csname r@abl3@125x4@abl-noI\endcsname{454.4}
\expandafter\def\csname p@abl3@125x4@abl-noI\endcsname{915.4}
\expandafter\def\csname y@abl3@125x4@abl-noI\endcsname{49.6}
\expandafter\def\csname e@abl3@125x4@abl-noI\endcsname{365.3}
\expandafter\def\csname q@abl3@125x4@abl-noI\endcsname{39.5}
\expandafter\def\csname r@abl3@125x12@abl-noI\endcsname{89.2}
\expandafter\def\csname p@abl3@125x12@abl-noI\endcsname{186.2}
\expandafter\def\csname y@abl3@125x12@abl-noI\endcsname{32.3}
\expandafter\def\csname e@abl3@125x12@abl-noI\endcsname{20.5}
\expandafter\def\csname q@abl3@125x12@abl-noI\endcsname{36.4}
\expandafter\def\csname r@abl3@30x16@abl-noBin\endcsname{37.2}
\expandafter\def\csname p@abl3@30x16@abl-noBin\endcsname{48.4}
\expandafter\def\csname y@abl3@30x16@abl-noBin\endcsname{1.5}
\expandafter\def\csname e@abl3@30x16@abl-noBin\endcsname{0.3}
\expandafter\def\csname q@abl3@30x16@abl-noBin\endcsname{35.3}
\expandafter\def\csname r@abl3@30x4@abl-noBin\endcsname{41.9}
\expandafter\def\csname p@abl3@30x4@abl-noBin\endcsname{60.4}
\expandafter\def\csname y@abl3@30x4@abl-noBin\endcsname{3.3}
\expandafter\def\csname e@abl3@30x4@abl-noBin\endcsname{3.5}
\expandafter\def\csname q@abl3@30x4@abl-noBin\endcsname{35.2}
\expandafter\def\csname r@abl3@60x8@abl-noBin\endcsname{40.2}
\expandafter\def\csname p@abl3@60x8@abl-noBin\endcsname{56.5}
\expandafter\def\csname y@abl3@60x8@abl-noBin\endcsname{2.6}
\expandafter\def\csname e@abl3@60x8@abl-noBin\endcsname{0.8}
\expandafter\def\csname q@abl3@60x8@abl-noBin\endcsname{36.7}
\expandafter\def\csname r@abl3@125x4@abl-noBin\endcsname{70.6}
\expandafter\def\csname p@abl3@125x4@abl-noBin\endcsname{143.6}
\expandafter\def\csname y@abl3@125x4@abl-noBin\endcsname{5.9}
\expandafter\def\csname e@abl3@125x4@abl-noBin\endcsname{31.4}
\expandafter\def\csname q@abl3@125x4@abl-noBin\endcsname{33.3}
\expandafter\def\csname r@abl3@125x12@abl-noBin\endcsname{35.6}
\expandafter\def\csname p@abl3@125x12@abl-noBin\endcsname{49.8}
\expandafter\def\csname y@abl3@125x12@abl-noBin\endcsname{1.8}
\expandafter\def\csname e@abl3@125x12@abl-noBin\endcsname{1.3}
\expandafter\def\csname q@abl3@125x12@abl-noBin\endcsname{32.6}
\expandafter\def\csname r@abl3@30x16@abl-noZ\endcsname{27.5}
\expandafter\def\csname p@abl3@30x16@abl-noZ\endcsname{31.4}
\expandafter\def\csname y@abl3@30x16@abl-noZ\endcsname{0.0}
\expandafter\def\csname e@abl3@30x16@abl-noZ\endcsname{0.2}
\expandafter\def\csname q@abl3@30x16@abl-noZ\endcsname{27.3}
\expandafter\def\csname r@abl3@30x4@abl-noZ\endcsname{35.8}
\expandafter\def\csname p@abl3@30x4@abl-noZ\endcsname{55.7}
\expandafter\def\csname y@abl3@30x4@abl-noZ\endcsname{2.1}
\expandafter\def\csname e@abl3@30x4@abl-noZ\endcsname{5.8}
\expandafter\def\csname q@abl3@30x4@abl-noZ\endcsname{27.9}
\expandafter\def\csname r@abl3@60x8@abl-noZ\endcsname{30.6}
\expandafter\def\csname p@abl3@60x8@abl-noZ\endcsname{44.4}
\expandafter\def\csname y@abl3@60x8@abl-noZ\endcsname{0.9}
\expandafter\def\csname e@abl3@60x8@abl-noZ\endcsname{1.3}
\expandafter\def\csname q@abl3@60x8@abl-noZ\endcsname{28.3}
\expandafter\def\csname r@abl3@125x4@abl-noZ\endcsname{47.5}
\expandafter\def\csname p@abl3@125x4@abl-noZ\endcsname{90.7}
\expandafter\def\csname y@abl3@125x4@abl-noZ\endcsname{2.2}
\expandafter\def\csname e@abl3@125x4@abl-noZ\endcsname{12.3}
\expandafter\def\csname q@abl3@125x4@abl-noZ\endcsname{32.9}
\expandafter\def\csname r@abl3@125x12@abl-noZ\endcsname{34.2}
\expandafter\def\csname p@abl3@125x12@abl-noZ\endcsname{45.3}
\expandafter\def\csname y@abl3@125x12@abl-noZ\endcsname{0.8}
\expandafter\def\csname e@abl3@125x12@abl-noZ\endcsname{0.9}
\expandafter\def\csname q@abl3@125x12@abl-noZ\endcsname{32.5}
\expandafter\def\csname r@abl3@30x16@abl-noD\endcsname{36.6}
\expandafter\def\csname p@abl3@30x16@abl-noD\endcsname{41.7}
\expandafter\def\csname y@abl3@30x16@abl-noD\endcsname{0.0}
\expandafter\def\csname e@abl3@30x16@abl-noD\endcsname{0.2}
\expandafter\def\csname q@abl3@30x16@abl-noD\endcsname{36.4}
\expandafter\def\csname r@abl3@30x4@abl-noD\endcsname{33.8}
\expandafter\def\csname p@abl3@30x4@abl-noD\endcsname{47.7}
\expandafter\def\csname y@abl3@30x4@abl-noD\endcsname{0.6}
\expandafter\def\csname e@abl3@30x4@abl-noD\endcsname{2.6}
\expandafter\def\csname q@abl3@30x4@abl-noD\endcsname{30.6}
\expandafter\def\csname r@abl3@60x8@abl-noD\endcsname{32.5}
\expandafter\def\csname p@abl3@60x8@abl-noD\endcsname{42.4}
\expandafter\def\csname y@abl3@60x8@abl-noD\endcsname{0.1}
\expandafter\def\csname e@abl3@60x8@abl-noD\endcsname{0.6}
\expandafter\def\csname q@abl3@60x8@abl-noD\endcsname{31.8}
\expandafter\def\csname r@abl3@125x4@abl-noD\endcsname{56.0}
\expandafter\def\csname p@abl3@125x4@abl-noD\endcsname{119.8}
\expandafter\def\csname y@abl3@125x4@abl-noD\endcsname{5.6}
\expandafter\def\csname e@abl3@125x4@abl-noD\endcsname{17.1}
\expandafter\def\csname q@abl3@125x4@abl-noD\endcsname{33.3}
\expandafter\def\csname r@abl3@125x12@abl-noD\endcsname{33.7}
\expandafter\def\csname p@abl3@125x12@abl-noD\endcsname{44.8}
\expandafter\def\csname y@abl3@125x12@abl-noD\endcsname{0.6}
\expandafter\def\csname e@abl3@125x12@abl-noD\endcsname{0.7}
\expandafter\def\csname q@abl3@125x12@abl-noD\endcsname{32.4}
\expandafter\def\csname r@abl3@30x16@abl-noT\endcsname{26.9}
\expandafter\def\csname p@abl3@30x16@abl-noT\endcsname{32.2}
\expandafter\def\csname y@abl3@30x16@abl-noT\endcsname{0.2}
\expandafter\def\csname e@abl3@30x16@abl-noT\endcsname{0.3}
\expandafter\def\csname q@abl3@30x16@abl-noT\endcsname{26.4}
\expandafter\def\csname r@abl3@30x4@abl-noT\endcsname{35.4}
\expandafter\def\csname p@abl3@30x4@abl-noT\endcsname{56.3}
\expandafter\def\csname y@abl3@30x4@abl-noT\endcsname{2.6}
\expandafter\def\csname e@abl3@30x4@abl-noT\endcsname{5.7}
\expandafter\def\csname q@abl3@30x4@abl-noT\endcsname{27.2}
\expandafter\def\csname r@abl3@60x8@abl-noT\endcsname{30.7}
\expandafter\def\csname p@abl3@60x8@abl-noT\endcsname{42.1}
\expandafter\def\csname y@abl3@60x8@abl-noT\endcsname{0.7}
\expandafter\def\csname e@abl3@60x8@abl-noT\endcsname{1.2}
\expandafter\def\csname q@abl3@60x8@abl-noT\endcsname{28.8}
\expandafter\def\csname r@abl3@125x4@abl-noT\endcsname{48.6}
\expandafter\def\csname p@abl3@125x4@abl-noT\endcsname{92.6}
\expandafter\def\csname y@abl3@125x4@abl-noT\endcsname{2.7}
\expandafter\def\csname e@abl3@125x4@abl-noT\endcsname{12.9}
\expandafter\def\csname q@abl3@125x4@abl-noT\endcsname{33.0}
\expandafter\def\csname r@abl3@125x12@abl-noT\endcsname{33.9}
\expandafter\def\csname p@abl3@125x12@abl-noT\endcsname{44.4}
\expandafter\def\csname y@abl3@125x12@abl-noT\endcsname{0.7}
\expandafter\def\csname e@abl3@125x12@abl-noT\endcsname{0.8}
\expandafter\def\csname q@abl3@125x12@abl-noT\endcsname{32.5}
\expandafter\def\csname r@abl3@30x16@abl-noGate\endcsname{28.1}
\expandafter\def\csname p@abl3@30x16@abl-noGate\endcsname{32.6}
\expandafter\def\csname y@abl3@30x16@abl-noGate\endcsname{0.2}
\expandafter\def\csname e@abl3@30x16@abl-noGate\endcsname{0.2}
\expandafter\def\csname q@abl3@30x16@abl-noGate\endcsname{27.7}
\expandafter\def\csname r@abl3@30x4@abl-noGate\endcsname{34.2}
\expandafter\def\csname p@abl3@30x4@abl-noGate\endcsname{54.1}
\expandafter\def\csname y@abl3@30x4@abl-noGate\endcsname{2.7}
\expandafter\def\csname e@abl3@30x4@abl-noGate\endcsname{4.3}
\expandafter\def\csname q@abl3@30x4@abl-noGate\endcsname{27.2}
\expandafter\def\csname r@abl3@60x8@abl-noGate\endcsname{30.6}
\expandafter\def\csname p@abl3@60x8@abl-noGate\endcsname{43.2}
\expandafter\def\csname y@abl3@60x8@abl-noGate\endcsname{0.9}
\expandafter\def\csname e@abl3@60x8@abl-noGate\endcsname{1.1}
\expandafter\def\csname q@abl3@60x8@abl-noGate\endcsname{28.6}
\expandafter\def\csname r@abl3@125x4@abl-noGate\endcsname{55.5}
\expandafter\def\csname p@abl3@125x4@abl-noGate\endcsname{127.2}
\expandafter\def\csname y@abl3@125x4@abl-noGate\endcsname{3.4}
\expandafter\def\csname e@abl3@125x4@abl-noGate\endcsname{19.0}
\expandafter\def\csname q@abl3@125x4@abl-noGate\endcsname{33.0}
\expandafter\def\csname r@abl3@125x12@abl-noGate\endcsname{34.5}
\expandafter\def\csname p@abl3@125x12@abl-noGate\endcsname{46.7}
\expandafter\def\csname y@abl3@125x12@abl-noGate\endcsname{1.0}
\expandafter\def\csname e@abl3@125x12@abl-noGate\endcsname{1.0}
\expandafter\def\csname q@abl3@125x12@abl-noGate\endcsname{32.5}
\expandafter\def\csname r@abl3@30x16@abl-noL2\endcsname{35.6}
\expandafter\def\csname p@abl3@30x16@abl-noL2\endcsname{44.3}
\expandafter\def\csname y@abl3@30x16@abl-noL2\endcsname{0.6}
\expandafter\def\csname e@abl3@30x16@abl-noL2\endcsname{0.3}
\expandafter\def\csname q@abl3@30x16@abl-noL2\endcsname{34.7}
\expandafter\def\csname r@abl3@30x4@abl-noL2\endcsname{36.9}
\expandafter\def\csname p@abl3@30x4@abl-noL2\endcsname{51.6}
\expandafter\def\csname y@abl3@30x4@abl-noL2\endcsname{1.0}
\expandafter\def\csname e@abl3@30x4@abl-noL2\endcsname{4.3}
\expandafter\def\csname q@abl3@30x4@abl-noL2\endcsname{31.6}
\expandafter\def\csname r@abl3@60x8@abl-noL2\endcsname{33.6}
\expandafter\def\csname p@abl3@60x8@abl-noL2\endcsname{44.8}
\expandafter\def\csname y@abl3@60x8@abl-noL2\endcsname{0.5}
\expandafter\def\csname e@abl3@60x8@abl-noL2\endcsname{0.7}
\expandafter\def\csname q@abl3@60x8@abl-noL2\endcsname{32.4}
\expandafter\def\csname r@abl3@125x4@abl-noL2\endcsname{46.1}
\expandafter\def\csname p@abl3@125x4@abl-noL2\endcsname{83.4}
\expandafter\def\csname y@abl3@125x4@abl-noL2\endcsname{2.0}
\expandafter\def\csname e@abl3@125x4@abl-noL2\endcsname{11.1}
\expandafter\def\csname q@abl3@125x4@abl-noL2\endcsname{32.9}
\expandafter\def\csname r@abl3@125x12@abl-noL2\endcsname{33.4}
\expandafter\def\csname p@abl3@125x12@abl-noL2\endcsname{43.1}
\expandafter\def\csname y@abl3@125x12@abl-noL2\endcsname{0.4}
\expandafter\def\csname e@abl3@125x12@abl-noL2\endcsname{0.6}
\expandafter\def\csname q@abl3@125x12@abl-noL2\endcsname{32.4}
\expandafter\def\csname r@gamma@30x16@Customized@gamma4\endcsname{34.4}
\expandafter\def\csname p@gamma@30x16@Customized@gamma4\endcsname{43.3}
\expandafter\def\csname y@gamma@30x16@Customized@gamma4\endcsname{0.4}
\expandafter\def\csname e@gamma@30x16@Customized@gamma4\endcsname{0.1}
\expandafter\def\csname q@gamma@30x16@Customized@gamma4\endcsname{33.9}
\expandafter\def\csname r@gamma@30x16@Random@gamma4\endcsname{34.4}
\expandafter\def\csname p@gamma@30x16@Random@gamma4\endcsname{49.3}
\expandafter\def\csname y@gamma@30x16@Random@gamma4\endcsname{2.0}
\expandafter\def\csname e@gamma@30x16@Random@gamma4\endcsname{0.1}
\expandafter\def\csname q@gamma@30x16@Random@gamma4\endcsname{32.2}
\expandafter\def\csname r@gamma@30x4@Customized@gamma4\endcsname{46.4}
\expandafter\def\csname p@gamma@30x4@Customized@gamma4\endcsname{69.8}
\expandafter\def\csname y@gamma@30x4@Customized@gamma4\endcsname{3.4}
\expandafter\def\csname e@gamma@30x4@Customized@gamma4\endcsname{9.4}
\expandafter\def\csname q@gamma@30x4@Customized@gamma4\endcsname{33.7}
\expandafter\def\csname r@gamma@30x4@Random@gamma4\endcsname{82.8}
\expandafter\def\csname p@gamma@30x4@Random@gamma4\endcsname{135.8}
\expandafter\def\csname y@gamma@30x4@Random@gamma4\endcsname{15.9}
\expandafter\def\csname e@gamma@30x4@Random@gamma4\endcsname{32.8}
\expandafter\def\csname q@gamma@30x4@Random@gamma4\endcsname{34.1}
\expandafter\def\csname r@gamma@125x4@Customized@gamma4\endcsname{76.0}
\expandafter\def\csname p@gamma@125x4@Customized@gamma4\endcsname{110.5}
\expandafter\def\csname y@gamma@125x4@Customized@gamma4\endcsname{4.4}
\expandafter\def\csname e@gamma@125x4@Customized@gamma4\endcsname{38.5}
\expandafter\def\csname q@gamma@125x4@Customized@gamma4\endcsname{33.1}
\expandafter\def\csname r@gamma@125x4@Random@gamma4\endcsname{246.9}
\expandafter\def\csname p@gamma@125x4@Random@gamma4\endcsname{435.0}
\expandafter\def\csname y@gamma@125x4@Random@gamma4\endcsname{18.1}
\expandafter\def\csname e@gamma@125x4@Random@gamma4\endcsname{194.0}
\expandafter\def\csname q@gamma@125x4@Random@gamma4\endcsname{34.8}
\expandafter\def\csname r@gamma@340x4@Customized@gamma4\endcsname{71.1}
\expandafter\def\csname p@gamma@340x4@Customized@gamma4\endcsname{106.9}
\expandafter\def\csname y@gamma@340x4@Customized@gamma4\endcsname{7.1}
\expandafter\def\csname e@gamma@340x4@Customized@gamma4\endcsname{27.1}
\expandafter\def\csname q@gamma@340x4@Customized@gamma4\endcsname{36.9}
\expandafter\def\csname r@gamma@340x4@Random@gamma4\endcsname{108.2}
\expandafter\def\csname p@gamma@340x4@Random@gamma4\endcsname{172.3}
\expandafter\def\csname y@gamma@340x4@Random@gamma4\endcsname{9.1}
\expandafter\def\csname e@gamma@340x4@Random@gamma4\endcsname{61.9}
\expandafter\def\csname q@gamma@340x4@Random@gamma4\endcsname{37.2}
\expandafter\def\csname r@gamma@340x8@Customized@gamma4\endcsname{37.7}
\expandafter\def\csname p@gamma@340x8@Customized@gamma4\endcsname{50.8}
\expandafter\def\csname y@gamma@340x8@Customized@gamma4\endcsname{1.3}
\expandafter\def\csname e@gamma@340x8@Customized@gamma4\endcsname{0.6}
\expandafter\def\csname q@gamma@340x8@Customized@gamma4\endcsname{35.9}
\expandafter\def\csname r@gamma@340x8@Random@gamma4\endcsname{38.9}
\expandafter\def\csname p@gamma@340x8@Random@gamma4\endcsname{58.5}
\expandafter\def\csname y@gamma@340x8@Random@gamma4\endcsname{2.5}
\expandafter\def\csname e@gamma@340x8@Random@gamma4\endcsname{0.5}
\expandafter\def\csname q@gamma@340x8@Random@gamma4\endcsname{35.9}
\expandafter\def\csname r@gamma@30x16@Customized@gamma0.25\endcsname{39.1}
\expandafter\def\csname p@gamma@30x16@Customized@gamma0.25\endcsname{54.2}
\expandafter\def\csname y@gamma@30x16@Customized@gamma0.25\endcsname{1.1}
\expandafter\def\csname e@gamma@30x16@Customized@gamma0.25\endcsname{3.3}
\expandafter\def\csname q@gamma@30x16@Customized@gamma0.25\endcsname{34.7}
\expandafter\def\csname r@gamma@30x16@Random@gamma0.25\endcsname{52.5}
\expandafter\def\csname p@gamma@30x16@Random@gamma0.25\endcsname{89.9}
\expandafter\def\csname y@gamma@30x16@Random@gamma0.25\endcsname{10.2}
\expandafter\def\csname e@gamma@30x16@Random@gamma0.25\endcsname{8.9}
\expandafter\def\csname q@gamma@30x16@Random@gamma0.25\endcsname{33.4}
\expandafter\def\csname r@gamma@30x4@Customized@gamma0.25\endcsname{58.7}
\expandafter\def\csname p@gamma@30x4@Customized@gamma0.25\endcsname{93.7}
\expandafter\def\csname y@gamma@30x4@Customized@gamma0.25\endcsname{3.7}
\expandafter\def\csname e@gamma@30x4@Customized@gamma0.25\endcsname{21.0}
\expandafter\def\csname q@gamma@30x4@Customized@gamma0.25\endcsname{34.0}
\expandafter\def\csname r@gamma@30x4@Random@gamma0.25\endcsname{93.1}
\expandafter\def\csname p@gamma@30x4@Random@gamma0.25\endcsname{158.3}
\expandafter\def\csname y@gamma@30x4@Random@gamma0.25\endcsname{15.8}
\expandafter\def\csname e@gamma@30x4@Random@gamma0.25\endcsname{43.1}
\expandafter\def\csname q@gamma@30x4@Random@gamma0.25\endcsname{34.1}
\expandafter\def\csname r@gamma@125x4@Customized@gamma0.25\endcsname{113.2}
\expandafter\def\csname p@gamma@125x4@Customized@gamma0.25\endcsname{179.1}
\expandafter\def\csname y@gamma@125x4@Customized@gamma0.25\endcsname{4.6}
\expandafter\def\csname e@gamma@125x4@Customized@gamma0.25\endcsname{75.3}
\expandafter\def\csname q@gamma@125x4@Customized@gamma0.25\endcsname{33.2}
\expandafter\def\csname r@gamma@125x4@Random@gamma0.25\endcsname{272.6}
\expandafter\def\csname p@gamma@125x4@Random@gamma0.25\endcsname{469.9}
\expandafter\def\csname y@gamma@125x4@Random@gamma0.25\endcsname{18.1}
\expandafter\def\csname e@gamma@125x4@Random@gamma0.25\endcsname{219.7}
\expandafter\def\csname q@gamma@125x4@Random@gamma0.25\endcsname{34.8}
\expandafter\def\csname r@gamma@340x4@Customized@gamma0.25\endcsname{138.8}
\expandafter\def\csname p@gamma@340x4@Customized@gamma0.25\endcsname{216.6}
\expandafter\def\csname y@gamma@340x4@Customized@gamma0.25\endcsname{8.9}
\expandafter\def\csname e@gamma@340x4@Customized@gamma0.25\endcsname{92.6}
\expandafter\def\csname q@gamma@340x4@Customized@gamma0.25\endcsname{37.3}
\expandafter\def\csname r@gamma@340x4@Random@gamma0.25\endcsname{168.6}
\expandafter\def\csname p@gamma@340x4@Random@gamma0.25\endcsname{275.6}
\expandafter\def\csname y@gamma@340x4@Random@gamma0.25\endcsname{9.0}
\expandafter\def\csname e@gamma@340x4@Random@gamma0.25\endcsname{122.3}
\expandafter\def\csname q@gamma@340x4@Random@gamma0.25\endcsname{37.2}
\expandafter\def\csname r@gamma@340x8@Customized@gamma0.25\endcsname{47.5}
\expandafter\def\csname p@gamma@340x8@Customized@gamma0.25\endcsname{80.8}
\expandafter\def\csname y@gamma@340x8@Customized@gamma0.25\endcsname{3.0}
\expandafter\def\csname e@gamma@340x8@Customized@gamma0.25\endcsname{8.1}
\expandafter\def\csname q@gamma@340x8@Customized@gamma0.25\endcsname{36.4}
\expandafter\def\csname r@gamma@340x8@Random@gamma0.25\endcsname{52.0}
\expandafter\def\csname p@gamma@340x8@Random@gamma0.25\endcsname{92.1}
\expandafter\def\csname y@gamma@340x8@Random@gamma0.25\endcsname{5.6}
\expandafter\def\csname e@gamma@340x8@Random@gamma0.25\endcsname{9.8}
\expandafter\def\csname q@gamma@340x8@Random@gamma0.25\endcsname{36.6}
\expandafter\def\csname r@gamma@30x16@CEM-MLP@gamma4\endcsname{26.7}
\expandafter\def\csname p@gamma@30x16@CEM-MLP@gamma4\endcsname{32.7}
\expandafter\def\csname y@gamma@30x16@CEM-MLP@gamma4\endcsname{0.0}
\expandafter\def\csname e@gamma@30x16@CEM-MLP@gamma4\endcsname{0.0}
\expandafter\def\csname q@gamma@30x16@CEM-MLP@gamma4\endcsname{26.6}
\expandafter\def\csname r@gamma@30x4@CEM-MLP@gamma4\endcsname{30.5}
\expandafter\def\csname p@gamma@30x4@CEM-MLP@gamma4\endcsname{47.2}
\expandafter\def\csname y@gamma@30x4@CEM-MLP@gamma4\endcsname{0.8}
\expandafter\def\csname e@gamma@30x4@CEM-MLP@gamma4\endcsname{2.1}
\expandafter\def\csname q@gamma@30x4@CEM-MLP@gamma4\endcsname{27.6}
\expandafter\def\csname r@gamma@125x4@CEM-MLP@gamma4\endcsname{46.6}
\expandafter\def\csname p@gamma@125x4@CEM-MLP@gamma4\endcsname{95.9}
\expandafter\def\csname y@gamma@125x4@CEM-MLP@gamma4\endcsname{3.5}
\expandafter\def\csname e@gamma@125x4@CEM-MLP@gamma4\endcsname{10.0}
\expandafter\def\csname q@gamma@125x4@CEM-MLP@gamma4\endcsname{33.1}
\expandafter\def\csname r@gamma@340x4@CEM-MLP@gamma4\endcsname{38.1}
\expandafter\def\csname p@gamma@340x4@CEM-MLP@gamma4\endcsname{54.7}
\expandafter\def\csname y@gamma@340x4@CEM-MLP@gamma4\endcsname{0.8}
\expandafter\def\csname e@gamma@340x4@CEM-MLP@gamma4\endcsname{1.4}
\expandafter\def\csname q@gamma@340x4@CEM-MLP@gamma4\endcsname{35.9}
\expandafter\def\csname r@gamma@340x8@CEM-MLP@gamma4\endcsname{36.5}
\expandafter\def\csname p@gamma@340x8@CEM-MLP@gamma4\endcsname{48.7}
\expandafter\def\csname y@gamma@340x8@CEM-MLP@gamma4\endcsname{0.6}
\expandafter\def\csname e@gamma@340x8@CEM-MLP@gamma4\endcsname{0.2}
\expandafter\def\csname q@gamma@340x8@CEM-MLP@gamma4\endcsname{35.7}
\expandafter\def\csname r@gamma@30x16@CEM-MLP@gamma0.25\endcsname{30.1}
\expandafter\def\csname p@gamma@30x16@CEM-MLP@gamma0.25\endcsname{42.5}
\expandafter\def\csname y@gamma@30x16@CEM-MLP@gamma0.25\endcsname{0.3}
\expandafter\def\csname e@gamma@30x16@CEM-MLP@gamma0.25\endcsname{2.3}
\expandafter\def\csname q@gamma@30x16@CEM-MLP@gamma0.25\endcsname{27.5}
\expandafter\def\csname r@gamma@30x4@CEM-MLP@gamma0.25\endcsname{42.2}
\expandafter\def\csname p@gamma@30x4@CEM-MLP@gamma0.25\endcsname{64.6}
\expandafter\def\csname y@gamma@30x4@CEM-MLP@gamma0.25\endcsname{1.1}
\expandafter\def\csname e@gamma@30x4@CEM-MLP@gamma0.25\endcsname{10.9}
\expandafter\def\csname q@gamma@30x4@CEM-MLP@gamma0.25\endcsname{30.2}
\expandafter\def\csname r@gamma@125x4@CEM-MLP@gamma0.25\endcsname{81.5}
\expandafter\def\csname p@gamma@125x4@CEM-MLP@gamma0.25\endcsname{188.0}
\expandafter\def\csname y@gamma@125x4@CEM-MLP@gamma0.25\endcsname{6.5}
\expandafter\def\csname e@gamma@125x4@CEM-MLP@gamma0.25\endcsname{41.4}
\expandafter\def\csname q@gamma@125x4@CEM-MLP@gamma0.25\endcsname{33.6}
\expandafter\def\csname r@gamma@340x4@CEM-MLP@gamma0.25\endcsname{50.5}
\expandafter\def\csname p@gamma@340x4@CEM-MLP@gamma0.25\endcsname{82.6}
\expandafter\def\csname y@gamma@340x4@CEM-MLP@gamma0.25\endcsname{1.3}
\expandafter\def\csname e@gamma@340x4@CEM-MLP@gamma0.25\endcsname{12.8}
\expandafter\def\csname q@gamma@340x4@CEM-MLP@gamma0.25\endcsname{36.4}
\expandafter\def\csname r@gamma@340x8@CEM-MLP@gamma0.25\endcsname{41.0}
\expandafter\def\csname p@gamma@340x8@CEM-MLP@gamma0.25\endcsname{57.5}
\expandafter\def\csname y@gamma@340x8@CEM-MLP@gamma0.25\endcsname{0.8}
\expandafter\def\csname e@gamma@340x8@CEM-MLP@gamma0.25\endcsname{4.0}
\expandafter\def\csname q@gamma@340x8@CEM-MLP@gamma0.25\endcsname{36.2}
\expandafter\def\csname r@gamma@30x16@CEM@gamma4\endcsname{27.4}
\expandafter\def\csname p@gamma@30x16@CEM@gamma4\endcsname{31.1}
\expandafter\def\csname y@gamma@30x16@CEM@gamma4\endcsname{0.0}
\expandafter\def\csname e@gamma@30x16@CEM@gamma4\endcsname{0.0}
\expandafter\def\csname q@gamma@30x16@CEM@gamma4\endcsname{27.3}
\expandafter\def\csname r@gamma@30x4@CEM@gamma4\endcsname{31.9}
\expandafter\def\csname p@gamma@30x4@CEM@gamma4\endcsname{51.2}
\expandafter\def\csname y@gamma@30x4@CEM@gamma4\endcsname{2.7}
\expandafter\def\csname e@gamma@30x4@CEM@gamma4\endcsname{2.2}
\expandafter\def\csname q@gamma@30x4@CEM@gamma4\endcsname{26.9}
\expandafter\def\csname r@gamma@125x4@CEM@gamma4\endcsname{43.3}
\expandafter\def\csname p@gamma@125x4@CEM@gamma4\endcsname{84.6}
\expandafter\def\csname y@gamma@125x4@CEM@gamma4\endcsname{2.7}
\expandafter\def\csname e@gamma@125x4@CEM@gamma4\endcsname{7.8}
\expandafter\def\csname q@gamma@125x4@CEM@gamma4\endcsname{32.8}
\expandafter\def\csname r@gamma@340x4@CEM@gamma4\endcsname{38.1}
\expandafter\def\csname p@gamma@340x4@CEM@gamma4\endcsname{50.5}
\expandafter\def\csname y@gamma@340x4@CEM@gamma4\endcsname{0.5}
\expandafter\def\csname e@gamma@340x4@CEM@gamma4\endcsname{1.8}
\expandafter\def\csname q@gamma@340x4@CEM@gamma4\endcsname{35.7}
\expandafter\def\csname r@gamma@340x8@CEM@gamma4\endcsname{36.1}
\expandafter\def\csname p@gamma@340x8@CEM@gamma4\endcsname{47.0}
\expandafter\def\csname y@gamma@340x8@CEM@gamma4\endcsname{0.2}
\expandafter\def\csname e@gamma@340x8@CEM@gamma4\endcsname{0.2}
\expandafter\def\csname q@gamma@340x8@CEM@gamma4\endcsname{35.6}
\expandafter\def\csname r@gamma@30x16@CEM@gamma0.25\endcsname{31.7}
\expandafter\def\csname p@gamma@30x16@CEM@gamma0.25\endcsname{46.2}
\expandafter\def\csname y@gamma@30x16@CEM@gamma0.25\endcsname{0.9}
\expandafter\def\csname e@gamma@30x16@CEM@gamma0.25\endcsname{2.6}
\expandafter\def\csname q@gamma@30x16@CEM@gamma0.25\endcsname{28.2}
\expandafter\def\csname r@gamma@30x4@CEM@gamma0.25\endcsname{42.0}
\expandafter\def\csname p@gamma@30x4@CEM@gamma0.25\endcsname{62.4}
\expandafter\def\csname y@gamma@30x4@CEM@gamma0.25\endcsname{1.1}
\expandafter\def\csname e@gamma@30x4@CEM@gamma0.25\endcsname{10.5}
\expandafter\def\csname q@gamma@30x4@CEM@gamma0.25\endcsname{30.3}
\expandafter\def\csname r@gamma@125x4@CEM@gamma0.25\endcsname{62.7}
\expandafter\def\csname p@gamma@125x4@CEM@gamma0.25\endcsname{120.5}
\expandafter\def\csname y@gamma@125x4@CEM@gamma0.25\endcsname{1.9}
\expandafter\def\csname e@gamma@125x4@CEM@gamma0.25\endcsname{27.9}
\expandafter\def\csname q@gamma@125x4@CEM@gamma0.25\endcsname{32.9}
\expandafter\def\csname r@gamma@340x4@CEM@gamma0.25\endcsname{48.1}
\expandafter\def\csname p@gamma@340x4@CEM@gamma0.25\endcsname{73.4}
\expandafter\def\csname y@gamma@340x4@CEM@gamma0.25\endcsname{0.5}
\expandafter\def\csname e@gamma@340x4@CEM@gamma0.25\endcsname{11.6}
\expandafter\def\csname q@gamma@340x4@CEM@gamma0.25\endcsname{36.0}
\expandafter\def\csname r@gamma@340x8@CEM@gamma0.25\endcsname{40.5}
\expandafter\def\csname p@gamma@340x8@CEM@gamma0.25\endcsname{54.2}
\expandafter\def\csname y@gamma@340x8@CEM@gamma0.25\endcsname{0.3}
\expandafter\def\csname e@gamma@340x8@CEM@gamma0.25\endcsname{4.2}
\expandafter\def\csname q@gamma@340x8@CEM@gamma0.25\endcsname{35.9}
\expandafter\def\csname r@gamma@30x16@DataDriven-all@gamma4\endcsname{25.0}
\expandafter\def\csname p@gamma@30x16@DataDriven-all@gamma4\endcsname{32.0}
\expandafter\def\csname y@gamma@30x16@DataDriven-all@gamma4\endcsname{0.6}
\expandafter\def\csname e@gamma@30x16@DataDriven-all@gamma4\endcsname{0.1}
\expandafter\def\csname q@gamma@30x16@DataDriven-all@gamma4\endcsname{24.3}
\expandafter\def\csname r@gamma@30x4@DataDriven-all@gamma4\endcsname{136.5}
\expandafter\def\csname p@gamma@30x4@DataDriven-all@gamma4\endcsname{226.1}
\expandafter\def\csname y@gamma@30x4@DataDriven-all@gamma4\endcsname{17.5}
\expandafter\def\csname e@gamma@30x4@DataDriven-all@gamma4\endcsname{89.8}
\expandafter\def\csname q@gamma@30x4@DataDriven-all@gamma4\endcsname{29.1}
\expandafter\def\csname r@gamma@125x4@DataDriven-all@gamma4\endcsname{488.0}
\expandafter\def\csname p@gamma@125x4@DataDriven-all@gamma4\endcsname{1048.1}
\expandafter\def\csname y@gamma@125x4@DataDriven-all@gamma4\endcsname{64.2}
\expandafter\def\csname e@gamma@125x4@DataDriven-all@gamma4\endcsname{384.4}
\expandafter\def\csname q@gamma@125x4@DataDriven-all@gamma4\endcsname{39.4}
\expandafter\def\csname r@gamma@340x4@DataDriven-all@gamma4\endcsname{255.7}
\expandafter\def\csname p@gamma@340x4@DataDriven-all@gamma4\endcsname{772.2}
\expandafter\def\csname y@gamma@340x4@DataDriven-all@gamma4\endcsname{35.4}
\expandafter\def\csname e@gamma@340x4@DataDriven-all@gamma4\endcsname{180.2}
\expandafter\def\csname q@gamma@340x4@DataDriven-all@gamma4\endcsname{40.1}
\expandafter\def\csname r@gamma@340x8@DataDriven-all@gamma4\endcsname{45.1}
\expandafter\def\csname p@gamma@340x8@DataDriven-all@gamma4\endcsname{90.6}
\expandafter\def\csname y@gamma@340x8@DataDriven-all@gamma4\endcsname{7.4}
\expandafter\def\csname e@gamma@340x8@DataDriven-all@gamma4\endcsname{1.1}
\expandafter\def\csname q@gamma@340x8@DataDriven-all@gamma4\endcsname{36.6}
\expandafter\def\csname r@gamma@30x16@DataDriven-all@gamma0.25\endcsname{59.3}
\expandafter\def\csname p@gamma@30x16@DataDriven-all@gamma0.25\endcsname{102.9}
\expandafter\def\csname y@gamma@30x16@DataDriven-all@gamma0.25\endcsname{13.1}
\expandafter\def\csname e@gamma@30x16@DataDriven-all@gamma0.25\endcsname{19.9}
\expandafter\def\csname q@gamma@30x16@DataDriven-all@gamma0.25\endcsname{26.3}
\expandafter\def\csname r@gamma@30x4@DataDriven-all@gamma0.25\endcsname{138.4}
\expandafter\def\csname p@gamma@30x4@DataDriven-all@gamma0.25\endcsname{231.8}
\expandafter\def\csname y@gamma@30x4@DataDriven-all@gamma0.25\endcsname{16.7}
\expandafter\def\csname e@gamma@30x4@DataDriven-all@gamma0.25\endcsname{92.7}
\expandafter\def\csname q@gamma@30x4@DataDriven-all@gamma0.25\endcsname{29.0}
\expandafter\def\csname r@gamma@125x4@DataDriven-all@gamma0.25\endcsname{510.6}
\expandafter\def\csname p@gamma@125x4@DataDriven-all@gamma0.25\endcsname{1075.4}
\expandafter\def\csname y@gamma@125x4@DataDriven-all@gamma0.25\endcsname{63.7}
\expandafter\def\csname e@gamma@125x4@DataDriven-all@gamma0.25\endcsname{407.6}
\expandafter\def\csname q@gamma@125x4@DataDriven-all@gamma0.25\endcsname{39.3}
\expandafter\def\csname r@gamma@340x4@DataDriven-all@gamma0.25\endcsname{327.6}
\expandafter\def\csname p@gamma@340x4@DataDriven-all@gamma0.25\endcsname{836.3}
\expandafter\def\csname y@gamma@340x4@DataDriven-all@gamma0.25\endcsname{36.5}
\expandafter\def\csname e@gamma@340x4@DataDriven-all@gamma0.25\endcsname{250.7}
\expandafter\def\csname q@gamma@340x4@DataDriven-all@gamma0.25\endcsname{40.4}
\expandafter\def\csname r@gamma@340x8@DataDriven-all@gamma0.25\endcsname{73.8}
\expandafter\def\csname p@gamma@340x8@DataDriven-all@gamma0.25\endcsname{180.9}
\expandafter\def\csname y@gamma@340x8@DataDriven-all@gamma0.25\endcsname{19.3}
\expandafter\def\csname e@gamma@340x8@DataDriven-all@gamma0.25\endcsname{16.2}
\expandafter\def\csname q@gamma@340x8@DataDriven-all@gamma0.25\endcsname{38.3}
\expandafter\def\csname r@gamma@30x16@CEM-v6@gamma4\endcsname{24.5}
\expandafter\def\csname p@gamma@30x16@CEM-v6@gamma4\endcsname{29.7}
\expandafter\def\csname y@gamma@30x16@CEM-v6@gamma4\endcsname{0.0}
\expandafter\def\csname e@gamma@30x16@CEM-v6@gamma4\endcsname{0.0}
\expandafter\def\csname q@gamma@30x16@CEM-v6@gamma4\endcsname{24.5}
\expandafter\def\csname r@gamma@30x4@CEM-v6@gamma4\endcsname{31.9}
\expandafter\def\csname p@gamma@30x4@CEM-v6@gamma4\endcsname{48.0}
\expandafter\def\csname y@gamma@30x4@CEM-v6@gamma4\endcsname{2.0}
\expandafter\def\csname e@gamma@30x4@CEM-v6@gamma4\endcsname{3.2}
\expandafter\def\csname q@gamma@30x4@CEM-v6@gamma4\endcsname{26.6}
\expandafter\def\csname r@gamma@125x4@CEM-v6@gamma4\endcsname{43.4}
\expandafter\def\csname p@gamma@125x4@CEM-v6@gamma4\endcsname{80.3}
\expandafter\def\csname y@gamma@125x4@CEM-v6@gamma4\endcsname{2.7}
\expandafter\def\csname e@gamma@125x4@CEM-v6@gamma4\endcsname{7.8}
\expandafter\def\csname q@gamma@125x4@CEM-v6@gamma4\endcsname{32.8}
\expandafter\def\csname r@gamma@340x4@CEM-v6@gamma4\endcsname{37.6}
\expandafter\def\csname p@gamma@340x4@CEM-v6@gamma4\endcsname{48.7}
\expandafter\def\csname y@gamma@340x4@CEM-v6@gamma4\endcsname{0.5}
\expandafter\def\csname e@gamma@340x4@CEM-v6@gamma4\endcsname{1.3}
\expandafter\def\csname q@gamma@340x4@CEM-v6@gamma4\endcsname{35.8}
\expandafter\def\csname r@gamma@340x8@CEM-v6@gamma4\endcsname{36.1}
\expandafter\def\csname p@gamma@340x8@CEM-v6@gamma4\endcsname{46.9}
\expandafter\def\csname y@gamma@340x8@CEM-v6@gamma4\endcsname{0.3}
\expandafter\def\csname e@gamma@340x8@CEM-v6@gamma4\endcsname{0.2}
\expandafter\def\csname q@gamma@340x8@CEM-v6@gamma4\endcsname{35.6}
\expandafter\def\csname r@gamma@30x16@CEM-v6@gamma0.25\endcsname{30.5}
\expandafter\def\csname p@gamma@30x16@CEM-v6@gamma0.25\endcsname{42.1}
\expandafter\def\csname y@gamma@30x16@CEM-v6@gamma0.25\endcsname{0.4}
\expandafter\def\csname e@gamma@30x16@CEM-v6@gamma0.25\endcsname{2.5}
\expandafter\def\csname q@gamma@30x16@CEM-v6@gamma0.25\endcsname{27.6}
\expandafter\def\csname r@gamma@30x4@CEM-v6@gamma0.25\endcsname{43.3}
\expandafter\def\csname p@gamma@30x4@CEM-v6@gamma0.25\endcsname{64.0}
\expandafter\def\csname y@gamma@30x4@CEM-v6@gamma0.25\endcsname{1.3}
\expandafter\def\csname e@gamma@30x4@CEM-v6@gamma0.25\endcsname{12.3}
\expandafter\def\csname q@gamma@30x4@CEM-v6@gamma0.25\endcsname{29.7}
\expandafter\def\csname r@gamma@125x4@CEM-v6@gamma0.25\endcsname{63.3}
\expandafter\def\csname p@gamma@125x4@CEM-v6@gamma0.25\endcsname{118.5}
\expandafter\def\csname y@gamma@125x4@CEM-v6@gamma0.25\endcsname{2.5}
\expandafter\def\csname e@gamma@125x4@CEM-v6@gamma0.25\endcsname{27.8}
\expandafter\def\csname q@gamma@125x4@CEM-v6@gamma0.25\endcsname{33.0}
\expandafter\def\csname r@gamma@340x4@CEM-v6@gamma0.25\endcsname{48.1}
\expandafter\def\csname p@gamma@340x4@CEM-v6@gamma0.25\endcsname{71.9}
\expandafter\def\csname y@gamma@340x4@CEM-v6@gamma0.25\endcsname{0.6}
\expandafter\def\csname e@gamma@340x4@CEM-v6@gamma0.25\endcsname{11.4}
\expandafter\def\csname q@gamma@340x4@CEM-v6@gamma0.25\endcsname{36.1}
\expandafter\def\csname r@gamma@340x8@CEM-v6@gamma0.25\endcsname{40.6}
\expandafter\def\csname p@gamma@340x8@CEM-v6@gamma0.25\endcsname{54.2}
\expandafter\def\csname y@gamma@340x8@CEM-v6@gamma0.25\endcsname{0.4}
\expandafter\def\csname e@gamma@340x8@CEM-v6@gamma0.25\endcsname{4.3}
\expandafter\def\csname q@gamma@340x8@CEM-v6@gamma0.25\endcsname{36.0}
\newcommand{\nRuns}{4000}
\newcommand{\nCollRuns}{8}

\newcommand{\nSigConds}{37}
\newcommand{\nTestConds}{40}
\newcommand{\nAllComp}{160}
\newcommand{\nSigAllBase}{37}
\newcommand{\nMpcRuns}{25}
\newcommand{\mpcRestMax}{1.4}

\newcommand{\gammaWin}{9}
\newcommand{\gammaTot}{10}
\newcommand{\ciDpsAbc}{2.4}
\newcommand{\ciBaseAbc}{23.5}
\newcommand{\ciDpsFull}{0.8}
\newcommand{\ciBaseFull}{20.1}
\newcommand{\ciDpsPre}{1.0}
\newcommand{\ciBasePre}{18.3}
\providecommand{\mpc}[3]{\csname m@#1@#2@#3\endcsname}
\expandafter\def\csname m@30@Random@replay\endcsname{41.4}
\expandafter\def\csname m@30@Random@mpc\endcsname{42.3}
\expandafter\def\csname m@30@Random@diff\endcsname{0.9}
\expandafter\def\csname m@30@Closest@replay\endcsname{80.1}
\expandafter\def\csname m@30@Closest@mpc\endcsname{97.1}
\expandafter\def\csname m@30@Closest@diff\endcsname{17.1}
\expandafter\def\csname m@30@DataDriven-all@replay\endcsname{40.0}
\expandafter\def\csname m@30@DataDriven-all@mpc\endcsname{43.0}
\expandafter\def\csname m@30@DataDriven-all@diff\endcsname{3.1}
\expandafter\def\csname m@30@Customized@replay\endcsname{37.2}
\expandafter\def\csname m@30@Customized@mpc\endcsname{38.3}
\expandafter\def\csname m@30@Customized@diff\endcsname{1.0}
\expandafter\def\csname m@30@CEM@replay\endcsname{28.4}
\expandafter\def\csname m@30@CEM@mpc\endcsname{29.2}
\expandafter\def\csname m@30@CEM@diff\endcsname{0.8}
\expandafter\def\csname m@125ABC@Random@replay\endcsname{231.0}
\expandafter\def\csname m@125ABC@Random@mpc\endcsname{246.5}
\expandafter\def\csname m@125ABC@Random@diff\endcsname{15.6}
\expandafter\def\csname m@125ABC@Closest@replay\endcsname{563.6}
\expandafter\def\csname m@125ABC@Closest@mpc\endcsname{581.3}
\expandafter\def\csname m@125ABC@Closest@diff\endcsname{17.7}
\expandafter\def\csname m@125ABC@DataDriven-all@replay\endcsname{513.3}
\expandafter\def\csname m@125ABC@DataDriven-all@mpc\endcsname{506.5}
\expandafter\def\csname m@125ABC@DataDriven-all@diff\endcsname{-6.8}
\expandafter\def\csname m@125ABC@Customized@replay\endcsname{80.7}
\expandafter\def\csname m@125ABC@Customized@mpc\endcsname{101.6}
\expandafter\def\csname m@125ABC@Customized@diff\endcsname{20.8}
\expandafter\def\csname m@125ABC@CEM@replay\endcsname{47.5}
\expandafter\def\csname m@125ABC@CEM@mpc\endcsname{52.1}
\expandafter\def\csname m@125ABC@CEM@diff\endcsname{4.6}
\providecommand{\thv}[1]{\csname t@#1\endcsname}
\expandafter\def\csname t@wT\endcsname{$-$1.70}
\expandafter\def\csname t@wI\endcsname{3.27}
\expandafter\def\csname t@d0\endcsname{3.21}
\expandafter\def\csname t@tau\endcsname{0.13}
\expandafter\def\csname t@rho_c\endcsname{0.91}
\expandafter\def\csname t@wBi\endcsname{2.46}
\expandafter\def\csname t@wBo\endcsname{0.00}
\expandafter\def\csname t@wZ\endcsname{1.83}
\expandafter\def\csname t@wD\endcsname{3.78}
\expandafter\def\csname t@k\endcsname{12.70}
\expandafter\def\csname t@D0\endcsname{0.50}
\expandafter\def\csname t@wq\endcsname{0.78}
\expandafter\def\csname t@gate\endcsname{0.98}
\expandafter\def\csname t@wL2\endcsname{1.34}
\providecommand{\ext}[1]{\csname x@#1\endcsname}
\expandafter\def\csname x@currRuns\endcsname{4}
\expandafter\def\csname x@currSame\endcsname{4}
\expandafter\def\csname x@Labc0.05\endcsname{64}
\expandafter\def\csname x@Labc0.10\endcsname{64}
\expandafter\def\csname x@Labc0.30\endcsname{74}
\expandafter\def\csname x@Labc0.50\endcsname{134}
\expandafter\def\csname x@Labc1.00\endcsname{204}
\expandafter\def\csname x@Llot0.05\endcsname{58}
\expandafter\def\csname x@Llot0.10\endcsname{58}
\expandafter\def\csname x@Llot0.30\endcsname{62}
\expandafter\def\csname x@Llot0.50\endcsname{94}
\expandafter\def\csname x@Llot1.00\endcsname{168}
\expandafter\def\csname x@lbFullSlowMin\endcsname{2}
\expandafter\def\csname x@lbFullSlowMax\endcsname{8}
\expandafter\def\csname x@lbAbcFastMin\endcsname{35}
\expandafter\def\csname x@lbAbcFastMax\endcsname{52}
\expandafter\def\csname x@lbAbcSlowMin\endcsname{3}
\expandafter\def\csname x@lbAbcSlowMax\endcsname{18}
\expandafter\def\csname x@gCEM4actual\endcsname{34.4}
\expandafter\def\csname x@gCEM4lowerbound\endcsname{23.5}
\expandafter\def\csname x@gCEM4choiceloss\endcsname{3.4}
\expandafter\def\csname x@gCEM4interactionloss\endcsname{7.5}
\expandafter\def\csname x@gCEM4share\endcsname{31}
\expandafter\def\csname x@gCEM8actual\endcsname{27.8}
\expandafter\def\csname x@gCEM8lowerbound\endcsname{23.5}
\expandafter\def\csname x@gCEM8choiceloss\endcsname{2.6}
\expandafter\def\csname x@gCEM8interactionloss\endcsname{1.6}
\expandafter\def\csname x@gCEM8share\endcsname{62}
\expandafter\def\csname x@gCEM16actual\endcsname{27.6}
\expandafter\def\csname x@gCEM16lowerbound\endcsname{23.5}
\expandafter\def\csname x@gCEM16choiceloss\endcsname{3.7}
\expandafter\def\csname x@gCEM16interactionloss\endcsname{0.4}
\expandafter\def\csname x@gCEM16share\endcsname{90}
\expandafter\def\csname x@gnearfirst4actual\endcsname{192.9}
\expandafter\def\csname x@gnearfirst4lowerbound\endcsname{23.5}
\expandafter\def\csname x@gnearfirst4choiceloss\endcsname{0.0}
\expandafter\def\csname x@gnearfirst4interactionloss\endcsname{169.4}
\expandafter\def\csname x@gnearfirst8actual\endcsname{135.2}
\expandafter\def\csname x@gnearfirst8lowerbound\endcsname{23.5}
\expandafter\def\csname x@gnearfirst8choiceloss\endcsname{0.0}
\expandafter\def\csname x@gnearfirst8interactionloss\endcsname{111.7}
\expandafter\def\csname x@gnearfirst16actual\endcsname{54.3}
\expandafter\def\csname x@gnearfirst16lowerbound\endcsname{23.5}
\expandafter\def\csname x@gnearfirst16choiceloss\endcsname{0.0}
\expandafter\def\csname x@gnearfirst16interactionloss\endcsname{30.7}
\expandafter\def\csname x@gnearfarfirst4actual\endcsname{144.8}
\expandafter\def\csname x@gnearfarfirst4lowerbound\endcsname{23.5}
\expandafter\def\csname x@gnearfarfirst4choiceloss\endcsname{0.0}
\expandafter\def\csname x@gnearfarfirst4interactionloss\endcsname{121.3}
\expandafter\def\csname x@gnearfarfirst8actual\endcsname{93.8}
\expandafter\def\csname x@gnearfarfirst8lowerbound\endcsname{23.5}
\expandafter\def\csname x@gnearfarfirst8choiceloss\endcsname{0.0}
\expandafter\def\csname x@gnearfarfirst8interactionloss\endcsname{70.2}
\expandafter\def\csname x@gnearfarfirst16actual\endcsname{46.1}
\expandafter\def\csname x@gnearfarfirst16lowerbound\endcsname{23.5}
\expandafter\def\csname x@gnearfarfirst16choiceloss\endcsname{0.0}
\expandafter\def\csname x@gnearfarfirst16interactionloss\endcsname{22.6}
\expandafter\def\csname x@fullLightMin\endcsname{1.5}
\expandafter\def\csname x@fullLightMax\endcsname{2.2}
\expandafter\def\csname x@specLightMin\endcsname{-0.0}
\expandafter\def\csname x@specLightMax\endcsname{-0.0}
\expandafter\def\csname x@specThirtyFour\endcsname{-0.0}
\expandafter\def\csname x@specOneTwoFiveFour\endcsname{0.0}
\expandafter\def\csname x@LmaxABC\endcsname{146}
\expandafter\def\csname x@LmaxAll\endcsname{183}
\expandafter\def\csname x@nremDev\endcsname{2.6}
\expandafter\def\csname x@nremConds\endcsname{18}
\expandafter\def\csname x@nhatMax\endcsname{7.7}
\expandafter\def\csname x@nhatConds\endcsname{18}
\expandafter\def\csname x@nhatBeat\endcsname{15}
\expandafter\def\csname x@tlFracLowDPS\endcsname{80}
\expandafter\def\csname x@tlQ300DPS\endcsname{0}
\expandafter\def\csname x@tlQmaxDPS\endcsname{3}
\expandafter\def\csname x@tlActiveDPS\endcsname{8}
\expandafter\def\csname x@tlFracLowCustom\endcsname{9}
\expandafter\def\csname x@tlQ300Custom\endcsname{17}
\expandafter\def\csname x@tlQmaxCustom\endcsname{19}
\expandafter\def\csname x@tlActiveCustom\endcsname{10}
\expandafter\def\csname x@tlFracLowRandom\endcsname{9}
\expandafter\def\csname x@tlQ300Random\endcsname{11}
\expandafter\def\csname x@tlQmaxRandom\endcsname{31}
\expandafter\def\csname x@tlActiveRandom\endcsname{10}
\expandafter\def\csname x@aoMakeAbcDPS\endcsname{503}
\expandafter\def\csname x@aoPerAbcDPS\endcsname{4.0}
\expandafter\def\csname x@aoBadAbcDPS\endcsname{0}
\expandafter\def\csname x@aoMakeAbcCustom\endcsname{584}
\expandafter\def\csname x@aoPerAbcCustom\endcsname{4.7}
\expandafter\def\csname x@aoBadAbcCustom\endcsname{0}
\expandafter\def\csname x@aoMakeFullDPS\endcsname{949}
\expandafter\def\csname x@aoPerFullDPS\endcsname{2.8}
\expandafter\def\csname x@aoBadFullDPS\endcsname{0}
\expandafter\def\csname x@aoMakeFullCustom\endcsname{1404}
\expandafter\def\csname x@aoPerFullCustom\endcsname{4.1}
\expandafter\def\csname x@aoBadFullCustom\endcsname{0}
\expandafter\def\csname x@mlpAbcMin\endcsname{0.1}
\expandafter\def\csname x@mlpAbcMax\endcsname{0.6}
\expandafter\def\csname x@mlpRuns\endcsname{4}
\expandafter\def\csname x@mlpAbcSign\endcsname{mixed}
\expandafter\def\csname x@mlpFullMin\endcsname{0.1}
\expandafter\def\csname x@mlpFullMax\endcsname{3.4}
\expandafter\def\csname x@mlpFullSign\endcsname{slower}
\expandafter\def\csname x@rsNoisyDMin\endcsname{2.70}
\expandafter\def\csname x@rsNoisyDMax\endcsname{3.21}
\expandafter\def\csname x@rsNoisyLMin\endcsname{64}
\expandafter\def\csname x@rsNoisyLMax\endcsname{66}
\expandafter\def\csname x@ablAll125\endcsname{47.6}
\expandafter\def\csname x@rs125Min\endcsname{44.2}
\expandafter\def\csname x@rs125Max\endcsname{49.5}
\expandafter\def\csname x@rs125Faster\endcsname{two}
\expandafter\def\csname x@rsFMin\endcsname{0.775}
\expandafter\def\csname x@rsFMax\endcsname{0.785}
\expandafter\def\csname x@rsMeanMin\endcsname{32.5}
\expandafter\def\csname x@rsMeanMax\endcsname{32.9}
\expandafter\def\csname x@preRndMin\endcsname{48.3}
\expandafter\def\csname x@preRndMax\endcsname{53.9}
\expandafter\def\csname x@LminFI\endcsname{62}
\expandafter\def\csname x@nFI\endcsname{129}
\expandafter\def\csname x@nAE\endcsname{211}
\expandafter\def\csname x@fiWorst\endcsname{2.4}
\expandafter\def\csname x@Lfi0.05\endcsname{99}
\expandafter\def\csname x@v6Lam\endcsname{3.13}
\expandafter\def\csname x@v6LamMin\endcsname{2.85}
\expandafter\def\csname x@v6LamMax\endcsname{4.14}
\expandafter\def\csname x@v6F\endcsname{0.762}
\expandafter\def\csname x@v6Runs\endcsname{4}
\expandafter\def\csname x@LminABC\endcsname{16}
\expandafter\def\csname x@v6LLight\endcsname{85}
\expandafter\def\csname x@v6TLight\endcsname{22}
\expandafter\def\csname x@v6LSat\endcsname{232}
\expandafter\def\csname x@v6TSat\endcsname{69}
\expandafter\def\csname x@v6TSatFar\endcsname{27}
\expandafter\def\csname x@v6Sig\endcsname{39}
\expandafter\def\csname x@v6Tot\endcsname{40}
\expandafter\def\csname x@v6Slower\endcsname{0}
\expandafter\def\csname x@v6GainMin\endcsname{0.4}
\expandafter\def\csname x@v6GainMax\endcsname{1.1}
\expandafter\def\csname x@spDpsSixteenNear\endcsname{3}
\expandafter\def\csname x@spDpsSixteenFour\endcsname{77}
\expandafter\def\csname x@spDpsSixteenLen\endcsname{54}
\expandafter\def\csname x@spDpsFourNear\endcsname{1}
\expandafter\def\csname x@spDpsFourFour\endcsname{86}
\expandafter\def\csname x@spDpsFourLen\endcsname{57}
\expandafter\def\csname x@spVsixSixteenNear\endcsname{16}
\expandafter\def\csname x@spVsixSixteenFour\endcsname{21}
\expandafter\def\csname x@spVsixSixteenLen\endcsname{47}
\expandafter\def\csname x@spVsixFourNear\endcsname{4}
\expandafter\def\csname x@spVsixFourFour\endcsname{63}
\expandafter\def\csname x@spVsixFourLen\endcsname{59}

%% file: figures/overview.tex
\begin{figure}[t]
\centering
\begin{tikzpicture}[
  font=\footnotesize, node distance=2.5mm,
  blk/.style={draw, rounded corners=2pt, align=center, text width=5.3cm, minimum height=5.5mm, fill=white},
  arr/.style={-{Stealth[length=1.6mm]}, semithick}]
  \node[blk] (sample) {Sample candidates $\theta_k \sim \mathcal{N}\big(\mu, \operatorname{diag}(\varsigma^2)\big)$};
  \node[blk, below=7mm of sample] (arrive) {Vehicle $i$ arrives at the entrance};
  \node[blk, below=of arrive] (assign) {Assignment: $a_i = \arg\min_{j \in \mathcal{S}_{\mathrm{free}}} C_j(s;\theta_k)$};
  \node[blk, below=of assign] (cruise) {Cruising: A* route, Stanley tracking,\\ gap keeping, yielding};
  \node[blk, below=of cruise] (maneuver) {Maneuvering: Reeds--Shepp reverse-in\\ (replay mode; NMPC in the tracking mode)};
  \node[blk, below=of maneuver] (parked) {Parked};
  \begin{scope}[on background layer]
    \node[draw, dashed, rounded corners=3pt, fit=(arrive)(parked), inner sep=2.5mm, fill=black!4] (episode) {};
  \end{scope}
  \node[rotate=90, anchor=south, font=\scriptsize] (eplab) at (episode.west) {one episode (all $N$ vehicles)};
  \node[blk, below=7mm of episode] (score) {Training cost $F(\theta_k)$ from $J_c(\theta_k)$ over all training conditions $c$};
  \node[blk, below=of score] (refit) {Refit $\mu, \varsigma$ to the best candidates};
  \begin{scope}[on background layer]
    \coordinate (cemL) at ([xshift=-9mm]sample.west);
    \coordinate (cemR) at ([xshift=9mm]sample.east);
    \node[draw, rounded corners=3pt, fit=(sample)(refit)(cemL)(cemR), inner xsep=0mm, inner ysep=3mm] (cem) {};
  \end{scope}
  \node[rotate=90, anchor=south, font=\scriptsize] at (cem.west) {cross-entropy method (offline)};
  \draw[arr] (sample) -- (arrive);
  \draw[arr] (arrive) -- (assign);
  \draw[arr] (assign) -- (cruise);
  \draw[arr] (cruise) -- (maneuver);
  \draw[arr] (maneuver) -- (parked);
  \draw[arr] (episode) -- (score);
  \draw[arr] (score) -- (refit);
  \draw[arr] (refit.east) -- ++(5.75mm,0) |- (sample.east);   %
\end{tikzpicture}
\caption{Overview of the method. In each iteration of the cross-entropy method, every candidate parameter vector $\theta_k$ is evaluated by simulating complete episodes. Within an episode, the policy assigns each arriving vehicle to the free spot of lowest cost, after which the vehicle cruises to the spot and parks under fixed interaction rules; the parking time is known only when all vehicles have parked.}
\label{fig:overview}
\end{figure}

%% file: tables/abc.tex
\begin{table}[t]
\centering
\caption{Mean parking time [s] in zones A--C (training region, 20 seeds); $h$: mean headway, $h=16$\,s is outside the training set. Best per scenario in bold; \new{$^\dagger$ episodes with a collision; the simulation continues and all vehicles park.}}
\label{tab:abc}
\footnotesize
\begin{tabular}{rrrrrrr}
\toprule
Veh. & $h$\,[s] & Random & Closest & Data-dr. & Custom. & DPS \\
\midrule
30 & 4 & 82.3 & 138.3 & 138.9 & 47.6 & \textbf{34.4} \\
 & 8 & 52.7 & 81.6 & 77.8 & 36.4 & \textbf{27.8} \\
 & 12 & 42.4 & 49.7 & 42.3 & 35.6 & \textbf{27.4} \\
 & 16 & 38.9 & 37.2 & 31.6 & 35.5 & \textbf{27.6} \\
\addlinespace
60 & 4 & 133.1 & 248.7 & 211.6 & 61.6 & \textbf{36.1} \\
 & 8 & 59.7 & 130.3 & 100.0 & 37.0 & \textbf{30.3} \\
 & 12 & 43.1 & 59.8 & 42.6 & 34.5 & \textbf{30.1} \\
 & 16 & 38.9 & 39.5 & 33.2 & 33.9 & \textbf{30.3} \\
\addlinespace
125 & 4 & 245.3 & 561.9 & 489.5 & 83.4 & \textbf{48.9} \\
 & 8 & 72.1 & 317.4 & 239.7 & 36.7 & \textbf{34.8} \\
 & 12 & 43.9 & 137.9 & 66.8$^{\dagger}$ & 34.6 & \textbf{33.8} \\
 & 16 & 39.0 & 61.9 & 45.0$^{\dagger}$ & 33.9 & \textbf{33.3} \\
\bottomrule
\end{tabular}
\end{table}

%% file: tables/decomp.tex
\begin{table}[t]
\centering
\caption{Decomposition of the mean parking time [s] (20 seeds): waiting at the entrance before entering, yielding inside the lot, and the remainder (driving, car following, and maneuvering).}
\label{tab:decomp}
\footnotesize
\begin{tabular}{lrrrr}
\toprule
Policy & Entrance & Yielding & Remainder & Total \\
\midrule
\multicolumn{5}{l}{\textit{30 veh., $h=16$\,s, zones A--C}} \\
Closest & 3.1 & 8.1 & 26.0 & 37.2 \\
Customized & 0.3 & 0.6 & 34.6 & 35.5 \\
DPS & 0.2 & 0.2 & 27.3 & 27.6 \\
\addlinespace
\multicolumn{5}{l}{\textit{125 veh., $h=4$\,s, zones A--C}} \\
Closest & 465.7 & 53.9 & 42.3 & 561.9 \\
Customized & 45.7 & 4.5 & 33.1 & 83.4 \\
DPS & 13.6 & 2.4 & 32.9 & 48.9 \\
\addlinespace
\multicolumn{5}{l}{\textit{340 veh., $h=4$\,s, whole lot}} \\
Closest & 593.4 & 30.4 & 40.1 & 663.9 \\
Customized & 43.8 & 8.2 & 37.3 & 89.3 \\
DPS & 3.3 & 0.5 & 35.9 & 39.7 \\
\bottomrule
\end{tabular}
\end{table}

%% file: tables/ablation.tex
\begin{table}[t]
\centering
\caption{Ablation of the cost terms: training cost $F$ and mean parking time [s] on zones A, B, and C (20 seeds), averaged over \new{three} noisy CEM runs per variant. All terms: mean of the \new{four} noisy runs of \new{Section~\ref{sec:restarts}}. \new{$^\dagger$ some evaluation episodes contained a collision.}}
\label{tab:ablation}
\footnotesize
\begin{tabular}{lrccccc}
\toprule
 &  & \multicolumn{5}{c}{Veh. / $h$\,[s]} \\
\cmidrule(lr){3-7}
Variant & $F$ & 30/16 & 30/4 & 60/8 & 125/4 & 125/12 \\
\midrule
DPS & 0.775 & 27.6 & 34.4 & 30.3 & 48.9 & 33.8 \\
All terms & 0.781 & 27.8 & 34.2 & 30.3 & 47.6 & 34.1 \\
$w_I{=}0$ & 3.373 & 35.2 & 107.4 & 88.5 & 454.4 & 89.2$^\dagger$ \\
$w_B{=}0$ & 0.949 & 37.2 & 41.9 & 40.2 & 70.6 & 35.6 \\
$w_Z{=}0$ & 0.783 & 27.5 & 35.8 & 30.6 & 47.5 & 34.2 \\
$w_D{=}0$ & 0.841 & 36.6 & 33.8 & 32.5 & 56.0 & 33.7 \\
$w_T{=}0$ & 0.781 & 26.9 & 35.4 & 30.7 & 48.6 & 33.9 \\
$g{=}0$ & 0.794 & 28.1 & 34.2 & 30.6 & 55.5 & 34.5 \\
$w_{L2}{=}0$ & 0.851 & 35.6 & 36.9 & 33.6 & 46.1 & 33.4 \\
\bottomrule
\end{tabular}
\end{table}

%% file: tables/theta.tex
\begin{table}[t]
\centering
\caption{Optimized cost parameters $\theta$ of DPS and their search ranges.}
\label{tab:theta}
\footnotesize
\begin{tabular}{llcr}
\toprule
Param. & Meaning & Range & Value \\
\midrule
$w_T$ & route length (linear) & [$-$2.0, 2.0] & $-$1.70 \\
$w_I$ & interference & [0.0, 5.0] & 3.27 \\
$d_0$ & interference range [spots] & [0.5, 6.0] & 3.21 \\
$\tau$ & interference softness [spots] & [0.1, 2.0] & 0.13 \\
$\rho_c$ & weight of cruising vehicles' targets & [0.0, 1.0] & 0.91 \\
$w_B$ & being blocked on route & [0.0, 5.0] & 2.46 \\
$w_Z$ & zone change & [0.0, 5.0] & 1.83 \\
$w_D$ & demand pressure $\times$ far spots & [0.0, 4.0] & 3.78 \\
$\kappa$ & demand pressure slope & [1.0, 20.0] & 12.70 \\
$D_0$ & demand pressure threshold & [0.0, 1.5] & 0.50 \\
$w_q$ & entrance queue weight & [0.0, 1.0] & 0.78 \\
$g$ & blocking cost gated by escape option & [0.0, 1.0] & 0.98 \\
$w_{L2}$ & squared route length & [0.0, 5.0] & 1.34 \\
\bottomrule
\end{tabular}
\end{table}

%% file: tables/full.tex
\begin{table}[t]
\centering
\caption{Mean parking time [s] on the whole lot (not seen in training, 20 seeds); $h$: mean headway. Best per scenario in bold; \new{$^\dagger$ episodes with a collision; the simulation continues and all vehicles park.}}
\label{tab:full}
\footnotesize
\begin{tabular}{rrrrrrr}
\toprule
Veh. & $h$\,[s] & Random & Closest & Data-dr. & Custom. & DPS \\
\midrule
85 & 4 & 68.3 & 280.2 & 93.2 & 74.7 & \textbf{32.8} \\
 & 8 & 41.5 & 113.9 & 38.6 & 36.3 & \textbf{28.8} \\
 & 12 & 38.5 & 43.5 & 31.0 & 33.6 & \textbf{28.7} \\
 & 16 & 37.5 & 34.7 & 28.9 & 32.8 & \textbf{28.7} \\
\addlinespace
170 & 4 & 91.1 & 451.8 & 119.4 & 86.6 & \textbf{35.5} \\
 & 8 & 42.2 & 123.6$^{\dagger}$ & 38.5$^{\dagger}$ & 36.5 & \textbf{31.7} \\
 & 12 & 39.0 & 43.5 & 33.1 & 34.5 & \textbf{31.4} \\
 & 16 & 37.8 & 36.8 & 31.8 & 33.9 & \textbf{31.5} \\
\addlinespace
340 & 4 & 124.7 & 663.9 & 259.9 & 89.3 & \textbf{39.7} \\
 & 8 & 41.8 & 93.2$^{\dagger}$ & 53.6$^{\dagger}$ & 38.6 & \textbf{36.8} \\
 & 12 & 38.8 & 43.4 & 41.2 & 37.5 & \textbf{36.2} \\
 & 16 & 37.7 & 39.5 & 38.3 & 37.0 & \textbf{36.1} \\
\bottomrule
\end{tabular}
\end{table}

%% file: tables/preocc.tex
\begin{table}[t]
\centering
\caption{Mean parking time [s] in the partially occupied lot (mean headway 5\,s, 20 seeds): occupied fraction and number of entering vehicles. Best per scenario in bold.}
\label{tab:preocc}
\footnotesize
\begin{tabular}{rrrrrrr}
\toprule
Occ. & Veh. & Random & Closest & Data-dr. & Custom. & DPS \\
\midrule
30\% & 60 & 49.2 & 165.1 & 57.2 & 60.5 & \textbf{30.8} \\
 & 100 & 53.2 & 222.3 & 62.7 & 69.4 & \textbf{33.8} \\
\addlinespace
50\% & 60 & 49.6 & 151.4 & 55.9 & 66.2 & \textbf{32.6} \\
 & 100 & 53.9 & 197.8 & 58.6 & 74.2 & \textbf{35.6} \\
\addlinespace
70\% & 60 & 48.3 & 119.4 & 49.7 & 74.0 & \textbf{36.2} \\
 & 100 & 53.8 & 149.5 & 71.2 & 79.2 & \textbf{38.0} \\
\bottomrule
\end{tabular}
\end{table}

%% file: tables/zones.tex
\begin{table}[t]
\centering
\caption{Mean parking time [s] in zones F--I (not used in training, 20 seeds): vehicles / mean headway [s]. Best per scenario in bold.}
\label{tab:zones}
\footnotesize
\begin{tabular}{lrrrr}
\toprule
Policy & 60/4 & 60/8 & 129/4 & 129/8 \\
\midrule
Customized (best baseline) & 42.4 & 38.9 & 54.5 & 40.4 \\
DPS (trained on A--C) & 44.8 & 37.4 & \textbf{42.6} & \textbf{40.0} \\
DPS re-optimized on F--I & \textbf{39.8} & \textbf{35.6} & 44.1 & \textbf{40.0} \\
\bottomrule
\end{tabular}
\end{table}

%% file: tables/mpc.tex
\begin{table}[t]
\centering
\caption{Mean parking time [s] in the replay mode and in the tracking mode with the closed-loop nonlinear MPC (same arrival seeds); $\Delta$ = tracking $-$ replay.}
\label{tab:mpc}
\footnotesize
\begin{tabular}{lrrr}
\toprule
Policy & Replay & Tracking & $\Delta$ \\
\midrule
\multicolumn{4}{l}{\textit{30 veh., $h=8$\,s, whole lot}} \\
Random & 41.4 & 42.3 & +0.9 \\
Closest & 80.1 & 97.1 & +17.1 \\
Data-driven & 40.0 & 43.0 & +3.1 \\
Customized & 37.2 & 38.3 & +1.0 \\
DPS & 28.4 & 29.2 & +0.8 \\
\addlinespace
\multicolumn{4}{l}{\textit{125 veh., $h=4$\,s, zones A--C}} \\
Random & 231.0 & 246.5 & +15.6 \\
Closest & 563.6 & 581.3 & +17.7 \\
Data-driven & 513.3 & 506.5 & $-$6.8 \\
Customized & 80.7 & 101.6 & +20.8 \\
DPS & 47.5 & 52.1 & +4.6 \\
\bottomrule
\end{tabular}
\end{table}

%% file: tables/stats.tex
\begin{table}[t]
\centering
\caption{DPS versus the best baseline in each scenario: mean paired difference $\Delta$ in parking time over 20 seeds (negative = DPS faster) and $p$-value of the exact two-sided paired sign-flip permutation test\new{, Holm-corrected over all scenarios of the table}.}
\label{tab:stats}
\footnotesize
\begin{tabular}{llrr}
\toprule
Scenario & Best baseline & $\Delta$\,[s] & $p_{\mathrm{Holm}}$ \\
\midrule
\multicolumn{4}{l}{\textit{Zones A--C (Table~\ref{tab:abc})}} \\
30 veh., 4\,s & Customized & $-$13.2 & $<$0.001 \\
30 veh., 8\,s & Customized & $-$8.6 & $<$0.001 \\
30 veh., 12\,s & Customized & $-$8.3 & $<$0.001 \\
30 veh., 16\,s & Data-driven & $-$4.0 & 0.017 \\
60 veh., 4\,s & Customized & $-$25.4 & $<$0.001 \\
60 veh., 8\,s & Customized & $-$6.6 & $<$0.001 \\
60 veh., 12\,s & Customized & $-$4.5 & $<$0.001 \\
60 veh., 16\,s & Data-driven & $-$2.9 & 0.004 \\
125 veh., 4\,s & Customized & $-$34.4 & $<$0.001 \\
125 veh., 8\,s & Customized & $-$1.9 & 0.002 \\
125 veh., 12\,s & Customized & $-$0.8 & 0.008 \\
125 veh., 16\,s & Customized & $-$0.6 & 0.015 \\
\addlinespace
\multicolumn{4}{l}{\textit{Whole lot (Table~\ref{tab:full})}} \\
85 veh., 4\,s & Random & $-$35.5 & $<$0.001 \\
85 veh., 8\,s & Customized & $-$7.6 & $<$0.001 \\
85 veh., 12\,s & Data-driven & $-$2.3 & $<$0.001 \\
85 veh., 16\,s & Data-driven & $-$0.2 & 0.524 \\
170 veh., 4\,s & Customized & $-$51.2 & $<$0.001 \\
170 veh., 8\,s & Customized & $-$4.8 & $<$0.001 \\
170 veh., 12\,s & Data-driven & $-$1.7 & $<$0.001 \\
170 veh., 16\,s & Data-driven & $-$0.3 & 0.037 \\
340 veh., 4\,s & Customized & $-$49.6 & $<$0.001 \\
340 veh., 8\,s & Customized & $-$1.9 & $<$0.001 \\
340 veh., 12\,s & Customized & $-$1.3 & $<$0.001 \\
340 veh., 16\,s & Customized & $-$0.9 & $<$0.001 \\
\addlinespace
\multicolumn{4}{l}{\textit{Whole lot, mean headway (Fig.~\ref{fig:rate})}} \\
30 veh., 4\,s & Customized & $-$17.1 & $<$0.001 \\
30 veh., 8\,s & Customized & $-$7.7 & $<$0.001 \\
30 veh., 12\,s & Data-driven & $-$1.3 & 0.524 \\
30 veh., 16\,s & Data-driven & +2.3 & 0.004 \\
\addlinespace
\multicolumn{4}{l}{\textit{Whole lot, demand sweep (Fig.~\ref{fig:sweep})}} \\
30 veh., 5\,s & Customized & $-$12.7 & $<$0.001 \\
60 veh., 5\,s & Random & $-$19.8 & $<$0.001 \\
100 veh., 5\,s & Random & $-$23.4 & $<$0.001 \\
150 veh., 5\,s & Customized & $-$21.1 & $<$0.001 \\
250 veh., 5\,s & Customized & $-$12.3 & $<$0.001 \\
340 veh., 5\,s & Customized & $-$11.2 & $<$0.001 \\
\addlinespace
\multicolumn{4}{l}{\textit{Partially occupied lot (Table~\ref{tab:preocc})}} \\
60 veh., 5\,s, 30\% occ. & Random & $-$18.5 & $<$0.001 \\
60 veh., 5\,s, 50\% occ. & Random & $-$16.9 & $<$0.001 \\
60 veh., 5\,s, 70\% occ. & Random & $-$12.1 & $<$0.001 \\
100 veh., 5\,s, 30\% occ. & Random & $-$19.4 & $<$0.001 \\
100 veh., 5\,s, 50\% occ. & Random & $-$18.3 & $<$0.001 \\
100 veh., 5\,s, 70\% occ. & Random & $-$15.8 & $<$0.001 \\
\bottomrule
\end{tabular}
\end{table}

%% file: main.bbl
\begin{thebibliography}{10}
\providecommand{\url}[1]{#1}
\csname url@samestyle\endcsname
\providecommand{\newblock}{\relax}
\providecommand{\bibinfo}[2]{#2}
\providecommand{\BIBentrySTDinterwordspacing}{\spaceskip=0pt\relax}
\providecommand{\BIBentryALTinterwordstretchfactor}{4}
\providecommand{\BIBentryALTinterwordspacing}{\spaceskip=\fontdimen2\font plus
\BIBentryALTinterwordstretchfactor\fontdimen3\font minus
  \fontdimen4\font\relax}
\providecommand{\BIBforeignlanguage}[2]{{%
\expandafter\ifx\csname l@#1\endcsname\relax
\typeout{** WARNING: IEEEtran.bst: No hyphenation pattern has been}%
\typeout{** loaded for the language `#1'. Using the pattern for}%
\typeout{** the default language instead.}%
\else
\language=\csname l@#1\endcsname
\fi
#2}}
\providecommand{\BIBdecl}{\relax}
\BIBdecl

\bibitem{banzhaf2017future}
H.~Banzhaf, D.~Nienh{\"u}ser, S.~Knoop, and J.~M. Z{\"o}llner, ``The future of
  parking: A survey on automated valet parking with an outlook on high density
  parking,'' in \emph{IEEE Intelligent Vehicles Symposium (IV)}, 2017, pp.
  1827--1834.

\bibitem{wang2023pse}
Y.~Wang, ``Parking space allocation strategy optimization during planned
  special events,'' {MSc} thesis, Delft University of Technology, 2023.

\bibitem{rolfs2024terminal}
L.~Rolfs, L.~Panter, M.~Elgharwar, M.~Hoff-Hoffmeyer-Zlotnik, S.~Leohold, and
  M.~Freitag, ``Towards automated driving on automobile terminals,''
  \emph{Logistics Journal: Proceedings}, 2024.

\bibitem{shen2020fleet}
X.~Shen, X.~Zhang, and F.~Borrelli, ``Autonomous parking of vehicle fleet in
  tight environments,'' in \emph{American Control Conference (ACC)}, 2020, pp.
  3035--3040, arXiv:1910.02349.

\bibitem{dlp}
{UC Berkeley MPC Lab}, ``Dragon lake parking ({DLP}) dataset,''
  \url{https://sites.google.com/berkeley.edu/dlp-dataset}, accessed 2026-10.

\bibitem{shen2022parkpredict}
X.~Shen, M.~Lacayo, N.~Guggilla, and F.~Borrelli, ``{ParkPredict+}: Multimodal
  intent and motion prediction for vehicles in parking lots with {CNN} and
  transformer,'' in \emph{IEEE International Conference on Intelligent
  Transportation Systems (ITSC)}, 2022, pp. 3999--4004, arXiv:2204.10777.

\bibitem{shen2026parking}
X.~Shen, Y.~Choi, A.~Wong, F.~Borrelli, S.~Moura, and S.~Woo, ``Parking of
  connected automated vehicles: Vehicle control, parking assignment, and
  multi-agent simulation,'' \emph{International Journal of Urban Sciences}, pp.
  1--33, 2026.

\bibitem{roughgarden2002selfish}
T.~Roughgarden and {\'E}.~Tardos, ``How bad is selfish routing?'' \emph{Journal
  of the ACM}, vol.~49, no.~2, pp. 236--259, 2002.

\bibitem{xie2023drl}
J.~Xie, Z.~He, and Y.~Zhu, ``A {DRL} based cooperative approach for parking
  space allocation in an automated valet parking system,'' \emph{Applied
  Intelligence}, vol.~53, no.~5, pp. 5368--5387, 2023.

\bibitem{rubinstein1999cem}
R.~Y. Rubinstein, ``The cross-entropy method for combinatorial and continuous
  optimization,'' \emph{Methodology and Computing in Applied Probability},
  vol.~1, no.~2, pp. 127--190, 1999.

\bibitem{deboer2005tutorial}
P.-T. de~Boer, D.~P. Kroese, S.~Mannor, and R.~Y. Rubinstein, ``A tutorial on
  the cross-entropy method,'' \emph{Annals of Operations Research}, vol. 134,
  no.~1, pp. 19--67, 2005.

\bibitem{mannor2003cem}
S.~Mannor, R.~Rubinstein, and Y.~Gat, ``The cross entropy method for fast
  policy search,'' in \emph{International Conference on Machine Learning
  (ICML)}, 2003.

\bibitem{deisenroth2013survey}
M.~P. Deisenroth, G.~Neumann, and J.~Peters, ``A survey on policy search for
  robotics,'' \emph{Foundations and Trends in Robotics}, vol.~2, no. 1--2, pp.
  1--142, 2013.

\bibitem{geng2013smart}
Y.~Geng and C.~G. Cassandras, ``New ``smart parking'' system based on resource
  allocation and reservations,'' \emph{IEEE Transactions on Intelligent
  Transportation Systems}, vol.~14, no.~3, pp. 1129--1139, 2013.

\bibitem{kotb2016iparker}
A.~O. Kotb, Y.-C. Shen, X.~Zhu, and Y.~Huang, ``{iParker}---a new smart
  car-parking system based on dynamic resource allocation and pricing,''
  \emph{IEEE Transactions on Intelligent Transportation Systems}, vol.~17,
  no.~9, pp. 2637--2647, 2016.

\bibitem{boateng2025avpc}
G.~O. Boateng, H.~Si, H.~Xia, X.~Guo, C.~Chen, I.~O. Agyemang, and N.~Ansari,
  ``Automated valet parking and charging: A dynamic pricing and
  reservation-based framework leveraging multi-agent reinforcement learning,''
  \emph{IEEE Transactions on Intelligent Vehicles}, vol.~10, no.~2, pp.
  1010--1029, 2025.

\bibitem{zhang2022online}
X.~Zhang, C.~Zhao, F.~Liao, X.~Li, and Y.~Du, ``Online parking assignment in an
  environment of partially connected vehicles: A multi-agent deep reinforcement
  learning approach,'' \emph{Transportation Research Part C: Emerging
  Technologies}, vol. 138, p. 103624, 2022.

\bibitem{banzhaf2017kdeques}
H.~Banzhaf, F.~Quedenfeld, D.~Nienh{\"u}ser, S.~Knoop, and J.~M. Z{\"o}llner,
  ``High density valet parking using k-deques in driveways,'' in \emph{IEEE
  Intelligent Vehicles Symposium (IV)}, 2017, pp. 1413--1420.

\bibitem{guo2023garage}
T.~Guo and J.~Yu, ``Toward efficient physical and algorithmic design of
  automated garages,'' in \emph{IEEE International Conference on Robotics and
  Automation (ICRA)}, 2023, pp. 1364--1370, arXiv:2302.01305.

\bibitem{choe2026drop}
B.~Choe, M.~Kang, and H.~Ahn, ``High-density automated valet parking with
  relocation-free sequential operations,'' in \emph{IEEE International
  Conference on Intelligent Transportation Systems (ITSC)}, 2026,
  arXiv:2603.23803.

\bibitem{okoso2019mapf}
A.~Okoso, K.~Otaki, and T.~Nishi, ``Multi-agent path finding with priority for
  cooperative automated valet parking,'' in \emph{IEEE Intelligent
  Transportation Systems Conference (ITSC)}, 2019, pp. 2135--2140.

\bibitem{chen2026avpc}
C.~Chen, H.~Si, G.~O. Boateng, X.~Guo, and D.~Yao, ``Prioritized multi-agent
  path finding for {AVPC} leveraging distributional dueling {DQN},'' \emph{IEEE
  Open Journal of Intelligent Transportation Systems}, vol.~7, pp. 1809--1820,
  2026.

\bibitem{kneissl2021multi}
M.~Kneissl, A.~K. Madhusudhanan, A.~Molin, H.~Esen, and S.~Hirche, ``A
  multi-vehicle control framework with application to automated valet
  parking,'' \emph{IEEE Transactions on Intelligent Transportation Systems},
  vol.~22, no.~9, pp. 5697--5707, 2021.

\bibitem{islam2026dmvavp}
Z.~Islam and M.~El-Darieby, ``{DMV-AVP}: Distributed multi-vehicle autonomous
  valet parking using {Autoware},'' in \emph{IEEE Intelligent Vehicles
  Symposium (IV)}, 2026, pp. 1255--1260.

\bibitem{wei2026copark}
J.~Wei, Y.~Chen, S.~Song, Y.~Wu, A.~Rehr, and A.~Valada, ``{CoPark}: Learning
  reactive parking via self-play,'' \emph{arXiv preprint arXiv:2606.04149},
  2026.

\bibitem{salimans2017es}
T.~Salimans, J.~Ho, X.~Chen, S.~Sidor, and I.~Sutskever, ``Evolution strategies
  as a scalable alternative to reinforcement learning,'' \emph{arXiv preprint
  arXiv:1703.03864}, 2017.

\bibitem{mania2018simple}
H.~Mania, A.~Guy, and B.~Recht, ``Simple random search of static linear
  policies is competitive for reinforcement learning,'' in \emph{Advances in
  Neural Information Processing Systems (NeurIPS)}, 2018.

\bibitem{szita2006tetris}
I.~Szita and A.~L{\H{o}}rincz, ``Learning {Tetris} using the noisy
  cross-entropy method,'' \emph{Neural Computation}, vol.~18, no.~12, pp.
  2936--2941, 2006.

\bibitem{verma2018pirl}
A.~Verma, V.~Murali, R.~Singh, P.~Kohli, and S.~Chaudhuri, ``Programmatically
  interpretable reinforcement learning,'' in \emph{International Conference on
  Machine Learning (ICML)}, 2018.

\bibitem{hansen2016cma}
N.~Hansen, ``The {CMA} evolution strategy: A tutorial,'' \emph{arXiv preprint
  arXiv:1604.00772}, 2016.

\bibitem{ault2020interpretable}
J.~Ault, J.~P. Hanna, and G.~Sharon, ``Learning an interpretable traffic signal
  control policy,'' in \emph{International Conference on Autonomous Agents and
  Multiagent Systems (AAMAS)}, 2020, pp. 88--96.

\bibitem{kong2015kinematic}
J.~Kong, M.~Pfeiffer, G.~Schildbach, and F.~Borrelli, ``Kinematic and dynamic
  vehicle models for autonomous driving control design,'' in \emph{Proc. IEEE
  Intelligent Vehicles Symposium (IV)}, 2015, pp. 1094--1099.

\bibitem{hart1968astar}
P.~E. Hart, N.~J. Nilsson, and B.~Raphael, ``A formal basis for the heuristic
  determination of minimum cost paths,'' \emph{IEEE Transactions on Systems
  Science and Cybernetics}, vol.~4, no.~2, pp. 100--107, 1968.

\bibitem{hoffmann2007stanley}
G.~M. Hoffmann, C.~J. Tomlin, M.~Montemerlo, and S.~Thrun, ``Autonomous
  automobile trajectory tracking for off-road driving: Controller design,
  experimental validation and racing,'' in \emph{American Control Conference
  (ACC)}, 2007, pp. 2296--2301.

\bibitem{reeds1990optimal}
J.~A. Reeds and L.~A. Shepp, ``Optimal paths for a car that goes both forwards
  and backwards,'' \emph{Pacific Journal of Mathematics}, vol. 145, no.~2, pp.
  367--393, 1990.

\bibitem{andersson2019casadi}
J.~A.~E. Andersson, J.~Gillis, G.~Horn, J.~B. Rawlings, and M.~Diehl,
  ``{CasADi}: a software framework for nonlinear optimization and optimal
  control,'' \emph{Mathematical Programming Computation}, vol.~11, no.~1, pp.
  1--36, 2019.

\bibitem{wachter2006ipopt}
A.~W{\"a}chter and L.~T. Biegler, ``On the implementation of an interior-point
  filter line-search algorithm for large-scale nonlinear programming,''
  \emph{Mathematical Programming}, vol. 106, no.~1, pp. 25--57, 2006.

\bibitem{ames2019cbf}
A.~D. Ames, S.~Coogan, M.~Egerstedt, G.~Notomista, K.~Sreenath, and P.~Tabuada,
  ``Control barrier functions: Theory and applications,'' in \emph{European
  Control Conference (ECC)}, 2019, pp. 3420--3431.

\bibitem{dresner2008aim}
K.~Dresner and P.~Stone, ``A multiagent approach to autonomous intersection
  management,'' \emph{Journal of Artificial Intelligence Research}, vol.~31,
  pp. 591--656, 2008.

\end{thebibliography}
